\documentclass[11pt,letterpaper]{article}
\usepackage[T1]{fontenc}
\usepackage{lmodern}
\usepackage[margin=0.9in]{geometry}
\usepackage{amsmath,amssymb,amsthm,mathtools}
\usepackage{graphicx}
\usepackage{authblk}
\usepackage[numbers,sort&compress]{natbib}
\usepackage[hyphens]{url}
\usepackage[hidelinks,linktoc=all]{hyperref}
\usepackage{bookmark}
\usepackage{microtype,enumitem,booktabs,xcolor,tikz}
\newcommand{\doi}[1]{\href{https://doi.org/#1}{\textsc{doi}}}
\setlist{itemsep=1pt,topsep=4pt,leftmargin=2em}
\allowdisplaybreaks[2]
\newtheorem{theorem}{Theorem}[section]
\newtheorem{lemma}[theorem]{Lemma}
\newtheorem{corollary}[theorem]{Corollary}
\newtheorem{proposition}[theorem]{Proposition}

\newtheorem{mainresult}{Theorem}

\theoremstyle{definition}
\newtheorem{definition}[theorem]{Definition}
\newtheorem{example}[theorem]{Example}
\theoremstyle{remark}

\newcommand{\Tr}{\operatorname{Tr}}
\newcommand{\T}{\mathsf T}
\newcommand{\R}{\mathbb R}
\newcommand{\norm}[1]{\lVert#1\rVert}
\newcommand{\C}{\mathbb C}
\newcommand{\GL}{\mathrm{GL}}
\newcommand{\ip}[2]{\langle #1,#2\rangle}
\newcommand{\Ad}{\mathrm{Ad}}
\newcommand{\gG}{\mathcal G}
\newcommand{\cO}{\mathcal O}
\newcommand{\cE}{\mathcal E}
\newcommand{\cA}{\mathcal A}
\newcommand{\E}{\mathbb E}
\newcommand{\spec}{\operatorname{spec}}

\newcommand{\diag}{\operatorname{diag}}
\newcommand{\id}{\operatorname{id}}

\newcommand{\ii}{\mathrm i}

\newcommand{\re}{\operatorname{Re}}
\newcommand{\im}{\operatorname{Im}}

\usetikzlibrary{arrows.meta,positioning}
\tikzset{
  treeleaf/.style={
    draw, rounded corners=2pt, fill=black!3,
    minimum width=16mm, minimum height=9mm, inner sep=4pt
  },
  treemean/.style={
    draw, circle, fill=white,
    minimum size=11mm, inner sep=1pt
  },
  treeedge/.style={
    -{Stealth[length=2mm,width=1.4mm]}, semithick
  },
  treefactor/.style={
    fill=white, inner sep=2pt, font=\small
  },
  treeweight/.style={font=\small, align=center}
}

\usepackage{orcidlink}
\usepackage[labelfont=bf,labelsep=space]{caption}
\hypersetup{pdftitle={Characterization of additive quantum R\'enyi divergences},pdfauthor={Pratik Roy},
 pdfsubject={Matrix interpolation and the comparison of quantum experiments},
 pdfkeywords={quantum R\'enyi divergence, matrix interpolation, data processing, sufficiency, quantum channels}}
\title{\huge Characterization of additive quantum R\'enyi divergences}

\author{Pratik Roy\footnote{{\texttt{roy.pratik92@gmail.com}}}\,\kern.16em\textsuperscript{\large\protect\orcidlink{0000-0003-4327-3132}}}
\affil{Institute of Mathematics, University of Warsaw, 
Banacha 2, 02-097 Warsaw, Poland}

\date{}

\newcommand{\figurePalette}{%
  \ifdefined\StripToCircleMono
    \colorlet{aInk}{black!78}
    \colorlet{bInk}{black}
    \colorlet{cInk}{black!62}
    \colorlet{mixink}{black}
    \colorlet{aTint}{black!10}
    \colorlet{bTint}{black!22}
    \colorlet{cTint}{black!3}
  \else
    \definecolor{aInk}{HTML}{007A72}
    \definecolor{bInk}{HTML}{635299}
    \definecolor{cInk}{HTML}{AE4821}
    \definecolor{mixink}{HTML}{1E4566}
    \colorlet{aTint}{aInk!11}
    \colorlet{bTint}{bInk!16}
    \colorlet{cTint}{cInk!10}
  \fi
  \colorlet{rhoInk}{aInk}
  \colorlet{refInk}{bInk}
  \colorlet{phaseInk}{cInk}
}

\tikzset{
  figmath/.style={anchor=base,inner sep=0pt},
  figchange/.style={-{Stealth[length=2mm,width=1.4mm]},semithick,draw=mixink,text=mixink},
  figsite/.style={circle,draw=refInk,text=refInk,fill=refInk!6,
                  minimum size=6.4mm,line width=.6pt,inner sep=1pt,
                  text height=6.4pt,text depth=.2pt},
  figedge/.style={-{Stealth[length=2mm,width=1.4mm]},draw=#1,text=#1,line width=.75pt}
}

\newcommand{\drawMeanTree}{%
  \begin{tikzpicture}[
    font=\normalsize, x=20mm, y=20mm,
    treeink/.style={draw=##1,text=##1,fill=##1!6}
  ]
    \figurePalette

    \node[treemean] (root) at (0,0) {$\#_{\theta_2}$};
    \node[treemean,treeink=mixink] (inner) at (-1,-1) {$\#_{\theta_1}$};
    \node[treeleaf,treeink=aInk] (first) at (-2,-2) {$\rho^{-s_1}$};
    \node[treeleaf,treeink=bInk] (second) at (0,-2) {$\sigma^{-t}$};
    \node[treeleaf,treeink=cInk] (third) at (1,-1) {$\rho^{-s_2}$};
    \pgfmathsetlengthmacro{\leafOffset}{4.5mm+.5\pgflinewidth}
    \draw[treeedge] (inner.north east) -- node[treefactor,above left] {$1-\theta_2$} (root.south west);
    \draw[treeedge] ([xshift=-\leafOffset,yshift=\leafOffset]third.center) -- node[treefactor,above right] {$\theta_2$} (root.south east);
    \draw[treeedge] ([xshift=\leafOffset,yshift=\leafOffset]first.center) -- node[treefactor,above left] {$1-\theta_1$} (inner.south west);
    \draw[treeedge] ([xshift=-\leafOffset,yshift=\leafOffset]second.center) -- node[treefactor,above right] {$\theta_1$} (inner.south east);

    \node[treeweight] at ([yshift=-8mm]first.center) {$\textcolor{aInk}{w_1}=(1-\theta_2)(1-\theta_1)$};
    \node[treeweight] at ([yshift=-8mm]second.center) {$\textcolor{bInk}{w_2}=(1-\theta_2)\theta_1$};
    \node[treeweight] at ([yshift=-8mm]third.center) {$\textcolor{cInk}{w_3}=\theta_2$};

    \node[above=5mm] at (current bounding box.north) {
      $K_{\mathcal T}
       =(\textcolor{aInk}{\rho^{-s_1}}
         \textcolor{mixink}{\#_{\theta_1}}
         \textcolor{bInk}{\sigma^{-t}})
         \#_{\theta_2}\textcolor{cInk}{\rho^{-s_2}}$
    };

    \node[below=4mm] at (current bounding box.south) {
      $u=\textcolor{aInk}{w_1}s_1+\textcolor{cInk}{w_3}s_2,\qquad
       v=\textcolor{bInk}{w_2}t,\qquad c=u+v$
    };
  \end{tikzpicture}%
}

\newcommand{\drawStripToCircle}{%
\begin{tikzpicture}[x=1cm,y=1cm,font=\small,
    heading/.style={font=\small\sffamily,anchor=base,inner sep=0pt},
    edge/.style={-{Stealth[length=1.55mm,width=1.1mm]},line width=.55pt},
    leaf/.style={draw=##1,fill=##1!6,text=##1,rounded corners=1.3pt,
                 minimum width=7.2mm,minimum height=6.2mm,inner sep=1pt},
    mean/.style={circle,minimum size=7.1mm,inner sep=1pt,draw=##1,text=##1},
    measure/.style={font=\footnotesize,inner sep=0pt},
    mesh/.style={draw=black!27,line width=.3pt},
    rim/.style={line width=1.65pt},
    level/.style={line width=.8pt,dash pattern=on 2.4pt off 1.65pt},
    joint/.style={draw=black!80,fill=white,line width=.5pt}
]
\figurePalette
\node[heading] at (1.62,2.18) {The tree};
\begin{scope}[shift={(2.06,.88)},x=8.8mm,y=8.8mm]
  \node[mean=black] (K) at (0,0) {$K$};
  \node[mean=mixink,fill=mixink!6] (M) at (-1,-1) {$M$};
  \node[leaf=cInk] (C) at (1,-1) {$C$};
  \node[leaf=aInk] (A) at (-2,-2) {$A$};
  \node[leaf=bInk] (B) at (0,-2) {$B$};
  \pgfmathsetlengthmacro{\leafOffset}{3.1mm+.5\pgflinewidth}
  \draw[edge] ([xshift=\leafOffset,yshift=\leafOffset]A.center)
    -- (M.south west);
  \draw[edge] ([xshift=-\leafOffset,yshift=\leafOffset]B.center)
    -- (M.south east);
  \draw[edge] (M.north east) -- (K.south west);
  \draw[edge] ([xshift=-\leafOffset,yshift=\leafOffset]C.center)
    -- (K.south east);
  \node[measure] at (-1.75,-1.25) {$\tfrac12$};
  \node[measure] at (-.25,-1.25) {$\tfrac12$};
  \node[measure] at (-.75,-.25) {$\tfrac23$};
  \node[measure] at (.75,-.25) {$\tfrac13$};
\end{scope}
\node[figmath] at (1.62,-1.78) {$M=A\#_{1/2}B$};
\foreach \x/\titletext/\wtL/\colL/\wtR/\colR/\markx/\wt/\ink/\den in {
  4.80/First strip/A/aInk/B/bInk/0/M/mixink/2,
  7.62/Second strip/M/mixink/C/cInk/-.31/K/black/3}{
  \begin{scope}[shift={(\x,0)}]
    \node[heading] at (0,2.18) {\titletext};
    \foreach \k in {-4,...,4} \draw[mesh] (-.93,.31*\k)--(.93,.31*\k);
    \foreach \k in {-2,...,2} \draw[mesh] (.31*\k,-1.24)--(.31*\k,1.24);
    \foreach \u/\lab/\clr/\val in {-.93/\wtL/\colL/0,.93/\wtR/\colR/1}{
      \draw[rim,\clr] (\u,-1.08)--(\u,1.08);
      \foreach \s in {-1,1}
        \draw[\clr,line width=1.1pt,densely dotted] (\u,1.12*\s)--(\u,1.34*\s);
      \node[figmath,text=\clr] at (\u,1.49) {$\lab$};
      \node[figmath] at (\u,-1.78) {$\val$};
    }
    \draw[level,\ink] (\markx,-1.34)--(\markx,1.34);
    \fill[\ink] (\markx,0) circle (1.5pt);
    \node[figmath,text=\ink] at (\markx,1.49) {$\wt$};
    \node[figmath] at (\markx,-1.78) {$\tfrac{1}{\den}$};
  \end{scope}
}
\draw[edge,mixink] (5.07,1.73) .. controls (5.45,2.11) and (6.04,2.11) .. (6.42,1.73);
\draw[figchange] (8.81,0)--(9.87,0)
 node[midway,above=1pt] {$\varphi_{1/3}$}
 node[midway,below=1pt,font=\footnotesize] {$\tfrac13\mapsto 0$};
\def\rad{1.12}
\begin{scope}[shift={(11.65,0)}]
  \node[heading] at (0,2.18) {Two arcs};
  \begin{scope}[scale=\rad]
    \begin{scope}
      \clip (0,0) circle (1);
      \draw[mesh] (-1,0)--(1,0);
      \foreach \k in {1,2,3,4}{
        \pgfmathsetmacro{\tval}{exp(-pi*\k/6)}
        \pgfmathsetmacro{\yc}{sin(60)*(1+\tval^2)/(1-\tval^2)}
        \pgfmathsetmacro{\rc}{sin(60)*2*\tval/(1-\tval^2)}
        \draw[mesh] (.5,\yc) circle (\rc) (.5,-\yc) circle (\rc);
      }
      \foreach \ang in {90,150}{
        \pgfmathsetmacro{\rc}{sin(60)/sin(\ang)}
        \draw[mesh] (60:1) arc (\ang:{360-\ang}:\rc);
      }
      \draw[level] (60:1) arc (120:240:1);
      \draw[mesh] (60:1)--(-60:1) (60:1) arc (30:-30:{sqrt(3)});
    \end{scope}
    \draw[rim,mixink] (60:1) arc (60:300:1);
    \draw[rim,cInk] (-60:1) arc (-60:60:1);
    \foreach \ang in {-60,60} \draw[joint] (\ang:1) circle (1.4pt);
  \end{scope}
  \fill (0,0) circle (1.55pt);
  \node[fill=white,inner sep=.45pt,font=\footnotesize] at (-.20,0) {$0$};
  \foreach \u/\lab/\clr/\num in {-1.46/M/mixink/2,1.46/C/cInk/1}{
    \node[text=\clr] at (\u,.30) {$\lab$};
    \node[text=\clr] at (\u,-.25) {$\tfrac{\num}3$};
  }
  \node[figmath] at (0,-1.78) {$K=M\#_{1/3}C$};
\end{scope}
\draw[black!32,thin] (13.68,-2.00)--(13.68,2.45);
\begin{scope}[shift={(15.24,0)}]
  \node[heading] at (0,2.18) {Three arcs};
  \foreach \a/\b/\clr/\tone/\lab/\ang in {
      60/180/aInk/aTint/A/120,180/300/bInk/bTint/B/240,-60/60/cInk/cTint/C/0}{
    \fill[\tone] (0,0)--(\a:\rad) arc (\a:\b:\rad)--cycle;
    \draw[mesh] (0,0)--(\a:\rad);
    \draw[rim,\clr] (\a:\rad) arc (\a:\b:\rad);
    \node[text=\clr] at (\ang:.62) {$\lab$};
  }
  \foreach \ang in {60,180,300} \draw[joint] (\ang:\rad) circle (1.4pt);
  \fill (0,0) circle (1.55pt);
  \node[figmath] at (0,-1.78) {$R[W]$};
\end{scope}
\end{tikzpicture}%
}

\newcommand{\drawHalfOrderCircles}{%
\begin{tikzpicture}[x=1cm,y=1cm,font=\small]
\figurePalette
\foreach \x/\lab/\ink/\tone/\j in {-1.3/\rho/rhoInk/aTint/1,1.3/\sigma/refInk/bTint/2}{
  \begin{scope}[shift={(\x,0)}]
    \fill[\tone] (90:1) arc(90:-90:1)--cycle;
    \draw (0,0) circle (1) (0,1)--(0,-1);
    \node at (-.43,0) {$I$};
    \node[text=\ink] at (.43,0) {$\lab$};
    \node[figmath] at (0,-1.47) {$R_{\j}=\textcolor{\ink}{\lab^{1/2}}$};
  \end{scope}
  \begin{scope}[shift={(\x+7,0)}]
    \draw[fill=\tone] (0,0) circle (1);
    \node[text=\ink] at (0,0) {$\lab$};
    \node[figmath] at (0,-1.47) {$R_{\j}=\textcolor{\ink}{\lab}$};
  \end{scope}
}
\foreach \x/\r in {0/1,7/{1/2}}{
  \node[figmath] at (\x,1.30) {$r=\r$};
  \draw[thin] (\x-2.4,-1.72)--(\x+2.4,-1.72);
}
\node[figmath] at (0,-2.20) {$\Tr \rho^{1/2}\sigma^{1/2}$};
\node[figmath] at (7,-2.20) {$\Tr (\rho^{1/2}\sigma\rho^{1/2})^{1/2}$};
\end{tikzpicture}%
}

\newcommand{\drawOrderOneLimits}{%
\begin{tikzpicture}[x=1cm,y=1cm,font=\small]
\figurePalette
\path[use as bounding box] (-1.9,-2.25) rectangle (9.5,1.02);
\begin{scope}
  \fill[aTint] (0,0)--(0:1) arc(0:90:1)--cycle;
  \fill[bTint] (0,0)--(90:1) arc(90:180:1)--cycle;
  \draw (0,0) circle (1) (-1,0)--(1,0) (0,0)--(0,1);
  \node[text=rhoInk] at (.43,.43) {$\rho$};
  \node[text=refInk] at (-.43,.43) {$\sigma$};
  \node at (0,-.43) {$I$};
  \node[figmath] at (0,-1.47) {$P$};
  \node[figmath] at (0,-2.05) {$W=\rho^{-1/4}P\rho^{-1/4}$};
\end{scope}
\draw[figchange] (1.38,0)--(6.22,0)
  node[midway,above=2pt,font=\small\sffamily] {reflect in the real axis}
  node[midway,below=2pt] {$A\longmapsto\rho^{1/2}A^{-1}\rho^{1/2}$};
\begin{scope}[xshift=7.6cm]
  \fill[aTint] (0,0)--(0:1) arc(0:180:1)--cycle;
  \fill[bTint] (0,0)--(180:1) arc(180:270:1)--cycle;
  \draw (0,0) circle (1) (-1,0)--(1,0) (0,0)--(0,-1);
  \node at (.43,-.43) {$I$};
  \node[text=refInk] at (-.43,-.43) {$B$};
  \node[text=rhoInk] at (0,.43) {$\rho$};
  \node[figmath] at (0,-1.47) {$\widehat P$};
  \node[figmath] at (0,-2.05) {$W^{-1}=\rho^{-1/4}\widehat P\rho^{-1/4}$};
\end{scope}
\end{tikzpicture}%
}

\newcommand{\drawCoherenceCycles}{%
\begin{tikzpicture}[font=\small,x=1cm,y=1cm]
\figurePalette
\path[use as bounding box] (-1.6,-2.14) rectangle (10.90,1.42);
\begin{scope}
  \fill[aTint] (0,0)--(0:1) arc(0:90:1)--cycle;
  \fill[bTint] (0,0)--(90:1) arc(90:180:1)--cycle;
  \draw (0,0) circle (1) (-1,0)--(1,0) (0,-1)--(0,1);
  \draw[figedge=rhoInk] (4:1.13) arc(4:86:1.13);
  \draw[figedge=refInk] (94:1.13) arc(94:176:1.13);
  \node[text=rhoInk] at (.43,.43) {$\rho^s$};
  \node[text=refInk] at (-.43,.43) {$\sigma^s$};
  \node at (-.43,-.43) {$I$};
  \node at (.43,-.43) {$I$};
  \node at (1.36,0) {$1$};
  \node[figmath] at (0,-1.99) {$P_s$};
\end{scope}
\pgfmathsetmacro{\halfheight}{1.25*sqrt(3)/2}
\foreach \x/\ink/\u/\v/\w/\arr in {4.65/rhoInk/01/12/20/->,9.30/phaseInk/10/21/02/<-}{
  \begin{scope}[shift={(\x,0)},edge/.style={figedge=\ink,
       >={Stealth[length=2mm,width=1.4mm]},arrows/.expanded=\arr}]
    \node[figsite] (A) at (0,\halfheight) {$0$};
    \node[figsite] (B) at (-1.25,-\halfheight) {$1$};
    \node[figsite] (C) at (1.25,-\halfheight) {$2$};
    \draw[edge] (A)--node[midway,left=1pt] {$\rho_{\u}$} (B);
    \draw[edge] (B)--node[midway,below=1pt] {$\rho_{\v}$} (C);
    \draw[edge] (C)--node[midway,right=1pt] {$\rho_{\w}$} (A);
  \end{scope}
}
\node[figmath,text=rhoInk] at (4.65,-1.99) {$\rho_{01}\rho_{12}\rho_{20}$};
\node[figmath,text=phaseInk] at (9.30,-1.99) {$\overline{\rho_{01}\rho_{12}\rho_{20}}$};
\end{tikzpicture}%
}

\newcommand{\drawFourLevelRing}{%
\begin{tikzpicture}[font=\small,x=1cm,y=1cm,
    upper/.style={figmath,yshift=2.1mm},lower/.style={figmath,yshift=-4.5mm}]
\figurePalette
\node[figsite] (A) at (0,1.2) {$0$};
\node[figsite] (B) at (2.4,1.2) {$1$};
\node[figsite] (C) at (2.4,-1.2) {$2$};
\node[figsite] (D) at (0,-1.2) {$3$};
\draw[figedge=rhoInk] (A)--node[upper] {$r$} (B);
\draw[figedge=rhoInk] (B)--node[right=1pt] {$r$} (C);
\draw[figedge=rhoInk] (C)--node[lower] {$r$} (D);
\draw[figedge=phaseInk] (D)--node[left=1pt] {$r e^{\ii\varphi}$} (A);
\foreach \row/\u/\lab/\ink/\side in {A/3/{r e^{\ii\varphi}}/phaseInk/upper,D/{3'}/r/rhoInk/lower}{
  \node[figsite] (P) at ([xshift=58mm]\row.center) {$\u$};
  \node[figsite] (Q) at ([xshift=24mm]P.center) {$0$};
  \node[figsite] (S) at ([xshift=24mm]Q.center) {$1$};
  \draw[figedge=\ink] (P)--node[\side] {$\lab$} (Q);
  \draw[figedge=rhoInk] (Q)--node[\side] {$r$} (S);
}
\draw[figchange] (3.2,0)--node[above=1pt,font=\small\sffamily] {omit $2$} (5.0,0);
\draw[figchange] (5.8,.66)--node[right=3pt] {$|3'\rangle=e^{\ii\varphi}|3\rangle$} (5.8,-.66);
\end{tikzpicture}%
}

\numberwithin{equation}{section}

\begin{document}
\maketitle
\begin{abstract}
For faithful states on finite dimensional systems, we characterize all quantum extensions of the classical R\'enyi divergence that are additive under tensor products and monotone under quantum channels. We impose no continuity assumption. 
At every positive finite order $\alpha\neq1$, the extensions form a Bauer simplex, with each extension a unique probability mixture of the extreme extensions. The extreme points are precisely the simultaneous pointwise limits of a two-circle complex interpolation construction. 
At order one, every additive quantum relative entropy admits a limiting one-circle representation and can be approached by extreme extensions along any prescribed sequence of other orders tending to one. 
We prove a representation theorem for multiplicative functions of positive matrices. The same interpolation method also gives a one-circle representation of multivariate matrix means respecting direct sums and tensor products.
All divergences are monotone under trace-preserving $2$-positive maps, and at each positive finite order some divergence distinguishes an experiment from its transpose.
In dimensions at most $d\geq2$, the extreme extensions at any $2d-2$ distinct positive finite orders suffice to determine a faithful binary quantum experiment up to mutual simulation. This number is optimal even for classical experiments.
\end{abstract}

\clearpage
\begingroup
\renewcommand{\baselinestretch}{.90}\small
\tableofcontents
\endgroup
\clearpage

\section{Introduction}\label{sec:intro}



A classical binary experiment has two possible probability distributions $\mathbf{p},\mathbf{q}$. For an outcome $j$, the logarithmic likelihood ratio $\log(p_j/q_j)$ measures the evidence in favour of $\mathbf{p}$ over $\mathbf{q}$. How should we combine the contributions of the individual outcomes? In 1961 R\'enyi~\cite{Renyi:1961} required information gains to add for independent experiments and to combine according to a suitable mean for mutually exclusive alternatives. For normalized $\mathbf{p},\mathbf{q}$ this gives
\[
  D(\mathbf{p},\mathbf{q})=g^{-1}\left(\sum_j p_j\,g\left(\log\frac{p_j}{q_j}\right)\right)
\]
for a continuous strictly increasing $g$. To apply the same rule to a subset of outcomes, R\'enyi allowed total masses less than one. Tensoring with a one-point pair of masses $a,b\in(0,1]$ shifts every log likelihood ratio by $\log(a/b)$, which can be any real number. Additivity requires the mean to shift by the same amount. This leaves only linear and exponential scales up to affine transformations. A continuity condition as a mass tends to zero selects the positive orders. For strictly positive probability distributions on a finite set the resulting divergences are, in natural logarithms,
\begin{equation}\label{eq:classical}
 D_\alpha(\mathbf{p},\mathbf{q})=\frac{\log M_\alpha(\mathbf{p},\mathbf{q})}{\alpha-1},
 \qquad M_\alpha(\mathbf{p},\mathbf{q})=\sum_j q_j\left(\frac{p_j}{q_j}\right)^\alpha
                  \qquad(\alpha>0,\ \alpha\ne1).
\end{equation}
At order one the continuous limit is the relative entropy
\begin{equation}\label{eq:classicalone}
                 D_1(\mathbf{p},\mathbf{q})=\sum_j p_j\log\frac{p_j}{q_j}.
\end{equation}
An important property of these formulas is that, if we process outcomes by a stochastic map, the divergence can only decrease or stay the same. This is the \emph{data processing inequality} (DPI).

We want to understand possible meaningful ways to combine outcomes when the two states we receive are described by density matrices $\rho$ and $\sigma$. If the matrices commute, we can read off $\mathbf{p}$ and $\mathbf{q}$ in a common eigenbasis. Otherwise the classical formula leaves us a choice of where to place the matrix powers. Petz's theory of quasi-entropies~\cite{Petz:1986entropies} gives the prescription $M_\alpha=\Tr\rho^\alpha\sigma^{1-\alpha}$. M\"uller-Lennert et al.~\cite{Muller-Lennert:2013renyi} formulated quantum analogues of R\'enyi's axioms and introduced the \emph{sandwiched} R\'enyi divergence. Wilde, Winter and Yang~\cite{Wilde:2013} independently introduced it for $\alpha>1$.

The difference is visible already at order $1/2$. In the classical sum $\sum_j\sqrt{p_jq_j}$ we can take the square roots before or after multiplying. The Petz and sandwiched prescriptions give, respectively,
\begin{equation}\label{eq:halves}
          \Tr \rho^{1/2}\sigma^{1/2}
      \qquad\text{and}\qquad
          \Tr (\rho^{1/2}\sigma\rho^{1/2})^{1/2}.
\end{equation}
The first is the trace of $\sigma^{1/2}\rho^{1/2}$ and the second is its trace norm. Equality would force this product to be positive, hence self-adjoint. Thus the answers differ on \emph{every} noncommuting pair, even though both divergences are additive and obey data processing at this order.

More generally, Audenaert and Datta~\cite{Audenaert:2013entropies} studied the $\alpha$--$z$ family obtained by replacing $M_\alpha$ in~\eqref{eq:classical} by
\[
 M_{\alpha,z}(\rho,\sigma)=
 \Tr\big[(\sigma^{(1-\alpha)/(2z)}\rho^{\alpha/z}\sigma^{(1-\alpha)/(2z)})^z\big],
 \qquad z>0.
\]
For commuting states $z$ drops out. In general $z=1$ gives the Petz divergence and $z=\alpha$ the sandwiched divergence. The same trace had already appeared in the study of fluctuations of entropy production by Jak\v{s}i\'c, Ogata, Pautrat and Pillet~\cite{Jaksic:2011}. For a state $\sigma$ and its time evolution $\sigma_t$, their entropic pressure is $e_{2z,t}(\alpha)=\log M_{\alpha,z}(\sigma_t,\sigma)$ for $z\ge1/2$. For data processing in the sandwiched case see~\cite{Frank:2013monotonicity,Beigi:2013sandwiched} and for the full range of $(\alpha,z)$ see~\cite{Zhang:2018conjecture}.

There is freedom even at order one. Both the Umegaki~\cite{umegaki1962conditional} and the Belavkin--Staszewski~\cite{Belavkin:1982} relative entropies extend~\eqref{eq:classicalone} and satisfy additivity and data processing. For further examples see~\cite{Mosonyi:2024,Capel:2026geodesic} and for related characterizations under different assumptions see~\cite{Matsumoto:2010,Wilming:2017,Gour:2026lorenz,Longo:2026}.

\subsection*{Main results}

In the spirit of R\'enyi's original characterization, we ask \emph{which measures of distinguishability between quantum states are compatible with a given classical R\'enyi divergence?}

To formulate this question precisely, we call a pair $E=(\rho,\sigma)$ of faithful states on a finite-dimensional complex Hilbert space a \emph{binary quantum experiment}. Thus $\rho,\sigma$ are positive definite matrices with $\Tr\rho=\Tr\sigma=1$. We sometimes refer to $\rho$ as the signal and $\sigma$ as the reference.
Given a second experiment $E'=(\rho',\sigma')$, independent preparation under either hypothesis gives the experiment
\[
    E\otimes E'=(\rho\otimes\rho',\sigma\otimes\sigma').
\]
We can also process an experiment by a quantum channel $\Phi$, a completely positive trace-preserving linear map, obtaining $\Phi E=(\Phi(\rho),\Phi(\sigma))$. The input and output dimensions may differ. We take the support of $\Phi(I)$ as the output space.

\begin{definition}\label{def:div}
Fix $0<\alpha<\infty$, including $\alpha=1$. An \emph{additive quantum R\'enyi divergence of order $\alpha$} is a real-valued function $D$ on faithful binary quantum experiments in all finite dimensions which agrees with~\eqref{eq:classical} on diagonal pairs, using~\eqref{eq:classicalone} at order one, and satisfies
\begin{equation}\label{intro:laws}
    D(E\otimes E')=D(E)+D(E'),\qquad D(\Phi E)\le D(E)
\end{equation}
for all experiments $E,E'$ and quantum channels $\Phi$. We denote the set of all such divergences by $\mathcal D_\alpha$. We refer to the elements of $\mathcal D_\alpha$ as \emph{R\'enyi extensions} of order $\alpha$, or simply as extensions when the order is clear. At order one we also call them \emph{additive quantum relative entropies}.
\end{definition}

We restrict attention to positive finite orders since the extension is unique at either endpoint. At $\alpha=0$, it is the zero function, and at $\alpha=\infty$, it is the max-relative entropy
\[
  D_{\max}(\rho,\sigma) = \log\|\sigma^{-1/2}\rho\sigma^{-1/2}\|_\infty.
\]
This follows from the coincidence of the classical bounds in \eqref{eq:measureprepare} at both endpoints, using the preparation in \eqref{eq:maxcost} and the binary measurement in the proof of Lemma~\ref{lem:herald}.

Since unitary conjugation is reversible, the classical formula holds for every commuting pair. Moreover, discarding the system gives the trivial experiment $\mathbf1=(1,1)$, so data processing implies $D(E)\ge0$.

The set $\mathcal D_\alpha$ is convex, since convex combinations preserve both the classical formula and~\eqref{intro:laws}. For instance, at order $1/2$ we can take any weighted average of the Petz and sandwiched R\'enyi divergences discussed above. This suggests studying those extensions which cannot be expressed as nontrivial convex combinations of other extensions of the same order.
A R\'enyi extension $D\in\mathcal D_\alpha$ \emph{extreme} if
\[
    D=\tfrac12(D'+D''),\qquad D',D''\in\mathcal D_\alpha
    \quad\Longrightarrow\quad D'=D''=D.
\]
Here equality means equality as functions on all faithful binary quantum experiments in every finite dimension. For bounds on the value at a single pair see~\cite{Gour:2020,Rubboli:2026}.

Our first two results characterize $\mathcal D_\alpha$ for every positive finite order. We assume neither continuity nor any averaging rule for experiments.
Theorems~A and~B rely on the technique of complex interpolation on circles. The basic operation is to divide a circle into arcs, assign a matrix to each arc and interpolate to obtain a matrix at the center. The precise constructions and proofs are given in the sections linked below.

\begin{mainresult}[R\'enyi divergences at $\alpha\neq1$, Theorems~\ref{bauer:thm} and~\ref{thm:character}]
Fix a positive finite order different from one. Every R\'enyi extension of this order is an average of extreme extensions with respect to a unique probability measure on these functions. The extreme extensions are precisely the pointwise limits of the \hyperref[def:circles]{two-circle construction}. One sequence of choices must work for every pair in every dimension.
\end{mainresult}

\begin{mainresult}[Relative entropies at $\alpha=1$, Theorem~\ref{thm:one}]
The additive quantum relative entropies are precisely the pointwise limits of the \hyperref[eq:onecenter]{one-circle construction}. Moreover, given any such relative entropy and any sequence of other positive orders tending to one, we can choose an extreme extension at each of these orders so that the resulting sequence converges pointwise to the given relative entropy.
\end{mainresult}

Theorem~A separates the characterization problem into two questions. First, can every R\'enyi extension of order $\alpha\ne1$ be represented uniquely as a probability mixture of extreme extensions? Second, can we give an explicit construction of all the extreme extensions at that order? We answer the first question in Section~\ref{sec:experiments} and the second in Sections~\ref{sec:circles} and~\ref{sec:proof}.

The first question has a substantial history. In the classical setting, integral representations of additive divergences were studied by Mu, Pomatto, Strack and Tamuz~\cite{Mu:2021}. For uniqueness with normalized directions in a multivariate classical setting see Balsubramani~\cite{Balsubramani:2026log}. At fixed order all R\'enyi extensions agree on classical data, so distinguishing them requires noncommuting inputs.
Haapasalo~\cite{Haapasalo:2025} obtained a representation covering quantum experiments by applying the comparison theory of Fritz~\cite{Fritz:2026}. Haapasalo's extremality theorem already includes the normalized tests arising from multiplicative functions that add over classical records. 
At fixed order different from one we establish uniqueness of the representing measure and identify its possible support.
The proof in Appendix~\ref{app:calibration} gives the existence of the mixture, and a common erasure on several experiments gives uniqueness in Section~\ref{sec:bauer}.
The proof brings us back to R\'enyi's averaging rule. Toss a fair coin and on tails replace the output by a distinguishable blank. At order $\alpha\ne1$, write $Q=\exp((\alpha-1)D)$ for the quantity inside the logarithm. A R\'enyi extension $D$ of this order is extreme precisely when this operation replaces $Q$ by $(1+Q)/2$ on every input.

We begin the construction of extreme extensions above order one in Section~\ref{sec:trees}. We combine powers of the inverses of the two states along the branches of a rooted tree using weighted geometric means. For the resulting \textit{tree divergences} we prove data processing by complex interpolation between two lines in the complex plane, allowing independent left and right weights.
To go beyond tree divergences, in Section~\ref{statement} we consider complex interpolation on the unit disk. We divide its boundary into arcs, assign a matrix to each arc and interpolate at the center. With two distinct matrices we recover their weighted geometric mean. With three, the arrangement of the arcs can affect the result~\cite{Qiu:2013}. We use two such circles to construct the \textit{circle divergences}. It is precisely the dependence on the arrangement of the arcs that allows circle divergences to distinguish a pair of states from its transpose, a distinction no \hyperref[tree:extreme]{tree divergence} can make.

There is, however, no reason to stop at two circles. We can place the matrix obtained at the center of one circle on an arc of another and repeat this operation arbitrarily many times. Theorem~\ref{thm:nested-contraction} shows that data processing survives any finite number of such iterations, provided the two factors entering the final trace have the prescribed combined masses of the original labels. This gives a considerably larger family of constructions of extreme extensions.

How many circles do we actually need? The answer gives Section~\ref{sec:proof} its title, \emph{Two circles are enough}. At every positive finite order different from one, every extreme extension is a simultaneous pointwise limit of divergences constructed from just two circles carrying only the original labels, without any intermediate interpolation. We look at supporting linear functionals on large tensor powers. Symmetry under permutations lets us pass back to a single copy, where the possible supporting functionals constrain the change of basis relating two matrix weights. This gives the representation theorem on which the converse rests.

What can we learn from this characterization? Suppose one source prepares either $\rho$ or $\sigma$ and a second prepares either $\rho'$ or $\sigma'$. To simulate the second source using the first, a single channel must send $\rho$ to $\rho'$ and $\sigma$ to $\sigma'$ without being told which state was prepared. If each source can simulate the other, data processing in both directions forces every R\'enyi extension to take the same value on the two pairs.
Can we infer the existence of the two channels from the equality of the divergences? This is the question of sufficiency studied by Galke, van Luijk and Wilming~\cite{Galke:2023sufficiency}. We first allow all extreme extensions at each of a prescribed set of orders.

\begin{mainresult}[Mutual simulation, Theorem~\ref{thm:orders}]
Fix $d\ge2$ and choose any $2d-2$ distinct positive finite orders. Two pairs of faithful states, each of dimension at most $d$, can be \hyperref[sep:sec]{obtained from one another by channels} if and only if all extreme extensions at the chosen orders agree on the two pairs. If order one is included, any single additive quantum relative entropy suffices there. Every shorter list fails even for classical pairs on $d$ points.
\end{mainresult}

Theorem~C counts orders. It allows many different extensions at the same order. How many individual values do we need? In Section~\ref{sep:lists} we show that $2d^2-1$ readings suffice at the prescribed orders.

Suppose a source prepares one of two states $\rho,\sigma$. A second source prepares their transposes $\rho^\T,\sigma^\T$ in a fixed basis. Conjugating the Kraus operators of a channel taking one experiment to the other would give the reverse conversion. Thus a single divergence separating them rules out both conversions. Every $\alpha$--$z$ divergence takes the same value on the two experiments. Even joint measurements on arbitrarily many copies give the same set of attainable pairs of outcome distributions~\cite{vanLuijk:2026}. We shall see in Section~\ref{sub:orientation} how to obtain a different answer by changing the order of two arcs on a circle.

The arguments for circle divergences also characterize matrix means. Consider a rule that assigns to $k$ positive definite matrices another positive definite matrix of the same size, in every dimension.

\begin{mainresult}[Matrix means, Theorem~\ref{class:onemean}]
The rule preserves order and respects simultaneous unitary conjugation, direct sums and tensor products if and only if it is a limit of \hyperref[lem:boundaryfactors]{one-circle centers} with the inputs and the identity as labels. One sequence of partitions works in every size, locally uniformly in the inputs. The identity label is unnecessary in degree one, when a common rescaling of the inputs rescales the output by the same factor.
\end{mainresult}

The \hyperref[proof:onemean]{proof} also gives an exact test for prescribing values of the mean at several tuples at once. In degree one, Theorem~\ref{class:onemean} for finite label sets and Corollary~\ref{class:onemeancont} for continuous fields give the classification of geometric means asked for by Bunth and Vrana~\cite{Bunth:2021equivariant}.

While this manuscript was in preparation, a related preprint by
Zeng~\cite{Zeng:2026} appeared on Zenodo. For pairs of states with
equal supports, the two-circle formulas and integral representation
in Sections~4.7--4.9 of that work overlap with parts of our
Theorem~A. 

\subsection*{Outline of the paper}

In Section~\ref{sec:experiments} we fix an order $\alpha\ne1$
and show that the R\'enyi extensions form a Bauer simplex.
A fair coin that decides whether to erase the output gives a
test for extremality. Applying a common erasure to several
experiments recovers the mixed moments of the representing
measure and proves uniqueness. Appendix~\ref{app:calibration}
proves existence and shows that agreement with the classical
formula on three suitably chosen binary experiments fixes the
order.

Section~\ref{sec:circles} begins for simplicity with divergences built from
trees of weighted geometric means at orders above one.
Passing from interpolation on a strip to interpolation on a disk
gives the two-circle construction on both sides of order one.
We then reduce the converse to a representation problem for
multiplicative functions of positive matrices.
Appendix~\ref{app:disk} proves data processing for any finite
number of iterations of the circle construction, and
Appendix~\ref{app:regularization} reduces the problem 
of representing an arbitrary divergence as an interpolation norm 
to the more manageable problem of establishing a trace law.

In Section~\ref{sec:proof} we construct a matrix-valued function
with the prescribed trace law. Supporting linear forms on tensor
powers first give us the spectrum. To recover the matrix factors
we use two circle metrics and, when both can be trivial, a
logarithmic generator obtained by shrinking the arcs.
Appendix~\ref{app:smallarcs} gives the estimates for shrinking
arcs and proves the scalar resonance theorem used in both cases.
We conclude by characterizing multivariate matrix means in terms
of a single circle, first for finitely many inputs and then
for continuous families.

In Section~\ref{sec:one} we obtain the one-circle representation
of additive quantum relative entropies at $\alpha=1$ and show how to approximate
each of them by extreme extensions at nearby orders. To transfer
inequalities from orders above one to order one, we show how
to raise the success probability of a transformation while
controlling its effect on the reference.
Appendix~\ref{app:units} constructs the approximate matrix units
used in this step. Appendix~\ref{app:law} shows how derivatives
with respect to the reference on tensor products determine a
unique probability law on matrix-valued functions.

Section~\ref{sec:identify} asks how much of an experiment we
can recover at a single order $\alpha\ne1$. We first show how
to distinguish a qutrit experiment from its transpose.
Appendix~\ref{app:orientation} supplies the uniform sign
estimate for this example. We then show how to separate the
irreducible components of an arbitrary experiment and prove
that $2d-2$ orders are necessary and sufficient to decide
mutual simulation in dimensions at most $d$, for $d\ge2$.
We conclude with finite lists of divergences and bounds on
the simulation error when their values agree only approximately.

In Section~\ref{sec:end} we discuss the remaining questions
about singular states, the convex structure at order one and
the extension to von Neumann algebras. We also consider exact
conversion of experiments, extensions to several preparations
and the relation to the quantum null energy condition.

\subsection*{Guide to the proofs}

\noindent\textit{Theorem~A.}
For the construction, start with Definition~\ref{def:circles}
and read Appendix~\ref{app:disk} with the four inequalities of
Lemma~\ref{lem:corners} at hand. For the converse,
Theorem~\ref{bauer:thm} reduces the problem to identifying the
moments. Theorem~\ref{class:both} does this assuming the matrix
representation of Theorem~\ref{thm:universal}. Thus one can
read the \hyperref[proof:character]{proof of Theorem~A} at
the end of Section~\ref{ordinary} before turning to the
\hyperref[proof:universal]{proof of the representation theorem}
in Section~\ref{sec:proof}.

\medskip
\noindent\textit{Theorem~B.}
Assuming Theorem~A, one can go from Section~\ref{ordinary}
directly to Section~\ref{sec:one}, consulting
Section~\ref{hermitian} for the definition of a logarithmic
generator and Corollary~\ref{cor:gen-approx} for its
approximation. The \hyperref[proof:one]{proof of Theorem~B}
first assumes Proposition~\ref{prop:comparison}, which
transfers inequalities from orders above one to order one.
Section~\ref{sec:amplification} gives its
\hyperref[proof:comparison]{proof}.

\medskip
\noindent\textit{Theorem~C.}
The \hyperref[proof:orders]{proof} is independent of the
converse in Theorem~A and of Theorem~B.
Section~\ref{sec:blocks} constructs the required moments using
Theorem~\ref{thm:nested-contraction} and proves extremality
by the switch argument of Theorem~\ref{thm:extremeray}.
If the list of orders includes $1$, the direct argument
for~\eqref{eq:oneflag} following Proposition~\ref{prop:oneflag}
suffices.

\medskip
\noindent\textit{Theorem~D.}
Readers interested in matrix means can start with the circle
centers in Section~\ref{statement}. The main ingredients of the
\hyperref[proof:onemean]{proof} in Section~\ref{finish} are the
tensor words of Section~\ref{hermitian}, the argument of
Theorem~\ref{class:linear} and the passage from tensor
inequalities to analytic disks in Lemma~\ref{conv:disc}.

\subsection*{Notation}

$\alpha\in(0,\infty)$ denotes the R\'enyi order and
$\mathcal D_\alpha$ the set of R\'enyi extensions of order
$\alpha$. For $\alpha\ne1$, we write $\mathcal Q_\alpha$
for the set of moments and $\mathcal E_\alpha$ for the
set of extreme points of $\mathcal D_\alpha$. We denote a
generic extreme extension by $D_{\mathrm{ext}}$ and the one
corresponding to a moment $Q$ by $D_Q=(\alpha-1)^{-1}\log Q$
on states.
For $D\in\mathcal D_1$, $\delta_D$ denotes its extension
to pairs of arbitrary positive traces in~\eqref{eq:delta}.
All logarithms are natural.

We use boldface for tuples of scalar or matrix inputs,
such as $\mathbf x=(x_1,\ldots,x_k)$ and
$\mathbf X=(X_1,\ldots,X_k)$. The matrix inputs are positive
definite, of the same size and of arbitrary traces.
Direct sums, tensor products and linear maps act
componentwise on tuples.

We write $E=(\rho,\sigma)$ and $E'=(\rho',\sigma')$ for
quantum experiments, with $\rho,\rho'$ the signals and
$\sigma,\sigma'$ the references. For a moment $Q$ we write
$Q(\mathbf X)=Q(A,B)$ when $\mathbf X=(A,B)$, and
$Q(E)=Q(\rho,\sigma)$. We identify probability distributions
with diagonal density matrices and denote the trivial
experiment by $\mathbf1=(1,1)$. For a channel $\Phi$ we take
the support of $\Phi(I)$ as the output space.
We write $E\simeq E'$ for mutual simulation by channels and
$E\succeq_{>}E'$ if $D(E)\ge D(E')$ for every R\'enyi
extension of every finite order above one.

$\Tr$ is the unnormalized trace. We write $A^*,A^\T,A^{-\T}$
for the adjoint, transpose and inverse transpose, respectively,
and $E^\T=(\rho^\T,\sigma^\T)$ in a common basis.
We use $\|\cdot\|_p$ for the Schatten $p$-norm,
$\|\cdot\|=\|\cdot\|_\infty$ for the operator norm and
$\|A\|_{p;L,R}=\|L^{1/2}AR^{1/2}\|_p$ for the weighted
norm with $L,R>0$.

On the unit circle, $m$ denotes normalized arc length.
The mass of a label is the total length of the arcs carrying
it. For a matrix weight $W$, $R[W]$ and $C[W]$ denote the
row and column centers in~\eqref{short}. We use the row
center unless otherwise stated. For two labels $A,B$ of
masses $1-\theta,\theta$, both centers equal the weighted
geometric mean $A\#_\theta B$.
We write $\mathcal L$ for the pointwise closure of the
one-circle relative entropies in~\eqref{eq:onecenter}.

In Sections~\ref{ordinary} and~\ref{sec:proof}, $S$ denotes
an admissible function with Schatten exponent $q$ and
scalar weights $\mathbf w=(w_i)_i$, and $J$ its associated
trace law. For a positive matrix representative $M$,
\[
       S(\mathbf X)=\|M(\mathbf X)\|_q,\qquad
       J(\mathbf X)=\Tr M(\mathbf X).
\]
We write $\mathbf E=(X_i^{-1})_i$ for the inverse tuple,
$j(\mathbf E)=J(\mathbf X)$ and
$C(\mathbf E)=j(\mathbf E)c(\mathbf E)$, where $c$ is
the trace-one matrix of Lemma~\ref{selection}.
For polynomials in the entries of a random list of
matrices $W$, we write $h(p)=\E p(W)$ and
$p^\#(W)=\overline{p(W^*)}$.

In Section~\ref{s:irreducibles}, $[\rho,\sigma]_{\rm u}$
denotes the simultaneous unitary equivalence class of a pair
and $\mu_\alpha(E)$ the measure on normalized irreducible
block classes of $E$.

\section{The convex structure of R\'enyi extensions}\label{sec:experiments}

We first study the convex structure of $\mathcal D_\alpha$. We can characterize its extreme points and establish uniqueness of the representing measure without knowing a single explicit formula for a quantum moment. The main ingredient is a source that keeps a classical record of how it prepared a state. We take $\alpha\ne1$ in Sections~\ref{sec:experiments}--\ref{sec:proof}. 

\subsection{Classical bounds and classical records}\label{sec:laws}

Given a quantum experiment $E=(\rho,\sigma)$, DPI gives both upper and lower bounds on the value of any extension $D\in\mathcal D_\alpha$ in terms of classical divergences. The lower bound is obtained by measuring the two states, and the upper bound by preparing them from classical distributions.

A measurement with finitely many outcomes is specified by a family $\mathbf{M}=(M_j)_j$ of positive semidefinite matrices satisfying $\sum_j M_j=I$. The corresponding \emph{measurement channel} acts on an arbitrary input matrix $Z$ as
\[
    \mathcal M(Z)=\sum_j\Tr(ZM_j)|j\rangle\langle j|.
\]
We treat classical probability distributions as diagonal density matrices, and write $\mathbf{p}^{\mathbf{M}}=\mathcal M(\rho)$ and $\mathbf{q}^{\mathbf{M}}=\mathcal M(\sigma)$ for the two outcome distributions. We omit outcomes with $M_j=0$, so both distributions are strictly positive by faithfulness.
Conversely, a \emph{preparation channel} assigns a density matrix $\tau_i$ to each classical symbol $i$ and acts on an arbitrary matrix $Z$ on the classical register as
\[
    \mathcal P(Z)=\sum_i\langle i|Z|i\rangle\tau_i.
\]
Suppose that two strictly positive probability distributions $\mathbf{p},\mathbf{q}$ give rise to $\rho,\sigma$ under the same preparation channel, i.e.,
\(
    \rho=\mathcal P(\mathbf{p})=\sum_i p_i\tau_i,\ 
    \sigma=\mathcal P(\mathbf{q})=\sum_i q_i\tau_i.
\)
For any $D\in\mathcal D_\alpha$, applying data processing first to the preparation channel and then to the measurement channel gives
\begin{equation}\label{eq:measureprepare}
    D_\alpha(\mathbf{p},\mathbf{q})\geq D(\rho,\sigma) \geq D_\alpha(\mathbf{p}^{\mathbf{M}},\mathbf{q}^{\mathbf{M}}),
\end{equation}
with $D_\alpha$ denoting the unique classical R\'enyi divergence of order $\alpha$.

The lower bound already shows that $D(\rho,\sigma)=0$ if and only if $\rho=\sigma$. Indeed, if $\rho\ne\sigma$, let $P$ be the projection onto the positive spectral subspace of $\rho-\sigma$. Since $\Tr P(\rho-\sigma)>0$, the binary measurement $(P,I-P)$ gives distinct outcome distributions. Strict Jensen inequality in~\eqref{eq:classical} or~\eqref{eq:classicalone} then gives $D(\rho,\sigma)>0$. The converse follows from the classical formula.

For commuting states, measurement in a common eigenbasis and preparation of the corresponding basis states make both bounds equalities. When $\rho$ and $\sigma$ do not commute, we can still prepare them from a classical pair $\mathbf{p},\mathbf{q}$ by allowing the states $\tau_i$ to be nonorthogonal. Such a preparation always exists for faithful states, as we shall see in Lemma~\ref{lem:momentcompact}. The two classical bounds, however, need no longer coincide. Indeed, at order $1/2$ they must accommodate the distinct values of the Petz and sandwiched divergences discussed in~\eqref{eq:halves}. Thus even for qubits these bounds leave room for different R\'enyi extensions.

Suppose that an observable, say a conserved charge, commutes with both states. Its spectral projections split the Hilbert space into sectors. We can read the sector $j$ without disturbing either state, since removing the off-diagonal blocks changes neither of them. Write $p_j,q_j$ for the probabilities of the sectors and $\rho_j,\sigma_j$ for the normalized states within them. These projections are central in the algebra of block diagonal observables. The full experiment is
\begin{equation}\label{eq:cq-experiment}
           \Big(\bigoplus_j p_j \rho_j,\ \bigoplus_j q_j \sigma_j\Big).
\end{equation}
We call $j$ a \emph{classical record}, or flag. States such as $\bigoplus_j p_j \rho_j$ are usually called classical-quantum (cq) systems.
In the classical case, the log likelihood ratio for \eqref{eq:cq-experiment} is the sum of $\log(p_j/q_j)$ and the log likelihood ratio within sector $j$. This suggests asking whether $Q=\exp((\alpha-1)D)$ satisfies what we call the classical flag law~\cite{Muller-Lennert:2013renyi,Tomamichel:2015gtd,Kibe:2026offdiagonal}
\begin{equation}\label{eq:flag}
 Q\Big(\bigoplus_j p_j \rho_j,\bigoplus_j q_j \sigma_j\Big)
       =\sum_j p_j^\alpha q_j^{1-\alpha}Q(\rho_j,\sigma_j).
\end{equation}
Definition~\ref{def:div} does not impose this rule. The rule takes a simpler form if we allow the two matrices to have arbitrary positive traces. We use boldface for tuples of matrix or scalar inputs and write $E=(\rho,\sigma)$ for an experiment.

\begin{definition}
Let $\mathbf{X}=(A,B)$ and $\mathbf{Y}=(C,F)$ be pairs of positive definite matrices with arbitrary positive traces\footnote{Arbitrary traces allow closure under $\oplus$ and $\otimes$.}, and let $x,y$ be positive scalars. An \emph{order-$\alpha$ moment} is a strictly positive finite function $Q$ satisfying
\begin{equation}\label{intro:mom}
  Q(x,y)=x^\alpha y^{1-\alpha},\quad
  Q(\mathbf{X}\oplus \mathbf{Y})=Q(\mathbf{X})+Q(\mathbf{Y}),\quad Q(\mathbf{X}\otimes \mathbf{Y})=Q(\mathbf{X})Q(\mathbf{Y}),
\end{equation}
and obeying data processing in the form
\[
 Q(\Phi \mathbf{X})\ge Q(\mathbf{X})\quad(0<\alpha<1),\qquad
 Q(\Phi \mathbf{X})\le Q(\mathbf{X})\quad(\alpha>1).
\]
We write $\mathcal Q_\alpha$ for the space of moments and use $D_Q=(\alpha-1)^{-1}\log Q$ on states.
\end{definition}

Every moment $Q\in\mathcal Q_\alpha$ gives a R\'enyi extension $D_Q$ satisfying the flag law~\eqref{eq:flag}. Conversely, if a R\'enyi extension $D$ satisfies the flag law, then $Q=\exp((\alpha-1)D)$ extends uniquely by homogeneity to a moment. Indeed, the flag law gives additivity on direct sums, while~\eqref{intro:laws} gives tensor multiplicativity and data processing. We shall see that the flag law singles out precisely the extreme extensions and that it suffices to test it on a single erasure probability. At order one the corresponding rule for $D$ holds for every extension.

\begin{lemma}\label{lem:momentcompact}
Let $u=(\mathbf{p},\mathbf{q})$ be any faithful classical experiment with $\mathbf{p}\neq \mathbf{q}$. Given a compact set of faithful experiments in a fixed dimension, some common number of copies of $u$ suffices to prepare each experiment in the set by a channel. Moreover, $\mathcal Q_\alpha$ is compact and metrizable for pointwise convergence, which agrees here with locally uniform convergence in each dimension.
\end{lemma}
\begin{proof}
Choose an event $A$ with $a=\mathbf{p}(A)>b=\mathbf{q}(A)$, taking its complement if necessary. Decide for $\mathbf{p}$ when the empirical frequency of $A$ exceeds $(a+b)/2$ and for $\mathbf{q}$ otherwise. Both error probabilities tend to zero by the law of large numbers. Thus the two-by-two stochastic matrix $T$, with rows indexed by the true preparation and columns by the decision, tends to the identity.

We want the output to be exactly $(\rho,\sigma)$. For sufficiently many samples $T$ is invertible. Conditional on the decision, prepare the corresponding entry of $T^{-1}(\rho,\sigma)^{\mathsf T}$. Each entry has trace one because the inverse has row sums one. As $T^{-1}\to I$, the entries converge uniformly to $\rho,\sigma$ on the compact set. The common positive lower bound on the least eigenvalues therefore makes both entries positive definite for all sufficiently large sample sizes $k$. Averaging over decisions gives the desired pair.

Preparation and discarding give
\(
  0\leq D_Q(\rho,\sigma)\leq kD_\alpha(u)
\)
uniformly over the compact set and all $Q\in\mathcal Q_\alpha$. To extend these bounds to matrices of arbitrary trace, note that tensor multiplicativity and the scalar normalization give
\[
  Q(aA,bB)=a^\alpha b^{1-\alpha}Q(A,B), \qquad a,b>0.
\]
Writing $a=\Tr A$ and $b=\Tr B$,
\[
  Q(A,B)=a^\alpha b^{1-\alpha}
  Q\left(\frac{A}{a},\frac{B}{b}\right).
\]
For a fixed dimension $d$, on each set
\[
  K_{m,M}=\{(A,B):mI\leq A,B\leq MI\},
  \qquad 0<m<M<\infty,
\]
the traces lie in $[dm,dM]$ and the normalized pairs form a compact set of faithful experiments. Hence all the moments are uniformly bounded above and away from zero on $K_{m,M}$.

For pairs $\mathbf{X},\mathbf{Y}$ of the same size and $0<\lambda<1$, direct-sum additivity and homogeneity give
\[
  Q\big(\lambda \mathbf{X}\oplus(1-\lambda)\mathbf{Y}\big)
  =\lambda Q(\mathbf{X})+(1-\lambda)Q(\mathbf{Y}).
\]
Forgetting the classical flag gives the pair $\lambda \mathbf{X}+(1-\lambda)\mathbf{Y}$. Data processing therefore gives joint concavity of $Q$ below order one and joint convexity above it.

The uniform bounds on $K_{m/2,2M}$ now bound the secant slopes of every moment on $K_{m,M}$. Indeed, each line segment in $K_{m,M}$ can be extended at both ends by a distance $m/2$ within the larger set, using the maximum of the two operator norms. Convexity or concavity along each such line gives a common Lipschitz bound on $K_{m,M}$. The Arzel\`a--Ascoli theorem and a diagonal argument over the sets $K_{1/n,n}$ in all dimensions give compactness for locally uniform convergence, since all the defining laws pass to limits. This topology is metrizable, and the pointwise topology is Hausdorff, so the two agree on the compact family.
\end{proof}

\subsection{Integral representation and extremality}\label{sec:bauer}

With probability $t$ keep the output of the experiment $E$ and with the remaining probability replace it by a distinguishable blank. For $0<t<1$ the resulting experiment is
\begin{equation}\label{eq:erasure}
  e_t(E)=tE\oplus(1-t)\mathbf1 .
\end{equation}
Put $e_0(E)=\mathbf1$ by discarding the zero block. This is the simplest special case of a source with a classical record. For any moment $Q$ we have $Q(e_t(E))=1+t(Q(E)-1)$. Suppose first that $D=\int_{\mathcal Q_\alpha}D_Q\,d\nu(Q)$ for some probability measure $\nu$. Then
\[
 (\alpha-1)D(e_t(E))=\int\log\big(1+t(Q(E)-1)\big)\,d\nu(Q).
\]
The derivative at $t=0$ gives the average of $Q(E)-1$. Haapasalo~\cite{Haapasalo:2025} uses this derivative to establish extremality. We will apply it to a whole tensor product with a \emph{common} erasure. This lets us recover all the mixed moments of the unknown distribution.

To carry out the differentiation argument for a general $D$, we first need to know that an integral of this form exists. This part of the argument uses comparison of experiments in the sense of Fritz~\cite{Fritz:2026} and Haapasalo~\cite{Haapasalo:2025}. We state a slightly stronger result, since the classical formula need only be imposed on a few experiments. For $b>1$ and $0<t<1$, consider two coins whose odds of the second outcome differ by a factor $b$,
\begin{equation}\label{coins:def}
 u_{b,t}=\left(\frac{(1-t,bt)}{1-t+bt},\ (1-t,t)\right).
\end{equation}

\begin{proposition}\label{prop:exist}
Suppose a real function $D$ on faithful experiments satisfies~\eqref{intro:laws}. If $D(u_{2,t})=D_\alpha(u_{2,t})$ for three distinct values of $t\in(0,1)$, there is a Borel probability measure $\nu$ on $\mathcal Q_\alpha$ such that
\begin{equation}\label{bauer:main}
       D(E)=\int_{\mathcal Q_\alpha} D_Q(E)\,d\nu(Q).
\end{equation}
In particular $D$ agrees with $D_\alpha$ on every classical experiment.
\end{proposition}

The \hyperref[proof:coins]{proof} in Appendix~\ref{coins:finite} starts from a representation in which the classical order can vary with the integrand. We normalize at the first coin and take a linear combination of all three readings which vanishes at $\alpha$ and is strictly positive at every other order. This forces the measure to be concentrated at $\alpha$. If the coins can be chosen with $\alpha$ in mind, even two suffice (Proposition~\ref{calib:thm}).

We can now return to erasures. All spaces of functions below carry the topology of pointwise convergence.

\begin{theorem}[Moments and erasure]\label{bauer:thm}
The representation~\eqref{bauer:main} is unique for each $D\in\mathcal D_\alpha$. The extreme points of $\mathcal D_\alpha$ are exactly the $D_Q$ with $Q\in\mathcal Q_\alpha$. In particular $\mathcal D_\alpha$ is a compact metrizable simplex with closed extreme boundary, also called a Bauer simplex.

Fix any $t\in(0,1)$. A R\'enyi extension $D\in\mathcal D_\alpha$ is extreme if and only if for every experiment $E$
\begin{equation}\label{intro:extreme}
 e^{(\alpha-1)D(e_t(E))}
        =1-t+t e^{(\alpha-1)D(E)} .
\end{equation}
\end{theorem}
\begin{proof}
\MakeLinkTarget*{proof:bauer}\label{proof:bauer}Proposition~\ref{prop:exist} applies to every R\'enyi extension of order $\alpha$. Conversely, every probability measure on $\mathcal Q_\alpha$ defines a R\'enyi extension through~\eqref{bauer:main}, since the functions being averaged have the same classical values and obey~\eqref{intro:laws}.

For $0\le t\le 1/2$ the derivative of $\log(1+t(Q(E)-1))$ is bounded in absolute value by $2|Q(E)-1|$. For each fixed $E$ this is uniformly bounded in $Q$ by Lemma~\ref{lem:momentcompact}, so we may differentiate under the integral at zero. In particular the number
\[
   \Lambda_D(E)=1+(\alpha-1)\left.\frac{d}{dt}D(e_t(E))\right|_{t=0+}
\]
is the mean of $Q(E)$ under $\nu$. For two experiments we obtain
\[
  \Lambda_D(E\otimes E')-\Lambda_D(E)\Lambda_D(E')
              =\operatorname{Cov}_{\nu}(Q(E),Q(E')).
\]
For experiments $E^{(1)},\ldots,E^{(k)}$, applying a common erasure to their tensor product shows that $D$ determines
\[
                        \int\prod_{j=1}^k Q(E^{(j)})\,d\nu(Q).
\]
Evaluation on states separates the moments by homogeneity. The linear span of the evaluations is an algebra by tensor multiplicativity and contains the constants since $Q(\mathbf1)=1$. By Stone--Weierstrass it is uniformly dense in the continuous real functions on $\mathcal Q_\alpha$. This proves uniqueness.

The affine map~\eqref{bauer:main} is continuous for weak convergence of probabilities. As the domain is compact metrizable, the map is a homeomorphism onto its image. The extreme points are therefore the images of point masses, which form a closed set.

Finally, equality in~\eqref{intro:extreme} is equality in Jensen's inequality for the strictly convex function $x\mapsto\log(1-t+te^x)$ applied to $x=\log Q(E)$. Thus each evaluation is constant almost surely and, by continuity, on the whole support of $\nu$. Since the evaluations separate points, the support consists of one point. The converse follows from the flag law.
\end{proof}

For instance, both expressions in~\eqref{eq:halves} are moments of order $1/2$. The Petz and sandwiched R\'enyi divergences at this order are therefore extreme. Their arithmetic average is a R\'enyi extension whose unique representing measure assigns probability $1/2$ to each of the two moments.

For the characterization in the next two sections we need only consider extremality within $\mathcal D_\alpha$. We now ask whether extremality persists when we drop the prescribed classical values and impose only additivity and data processing. The following stronger property is the sufficiency direction of Haapasalo's extremality theorem~\cite{Haapasalo:2025}. We give a direct proof based on the large-system limit of a single classical switch.

\begin{theorem}[Extreme R\'enyi extensions generate extreme rays]\label{thm:extremeray}
Let $0<\alpha<\infty$, $\alpha\ne1$. Every extreme point $D$ of $\mathcal D_\alpha$ generates an extreme ray of the cone of real-valued functions on faithful binary quantum experiments satisfying~\eqref{intro:laws}. Equivalently, if $D=H_1+H_2$ with both summands in this cone, then $H_i=c_iD$ for some $c_i\geq0$ with $c_1+c_2=1$.
\end{theorem}

\begin{proof}
By Theorem~\ref{bauer:thm}, $D=D_Q$ for some $Q\in\mathcal Q_\alpha$. Write $F_i=(\alpha-1)H_i$ and $F=F_1+F_2=\log Q$. Let a single fair coin determine whether we prepare $n$ copies of $E$ or $n$ copies of $E'$, and keep the result. For $W_n=(E^{\otimes n}\oplus {E'}^{\otimes n})/2$ the flag law gives
\[
 \frac1n F(W_n)=\frac1n\log\frac{e^{nF(E)}+e^{nF(E')}}2
             \longrightarrow \max\{F(E),F(E')\}.
\]
We will show that the same branch must maximize both summands, although neither summand is assumed to satisfy the flag law.

For $U\in\{E,E'\}$ put $V=(U^{\otimes n}\oplus B)/2$. Choosing the auxiliary experiment $B$ appropriately gives the following channels.
\begin{equation}
 \begin{array}{lll}
 \alpha>1 & U^{\otimes n}\longrightarrow V\longleftarrow W_n, & B=\mathbf1,\\
 \alpha<1 & U^{\otimes n}\longleftarrow V\longrightarrow W_n, & B=E^{\otimes n}\otimes {E'}^{\otimes n}.
 \end{array}
\end{equation}
In the first row erase $U^{\otimes n}$ with probability $1/2$ or erase the other branch of $W_n$. In the second, partial trace on $B$ supplies either batch. Since the sign of $\alpha-1$ compensates for the reversal of the arrows, data processing gives $F_i(V)\leq\min\{nF_i(U),F_i(W_n)\}$ in both cases. The nonnegative losses $nF_i(U)-F_i(V)$ sum to $\log(Q(U)^n/Q(V))\leq\log2$ by the flag law. Thus $F_i(W_n)\geq n\max_U F_i(U)-\log2$. Summing and taking the limit gives
\[
 \sum_i\max_{U\in\{E,E'\}}F_i(U)\leq\lim_{n\to\infty}\frac{F(W_n)}n
       =\max_{U\in\{E,E'\}}\sum_i F_i(U)\leq\sum_i\max_{U\in\{E,E'\}}F_i(U).
\]
Equality throughout implies that every maximizer of $F$ maximizes both summands, including ties. Consequently $D(E)\leq D(E')$ implies $H_i(E)\leq H_i(E')$ for either sign of $\alpha-1$.

Fix $Z$ with $D(Z)>0$ and put $k_n=\lfloor nD(E)/D(Z)\rfloor$. Comparing $E^{\otimes n}$ with $Z^{\otimes k_n}$ and $Z^{\otimes(k_n+1)}$, with the convention $Z^{\otimes0}=\mathbf1$, gives
\[
 k_nH_i(Z)\leq nH_i(E)\leq(k_n+1)H_i(Z).
\]
Dividing by $n$ and taking the limit gives $H_i(E)=c_iD(E)$ with $c_i=H_i(Z)/D(Z)$. Discarding gives $H_i(Z)\geq H_i(\mathbf1)=0$, and evaluating the decomposition at $Z$ gives $c_1+c_2=1$.
\end{proof}

\subsubsection*{Bounds on exact conversion}

Suppose a channel takes $E^{\otimes n}$ to $(E')^{\otimes m}$.
Every real-valued function $F$ on faithful experiments satisfying
additivity and data processing~\eqref{intro:laws} gives
\[
                       mF(E')\le nF(E).
\]
We ask which of these inequalities we can discard without
weakening the resulting upper bound on $m/n$ for any choice
of source and target.

Call an experiment nontrivial if its two states are distinct.
Fix a nontrivial classical experiment $u$. For each nontrivial
$E$ there are positive integers $k_E,\ell_E$ such that
\[
     u^{\otimes k_E}\longrightarrow E,\qquad
     E^{\otimes\ell_E}\longrightarrow u,
\]
where each arrow denotes exact conversion by a channel.
The first conversion follows from Lemma~\ref{lem:momentcompact}.
For the second, we choose a binary measurement on $E$ giving
two distinct distributions and apply the same lemma to the
resulting classical experiment. Hence
\[
          \frac{F(u)}{\ell_E}\le F(E)\le k_E F(u).
\]
Additivity gives $F(\mathbf1)=0$. Every trivial experiment
is equivalent to $\mathbf1$, and discarding the input gives
$F(E)\ge0$ for every $E$. We can therefore normalize each
nonzero $F$ by $F(u)=1$. Let $K$ be the convex set of all
functions satisfying~\eqref{intro:laws} with this normalization.

\begin{corollary}[Necessity of the extreme extensions]
\label{cor:conversion-bounds}
Suppose a nonempty family $\mathcal G\subseteq K$ satisfies
\[
       \inf_{F\in\mathcal G}\frac{F(E)}{F(E')}
        =\inf_{F\in K}\frac{F(E)}{F(E')}
\]
for every pair of nontrivial experiments $E,E'$.
Then the pointwise closure of $\mathcal G$ contains every
extreme point of $K$. In particular, it contains
\[
    \widehat D_{\mathrm{ext}}
       =\frac{D_{\mathrm{ext}}}{D_{\mathrm{ext}}(u)}
    \qquad\text{for every }D_{\mathrm{ext}}\in\mathcal E_\alpha,
    \quad 0<\alpha<\infty,\quad \alpha\ne1.
\]
\end{corollary}

\begin{proof}
The bounds above place $K$ in a product of compact intervals.
Since its defining conditions are pointwise closed, $K$ is
compact for pointwise convergence. Suppose an extreme point
$H$ of $K$ lies outside the closure of $\mathcal G$.
Choose a neighborhood $U$ of $H$ in $K$ disjoint from
$\mathcal G$, given by finitely many conditions of the form
$|F(E^{(j)})-H(E^{(j)})|<\epsilon$.

The complement of $U$ in $K$ is a finite union of compact
convex sets, one for each one-sided violation of these
conditions. Its convex hull $L$ is compact, since a convex
combination needs at most one point from each of these sets.
Extremality gives $H\notin L$.

In the pointwise topology every continuous linear functional
is a finite linear combination of evaluations. We can therefore
strictly separate $H$ from $L$ by such a combination.
Since $F(u)=1$ throughout $K$, we can absorb
the separating constant into the coefficient of $u$.
Compactness allows us to approximate the coefficients by
rationals while preserving strict separation. Clearing
denominators gives experiments $E^{(j)}$ and integers $z_j$
such that
\[
       \sum_j z_j H(E^{(j)})<0<
       \min_{F\in L}\sum_j z_j F(E^{(j)}).
\]
By additivity we can express this separation as a comparison
of two experiments. Put
\[
 E=u\otimes\bigotimes_{z_j>0}(E^{(j)})^{\otimes z_j},
 \qquad
 E'=u\otimes\bigotimes_{z_j<0}(E^{(j)})^{\otimes(-z_j)}.
\]
The common factor $u$ makes both experiments nontrivial.
We have $H(E)<H(E')$, whereas $F(E)>F(E')$ for every
$F\in\mathcal G\subseteq L$. Thus
\[
    \inf_{F\in K}\frac{F(E)}{F(E')}
       \le \frac{H(E)}{H(E')}<1
       \le \inf_{F\in\mathcal G}\frac{F(E)}{F(E')},
\]
a contradiction. The last assertion follows from
Theorem~\ref{thm:extremeray}, since normalization at $u$
takes each extreme ray to an extreme point of $K$.
\end{proof}

A further consequence at order one follows from
Theorem~\ref{thm:one} below. The same closure contains
$D/D(u)$ for \emph{every} additive quantum relative entropy
$D$, including those that are not extreme in $\mathcal D_1$.
Indeed, if $D_j$ are extreme extensions at nearby orders
converging pointwise to $D$, then $D_j(u)\to D(u)>0$,
so $D_j/D_j(u)$ converges pointwise to $D/D(u)$.

\section{From trees to circles}\label{sec:circles}

By Theorem~\ref{bauer:thm}, to characterize the R\'enyi extensions at any order $\alpha\ne1$ it suffices to determine all the moments $Q\in\mathcal Q_\alpha$. We now turn to their construction. Many familiar operations on positive matrices respect direct sums and tensor products. The main difficulty is to combine these operations while retaining data processing. Beginning with weighted geometric means, we will see that complex interpolation provides such a natural operation \cite{Calderon1964,bergh1976interpolation}.

\subsection{Building a divergence from a tree}\label{sec:trees}

We first consider orders $\alpha>1$. Recall that the weighted geometric mean of positive definite $A,B$ is
\begin{equation}\label{eq:geometric}
       A\#_\theta B=A^{1/2}(A^{-1/2}BA^{-1/2})^\theta A^{1/2},
           \qquad 0\le\theta\le1 .
\end{equation}
On commuting matrices it is just $A^{1-\theta}B^\theta$. We will use two properties of this operation~\cite{Kubo:1980means}. One is that it is increasing in each argument. The other is that we can make an invertible change of coordinates before or after taking the mean,
\begin{equation}\label{eq:congruence}
           (CAC^*)\#_\theta(CBC^*)=C(A\#_\theta B)C^* .
\end{equation}
Indeed, conjugation by the unitary $(CAC^*)^{-1/2}CA^{1/2}$ takes $A^{-1/2}BA^{-1/2}$ to the corresponding matrix for the transformed pair. Taking the power in~\eqref{eq:geometric} gives~\eqref{eq:congruence}.

We form the tree divergences by iterating the mean operation with varying weights $\theta$. Let $\mathcal T$ be a finite rooted binary tree. At each leaf put either $\rho^{-s_i}$ or $\sigma^{-s_i}$ with $0\le s_i\le1$. At an internal vertex take the mean~\eqref{eq:geometric} of the values at its left and right children, with a parameter $\theta$ chosen for that vertex. We write $K_{\mathcal T}$ for the value at the root. All these choices, including the shape of the tree, are made independently of the input matrices and their dimension.

Give the root weight one. Divide the weight of each vertex between its children in the proportions $1-\theta$ and $\theta$. If $w_i$ is the resulting weight of leaf $i$, put
\[
 u=\sum_{\rho\text{ leaves}}w_i s_i,\qquad
 v=\sum_{\sigma\text{ leaves}}w_i s_i,\qquad c=u+v .
\]
Since the leaf weights sum to one, $c\le1$. For instance, in Fig.~\ref{fig:tree} we have $u=(1-\theta_2)(1-\theta_1)s_1+\theta_2s_2$ and $v=(1-\theta_2)\theta_1t$. Now, on commuting inputs $K_{\mathcal T}=\rho^{-u}\sigma^{-v}$. Thus a common eigenvector with eigenvalues $x,y$ contributes to $\Tr[(\rho^{q/2}K_{\mathcal T}\rho^{q/2})^r]$ the term
\[
             x^{r(q-u)}y^{-rv}=x^{r(q-c)}(x/y)^{rv}.
\]
Comparing with $x(x/y)^{\alpha-1}$ gives both $r$ and $\alpha$ once we choose $q$.

\begin{proposition}[Tree divergences above order one]\label{prop:tree}
Suppose $v>0$ and choose $1\le q\le2$ with $q>c$. Then
\begin{equation}\label{eq:tree}
  Q_{q,\mathcal T}(\rho,\sigma)=\Tr\big[(\rho^{q/2}K_{\mathcal T}\rho^{q/2})^r\big],
  \qquad
 r=\frac1{q-c},\qquad \alpha=1+rv,
\end{equation}
defines a moment of order $\alpha$. In particular, the corresponding divergence is an extreme R\'enyi extension. Its data processing inequality holds also for trace-preserving $2$-positive maps.
\end{proposition}

\begin{figure}[t]
  \centering
  \drawMeanTree
  \caption{\textsf{A tree with three leaves. The arrows give the order of matrix evaluation. Moving in the opposite direction and multiplying the weights along each path gives the contribution of the corresponding leaf to the classical exponents.}}\label{fig:tree}
\end{figure}

We call $D_{q,\mathcal T}=(\alpha-1)^{-1}\log Q_{q,\mathcal T}$ on states a tree divergence. For a single leaf $\sigma^{-t}$ we recover the $\alpha$--$z$ moment with $z=r$, $q=\alpha/r$ and $t=(\alpha-1)/r$. Thus $1\le q\le2$ and $t\le1$ give precisely the data processing range $\max\{\alpha/2,\alpha-1\}\le r\le\alpha$ above one~\cite[Theorem~1.2]{Zhang:2018conjecture}.

For another example take $1<\alpha\le2$ and put $q=2$, $K_{\mathcal T}=\rho^{-1}\#_{\alpha-1}\sigma^{-1}$. Then $c=1$, $r=1$, and congruence by $\rho^{1/2}$ gives the maximal geometric moment~\cite{Matsumoto:2013new}
\[
                      \Tr \rho(\rho^{1/2}\sigma^{-1}\rho^{1/2})^{\alpha-1}.
\]

There is also a direct overlap with the construction of Bunth and Vrana~\cite{Bunth:2021equivariant}. For $\alpha>1$ and $0\le\gamma<1$ take $q=1$ and
\[
 s=\frac{\alpha-1}{\alpha-\gamma},\qquad
 K_{\mathcal T}=I\#_s(\sigma^{-1}\#_\gamma\rho^{-1})
                =(\sigma\#_\gamma\rho)^{-s}.
\]
The last equality follows by inverting~\eqref{eq:geometric}. Now $c=s<1$, $v=s(1-\gamma)$ and $r=(\alpha-\gamma)/(1-\gamma)$, so~\eqref{eq:tree} gives their divergence after taking the logarithm and dividing by $\alpha-1$.

Every operation before the trace in~\eqref{eq:tree} respects direct sums and tensor products. In view of the scalar calculation, only data processing remains. The \hyperref[proof:tree]{proof} in Section~\ref{sec:branches} explains the restrictions on $q$ and the leaf powers.

\subsection{Interpolation along the branches}\label{sec:branches}

Beigi~\cite[Theorems~4 and~6]{Beigi:2013sandwiched} used weighted norm interpolation to prove data processing for the sandwiched divergence. For related weighted Hilbert--Schmidt inequalities and interpolation arguments see Carlen and Zhang~\cite[Theorem~1.6 and Section~5]{Carlen:2022}. Zhang~\cite{Zhang:2021} studies convexity and monotonicity of trace functionals with two inverse powers. Here, we use weighted interpolation allowing independent left and right weights.

We work with an arbitrary matrix $Z$ and set $Z=\rho$ only at the end. For positive definite left and right weights $L,R$ write
\[
       \|Z\|_{p;L,R}=\|L^{1/2}ZR^{1/2}\|_p,\qquad
       \|Z\|_p=(\Tr|Z|^p)^{1/p},\quad 1\le p<\infty .
\]
At $p=\infty$ we use the operator norm. Taking adjoints exchanges the weights, so $\|Z\|_{p;L,R}=\|Z^*\|_{p;R,L}$. Given positive definite weights $L,R$ on the input space and $L',R'$ on the output space, we say that a linear map $\Phi$ contracts the corresponding weighted norms if
\[
  \|\Phi(Z)\|_{p;L',R'}\leq\|Z\|_{p;L,R}
\]
for every $Z$.

A map $\Phi$ is $2$-positive if $\id_2\otimes\Phi$ is positive. As for channels, we use $\operatorname{supp}\Phi(I)$ as the output space for a trace-preserving $2$-positive map $\Phi$. Indeed, $mI\le A\le MI$ with $m>0$ implies $m\Phi(I)\le\Phi(A)\le M\Phi(I)$. Compression to this support preserves traces and $2$-positivity, and the adjoint is unital and $2$-positive by self-duality of the positive cone at matrix level two.

\begin{lemma}\label{lem:corners}
Let $\Phi$ be trace preserving and $2$-positive. For any positive
definite $A,B$, $\Phi$ contracts each of the following four norms.
The corresponding output norms are obtained by replacing $A,B$
by $\Phi(A),\Phi(B)$, respectively, and keeping identity weights
unchanged.
\begin{equation}
\begin{array}{c|cc}
     & R=I & R=B^{-1}\\[2pt]\hline
  L=I & \rule{0pt}{15pt}\|Z\|_1 & \|ZB^{-1/2}\|_2\\[4pt]
  L=A^{-1} & \|A^{-1/2}Z\|_2
           & \|A^{-1/2}ZB^{-1/2}\|_\infty
\end{array}
\end{equation}
\end{lemma}
\begin{proof}
For $A>0$ the Schur complement gives
\[
 \begin{pmatrix}A&Z\\Z^*&B\end{pmatrix}\ge0
 \quad\Longleftrightarrow\quad Z^*A^{-1}Z\le B .
\]
Take $B=Z^*A^{-1}Z$, possibly singular. Applying $\id_2\otimes\Phi$ and taking the Schur complement again gives
\[
 \Phi(Z)^*\Phi(A)^{-1}\Phi(Z)\le\Phi(Z^*A^{-1}Z).
\]
Taking traces and using trace preservation gives the lower left entry. Applying it to $Z^*$ with weight $B^{-1}$ gives the upper right.

For $B>0$ the condition $Z^*A^{-1}Z\le B$ says precisely that $\|A^{-1/2}ZB^{-1/2}\|_\infty\le1$. By positivity, the right hand side of the displayed inequality is then at most $\Phi(B)$. Rescaling gives the lower right entry. This part uses only $2$-positivity. Applied to the unital adjoint $\Phi^*$ with $A=B=I$, it gives operator norm contraction, hence the upper left entry by duality.
\end{proof}

\begin{lemma}\label{lem:strip}
Suppose a linear map $\Phi$ contracts the weighted norms with input
data $(p_j,L_j,R_j)$ and output data $(p_j,L'_j,R'_j)$ for $j=0,1$.
For $0<\theta<1$ it also contracts the norm with input data
\[
  \frac1p=\frac{1-\theta}{p_0}+\frac{\theta}{p_1},\qquad
  L_\circ=L_0\#_\theta L_1,\qquad R_\circ=R_0\#_\theta R_1 ,
\]
and output weights $L'_\circ,R'_\circ$ obtained in the same way.
\end{lemma}

The \hyperref[proof:strip]{proof} in Appendix~\ref{app:disk} is the two-arc case of Lemma~\ref{lem:diskinterpolation}. To see where the geometric means come from, place the two endpoint norms on the lines $\re z=0$ and $\re z=1$. Take the analytic factors
\begin{equation}
 \begin{aligned}
 G_c(z)&=(L_0^{-1/2}L_1L_0^{-1/2})^{z/2}L_0^{1/2},\\
 G_r(z)&=R_0^{1/2}(R_0^{-1/2}R_1R_0^{-1/2})^{z/2}.
 \end{aligned}
\end{equation}
For $x=\re z$ we have
\[
 G_c(z)^*G_c(z)=L_0\#_x L_1,\qquad
 G_r(z)G_r(z)^*=R_0\#_x R_1.
\]
By polar decomposition, $\|G_c(z)ZG_r(z)\|_{p_j}=\|Z\|_{p_j;L_j,R_j}$
on the line $\re z=j$, with the analogous identity at $\theta$.
Both multipliers and their inverses are bounded on the strip. Thus the change of variables $A\mapsto G_c A G_r$ removes the two weights from the interpolation problem. For the unweighted norms one interpolates the reciprocal exponents. The affine function $(1-z)/p_0+z/p_1$ has precisely the desired real parts on the two lines.

We will also use this lemma with a scalar input. For fixed $Z$ it gives
\[
      \|Z\|_{p;L_\circ,R_\circ}\le
      \|Z\|_{p_0;L_0,R_0}^{1-\theta}\|Z\|_{p_1;L_1,R_1}^{\theta}.
\]
Indeed for $Z\ne0$ take $x\mapsto xZ$ with the absolute value at each endpoint multiplied by the corresponding norm of $Z$.

\begin{proof}[Proof of Proposition~\ref{prop:tree}]
\MakeLinkTarget*{proof:tree}\label{proof:tree}Interpolate down the columns of Lemma~\ref{lem:corners} with parameter $t$ and then across with parameter $s$, keeping the corresponding endpoint at zero or one. By Lemma~\ref{lem:strip} we get
\[
       L=A^{-t},\qquad R=B^{-s},\qquad
       \frac1p=1-\frac{t+s}{2},\qquad 0\le t,s\le1 .
\]
Now fix $A=\rho$ and $t=2-q$. At leaf $i$ take $B=\rho$ or $\sigma$ and $s=s_i$. The left weight stays fixed as we interpolate up the tree. Each vertex combines the right weights by its geometric mean and averages the reciprocal exponents with the same weights. Thus at the root
\[
      L=\rho^{q-2},\qquad R=K_{\mathcal T},\qquad
      \frac1p=\sum_i w_i\frac{q-s_i}{2}=\frac{q-c}{2}=\frac1{2r}.
\]
Putting $Z=\rho$ in the resulting contraction gives the required inequality, since
\[
       \|\rho\|_{p;L,R}^{p}
       =\|\rho^{q/2}K_{\mathcal T}^{1/2}\|_{2r}^{2r}
       = Q_{q,\mathcal T}(\rho,\sigma).
\]
Extremality follows from Theorem~\ref{bauer:thm}.
\end{proof}

We can also keep the tree fixed and ask how the answer changes as we vary the order. The normalization of the signal is important for this question.

\begin{corollary}
For a fixed tree including its leaf powers, $D_{q,\mathcal T}$ on states is nondecreasing in $\alpha$ over the orders in Proposition~\ref{prop:tree}.
\end{corollary}
\begin{proof}
With $p=2r$ we have $\alpha=1+pv/2$ and $q=c+2/p$, so
\[
        D_{q,\mathcal T}(\rho,\sigma)=\frac{2}{v}\log\|\rho^{1/p}Z\|_p,
        \qquad Z=\rho^{c/2}K_{\mathcal T}^{1/2}.
\]
For $p_1<p_2$ let $1/h=1/p_1-1/p_2$. H\"older's inequality gives
\[
        \|\rho^{1/p_1}Z\|_{p_1}
        \le \|\rho^{1/h}\|_h\,\|\rho^{1/p_2}Z\|_{p_2}
        =\|\rho^{1/p_2}Z\|_{p_2},
\]
where the last equality uses $\Tr \rho=1$.
\end{proof}

\subsection{From parallel lines to arcs of a circle}\label{statement}\label{prelim}

At each internal vertex of a tree we have interpolated between two matrix weights. To combine several weights we had to choose an order in which to perform these binary operations. We would like to be able to interpolate between several weights at once. This can be achieved by utilizing a different realization of the same interpolation problem.

In Lemma~\ref{lem:strip} we put one norm on each boundary line of a strip. Figure~\ref{fig:strip-to-circle} shows how two such strips give the tree $(A\#_{1/2}B)\#_{1/3}C$. By invariance under vertical translations, the whole line $\re z=1/2$ in the first strip carries the norm with right weight $M=A\#_{1/2}B$. This norm becomes the left boundary norm of the second strip.

For our purposes it is more useful to view Calder\'on's two-line construction as interpolation on a circle. Let $\varphi_\theta$ map the strip conformally onto the unit disk, sending $\theta$ to the origin. For instance we may take $\varphi_\theta(z)=\sin(\pi(z-\theta)/2)/\sin(\pi(z+\theta)/2)$, obtained by first mapping the strip to the upper half-plane by $z\mapsto e^{\pi\ii z}$ and then applying a fractional linear transformation. The two boundary lines become complementary arcs of normalized lengths $1-\theta$ and $\theta$. Indeed, the harmonic function $\re z$ on the strip takes the values zero and one on the two lines, so its value $\theta$ becomes the average of these boundary values on the circle. Thus in Fig.~\ref{fig:strip-to-circle} the second strip becomes a disk with $M$ occupying two thirds of its boundary and $C$ the remaining third.

So far we have merely rewritten the second interpolation. The first is still implicit in the label $M=A\#_{1/2}B$. But the weight $\frac23\cdot\frac12$ assigned to each of $A$ and $B$ by the tree is precisely the normalized length of half the arc carrying $M$. This suggests placing $A$ and $B$ directly on the two halves of that arc, leaving $C$ in place. We have thus brought all three leaves into a single interpolation problem, preserving their weights, although the interpolated matrix may change.

\begin{figure}[t]
\centering
\drawStripToCircle
\caption{\textsf{The first dashed line supplies the left boundary weight $M$ of the second strip. The second dashed line maps to the curve through the origin. Splitting the $M$-arc equally between $A$ and $B$ gives a weight $W$ with the same leaf masses. Its row center $R[W]$ need not equal $K$.}}\label{fig:strip-to-circle}
\end{figure}

We can now divide the circle into any number of arcs and use complex interpolation of families of Banach spaces~\cite{Coifman:1982,Cwikel:1987}.
First write a positive number on each arc. Regard the resulting scalar
function $W(\zeta)$, $|\zeta|=1$, as a boundary value on the unit disk, with normalized arc measure $m$. If we extend $\log W$ harmonically and exponentiate
its value at the origin we obtain
\[
    \exp\int\log W\,dm .
\]
This is the (scalar) weighted geometric mean of the labels. Equivalently,
take a bounded analytic scalar $G_c$ with bounded analytic inverse
and $W=|G_c|^2$ on the boundary. The same number is $|G_c(0)|^2$
by the mean-value property. For scalars we can use the same factor
$G_r=G_c$ for rows and columns.

Now consider matrix-valued weights. For two matrix labels we wrote down the analytic factors $G_c,G_r$ explicitly in Section~\ref{sec:branches}. For general boundary weights we first need to know that such factors exist. The Hardy space $H^2$ consists of square-integrable boundary functions with no negative Fourier modes; their value at zero is the constant Fourier coefficient.

\begin{lemma}[Spectral factors]\label{lem:boundaryfactors}
Suppose $m_0 I\leq W\leq m_1 I$ almost everywhere, with $0<m_0\le m_1<\infty$ and $W$ measurable. There are bounded analytic matrix functions $G_c,G_r$ with bounded analytic inverses such that
\[
                        W=G_c^*G_c=G_rG_r^*
\]
almost everywhere on the boundary. For the column center $C[W]=G_c(0)^*G_c(0)$ and the row center $R[W]=G_r(0)G_r(0)^*$ we have
\begin{equation}\label{short}
 \begin{aligned}
 v^* C[W]v&=\min_{f(0)=v}\int f^*Wf\,dm,\\
 x R[W]x^*&=\min_{g(0)=x}\int gWg^*\,dm ,
 \end{aligned}
\end{equation}
where $f,g$ range over $H^2$ columns and rows, respectively. In particular both centers depend only on $W$.
\end{lemma}

We give the \hyperref[proof:factors]{proof} in Appendix~\ref{app:disk}. Notice that if $G_r$ is a row factor of $W$, then $G_r(\bar z)^*$ is a column factor of the reflected weight. Also $G_r^{-1}$ is a column factor of $W^{-1}$. Thus
\begin{equation}\label{eq:reflection-inversion}
 C[W(\bar{\cdot})]=R[W],\qquad C[W^{-1}]=R[W]^{-1}.
\end{equation}
The first identity explains why we reflect one partition in Appendix~\ref{app:disk}.

The column center is the metric of the interpolated Hilbert space at zero~\cite[Proposition~3.1]{Qiu:2013}. We use the row center unless otherwise stated. Fix a finite partition of the circle and assign a label $X_i$ to each arc. The row center is then a function $H(\mathbf{X})$ of the matrix tuple $\mathbf{X}=(X_1,\ldots,X_k)$. We call such a function, or a simultaneous pointwise limit of such functions, a \emph{circle metric}. In taking the limit we fix the list of labels, allowing the number, lengths and arrangement of the arcs to vary. We refer to the total normalized length carrying a given label as its mass. The mass of a label is determined by the partition and is independent of the matrices substituted for the labels. In particular, distinct labels retain their individual masses even when evaluated at the same matrix.

Note that the definition of the center requires no finiteness assumption on the partitions or the labels $\mathbf X$.  One can use countably many labeled arcs to partition the circle, or more generally a measurable family of labels $\ell:\mathbb{T}\to\mathcal Y$ with $\mathcal Y$ an arbitrary index space, provided the resulting weight $\zeta\mapsto X_{\ell(\zeta)}$ is measurable and  satisfies the bounds in Lemma~\ref{lem:boundaryfactors}. We shall mostly be interested in a fixed finite list of independent matrix inputs. We return to continuous families of inputs in Corollary~\ref{class:onemeancont}.

Centers preserve order by~\eqref{short}. They also respect direct sums, invertible congruences and tensor products. Indeed, if $G,F$ are row factors of $W,V$, then $G\oplus F$, $SG$ and $G\otimes F$ are row factors of $W\oplus V$, $SWS^*$ and $W\otimes V$ for any invertible $S$. Direct sums and tensor products pair the labels on the same arcs. A congruence acts on every label, including the identity.

The least $b\ge0$ such that $e^{-b}A\le B\le e^b A$ is the \emph{logarithmic order distance} between $A,B>0$. It equals $\|\log(A^{-1/2}BA^{-1/2})\|_\infty$. For tuples we take the maximum over the entries.
The effect of changing a boundary weight depends on how much of the circle is affected. For the row center $R[W]$ and any bounded measurable $b\geq0$ we have
\begin{equation}\label{eq:integrated-order}
 e^{-b}W\leq W'\leq e^bW
 \quad\Longrightarrow\quad
 e^{-\delta}R[W]\leq R[W']\leq e^\delta R[W],
 \qquad \delta=\int b\,dm .
\end{equation}
We derive this estimate in the proof of Lemma~\ref{lem:circle-stability}. Corollary~\ref{cor:circle-compactness} then gives compactness of the family of circle metrics on a fixed list of variables.

For a scalar rescaling we have an exact formula. By~\eqref{eq:scalar-multiplier}, multiplying a label of mass $u$ by $a>0$ multiplies the center by $a^u$. Thus the circle metric determines the masses. In the other direction, one can see that the masses in turn determine the metric when the circle has two labels, even if each occupies several disjoint arcs. Let $A,B$ have masses $1-\theta,\theta$. Congruence by $A^{-1/2}$ gives the labels $I$ and $T=A^{-1/2}BA^{-1/2}$. Diagonalizing $T$ and applying the scalar formula on each eigenspace gives the center $T^\theta$. Undoing the congruence gives $A\#_\theta B$, independently of the placement of the arcs. With three labels the arrangement can affect the center, as shown by Cwikel and Janson~\cite{Cwikel:1987} and, for Hilbert space metrics, by Qiu~\cite[Theorem~4.1 and Corollary~4.2]{Qiu:2013}. 

Consider two circles labelled by $I,\rho,B$, and let $u,v$ be the total normalized lengths of $\rho,B$, respectively, across both circles. On commuting inputs the product of the centers is $\rho^uB^v$. Raising it to a power $r$ gives exponents $a=ru$ and $b=rv$. We choose $B,a,b$ so as to obtain the prescribed R\'enyi order $\alpha$.

Below order one we can simply take $B=\sigma$. Above one the exponent of $\sigma$ is negative. Recall that the weights in Lemma~\ref{lem:corners} are chosen from $\rho^{-1},I,\sigma^{-1}$. Congruence by $\rho^{1/2}$ turns them into $I,\rho,\rho^{1/2}\sigma^{-1}\rho^{1/2}$. With the last matrix as $B$, a common eigenvector with eigenvalues $x,y$ for $\rho,\sigma$ contributes $x^a(x/y)^b$. Thus we need $a+b=\alpha$ and $b=\alpha-1$.

\begin{definition}[Two-circle divergences]\label{def:circles}
Fix a positive finite order $\alpha\ne1$ and let $\rho,\sigma>0$ have arbitrary traces. Consider labels $I,\rho,B$ on two circles. Depending on $\alpha$, use the following assignments for the label $B$ and $a,b>0$.
\begin{equation}\label{eq:circle-degrees}
\begin{array}{c|c|cc}
     & B & a & b\\ \hline
 0<\alpha<1 & \rule{0pt}{15pt}\sigma & \alpha & 1-\alpha\\[3pt]
 \alpha>1 & \rho^{1/2}\sigma^{-1}\rho^{1/2} & 1 & \alpha-1
\end{array}
\end{equation}
Choose a finite $r\ge(a+b)/2$. Partition each of the two circles of normalized length one into finitely many arcs. Assign the labels $I,\rho,B$ to the arcs so that their total lengths across both circles are
\[
           2-\frac{a+b}{r},\qquad \frac a r,\qquad \frac b r ,
\]
respectively. Denote the pair of labeled partitions by $\mathcal P$ and the two row centers by $R_1,R_2$. We call
\begin{equation}\label{intro:circle}
 \begin{aligned}
 Q_{\mathcal P,r}(\rho,\sigma)
     &=\Tr\big[(R_1^{1/2}R_2R_1^{1/2})^r\big],\\
 D_{\mathcal P,r}(\rho,\sigma)
     &=\frac{1}{\alpha-1}\log Q_{\mathcal P,r}(\rho,\sigma)
 \end{aligned}
\end{equation}
the \emph{two-circle moment} and the \emph{two-circle divergence}, respectively, with the latter evaluated on states. We keep $r,\mathcal P$ fixed as we vary the inputs and their dimension.
\end{definition}

The restriction on $r$ says precisely that the two nontrivial labels fit on the two circles. There is no separate requirement on the share of either label carried by the first circle. The classical formula, the direct sum law and multiplicativity now follow from the corresponding properties of the centers. Theorem~\ref{thm:nested-contraction} proves data processing for~\eqref{intro:circle} even when the two factors are \hyperref[construction:nested]{iterated row centers} with the same combined masses. In particular, every such prescription gives an extreme extension by Theorem~\ref{bauer:thm}. How much of $\mathcal D_\alpha$ can we recover this way?

\begin{theorem}[Extreme R\'enyi extensions from two circles]\label{thm:character}
For $0<\alpha<\infty$, $\alpha\ne1$, the extreme points of $\mathcal D_\alpha$ are precisely the functions in the simultaneous pointwise closure $\mathcal E_\alpha$ of the two-circle divergences of order $\alpha$. Every $D\in\mathcal D_\alpha$ has the form
\[
             D(E)=\int_{\mathcal E_\alpha} D_{\mathrm{ext}}(E)\,d\mu(D_{\mathrm{ext}})
\]
for a unique Borel probability measure $\mu$. Conversely, every such measure gives a member of $\mathcal D_\alpha$.
\end{theorem}

Theorem~\ref{bauer:thm} gives the assertion about mixtures once we have identified the moments. We \hyperref[proof:character]{complete the proof} in Section~\ref{ordinary}, after Theorem~\ref{class:both}.

Fig.~\ref{fig:halves} recovers the Petz and sandwiched moments in~\eqref{eq:halves}. In fact, at most two labels per circle suffice to recover the entire $\alpha$--$z$ family in its data processing range~\cite[Theorem~1.2]{Zhang:2018conjecture}. Take $r=z$.

For $0<\alpha<1$, put $\rho$ on the first circle and $\sigma$ on the second, filling the remaining arcs with $I$. The prescribed lengths $\alpha/z$ and $(1-\alpha)/z$ fit precisely when $z\ge\max\{\alpha,1-\alpha\}$. For $\alpha>1$, put $I$ on the first circle and $B$ on the second, filling the remaining arcs with $\rho$. The prescribed lengths $2-\alpha/z$ and $(\alpha-1)/z$ lie in $[0,1]$ precisely when $\max\{\alpha/2,\alpha-1\}\le z\le\alpha$. The two centers are then
\[
 R_1=\rho^{\alpha/z-1},\qquad
 R_2=\rho\#_{(\alpha-1)/z}B
    =\rho^{1/2}\sigma^{(1-\alpha)/z}\rho^{1/2}.
\]
In both cases~\eqref{intro:circle} gives
\[
 Q_{\mathcal P,z}(\rho,\sigma)
 =\Tr\big[(\rho^{\alpha/(2z)}\sigma^{(1-\alpha)/z}
           \rho^{\alpha/(2z)})^z\big]
 =M_{\alpha,z}(\rho,\sigma),
\]
where the last equality uses that $X^*X$ and $XX^*$ have the same eigenvalues. At $z=\alpha>1$ the first circle carries only $I$. Thus even different values of $r$ can give the same point of $\mathcal E_\alpha$.

\begin{figure}[t]
\centering
\drawHalfOrderCircles
\caption{\textsf{Two choices of circles at order $1/2$. Below each disk is its row center $R_1$ or $R_2$. Doubling the arcs of $\rho$ and $\sigma$ and halving the final exponent leaves the classical moment unchanged.}}\label{fig:halves}
\end{figure}

\subsection{Recovering matrix factors from scalar functions}\label{ordinary}

For the moment, forget the particular way in which the two states enter the labels. Consider positive definite matrices $X_1,\ldots,X_k$ as independent variables of the same size, and write $\mathbf{X}=(X_1,\ldots,X_k)$. For scalar inputs we write $\mathbf{x}=(x_1,\ldots,x_k)$. Direct sums, tensor products and channels act componentwise on tuples. On commuting inputs we know what the answer should look like. A weighted geometric mean can be taken on each common eigenvector, and the resulting list of numbers can be measured in an $\ell_q$ norm. Here and in Section~\ref{sec:proof}, $q$ denotes a Schatten exponent. We shall write $q_0$ for the parameter called $q$ in~\eqref{eq:tree}.

\begin{definition}
Fix a probability vector $\mathbf{w}=(w_i)_i$ and $1\le q\le\infty$. A finite strictly positive scalar function $S$ is \emph{admissible} if it is invariant under simultaneous unitary conjugation, is nondecreasing in each argument with respect to the matrix order and satisfies
\begin{equation}\label{eq:abstractS}
 S(\mathbf{x})=\prod_i x_i^{w_i},\quad
 S(\mathbf{X}\otimes \mathbf{Y})=S(\mathbf{X})S(\mathbf{Y}),\quad
 S(\mathbf{X}\oplus \mathbf{Y})=\|(S(\mathbf{X}),S(\mathbf{Y}))\|_{\ell_q}.
\end{equation}
The first identity is for scalar inputs. Tensoring by scalar tuples shows that $S$ is homogeneous of degree $w_i$ in its $i$th argument. Comparison with scalar multiples then shows that $S$ is independent of every argument for which $w_i=0$. At $q=1$ we call $S$ a trace law. At $q=\infty$ the last norm is a maximum.
\end{definition}

For a tuple of diagonal matrices, decomposing into one-dimensional summands gives the formula just described. In general we have no eigenvalue list to start with. The following theorem supplies one.

\begin{theorem}[Representation by two circles]\label{thm:universal}
Fix $1\le q\le\infty$ and a probability vector $\mathbf w=(w_1,\ldots,w_k)$. For each prescription choose $1\le z<\infty$, allowing $z$ to vary between prescriptions. Let $\mathcal P$ be a pair of finite partitions of two circles of normalized length one. Label each arc directly by one of $I,X_1,\ldots,X_k$, giving $X_i$ total length $2w_i/z$ across the two circles. Keep $z$ and the labeled partitions fixed as the inputs and their size vary. With $R_1,R_2$ the respective row centers, put
\begin{equation}\label{eq:universal}
M_{\mathcal P,z}(\mathbf X)=(R_1^{1/2}R_2R_1^{1/2})^{z/2},
\qquad S_{\mathcal P,z}(\mathbf X)=\|M_{\mathcal P,z}(\mathbf X)\|_q .
\end{equation}
The admissible functions with exponent $q$ and weights $\mathbf w$ are exactly the simultaneous pointwise limits of the $S_{\mathcal P,z}$. Pointwise and locally uniform closure in each size agree.

Moreover, for every such $S$ we can choose a sequence $(\mathcal P_n,z_n)$ for which the matrices themselves converge,
\[
M_{\mathcal P_n,z_n}(\mathbf X)\longrightarrow M(\mathbf X),
\qquad S(\mathbf X)=\|M(\mathbf X)\|_q .
\]
Convergence is locally uniform in every size, and $z_n$ may vary with $n$. The positive definite matrix function $M$ respects unitary conjugation, direct sums and tensor products.
\end{theorem}

To check admissibility in~\eqref{eq:universal}, first fix $R_1$ and increase $R_2$. By the min--max principle each eigenvalue of $R_1^{1/2}R_2R_1^{1/2}$ can only increase. To vary $R_1$, interchange the factors, which preserves the eigenvalues. Thus the ordered eigenvalues of $M_{\mathcal P,z}$, and hence its Schatten norm, are nondecreasing in each input. The combined length of $X_i$ gives scalar degree $(z/2)(2w_i/z)=w_i$. The remaining laws follow from the corresponding laws for centers and pass to limits. On $cI\le X_i\le CI$ all the eigenvalues lie in $[c,C]$ by comparison with the two scalar tuples.

The same argument allows any finite number of intermediate circles in forming the two factors. Use the \hyperref[construction:nested]{iteration of Appendix~\ref*{app:disk}} with $k+1$ initial labels and require combined masses $2w_i/z$ for $X_i$. Each step preserves order, unitary conjugation, direct sums and tensor products, and the masses give the scalar degrees.

Section~\ref{sec:proof} proves that two circles carrying only the original labels suffice in the limit. We first reduce the problem to trace laws. The following theorem applies to any matrix representative with the stated properties, independently of how it is constructed.

\begin{theorem}[Change of Schatten exponent]\label{thm:reg}
For every admissible $S$ with exponent $q$ and scalar weights $\mathbf w$, there is a unique trace law $J$ with the same weights satisfying
\[
S(\mathbf X)\le J(\mathbf X)\le d^{1-1/q}S(\mathbf X)
\]
in every size $d$. The upper bound is attained on the tuple of identities. Moreover, $J(\Phi\mathbf X)\ge J(\mathbf X)$ for channels with faithful outputs.

Let $M$ be any positive matrix-valued function of the same size as its inputs, respecting unitary conjugation, direct sums and tensor products. Then, as identities on all tuples in every size,
\begin{equation}\label{eq:change}
J(\mathbf X)=\Tr M(\mathbf X)
\quad\Longleftrightarrow\quad
S(\mathbf X)=\|M(\mathbf X)\|_q .
\end{equation}
\end{theorem}

If $S$ is a trace law already, $J=S$. In general, consider the action of the algebra generated by a tensor power of the input tuple. We sum the values on the irreducible blocks, counting each with its full multiplicity. A product of two blocks may split further. Passing from the $\ell_q$ norm on these smaller blocks to their sum costs at most the dimension of the product. Since tensor powers commute with permutations of the copies, the individual block dimensions grow only polynomially. Taking roots removes the loss. The \hyperref[proof:reg]{proof} in Appendix~\ref{app:regularization} also shows how matrix order gives data processing.

We now return to moments of a pair $(A,B)$, with $B$ the reference. Write $I,A,F$ for the three labels in Definition~\ref{def:circles}. The variables $A,F$ are independent inputs of the admissible function. We substitute for $F$ only when evaluating the moment.

\begin{theorem}[Characterization of the moments]\label{class:both}
Fix $0<\alpha<\infty$, $\alpha\ne1$. For $A,B>0$ of arbitrary traces put
\begin{equation}\label{eq:ordinary}
Q(A,B)=S(A,F)^q,\qquad
(F,q,\mathbf w)=
\begin{cases}
(B,1,(\alpha,1-\alpha)),&0<\alpha<1,\\
(A^{1/2}B^{-1}A^{1/2},\alpha,(1/\alpha,1-1/\alpha)),&\alpha>1 .
\end{cases}
\end{equation}
This gives a bijection from the admissible functions of two variables with exponent $q$ and scalar weights $\mathbf w$ onto $\mathcal Q_\alpha$. Every such moment obeys data processing under trace-preserving $2$-positive maps.

For any $M$ representing $S$ as in Theorem~\ref{thm:universal}, the associated trace law $J$ and the moment $Q$ satisfy
\[
J(A,F)=\Tr M(A,F),\qquad
Q(A,B)=\Tr\big[M(A,F)^q\big].
\]
\end{theorem}

We \hyperref[proof:moments]{complete the proof} after checking admissibility under the change of variables in~\eqref{eq:ordinary}. The conversion from channel monotonicity to matrix order monotonicity above order one, established in the following lemma, is a key step in the characterization.

\begin{lemma}\label{lem:changeinputs}
Every $Q\in\mathcal Q_\alpha$ gives an admissible $S$ by inverting~\eqref{eq:ordinary}.
\end{lemma}
\begin{proof}
For $0<\alpha<1$ we have $S(A,F)=Q(A,F)$. Forgetting a flag gives joint concavity of $Q$. It is increasing in each argument, since a positive concave function on a half-line cannot decrease. Hence $S$ is a trace law with weights $(\alpha,1-\alpha)$.

For $\alpha>1$ we first show that $Q$ decreases when the reference increases. For $A,B>0$ of size $d$ and $\Delta\geq0$, merge the two blocks $(A,B)$ and $(\epsilon I,\Delta+\epsilon I)$ to obtain
\[
 Q(A+\epsilon I,B+\Delta+\epsilon I)
      \le Q(A,B)+Q(\epsilon I,\Delta+\epsilon I)
      \le Q(A,B)+\epsilon d.
\]
The last estimate is classical since the two matrices in the second block commute. Let $\epsilon$ decrease to zero and use Lemma~\ref{lem:momentcompact}.

We can also apply a contraction $V$ to both matrices whenever the outputs are positive definite. Indeed, completing $Z\mapsto VZV^*$ to a channel by adjoining the scalar $\Tr Z(I-V^*V)$ gives a nonnegative extra term in the output moment. We can drop this term, omitting the extra block altogether if $V$ is isometric.

For fixed $A$, the map $B\mapsto A^{1/2}B^{-1}A^{1/2}$ is an involution. Hence for independent $A,F>0$ we put
\[
  S(A,F)=Q(A,A^{1/2}F^{-1}A^{1/2})^{1/\alpha}.
\]
Increasing $F$ decreases the reference $A^{1/2}F^{-1}A^{1/2}$, so $S(A,F)$ increases. To vary the first input, fix $F$ and let $A\le C$. The contraction $V=A^{1/2}C^{-1/2}$ satisfies
\[
 VCV^*=A,\qquad V(C^{1/2}F^{-1}C^{1/2})V^*=A^{1/2}F^{-1}A^{1/2}.
\]
Thus $S(A,F)\le S(C,F)$. On scalars, $S(x,y)=Q(x,x/y)^{1/\alpha}=x^{1/\alpha}y^{1-1/\alpha}$. The change of variables respects unitary conjugation, tensor products and direct sums. By~\eqref{intro:mom}, taking the $\alpha$th root preserves multiplicativity and turns the sum rule for $Q$ into the $\ell_\alpha$ rule for $S$.
\end{proof}

\begin{proof}[Proof of Theorem~\ref{class:both}]
\MakeLinkTarget*{proof:moments}\label{proof:moments}The change $B\mapsto F$ in~\eqref{eq:ordinary} is an involution for fixed $A$. Thus $Q$ determines $S$ uniquely, and Lemma~\ref{lem:changeinputs} proves admissibility of the inverse.

Conversely, let $S$ be admissible with the indicated parameters. Choose the sequence in Theorem~\ref{thm:universal} and put $M_n=M_{\mathcal P_n,z_n}$. In the notation of~\eqref{eq:circle-degrees},
\begin{equation}\label{eq:circle-parameters}
q=a+b,\qquad \mathbf w=(a,b)/q,\qquad
r_n=qz_n/2\ge(a+b)/2 .
\end{equation}
The combined lengths of $A,F$ are $2w_1/z_n=a/r_n$ and $2w_2/z_n=b/r_n$. Thus each finite prescription gives exactly the moment in~\eqref{intro:circle},
\[
Q_{\mathcal P_n,r_n}(A,B)
=\Tr\big[M_n(A,F)^q\big]
\longrightarrow \Tr\big[M(A,F)^q\big]=S(A,F)^q .
\]
Theorem~\ref{thm:nested-contraction} gives the moment laws and the inequality for trace-preserving $2$-positive maps at every $n$. Above order one the third label on the output space is $\Phi(A)^{1/2}\Phi(B)^{-1}\Phi(A)^{1/2}$, so no relation between this label and $\Phi(F)$ is needed. All these laws pass to the strictly positive limit. Finally~\eqref{eq:change} gives $J(A,F)=\Tr M(A,F)$.
\end{proof}

\begin{proof}[Proof of Theorem~\ref{thm:character}]
\MakeLinkTarget*{proof:character}\label{proof:character}By Theorem~\ref{thm:nested-contraction}, every two-circle moment  in~\eqref{intro:circle} belongs to $\mathcal Q_\alpha$. Conversely, the proof of Theorem~\ref{class:both} shows that every $Q\in\mathcal Q_\alpha$ is a simultaneous pointwise limit of such moments.

Restricting the affine homeomorphism in the proof of Theorem~\ref{bauer:thm} to point masses gives a homeomorphism $Q\mapsto D_Q$ from $\mathcal Q_\alpha$ onto the closed extreme boundary of $\mathcal D_\alpha$. It carries the two-circle moments to the two-circle divergences, so their simultaneous pointwise closure $\mathcal E_\alpha$ is precisely this extreme boundary. Pushing forward the measures in~\eqref{bauer:main} under this homeomorphism gives the remaining assertions.
\end{proof}

To finish this section, we place the tree divergences of Section~\ref{sec:trees} in the more general family. The two-circle representation suggests using a tree on each side of the trace. This construction works at every positive finite order other than one. For a related use of iterated operator means and noncommutative $L^p$ interpolation in a multi-state problem see~\cite{Furuya:2021}.

In~\eqref{intro:circle} replace the row centers $R_1,R_2$ by the values $P_1,P_2$ of two trees of weighted geometric means on $I,A,F$. Require the combined weights of $A,F$ to be $a/r,b/r$, respectively. We allow $T^s=I\#_s T$ for $0\le s\le1$, with the convention that a vertex with parameter $\theta=0$ selects the left child and one with $\theta=1$ selects the right child. Write $Q(A,B)$ for the resulting trace. On states we again call $(\alpha-1)^{-1}\log Q$ a \emph{tree divergence}.

\begin{proposition}[Tree divergences are extreme]\label{tree:extreme}
Every such prescription gives an extreme point of $\mathcal D_\alpha$ invariant under simultaneous transposition. Each tree factor is a limit of row centers with its leaf weights combined by label.
\end{proposition}
\begin{proof}
A binary mean is a two-label center. Thus each factor preserves order in the independent variables $A,F$, simultaneous unitary conjugation, direct sums and tensor products. By the min--max argument following Theorem~\ref{thm:universal}, the $1/q$ power of the trace, viewed as a function of $A,F$, is admissible with $q=a+b$ and weights $(a,b)/q$. Theorems~\ref{class:both} and~\ref{bauer:thm} give extremality. Transposing the inputs transposes both factors and the matrix inside the trace. Finally Theorem~\ref{class:onemean} gives the approximation, since on scalars each tree is the geometric mean with the indicated weights.
\end{proof}

To recover Proposition~\ref{prop:tree}, take $A=\rho$ and $B=\sigma$. Here $\alpha>1$, so $F=\rho^{1/2}\sigma^{-1}\rho^{1/2}$ and the Schatten exponent is $q=\alpha$. With $q_0$ the tree parameter in~\eqref{eq:tree}, put
\[
 P_1=\rho^{q_0-1},\qquad P_2=\rho^{1/2}K_{\mathcal T}\rho^{1/2}.
\]
In the proof of Theorem~\ref{thm:nested-contraction} this gives $K_1=\rho^{q_0-2}$ and $K_2=K_{\mathcal T}$. Taking the adjoint restores the order of the factors in the proof of Proposition~\ref{prop:tree}. Congruence by $\rho^{1/2}$ passes through every vertex of $\mathcal T$ and sends the leaves $\rho^{-s_i},\sigma^{-s_i}$ to $\rho^{1-s_i},\rho\#_{s_i}F$, respectively. The combined weights of $\rho,F$ in $P_1,P_2$ are $(q_0-1)+(1-c)=q_0-c=1/r$ and $v=(\alpha-1)/r$. Since $\alpha/r=q_0-u\le2$, the two circles have enough total length. Thus every tree divergence of Section~\ref{sec:trees} is a special case of Proposition~\ref{tree:extreme}. In Section~\ref{sec:identify} we shall see what the passage from trees to arbitrary circle partitions adds to the information we can obtain from a pair of states.

\section{Two circles are enough}\label{sec:proof}

Let $J$ be the trace law associated with $S$ in Theorem~\ref{thm:reg}. We would like to be able to recover the matrix-valued function $M(\mathbf{X})$ directly from the trace $J$. It is important to keep in mind that $J$ is defined on every tuple in every dimension, including tensor powers of our original tuple and their restrictions to common invariant subspaces.

Assume momentarily that such an $M$ exists. Then, e.g., on two copies we could evaluate $J$ separately on the symmetric and antisymmetric subspaces. The difference would give
\[
 \Tr\bigl(\mathrm{Swap}\,(M(\mathbf{X})\otimes M(\mathbf{X}))\bigr)=\Tr M(\mathbf{X})^2 .
\]
Cyclic permutations on more copies would give all the power sums. Thus $J$ would determine the spectrum of $M(\mathbf{X})$. To prove Theorem~\ref{thm:universal} we have to construct the matrices themselves. We shall first recover the spectrum without assuming a representation and then see how two changes of inner product enter in the choice of a matrix with this spectrum.

A difficulty in making this choice is as follows. A supporting linear form for $J$ at a tuple of matrices gives one density matrix for each input. Passing to tensor powers and using permutation symmetry gives random densities with the right spectrum. Averaging them can destroy the spectrum. Instead, we use the effect of a common congruence on $J$ to prove a reverse variance inequality (Theorem~\ref{sign}). It lets us select a point $c$ with the required spectrum, continuously and compatibly with direct sums. The price is that $c$ need only be similar to a density matrix.

Write $\mathbf{E}=(X_1^{-1},\ldots,X_k^{-1})$ and $C(\mathbf{E})=J(\mathbf{X})c(\mathbf{E})$. The selection supplies two circle metrics $H_1,H_2$ on $\mathbf{E}$. One conjugates $c$ to $c^*$ and the other conjugates it back. Hence $D=H_2H_1$ commutes with $C$. If $c$ is ever non-Hermitian, $D$ has positive total scalar degree $s$. We know $C(x,\ldots,x)=x^{-1}$ and $D(x,\ldots,x)=x^s$. Why should this imply $C=D^{-1/s}$ on matrices? We can adjoin a scalar block at any eigenvalue of $D$ and perturb the enlarged tuple. Commutation then transfers the scalar identity to the corresponding eigenspace. Theorem~\ref{class:rigid} makes this argument precise.

When $c$ is always Hermitian, both metrics could be the identity. Section~\ref{hermitian} deals with this obstruction. We look for a limit $G(\mathbf{X})$ of $t^{-1}\log P_t(\mathbf{X})$ as the total length $t$ of the input arcs shrinks to zero. A tensor inequality characterizes the possible values of $G$. If none commuted with $C$, we could construct polynomials contradicting the sign furnished by the reverse variance inequality. We then apply the same scalar argument to $D=e^{-G}$ and obtain $C=e^G$. In either case we recover $J$ by taking a trace and $S$ by taking the prescribed Schatten norm.

\subsection{Densities from tensor powers}\label{s:first}\label{supports}\label{index}

We may omit inputs of weight zero since $J$ is independent of the corresponding input matrices. Merging the two flags of $t\mathbf{X}\oplus(1-t)\mathbf{Y}$ in Theorem~\ref{thm:reg} gives joint concavity of $J$. Since $J$ is finite on the open positive cone, at any tuple $\mathbf{X}$ we can choose a supporting form
\[
 \frac{J(\mathbf{Z})}{J(\mathbf{X})}\le 1+\sum_i\Tr U_i(Z_i-X_i).
\]
We call $\mathbf U$ a normalized supergradient. Choosing $\mathbf Z=\mathbf X$ and increasing one of the $X_i$ gives $U_i\geq0$ by monotonicity of $J$. Rescaling $X_i$ by $e^t$ for both signs of $t$ and using homogeneity of $J$ gives $\Tr U_i X_i=w_i$ at $t=0$. Since $\sum w_i=1$, the supporting inequality simplifies to 
\[
  \frac{J(\mathbf{Z})}{J(\mathbf{X})}\le \sum_i\Tr (U_iZ_i)
\]
Conjugating all inputs by $e^{tK}$ for $K^*=-K$ similarly gives $\sum_i\Tr K[X_i,U_i]=0$. Writing $B=\sum_i[X_i,U_i]$ and choosing $K=B^*$, this is $\Tr(B^*B)=0$, giving $\sum_i[X_i,U_i]=0$, so that $\sum_i X_iU_i$ is Hermitian. The normalized supergradients have closed graph by continuity of $J$ and are locally bounded since $\Tr U_i\le w_i/\lambda_{\min}(X_i)$.

Each input now gives a density matrix $X_i^{1/2}U_iX_i^{1/2}/w_i$. We shall need the corresponding densities on tensor powers to be marginals of one another. Write $\mathbf U_n$ for a normalized supergradient at $\mathbf{X}^{\otimes n}$ and define $\mathbf D_n$ by
\[
 D_{i,n}=\frac1{w_i}(X_i^{\otimes n})^{1/2}U_{i,n}(X_i^{\otimes n})^{1/2}.
\]
Start at a large $n$ and average the supporting form over permutations of the copies. Testing it on $\mathbf{Z}\otimes\mathbf{X}^{\otimes(n-m)},\,m<n,$ gives by multiplicativity a supporting form on the first $m$ copies with
\[
 U_{i,m}=\Tr_{\rm tail}\bigl[U_{i,n}(I\otimes X_i^{\otimes(n-m)})\bigr].
\]
By cyclicity on the traced factors $\mathbf D_m$ is the partial trace of $\mathbf D_n$. Compactness at each $m$ and a diagonal subsequence as $n\to\infty$ give a consistent exchangeable family.

For each fixed input $i$, the quantum de Finetti
theorem~\cite{Caves:2001unknown} applied to the consistent
exchangeable family $(D_{i,n})_{n\ge1}$ gives a probability
measure $\mu_i$ on the density matrices on $\C^d$ such that
\[
 D_{i,n}=\int\sigma^{\otimes n}\,d\mu_i(\sigma)
        =\E_i[\sigma^{\otimes n}],\qquad n\ge1,
\]
where $d$ is the size of $\mathbf X$. The same measure
works for every $n$, with a single draw of $\sigma$ used in
all tensor factors. In particular, we can determine the first
and second moments of $\Tr(P\sigma^{\otimes n})$ by considering
suitable restrictions of $\mathbf X^{\otimes n}$ and
$\mathbf X^{\otimes 2n}$, respectively.

For a common reducing projection $P$ of $\mathbf{X}^{\otimes n}$, satisfying $PX_i^{\otimes n}=X_i^{\otimes n}P$, multiply input $i$ by $e^t$ on the range of $P$ alone. The flag law gives the change in $J$ exactly as $(e^{tw_i}-1)J(\mathbf{X}^{\otimes n}|_P)$. Comparing derivatives at zero from both sides with the supporting form gives
\begin{equation}\label{weight}
 \E_i\Tr(P\sigma^{\otimes n})=\Tr(PD_{i,n})
 =\frac{J(\mathbf{X}^{\otimes n}|_P)}{J(\mathbf{X})^n},
\end{equation}
where the numerator is zero on the zero space. In particular the last equality holds for the density of \emph{every} normalized supergradient and the right hand side is independent of $i$.

\begin{lemma}\label{lem:spectral}
Fix a tuple $\mathbf{X}$ of size $d$. For each input $i$, the random density $\sigma$ in the de Finetti representation satisfies almost surely
\[
 \Tr(P\sigma^{\otimes n})
 =\frac{J(\mathbf{X}^{\otimes n}|_P)}{J(\mathbf{X})^n}
\]
simultaneously for all $n\geq1$ and all common reducing projections $P$ of $\mathbf{X}^{\otimes n}$.

In particular, the eigenvalues of $\sigma$, counted with multiplicity, are almost surely fixed by $\mathbf{X}$ and independent of the choice of input $i$. They are all strictly positive. Moreover, almost surely $\sigma$ commutes with every unitary symmetry of $\mathbf{X}$.
\end{lemma}

\begin{proof}
We first show that the expectation in~\eqref{weight} can be removed. Fix $n$ and a common reducing projection $P$ of $\mathbf{X}^{\otimes n}$, and consider the random variable
\[
 Z_P=\Tr(P\sigma^{\otimes n}).
\]
Since $P\otimes P$ reduces every member of $\mathbf{X}^{\otimes 2n}$, we can apply~\eqref{weight} once more to obtain
\begin{align*}
 \E_i Z_P^2
 &=\E_i\Tr\bigl((P\otimes P)\sigma^{\otimes 2n}\bigr)
 =\frac{J\bigl((\mathbf{X}^{\otimes n}|_P)^{\otimes 2}\bigr)}
 {J(\mathbf{X})^{2n}}
 =\left(\frac{J(\mathbf{X}^{\otimes n}|_P)}
 {J(\mathbf{X})^n}\right)^2
 =(\E_i Z_P)^2,
\end{align*}
where we used multiplicativity of $J$. Thus $Z_P$ has zero variance and equals its expectation almost surely. For each $n$ we can impose this equality simultaneously on a countable dense set of common reducing projections and extend it to all such projections by continuity of both $Z_P$ and $\E_i Z_P$ in $P$. Taking the intersection of these probability-one events over $n$ proves the first assertion.

To see how this determines the spectrum, recall that every permutation of the $n$ tensor factors commutes with $X_j^{\otimes n}$ for every $j$. Its spectral projections are therefore common reducing projections, even when the original tuple $\mathbf{X}$ is irreducible. In particular, let $C_n$ be the cyclic permutation of the $n$ factors and write its spectral decomposition as
\[
 C_n=\sum_{\omega^n=1}\omega P_\omega.
\]
Using the first assertion, we obtain
\[
 \Tr\sigma^n
 =\Tr(C_n\sigma^{\otimes n})
 =\sum_{\omega^n=1}\omega
 \frac{J(\mathbf{X}^{\otimes n}|_{P_\omega})}
 {J(\mathbf{X})^n}.
\]
The first equality can be seen in an eigenbasis of $\sigma$, where only basis tensors with all $n$ indices equal contribute to the trace. The right hand side depends only on $\mathbf{X}$. Since the first $d$ power sums determine the characteristic polynomial by Newton's identities, the spectrum of $\sigma$ is fixed and is the same for every input $i$.

Strict positivity follows by considering the projection $P_{\wedge}$ onto the one-dimensional antisymmetric subspace $\bigwedge^d\C^d$. For any matrix $T$ of size $d$, the restriction of $T^{\otimes d}$ to this subspace is multiplication by $\det T$. The first assertion and the scalar law for $J$ therefore give
\[
 \det\sigma
 =\Tr(P_{\wedge}\sigma^{\otimes d})
 =\frac{\prod_j(\det X_j)^{w_j}}{J(\mathbf{X})^d}>0.
\]

Finally, let $U$ be a unitary commuting with every $X_j$. Write $S$ for the swap on two copies and $P_\pm=(I\pm S)/2$ for its spectral projections. Since $V=U\otimes I$ commutes with every $X_j^{\otimes2}$, the restrictions of $\mathbf{X}^{\otimes2}$ to $P_\pm$ and $VP_\pm V^*$ are unitarily equivalent. By unitary invariance of $J$ and the first assertion,
\[
 \Tr(P_\pm\sigma^{\otimes2})
 =\Tr(VP_\pm V^*\sigma^{\otimes2}).
\]
Subtracting these two identities and using
$\Tr(S(A\otimes B))=\Tr(AB)$ gives
\[
 \Tr\sigma^2
 =\Tr(S\sigma^{\otimes2})
 =\Tr(VSV^*\sigma^{\otimes2})
 =\Tr(\sigma U\sigma U^*).
\]
Consequently,
\[
 \|\sigma-U\sigma U^*\|_2^2
 =2\Tr\sigma^2-2\Tr(\sigma U\sigma U^*)=0.
\]
Since the first assertion holds simultaneously for all common reducing projections, this conclusion holds simultaneously for every unitary symmetry $U$ of $\mathbf{X}$.
\end{proof}

Averaging these densities could change their spectrum. For example, averaging a diagonal density in dimension two with the one obtained by interchanging its entries gives $I/2$. To compare the draws at several tuples we put the tuples in separate blocks and draw a single density for the direct sum.

It will be convenient to index the draws by the inverse tuple $\mathbf{E}=(A_i)_i$, where $A_i=X_i^{-1}$, and write $j(\mathbf{E})=J(\mathbf{X})$. For a finite list $\mathbf{E}_l=(A_{li})_i$, possibly of different sizes, apply the construction to $\bigl(\bigoplus_l A_{li}^{-1}\bigr)_i$. Choose $i$ with probability $w_i$ and take the draw for this input. We write $\E_i$ for conditional expectation given $i$ and $\E$ for expectation over both choices. By symmetry under changes of block phases and by~\eqref{weight},
\[
 \sigma=\bigoplus_l a_l\sigma(\mathbf{E}_l),\qquad
 a_l=\frac{j(\mathbf{E}_l)}{\sum_h j(\mathbf{E}_h)},\qquad \Tr\sigma(\mathbf{E}_l)=1 .
\]
Identical blocks have identical draws by the symmetry exchanging them.

Consider a word $b=(l_1,\ldots,l_n)$ in these blocks, allowing repetitions. Write $X_{b,i}=\bigotimes_m A_{l_m i}^{-1}$ and let $V_b$ include the corresponding summand into the full tensor power. This word contributes a fraction $a_b=\prod_m a_{l_m}$ of the value of $J$. Varying just this summand in the supporting inequality and dividing by $a_b$ gives a normalized supergradient $(U_i^b)_i$ at $(X_{b,i})_i$. Compressing the de Finetti identity to the same summand gives
\begin{equation}\label{eq:word-density}
 U_i^b=a_b^{-1}V_b^*U_{i,n}V_b,\qquad
 \frac1{w_i}X_{b,i}^{1/2}U_i^b X_{b,i}^{1/2}
 =\E_i\bigotimes_m\sigma(\mathbf{E}_{l_m}).
\end{equation}
Here the same draw is used throughout the word. Taking repetitions of a single letter gives~\eqref{weight} on its block for every power, so the spectrum there is the one found for that tuple alone.

To use the Hermiticity of $\sum_i X_iU_i$ we undo one of the square roots in the definition of the densities. Put
\[
 W(\mathbf{E}_l)=A_{li}^{-1/2}\sigma(\mathbf{E}_l)A_{li}^{1/2}.
\]
By~\eqref{eq:word-density}, $\E\bigotimes_m W(\mathbf{E}_{l_m})=\sum_i X_{b,i}U_i^b$ is Hermitian. Reading off the entries gives, for holomorphic polynomials in the entries of the list $W=(W(\mathbf{E}_l))_l$,
\begin{equation}\label{reality}
 h(p^\#)=\overline{h(p)},\qquad h(p)=\E p(W),\qquad p^\#(W)=\overline{p(W^*)}.
\end{equation}

\begin{lemma}\label{flags}
The trace law $J$ is $C^1$ in each size. The joint laws are unique and consistent on sublists. For every $i$, if $\mathbf{E}_n\to \mathbf{E}$ then $\E_i\|W(\mathbf{E}_n)-W(\mathbf{E})\|_2^2\to0$. For $\mathbf{E}=\mathbf{E}_1\oplus \mathbf{E}_2$ we have almost surely
\begin{equation}\label{direct}
 j(\mathbf{E})W(\mathbf{E})=j(\mathbf{E}_1) W(\mathbf{E}_1)\oplus j(\mathbf{E}_2) W(\mathbf{E}_2).
\end{equation}
\end{lemma}
\begin{proof}
For each $n$ couple two tuples $\mathbf{E}_n^\pm\to \mathbf{E}$ by the direct sum construction, making any of the allowed choices of supporting forms. Write $\sigma_\pm=\sigma(\mathbf{E}_n^\pm)$. Since $\Tr(\mathrm{Swap}\,(A\otimes B))=\Tr AB$, the three expectations
\[
 \E_i\Tr\sigma_+^2,\qquad \E_i\Tr(\sigma_+\sigma_-),\qquad \E_i\Tr\sigma_-^2
\]
are the traces against the swap of the densities in~\eqref{eq:word-density} for the words $(+,+),(+,-),(-,-)$. For the middle word the swap need not commute with the inputs.

All three input tuples tend to $\mathbf{X}^{\otimes2}$ with $X_i=A_i^{-1}$. By local boundedness and closedness of the graph, from any subsequence we can extract a further one along which the three normalized supergradients converge to supporting forms there. The two projections $P_\pm=(I\pm\mathrm{Swap})/2$ reduce the limiting tuple. Hence by~\eqref{weight} all three expectations tend to
\[
 \frac{J(\mathbf{X}^{\otimes2}|_{P_+})-J(\mathbf{X}^{\otimes2}|_{P_-})}{J(\mathbf{X})^2}.
\]
This limit is independent of the subsequence, so $\E_i\|\sigma_+-\sigma_-\|_2^2\to0$.

In particular the means $\E_i\sigma_\pm$ differ by $o(1)$. By~\eqref{eq:word-density} for words of length one, the corresponding normalized supergradients then differ by $o(1)$, as do the ordinary supergradients obtained by multiplying by the respective values of $J$. Choose the original inputs to be $\mathbf{X}\pm t\mathbf{D}$ for a Hermitian direction $\mathbf{D}=(D_i)_i$ and denote these ordinary supergradients by $\mathbf{V}_t^\pm$. For any ordinary supergradient $\mathbf{V}$ at $\mathbf{X}$, concavity gives
\[
 \sum_i\Tr V_{t,i}^+D_i\le\sum_i\Tr V_iD_i\le\sum_i\Tr V_{t,i}^-D_i .
\]
The bounds coalesce as $t\downarrow0$. Thus the supergradient at $\mathbf{X}$ is unique. By local boundedness and closedness it varies continuously, and the supporting inequalities at the two ends of a segment now give differentiability.

Equation~\eqref{eq:word-density} therefore determines all joint moments of the Hermitian draws, since conjugating an entry just interchanges its indices. Compact support gives uniqueness and consistency on sublists. Holding one tuple fixed in the swap argument and applying the continuous similarities gives the assertion for $W$. Finally, in the list $(\mathbf{E},\mathbf{E}_1,\mathbf{E}_2)$ each inner block of $\mathbf{E}$ can be exchanged with its separate copy. Equality of the corresponding blocks of $\sigma$ gives~\eqref{direct}.
\end{proof}

If $W$ were Hermitian, $h(f^\# f)$ would be the second absolute moment of $f$. In general the two factors are evaluated at $W^*$ and $W$. The following inequality goes in the opposite direction to the usual variance inequality.

\begin{theorem}[Reverse variance inequality]\label{sign}
For holomorphic polynomials in the entries of the list,
\begin{align}
 h(e^p)&\le e^{h(p)} &&(p=p^\#),\label{reverse}\\
 h(f^\# f)&\le |h(f)|^2 &&(f\text{ arbitrary}).\label{rank}
\end{align}
In particular the form $(p,f)\mapsto h(p^\# f)$ has positive index one.
\end{theorem}
\begin{proof}
We may work at a single tuple $\mathbf{X}$. Indeed $W(\mathbf{E}_l)$ is obtained by compressing the draw for the direct sum to block $l$ and dividing by the real number $a_l$, so this substitution respects $\#$. We have used concavity to construct the draws. To get the sign in~\eqref{rank}, vary all the inputs by the same congruence. The resulting function
\[
 k_m(Z)=J\bigl((Z^{1/2}X_i^{\otimes m}Z^{1/2})_i\bigr),\qquad Z>0,
\]
is convex. Indeed, for $Z=Z_1+Z_2$ put $K_j=Z_j^{1/2}Z^{-1/2}$. Then $\sum_jK_j^*K_j=I$, so applying the channel $A\mapsto\bigoplus_j K_j A K_j^*$ gives $k_m(Z)\le k_m(Z_1)+k_m(Z_2)$ by Theorem~\ref{thm:reg}. Now use homogeneity.

At $I$ the two square-root derivatives give the Hermitian part of $\sum_i X_i^{\otimes m}U_{i,m}$ for the normalized gradient. This sum is already Hermitian, so
\[
 \frac{\nabla k_m(I)}{k_m(I)}=\sum_i X_i^{\otimes m}U_{i,m}=\E W^{\otimes m}.
\]
Since $\Tr W=1$, the supporting inequality at $I$ reads $k_m(Z)/k_m(I)\ge \E\Tr(W^{\otimes m}Z)$.

Given $p=p^\#$, multiply each monomial by a power of $\Tr W$ to make all degrees equal to some $m\ge1$. Every monomial of degree $m$ is an entry of $W^{\otimes m}$. Thus on trace-one matrices we can write $p(W)=\Tr(W^{\otimes m}H)$, taking $H=H^*$ since $\#$ replaces $H$ by $H^*$. For large $n$ the matrix $I+H/n$ is positive definite. By multiplicativity and the supporting inequality on $mn$ copies,
\[
 \left(\frac{k_m(I+H/n)}{k_m(I)}\right)^n
 =\frac{k_{mn}((I+H/n)^{\otimes n})}{k_{mn}(I)}
 \ge h\big((1+p/n)^n\big).
\]
Here all $n$ factors on the right use the same $W$. By the gradient formula the ratio on the left is $1+h(p)/n+o(1/n)$. Taking limits gives~\eqref{reverse}, since $(1+p/n)^n\to e^p$ uniformly on the compact support.

For real $t$ both sides of~\eqref{reverse} with $tp$ in place of $p$ are real by~\eqref{reality} and agree at zero. Comparing second derivatives there gives $h(p^2)\le h(p)^2$. Apply this to $(f+f^\#)/2$ and $(f-f^\#)/(2\ii)$ and add to obtain~\eqref{rank}. The form is nonpositive on $\ker h$ and positive on constants.
\end{proof}

\subsection{A point on the orbit and two circle metrics}\label{center}\label{class:joint}

If $W$ were Hermitian almost surely,~\eqref{rank} would force every entry of $W$ to have zero variance. The law would be concentrated at a single point $c$. In particular $h(p^\#p)$ would vanish whenever $p(c)=0$. We shall see that even for our non-Hermitian draws there is a point $c$ at which imposing $p(c)=0$ makes $h(p^\#p)$ nonpositive. The point need not be unique. The inequality will nevertheless give enough control to make the choice continuously.

Fix a finite list and denote the law of $W$ by $\mu$. By Lemma~\ref{lem:spectral} the corresponding densities belong to a product $\cO$ of fixed unitary orbits. Thus $\operatorname{supp}\mu$ lies in the union, over $i$, of the images of $\cO$ under
\[
 (Z_l)_l\longmapsto (A_{li}^{-1/2}Z_l A_{li}^{1/2})_l .
\]
Choose a Hilbert--Schmidt orthonormal basis of Hermitian matrices on each component. Write $z_j(W)=\Tr F_jW_l$ for the coordinate belonging to a basis vector $F_j$ on component $l$, with $j$ running through all the bases. The operation $\#$ conjugates polynomial coefficients in these coordinates, and $\bar c$ represents $c^*$. Let $\mathcal V$ be the common zero set of the polynomials vanishing on $\operatorname{supp}\mu$. Its real points belong to $\cO$, since the characteristic polynomials are fixed.

The form $[p,q]=h(p^\#q)$ has positive index one. We seek a hyperplane on which it is nonpositive. There is one at hand, $\ker h$. To obtain evaluation at a point we need such a hyperplane which is also an ideal.

\begin{lemma}\label{lem:select-evaluation}
There is a point $c\in\mathcal V$ such that $[p,p]\le0$ whenever $p(c)=0$.
\end{lemma}
\begin{proof}
Let $\cA$ be the uniform closure of the polynomials on $\operatorname{supp}\mu\cup(\operatorname{supp}\mu)^*$. This makes $\#$ isometric. We still integrate against $\mu$. Reality and~\eqref{rank} extend by continuity. Consider linear functionals $\lambda$ on $\cA$ with $\lambda(1)=1$ and $[p,p]\le0$ on $\ker\lambda$. Applying this condition to $p-\lambda(p)$ gives the equivalent inequalities
\begin{equation}\label{eq:selection-disks}
 |\lambda(p)-h(p)|^2\le |h(p)|^2-[p,p]\qquad(p\in\cA).
\end{equation}
These disks bound $\|\lambda\|$ by $1+\sqrt2$, so they define a compact convex set in the weak star topology by Banach--Alaoglu. It contains $h$.

For $a^\#a=1$ the change
\[
             \lambda\longmapsto\left(p\longmapsto
                 \frac{\lambda(ap)}{\lambda(a)}\right)
\]
maps this set continuously into itself. Indeed $[a,a]=1$ rules out $\lambda(a)=0$, and $[ap,ap]=[p,p]$. For small $\epsilon>0$ take $a=(1+\ii\epsilon z_j)/(1-\ii\epsilon z_j)$, which belongs to $\cA$ by a geometric series. At a fixed point, supplied by the Schauder--Tychonoff theorem, insert $(1-\ii\epsilon z_j)p$ to obtain
\[
 \ii\epsilon(1+\lambda(a))\lambda(z_jp)=(\lambda(a)-1)\lambda(p).
\]
Taking $p=1$ rules out $\lambda(a)=-1$. Thus $\lambda(z_jp)=c_j\lambda(p)$ with $c_j=\lambda(z_j)$. Fix this scalar and keep these linear constraints for all $p$. The remaining set is again compact convex and all subsequent changes preserve it by commutativity. Repeating for each coordinate gives $\lambda(p)=p(c)$ on polynomials. If $p$ vanishes on the support then $h(p)=[p,p]=0$, so~\eqref{eq:selection-disks} gives $p(c)=0$. Thus $c\in\mathcal V$.
\end{proof}

We will use the sign on this ideal twice, first to locate $c$ and $c^*$ and later to prove a maximum principle. In both arguments we can turn the coordinates into commuting self-adjoint operators. The following lemma records precisely what is needed of the law.

\begin{lemma}[Multiplication on the vanishing ideal]\label{lem:quotient}
Let $\cO$ be a product of unitary orbits of Hermitian matrices and let $\mu$ be a compactly supported probability measure on lists similar componentwise to members of $\cO$. Suppose $h(p)=\int p\,d\mu$ satisfies~\eqref{reality} and $[p,p]\le0$ on the ideal $\mathcal I_c$ of polynomials vanishing at $c$.

Give $\mathcal I_c$ the form $\ip{\dot p}{\dot q}=-[p,q]$, where $\dot p$ denotes the vector of $p$ after quotienting by the null space and completing. On this Hilbert space multiplication by the coordinates gives commuting bounded self-adjoint operators $M_j$ with joint spectrum in $\cO$. With $r_j=z_j-c_j$, $v_j=\dot r_j$ and $R_j=M_j-c_jI$ we have
\begin{equation}\label{eq:ideal-action}
 R_j\dot p=p(M)v_j\qquad (p\in\mathcal I_c).
\end{equation}
\end{lemma}
\begin{proof}
The trace pairing on Hermitian matrices extends complex bilinearly to all matrices. Thus on the support
\[
 \sum_j z_j(W)^2=\sum_l\Tr W_l^2=R^2
\]
for a fixed $R\ge0$, by similarity invariance. The squares here involve no complex conjugation. Since $z_j^\#=z_j$, for $p\in\mathcal I_c$ we obtain
\[
 \sum_j\|\dot{(z_jp)}\|^2
 =-h\left(p^\#p\sum_j z_j^2\right)=R^2\|\dot p\|^2 .
\]
Each multiplier therefore preserves the null space and has norm at most $R$. The multipliers commute and are symmetric since $[z_jp,q]=[p,z_jq]$, so their bounded extensions are commuting self-adjoint operators.

If a polynomial $a$ vanishes on the support then $ap$ has zero seminorm for every $p\in\mathcal I_c$, giving $a(M)=0$. In particular the characteristic polynomial identities hold on the joint spectrum. Its points have real coordinates and hence are Hermitian lists with the prescribed spectra. Finally,~\eqref{eq:ideal-action} follows by multiplying $p$ by $r_j$ in either order.
\end{proof}

Recall that the polynomial hull of a compact set $K$ consists of the points $x$ satisfying $|p(x)|\le\max_K|p|$ for all holomorphic polynomials. Boundedness of evaluation in Lemma~\ref{lem:select-evaluation}, applied to powers of $p$, puts $c$ in the hull of the support together with its adjoint. For the circle construction we need to use the original support and the Hermitian orbits instead.

\begin{proposition}\label{centerlaw}
There is a list $c$ of trace-one matrices such that both $c$ and $c^*$ belong to the polynomial hull of $\operatorname{supp}\mu\cup\cO$ and
\begin{equation}\label{conditional}
 p(c)=0\quad\Longrightarrow\quad h(p^\#p)\le0 .
\end{equation}
\end{proposition}
\begin{proof}
Take $c$ from Lemma~\ref{lem:select-evaluation}. Its traces follow from $c\in\mathcal V$. If $c$ is real it belongs to $\cO$. Otherwise choose $j$ with $\im c_j\ne0$. In Lemma~\ref{lem:quotient} the operator $M_j$ is self-adjoint, so $R_j$ is invertible. It commutes with $p(M)$, and~\eqref{eq:ideal-action} gives
\[
 \dot p=p(M)u,\qquad u=R_j^{-1}v_j,\qquad p\in\mathcal I_c .
\]
Consequently the functional
\[
 F(p)=h(p)+\ip{u}{p(M)u}
\]
vanishes on products $q^\#r$ with $q,r\in\mathcal I_c$. Indeed $(q^\#)(M)=q(M)^*$, so the second term is $\ip{\dot q}{\dot r}=-[q,r]$.

These products span the polynomials vanishing at both $c,\bar c$. To see this, choose an affine $b$ with $b(c)=1$ and $b(\bar c)=0$. For any such polynomial $p$ write $p=bp+(1-b)p$ and use $b^\#,p^\#,p,1-b\in\mathcal I_c$. Thus $F$ is a linear combination of the two evaluations. Since $F(p^\#)=\overline{F(p)}$, we have
\[
 F(p)=\lambda p(c)+\bar\lambda p(\bar c),\qquad
 2\re\lambda=F(1)=1+\|u\|^2 .
\]
Put $K=\operatorname{supp}\mu\cup\cO$. The joint spectral theorem gives
\[
 |\lambda||p(c)|^n=|F(bp^n)|
 \le(1+\|u\|^2)\max_K|b|\,(\max_K|p|)^n .
\]
Taking $n$th roots gives the hull bound at $c$, since $\lambda\ne0$. Using $1-b$ gives the bound at $\bar c$.
\end{proof}

How does a point in this hull give a circle metric? Suppose a bounded analytic disc takes boundary values of the form $W^{-1/2}ZW^{1/2}$ with $Z\in\cO$, where $W$ ranges over finitely many positive lists. Factor $W=G_c^*G_c$. Conjugating the disc by $G_c$ makes its boundary values Hermitian, since $G_cW^{-1/2}$ is unitary there. A bounded analytic matrix with Hermitian boundary values is constant, as one sees by comparing opposite Fourier modes. Thus $G_c(0)^*G_c(0)$ gives exactly the desired change of inner product at the center. For points of the hull we will have discs whose boundaries only approach the prescribed set.

\begin{theorem}[Polynomial hulls of similar orbits]\label{lem:orbit}
For any product $\cO$ of unitary orbits of Hermitian matrices and finitely many positive definite lists $L_j$ put $K=\bigcup_j L_j^{-1/2}\cO L_j^{1/2}$. Let $\mathcal H$ be the closure of the simultaneous column centers on these labels, with arbitrary masses and the same partition on all components. The polynomial hull of $K$ consists precisely of the $c$ satisfying $H^{1/2}cH^{-1/2}\in\cO$ for some $H\in\mathcal H$.
\end{theorem}
\begin{proof}
For actual centers choose the column factor with $G_c(0)>0$. The bounded discs $G_c^{-1}ZG_c$, $Z\in\cO$, have boundary in $K$ almost everywhere. The scalar maximum principle applied to polynomials, followed by passage to limits, gives one inclusion.

Conversely, in affine space the polynomial, holomorphic and plurisubharmonic hulls coincide by Taylor approximation and the Stein property. Fix a relatively compact open neighborhood of this compact hull. For $c$ in the hull, the disc theorem~\cite[Corollary~1.4 and the preceding paragraph]{Drinovec:2011poletsky} gives analytic discs $C_n$ centered at $c$, continuous up to the boundary, with values in this neighborhood. Outside a set of boundary measure at most $1/n$ their values lie within $1/n$ of $K$.

At each boundary point take the first index $j$ minimizing the distance to $L_j^{-1/2}\cO L_j^{1/2}$. Approximate the resulting measurable partition by a partition into finite unions of arcs, changing the index on a set of vanishing measure. Factor the resulting symbols as $G_{c,n}^*G_{c,n}$ with $G_{c,n}(0)>0$. The spectral bounds on the labels control both $G_{c,n}$ and $G_{c,n}^{-1}$ uniformly. By the preceding unitary observation $Z_n=G_{c,n}C_nG_{c,n}^{-1}$ approaches $\cO$ in boundary measure.

Since the discs $C_n$ are uniformly bounded, so are the $Z_n$. Hence $Z_n-Z_n^*\to0$ in $L^2$. Its strictly positive Fourier modes are precisely those of $Z_n$. Using the Hilbert--Schmidt norm on each component, Parseval gives
\[
 \|Z_n-Z_n(0)\|_{L^2}\le\|Z_n-Z_n^*\|_{L^2}\longrightarrow0 .
\]
It follows that $Z_n(0)$ approaches $\cO$. Along a subsequence $G_{c,n}(0)^2\to H$, whence $G_{c,n}(0)\,c\,G_{c,n}(0)^{-1}\to H^{1/2}cH^{-1/2}\in\cO$.
\end{proof}

Apply the theorem twice, to $c$ and to $c^*$ from Proposition~\ref{centerlaw}. We can use the labels $A_i=(A_{li})_l$ and $I$ since the latter includes $\cO$ in $K$. Reflection interchanges column and row centers. The two partitions may differ, but each must work on the whole list. The remaining issue is that Proposition~\ref{centerlaw} may allow different choices when the list is enlarged.

\begin{lemma}[Simultaneous selection]\label{selection}
There are two circle metrics $H_1,H_2$ on the labels $I,A_1,\ldots,A_k$ and matrices $c(\mathbf{E})$ with the spectrum of $\sigma(\mathbf{E})$ such that
\begin{equation}\label{symm}
 H_1 c=c^*H_1,\qquad H_2 c^*=cH_2.
\end{equation}
On every finite list the corresponding $c$ satisfies
\begin{equation}\label{conditional2}
 h(p^\#p)\le0\qquad\text{if }p(c)=0.
\end{equation}
Moreover $C(\mathbf{E})=j(\mathbf{E})c(\mathbf{E})$ is continuous in each size, respects direct sums, has scalar law $C(\mathbf{x})=\prod_i x_i^{-w_i}$ and satisfies $\Tr C(\mathbf{E})=j(\mathbf{E})$.
\end{lemma}
\begin{proof}
On a fixed finite list the two applications of Theorem~\ref{lem:orbit} give~\eqref{symm} and the spectrum. Indeed, $H_1^{1/2}cH_1^{-1/2}$ and $H_2^{1/2}c^*H_2^{-1/2}$ both belong to $\cO$. Each limit of centers on this list extends to a circle metric on all tuples by Corollary~\ref{cor:circle-compactness}.

For each $\mathbf{E}$ the possible $c(\mathbf{E})$ are uniformly bounded, since conjugation by the uniformly conditioned $H_1^{1/2}$ takes them to densities. Take the compact product of the corresponding closed balls and the two spaces of metrics. The spectrum and~\eqref{symm} give closed conditions. So does~\eqref{conditional2}, by testing $p-p(c)$ for arbitrary $p$.

Given finitely many of these conditions, apply the finite-list construction to the union of their lists. Lemma~\ref{flags} gives the required laws on passing to sublists. Repeated tuples can use the same coordinate, since block exchange puts their joint law on the diagonal. Thus the closed sets have the finite intersection property and all the conditions hold simultaneously for some choice.

To see why this gives continuity, write $p=p^\#=u+\ii v$ with $u,v$ real on the support. By~\eqref{reality}, $h(p)$ and $h(p^2)$ are real. Expanding~\eqref{conditional2} for $p-p(c)$ gives
\[
 |p(c)-h(p)|^2\le h(p)^2-h(p^2)
 =\int v^2\,d\mu-\operatorname{Var}_\mu(u).
\]
Consequently $|p(c)|\le\|u\|_2+\|v\|_2\le\sqrt2\|p\|_{L^2(\mu)}$. Apply this estimate to differences of Hermitian-basis coordinates of $W(\mathbf{E}_n),W(\mathbf{E})$ for $\mathbf{E}_n\to \mathbf{E}$. By Lemma~\ref{flags} the right side tends to zero, proving continuity of $c$ and hence of $C$. For the coordinate discrepancies in~\eqref{direct} it is exactly zero, giving the direct sum law for $C$. The trace and scalar laws follow from the spectrum.
\end{proof}

\subsection{A commuting logarithmic generator}\label{hermitian}

The first identity in~\eqref{symm} takes $c$ to $c^*$ by similarity and the second takes it back. Thus $H_2H_1$ commutes with $C$. If even one $c(\mathbf{E})$ fails to be Hermitian, some positive mass must be assigned to the input labels. In that case Theorem~\ref{class:rigid} will determine $C$ from the product.

Suppose now that every $c(\mathbf{E})$ is Hermitian. Then $H_1=H_2=I$ solves~\eqref{symm} for every tuple and tells us nothing about $C$. To see what information can survive as the input labels shrink, let them occupy a fraction $t$ of a circle, with center $P_t(\mathbf{X})$. Although $P_t(\mathbf{X})\to I$, we have
\[
 \frac1t\log P_t(a\mathbf{X})=(\log a)I+\frac1t\log P_t(\mathbf{X}),\qquad a>0.
\]
We shall find a limit of these normalized logarithms which commutes with $C$.

A \emph{logarithmic generator} is an order-preserving Hermitian matrix function $G$ on positive $k$-tuples in all sizes, respecting simultaneous unitary conjugation and direct sums, with
\[
 G(\mathbf{X}\otimes \mathbf{Y})=G(\mathbf{X})\otimes I+I\otimes G(\mathbf{Y}),\qquad
 G(\mathbf{x})=\sum_i \beta_i\log x_i
\]
for probability weights $\boldsymbol{\beta}=(\beta_i)_i$. We leave these weights free for now. As for circle metrics, we evaluate $G$ on a finite list componentwise.

Fix a Hermitian list $c=(c_l)_l$ of sizes $d_l$ and write $\gG=\prod_l\GL_{d_l}(\C)$, $U=\prod_l U(d_l)$, with identity $e$ and action $\Ad_g y=gyg^{-1}$. Write $T_i=(T_{li})_l$ for a positive definite list of the same sizes. For $\mathbf{T}=(T_1,\ldots,T_k)$ put
\[
 \cO=\Ad_U c,\qquad a_i=T_i^{1/2},\qquad \cE_i=\Ad_{a_i}\cO.
\]
Here $G(\mathbf{T})$ denotes the list with components $G((T_{li})_i)$. In our application $T_i=(A_{li}^{-1})_l$. Since the Hermitian list $c$ has the prescribed spectra, the law of $W$ is supported on $\bigcup_i\cE_i$. We use only the following properties of this law.

\begin{theorem}[A commuting generator]\label{real}
Let $h(p)=\int p\,d\mu$ for a probability measure on $\bigcup_i\cE_i$. Suppose $h(p^\#)=\overline{h(p)}$ and
\begin{equation}\label{negative}
 h(p^\#p)\le0\qquad\text{for all polynomials with }p(c)=0.
\end{equation}
Then $[G(\mathbf{T}),c]=0$ for some logarithmic generator $G$.
\end{theorem}

We first turn the search for $G$ into a system of linear inequalities. If no commuting value satisfies them, separation will give polynomials equal to one at $c$, bounded by one on $\cO$ and arbitrarily small on every $\cE_i$. The sign in~\eqref{negative} gives the maximum principle of Lemma~\ref{max}, with which we \hyperref[proof:commuting]{complete the proof} at the end of this subsection.

A \emph{tensor word} is a tensor product of representations $g\mapsto g_l$, $g\mapsto g_l^{-\T}$ and $g\mapsto1$. We allow different components of the list in the same word. Let $\pi$ range over finite direct sums of such words. These representations are holomorphic and respect adjoints. For example, for $\pi(g)=g_1\otimes g_2^{-\T}$ the derivative $d\pi(D)=\frac{d}{dt}\pi(e^{tD})|_{t=0}$ is $D_1\otimes I-I\otimes D_2^\T$.

\begin{theorem}[A linear test for generators]\label{class:linear}
A Hermitian list $D$ is the value of a logarithmic generator on $\mathbf{T}$ with prescribed weights $\boldsymbol{\beta}$ if and only if for every $\pi$ and unit vector $v$,
\begin{equation}\label{test}
 \ip{v}{d\pi(D)v}\le\sum_i\beta_i\log\ip{v}{\pi(T_i)v}.
\end{equation}
Every such $D$ is a limit of $t^{-1}\log P_t(\mathbf{T})$ as $t\downarrow0$, with $P_t$ a row center on $I,T_1,\ldots,T_k$ of masses $1-t,t\beta_1,\ldots,t\beta_k$.
\end{theorem}

We give the \hyperref[proof:linear]{proof} after Lemma~\ref{conv:disc}. We isolate the passage to analytic discs since we shall also use it for centers of fixed mass. On a common spectral box, convergence in the logarithmic order distance of Section~\ref{statement} is equivalent to convergence in norm.

\begin{lemma}[From tensor inequalities to analytic discs]\label{conv:disc}
Suppose $K\subset\gG$ is compact and right $U$-invariant. If $g\in\gG$ satisfies
\[
 \|\pi(g)^*v\|\le\max_{x\in K}\|\pi(x)^*v\|
\]
for every $\pi,v$, there are analytic discs centered at $g$, uniformly bounded together with their inverses, whose boundaries approach $K$ in measure.

In particular, for positive lists $R_i$ and probability weights $w_i$, the identity is a simultaneous limit of row centers with these labels and masses if
\[
             \sum_i w_i\log\ip{v}{\pi(R_i)v}\ge0
\]
for every tensor word $\pi$ and unit vector $v$.
\end{lemma}
\begin{proof}
Every polynomial in entries and inverse entries is of the form $f(x)=v^*\pi(x)b$. Products of entries use tensor products and sums use direct sums. To bound such a coefficient, average over the right unitary action. The matrix $H=\int_U\pi(u)bb^*\pi(u)^*\,du$ commutes with $\pi(U)$. Differentiating gives commutation with $d\pi(\mathfrak u)$ for $\mathfrak u=\operatorname{Lie} U$, hence by complex linearity with $d\pi(\mathfrak u+\ii\mathfrak u)$. Since $\gG$ is connected, $H$ and its positive square root commute with $\pi(\gG)$. Applying the hypothesis to $H^{1/2}v$ gives
\[
 \int_U|f(gu)|^2\,du=\|\pi(g)^*H^{1/2}v\|^2
 \le\max_{x\in K}\int_U|f(xu)|^2\,du\le\max_K|f|^2.
\]
Apply this to $f^m$ and take $2m$th roots. The left side after taking roots tends to $\max_{u\in U}|f(gu)|$ by full Haar support. In particular $|f(g)|\le\max_K|f|$.

Thus $(g,g^{-1})$ lies in the polynomial hull of the graph of inversion over $K$. The polynomial equations $AB=BA=I$ keep the hull on the graph. By compactness we can choose a relatively compact neighborhood of the hull whose closure still has invertible first coordinates. Apply the disc theorem used in Theorem~\ref{lem:orbit} in this neighborhood and project onto the first coordinates. This gives both uniform bounds.

For the last assertion we need to prescribe the masses even when some of the lists $R_i$ coincide. Append one scalar component for each label, giving the enlarged lists
\[
 \widehat R_i=\big(R_i,(e^{\delta_{ij}-w_j})_j\big).
\]
In a tensor word, let $\nu_j$ count the occurrences of the $j$th scalar component, counting its dual with a minus sign. The $i$th logarithm acquires the term $\sum_j \nu_j(\delta_{ij}-w_j)$, whose weighted sum over $i$ is zero. Thus the hypothesis holds for words in the enlarged group. It passes to direct sums by concavity of $\log$, with the squared norms of the components of $v$ as weights.

In particular $\max_i\ip{v}{\pi(\widehat R_i)v}\ge1$ for every unit vector $v$. This is precisely the squared norm test of the first assertion at $g=e$ for $K=\bigcup_i\widehat R_i^{1/2}\widehat U$, where $\widehat U$ is the enlarged unitary group. The resulting discs $G_n$ give boundary weights $G_nG_n^*$ with row center $I$, since $G_n(0)=I$ and the inverses are bounded analytic. These weights approach the set of enlarged labels in measure. Replace them by the nearest labels, breaking ties by index, and approximate the resulting partition in measure by finite unions of arcs. Uniform bounds on the weights and their inverses make the integrated logarithmic order error tend to zero. Hence the new centers tend to $I$ by~\eqref{eq:integrated-order}.

Let $p_{n,i}$ be the resulting masses and $g_{n,j}$ the $j$th added scalar component of $G_n$. By the mean-value property and the same error estimate,
\[
 0=\int\log|g_{n,j}|^2\,dm
   =\sum_i p_{n,i}(\delta_{ij}-w_j)+o(1)
   =p_{n,j}-w_j+o(1).
\]
Transferring pieces of arcs from labels in excess to those in deficit now costs vanishing total length, even for zero target masses. One more application of~\eqref{eq:integrated-order} and deletion of the scalar components give the assertion.
\end{proof}

\begin{proof}[Proof of Theorem~\ref{class:linear}]
\MakeLinkTarget*{proof:linear}\label{proof:linear}Suppose $D=G(\mathbf{T})$. On each component the matrices $T_i\otimes T_i^{-\T}$ reduce the line of $\Omega=\sum_j e_j\otimes e_j$ with eigenvalue one. The scalar value of $G$ on this line is zero. Thus, suppressing the component index,
\[
 (G(\mathbf{T})\otimes I+I\otimes G(\mathbf{T}^{-\T}))\Omega=0,
 \qquad G(\mathbf{T}^{-\T})=-G(\mathbf{T})^\T.
\]
The tensor and sum laws now give $G((\pi(T_i))_i)=d\pi(D)$. To test on a line $P=vv^*$ use the Schur complement to bound
\[
 \pi(T_i)\leq(\ip{v}{\pi(T_i)v}+\epsilon)P+C_\epsilon(I-P)
\]
for sufficiently large $C_\epsilon$. Order and the scalar law on this line give~\eqref{test} as $\epsilon\downarrow0$.

Conversely, we can realize the infinitesimal test by adding a single label. For $0<t<1$ put $s=t/(1-t)$ and $B=d\pi(D)$. Since $\pi(e^{-sD})=e^{-sB}$, Jensen's inequality for the spectral measure of $B$ at $v$ and~\eqref{test} give
\[
 (1-t)\log\ip{v}{\pi(e^{-sD})v}
       +t\sum_i\beta_i\log\ip{v}{\pi(T_i)v}
 \ge -t\ip{v}{Bv}+t\sum_i\beta_i\log\ip{v}{\pi(T_i)v}\ge0 .
\]
Thus Lemma~\ref{conv:disc} gives the identity as a limit of centers on $e^{-sD},T_i$ with masses $1-t,t\beta_i$. Congruence by $g=e^{sD/2}$ gives $e^{sD}$ as a limit for $I,gT_ig$.

Choose a finite partition whose center lies between $e^{-t^2}e^{sD}$ and $e^{t^2}e^{sD}$. Replace $gT_ig$ by $T_i$ and denote the resulting center by $P_t(\mathbf{T})$. On the fixed finite list $\|gT_ig-T_i\|=O(t)$ and the $T_i$ have a common positive lower bound. Thus the logarithmic order error is $O(t)$ on arcs of total mass $t$ and zero elsewhere. By~\eqref{eq:integrated-order} and operator monotonicity of $\log$,
\[
 \|\log P_t(\mathbf{T})-sD\|=O(t^2),\qquad
 t^{-1}\log P_t(\mathbf{T})\longrightarrow D .
\]
Each partition defines a logarithmic generator $t^{-1}\log P_t$ of weights $\boldsymbol{\beta}$ in all sizes. Indeed the logarithm preserves order and turns the tensor product of the centers into the sum of their logarithms on separate factors. By Corollary~\ref{cor:circle-compactness} a single subsequence converges locally uniformly in every size. Its limit is a generator with the prescribed value $D$.
\end{proof}

We will also need to approximate a given generator simultaneously on all tuples, both here and at order one.

\begin{corollary}[Approximation of logarithmic generators]\label{cor:gen-approx}
The logarithmic generators together with their weights form a compact family for locally uniform convergence in each size. For every generator $G$ of weights $\boldsymbol{\beta}$ there are $t_n\downarrow0$ and finite partitions with row centers $P_{t_n}$ of masses $1-t_n,t_n\beta_1,\ldots,t_n\beta_k$ on $I,X_1,\ldots,X_k$ such that
\[
                   t_n^{-1}\log P_{t_n}\longrightarrow G
\]
locally uniformly in every size. In particular $G$ is real analytic in each size.
\end{corollary}
\begin{proof}
Tensoring by scalars gives $G((a_iX_i)_i)=G(\mathbf{X})+(\sum_i\beta_i\log a_i)I$. Hence for $e^{-b_i}X_i\le Y_i\le e^{b_i}X_i$ we have
\[
             \|G(\mathbf{Y})-G(\mathbf{X})\|\le\sum_i\beta_i b_i .
\]
Comparison with the identity gives uniform bounds on spectral boxes. As in Corollary~\ref{cor:circle-compactness}, equicontinuity, compactness of the weight simplex and closedness of the defining laws give compactness.

For each $n$ choose a finite list in sizes at most $n$ such that every tuple in those sizes with $e^{-n}I\le X_i\le e^nI$ is within logarithmic order error $1/n$ of a list member in the same size. By Theorem~\ref{class:linear} choose $t_n$ decreasing to zero and one partition at stage $n$ for which the normalized logarithm differs from $G$ in operator norm by at most $1/n$ on the whole list. The displayed estimate for both generators bounds the error on the boxes by $3/n$. Lemma~\ref{class:analytic} gives analyticity.
\end{proof}

We return to Theorem~\ref{real}. Let $H$ be the stabilizer of $c$ in $U$, with Lie algebra $\mathfrak h\subset\mathfrak u=\operatorname{Lie} U$. The Hermitian lists commuting with $c$ form the real vector space $\mathcal D=\ii\mathfrak h$. We need~\eqref{test} to hold for one $D\in\mathcal D$ and one probability vector $\boldsymbol{\beta}$.

\begin{lemma}[A separating matrix coefficient]\label{coefficient}
If no such pair exists, some $\pi$ and unit vector $v$ satisfy
\begin{align}
 &\ip{v}{d\pi(D)v}=0\quad(D\in\mathcal D),\qquad
       \norm{\pi(a_i)v}<1\quad(1\le i\le k),\label{moment}\\
 &\varphi(g)=\ip{v}{\pi(g)v},\qquad
       |\varphi(u)|<1\quad(u\in U,\ u\ne e).\label{strict}
\end{align}
Near zero,
\begin{equation}\label{covariance}
 \log\varphi(e^K)=\ii\xi(K)-\tfrac12 V(K,K)+O(\norm K^3)
 \qquad (K\in\mathfrak u)
\end{equation}
with real linear $\xi$ vanishing on $\mathfrak h$ and real positive definite $V$.
\end{lemma}
\begin{proof}
Testing a coordinate on a unit vector $v$ gives an upper bound on $\ip{v}{D_lv}$ independent of $\boldsymbol{\beta}$. Testing its dual on $\bar v$ gives a lower bound. Finitely many such tests bound all entries by polarization. Together with the condition that $\boldsymbol{\beta}$ belong to the probability simplex, these tests give a compact set of pairs $(D,\boldsymbol{\beta})$. If this compact set contains no solution of the full system, finitely many more tests suffice to exclude all candidates.

Write the resulting infeasible system as $b_j(D)\le\sum_i\beta_i l_{ji}$, where
\[
 b_j(D)=\ip{v_j}{d\pi_j(D)v_j},\qquad
 l_{ji}=\log\ip{v_j}{\pi_j(T_i)v_j},\qquad 1\le j\le m .
\]
The convex hull of the columns $(l_{ji})_j$ misses the closed polyhedral cone $b(\mathcal D)+\R_+^m$. A strictly separating functional can be taken nonnegative on the cone and strictly negative on each column. Thus its coefficients $\lambda_j$ are nonnegative and
\[
 \sum_j\lambda_j b_j|_{\mathcal D}=0,\qquad \sum_j\lambda_j l_{ji}<0\quad\text{for every }i .
\]

We want to tensor the tests in these proportions. Rounding them to integers could destroy the exact cancellation on $\mathcal D$. Take $n_j=\lfloor N\lambda_j\rfloor$ copies of $(\pi_j,v_j)$ and set $\theta_j=N\lambda_j-n_j$. With $\pi_0(g)=1$, realize the fractional part by one further test
\[
      \left(\pi_0\oplus\pi_j,\ \sqrt{1-\theta_j}\oplus\sqrt{\theta_j}v_j\right).
\]
Tensor all these tests. The derivative expectations add to $N\sum_j\lambda_j b_j$, exactly zero on $\mathcal D$. Since $l_{ji}=\log\|\pi_j(a_i)v_j\|^2$, the log squared norm at $a_i$ is
\[
 \sum_j\big(n_j l_{ji}+\log(1-\theta_j+\theta_j e^{l_{ji}})\big)
       \le N\sum_j\lambda_j l_{ji}+\sum_j|l_{ji}|\longrightarrow-\infty .
\]

Finally tensor with the fixed test whose coefficient is
\[
        \frac{1+\sum_l\Tr(g_l+g_l^{-\T})}{1+2\sum_l d_l}.
\]
It uses the trivial representation and all basis vectors in separate copies of the defining and dual representations. Its derivative vanishes by cancellation of the two traces, so~\eqref{moment} holds for large $N$. Equality in the unitary coefficient bound would require a common phase. The trivial component forces phase one and the defining columns span each coordinate space, proving~\eqref{strict}.

Taylor expansion gives~\eqref{covariance} with $\xi(K)$ and $V(K,K)$ the mean and variance of $-\ii\,d\pi(K)$ in $v$. Equation~\eqref{moment} gives $\xi|_{\mathfrak h}=0$. Zero variance for $K\ne0$ would make the one-parameter subgroup act on $v$ by phases, contradicting~\eqref{strict}.
\end{proof}

The coefficient $\varphi$ is a function of $g$. To get a function of $\Ad_g c$ we average over the freedom to multiply $g$ on the right by a stabilizer. The vanishing of the linear term along $H$ is what prevents cancellation near the identity.

\begin{lemma}[Polynomials on the orbit]\label{peak}
If $\pi,v$ satisfy~\eqref{moment}--\eqref{covariance}, there are holomorphic polynomials $f_n$ in the matrix entries with $f_n(c)=1$, $\max_{\cO}|f_n|=1$ and $\max_{\bigcup_i\cE_i}|f_n|\to0$.
\end{lemma}
\begin{proof}
With normalized Haar measure on $H$ put
\[
 I_n(g)=\int_H\varphi(gh)^n\,dh
       =\ip{v^{\otimes n}}{\pi(g)^{\otimes n}\int_H\pi(h)^{\otimes n}v^{\otimes n}\,dh}.
\]
We claim that this is polynomial in $y=\Ad_g c$. The integral on the right projects onto the $H$-invariants. Expand the direct sums and decompose the tensor positions over the eigenspaces of $c_l$ or their duals. For each such eigenspace $E$ the stabilizer acts by the full unitary group of $E$. Scalar phases require equal numbers of defining and dual factors there.

After reordering, the factors for $E$ form $E^{\otimes r}\otimes(E^*)^{\otimes r}$. The invariant subspace identifies with the commutant of the unitary action on $E^{\otimes r}$. By Schur--Weyl duality~\cite{Fulton:1991representation} permutations span this commutant even for $r>\dim E$. Thus the invariant tensors are spanned by pairings. Each defining factor paired with a dual contributes the projection onto $E$. Under $g$ this projection becomes
\[
             g_l P_\lambda(c_l)g_l^{-1}=P_\lambda(y_l),
\]
where $P_\lambda$ is the interpolation polynomial equal to one at the eigenvalue of $E$ and zero at all other distinct eigenvalues of $c_l$. Products and linear combinations give the claim.

We next show that the averaging leaves a sufficiently large value at $e$. Fix a ball $\|L\|<\eta$ in $\mathfrak h$ on which $h=e^L$ is a chart and
\[
             \re\log\varphi(e^L)\le-b\|L\|^2
\]
for some $b>0$, by~\eqref{covariance}. Take the ball small enough that the Haar density $J_H$ is smooth and positive on its closure. On the compact complement of the chart in $H$,~\eqref{strict} bounds $|\varphi|$ by some $q<1$. Inside the chart put $K=\sqrt n L$. Since $\xi$ vanishes on $\mathfrak h$, $\varphi(e^{K/\sqrt n})^n\to e^{-V(K,K)/2}$. Extending the rescaled integrand by zero outside $\|K\|<\eta\sqrt n$ gives a bound $C e^{-b\|K\|^2}$. Dominated convergence therefore gives
\[
 n^{\dim H/2} I_n(e)\longrightarrow
           J_H(0)\int_{\mathfrak h} e^{-V(K,K)/2}\,dK>0 .
\]

Choose $u_n\in U$ maximizing $|I_n|$ on $U$. Outside any neighborhood of $H$, the cosets $uH$ stay uniformly away from $e$. There $|I_n(u)|$ decays exponentially by~\eqref{strict}. Hence $u_n$ approaches $H$, and right multiplication by suitable elements of $H$ lets us take $u_n\to e$ without changing $I_n(u_n)$. For large $n$ set
\[
 f_n(\Ad_g c)=I_n(u_ng)/I_n(u_n).
\]
The numerator is polynomial in $y=\Ad_g c$ since left translation by $u_n$ replaces $y$ by $\Ad_{u_n}y$. This choice gives both normalizations. For $g=a_i u$ with $u\in U$ we have
\[
 |\varphi(u_n g h)|\le\|\pi(a_i)\pi(u_n)^*v\|
                      \longrightarrow\|\pi(a_i)v\|<1
\]
uniformly in $u,h$. Thus the numerator decays exponentially on $\bigcup_i\cE_i$, whereas $|I_n(u_n)|\ge|I_n(e)|$ decays at most polynomially.
\end{proof}

It remains to see why such polynomials are impossible. If $f$ is one of them then $1-\re f$ has a minimum at $c$ on $\cO$. Its first derivative along the orbit vanishes and its second variation there is nonnegative. We use both facts to pass from the sign on squares in~\eqref{negative} to a maximum principle.

\begin{lemma}[A maximum principle]\label{max}
Under the hypotheses of Theorem~\ref{real}, every polynomial $f$ with $f(c)=1$ and $\re f\le1$ on $\cO$ satisfies $\re h(f)\ge1$.
\end{lemma}
\begin{proof}
In Hermitian coordinates $P=1-(f+f^\#)/2$ has real coefficients, minimum zero at $c$ on $\cO$ and $h(P)=1-\re h(f)$. We first arrange that the full differential $dP_c$ vanishes without changing $P$ on the complex orbit. On component $l$ use the polynomial
\[
             m_l(Z)=\prod_{\lambda\in\spec c_l}(Z-\lambda I)
\]
over \emph{distinct} eigenvalues. It vanishes on the orbit. Its differential at $c_l$ kills the off-diagonal eigenblocks and multiplies each diagonal block by $m_l'(\lambda)\ne0$, even when the block has dimension greater than one. Indeed, the off-diagonal Hermitian blocks are exactly the tangents $[K,c_l]$ for skew-Hermitian $K$, and each diagonal block commutes with $c_l$. Since $dP_c$ already vanishes on tangents, subtracting real linear combinations of the Hermitian coordinates of the $m_l$ cancels it on the remaining blocks. This leaves $h(P)$ unchanged. Differentiating along orbit curves now gives $d^2P_c\ge0$ on tangents.

Apply Lemma~\ref{lem:quotient} to the present law $\mu$ and point $c$. Here the coordinates $c_j$ are real, so $R_j=M_j-c_jI$ are self-adjoint. They may have a common kernel. Put $T=\sum_j R_j^2$, let $\Pi$ project onto $\ker T$ and write $v_j=\dot r_j$ for $r_j=z_j-c_j$. Equation~\eqref{eq:ideal-action} gives $R_i v_j=R_jv_i$, so
\[
 u_\epsilon=(T+\epsilon I)^{-1}\sum_jR_j v_j,\qquad
 R_i u_\epsilon=T(T+\epsilon I)^{-1}v_i\longrightarrow (I-\Pi)v_i .
\]
The convergence follows by the spectral theorem. For $p(c)=0$, write $p=\sum_j r_jp_j$. Then $\dot p=\sum_j p_j(M)v_j$ and $p_j(c)=\partial_j p(c)$. Since $M_j=c_jI$ on $\ker T$, we obtain the orthogonal decomposition
\begin{equation}\label{eq:tangent-projection}
 \dot p=\sum_j\partial_j p(c)\,\Pi v_j+
                \lim_{\epsilon\downarrow0}p(M)u_\epsilon .
\end{equation}

Write $P=\sum_{ij}r_i r_j A_{ij}$ with $A$ a real symmetric polynomial matrix and $A(c)=d^2P_c/2$. Apply~\eqref{eq:tangent-projection} to $r_i$ and $r_j A_{ij}$, take inner products and sum. This gives
\[
 -h(P)=\sum_{ij} A_{ij}(c)\ip{\Pi v_i}{\Pi v_j}
           +\lim_{\epsilon\downarrow0}\ip{u_\epsilon}{P(M)u_\epsilon}.
\]
The vectors $u_\epsilon$ need not stay bounded. The limit exists because
\[
 \ip{u_\epsilon}{P(M)u_\epsilon}
       =\sum_{ij}\ip{R_i u_\epsilon}{A_{ij}(M)R_j u_\epsilon}
\]
and every $R_i u_\epsilon$ converges. This limit is nonnegative since $P\ge0$ on $\cO$, which contains the joint spectrum by Lemma~\ref{lem:quotient}.

Finally, each scalar coordinate $m$ of the constraints $m_l=0$ vanishes on the support. Hence
\[
             0=\Pi\dot m=\sum_i\partial_i m(c)\,\Pi v_i .
\]
Expand the finitely many $\Pi v_i$ in an orthonormal basis of their span. For each basis vector the coefficients therefore form a vector in the complexified tangent space, the common kernel of the differentials above. On this space the Hermitian form of the real symmetric matrix $A(c)$ is nonnegative, by applying the tangential Hessian bound to the real and imaginary parts separately. This proves nonnegativity of the first term as well. Thus $h(P)\le0$.
\end{proof}

\begin{proof}[Proof of Theorem~\ref{real}]
\MakeLinkTarget*{proof:commuting}\label{proof:commuting}In the absence of a commuting generator, Theorem~\ref{class:linear} and Lemmas~\ref{coefficient} and~\ref{peak} give $f_n$ with $h(f_n)\to0$ by the support of $\mu$. But Lemma~\ref{max} gives $\re h(f_n)\ge1$ for every $n$.
\end{proof}

\subsection{The representation and the case of one circle}\label{finish}\label{class:onemeansec}

Recall that $\mathbf{E}=(A_i)_i$ with $A_i=X_i^{-1}$. The function $C(\mathbf{E})=J(\mathbf{X})c(\mathbf{E})$ of Lemma~\ref{selection} has trace $J(\mathbf{X})$ and takes the value $x^{-1}$ on common scalars $x$. To identify $C$, it suffices to find a commuting analytic matrix function $D$ of positive scalar degree $s$ as in Theorem~\ref{class:rigid}. Indeed, adjoining a scalar block with all inputs equal to $\lambda^{1/s}$ matches an eigenvalue $\lambda$ of $D(\mathbf{E})$. The perturbation in that theorem transfers the known scalar value of $C$ to the corresponding eigenspace. Only continuity is required of $C$ in this argument.

\begin{proof}[Proof of Theorem~\ref{thm:universal}]
\MakeLinkTarget*{proof:universal}\label{proof:universal}Suppose some $c(\mathbf{E})$ is non-Hermitian. By~\eqref{symm} we can take $D=H_2H_1$. This product respects unitaries and direct sums, is analytic by Lemma~\ref{class:analytic} and is similar to $H_1^{1/2}H_2H_1^{1/2}>0$. Its total scalar degree $s\le2$ is positive since degree zero forces $H_1=H_2=I$, contradicting~\eqref{symm}. Thus Theorem~\ref{class:rigid} gives
\[
 C(\mathbf{E})=D(\mathbf{E})^{-1/s}.
\]
On independent scalar inputs $C$ has degrees $-w_i$. Hence the two metrics have combined masses $sw_i$. By inversion and reflection $P_i(\mathbf{X})=H_i(\mathbf{E})^{-1}$ are circle metrics on $\mathbf{X}$. Since $D^{-1}=P_1P_2$ is similar to $P_1^{1/2}P_2P_1^{1/2}$, taking traces gives~\eqref{eq:universal} for $J$ with $z=2/s$. Here the positive representative is $M=(P_1^{1/2}P_2P_1^{1/2})^{1/s}$. By Corollary~\ref{cor:circle-compactness}, we may approximate each metric by centers of finite partitions with its masses fixed.

Suppose instead that every $c(\mathbf{E})$ is Hermitian. By Lemma~\ref{selection} we may apply Theorem~\ref{real} on every finite list with $T_i=(X_{li})_l$. For each tuple the condition $[G(\mathbf{X}),c(\mathbf{E})]=0$ is closed in the compact family of generators with their weights from Corollary~\ref{cor:gen-approx}. Since any finite collection of these conditions holds for a common generator, one $G$ satisfies them all.

By the same corollary $G$ is real analytic. Now $D(\mathbf{E})=e^{-G(\mathbf{X})}$ is positive, respects unitaries and sums, commutes with $C$ and has degree one in $\mathbf{E}$. Theorem~\ref{class:rigid} gives $C(\mathbf{E})=e^{G(\mathbf{X})}$, forcing $\beta_i=w_i$ by scalar calibration. Taking traces gives $J=\Tr e^G$. For the centers in Corollary~\ref{cor:gen-approx}, two identical circles $P_{t_n}$ with $z=1/t_n$ give the matrix
\[
 P_{t_n}^{1/t_n}=\exp(t_n^{-1}\log P_{t_n})\longrightarrow e^G
\]
in~\eqref{eq:universal}, with combined masses $2t_n w_i$.

Both positive representatives respect unitaries, sums and tensors. Thus Theorem~\ref{thm:reg} gives $S=\|M\|_q$ for the original exponent $q$, including $q=\infty$. Admissibility of the circle formulas and their limits was proved in the preceding section. At fixed $q,\mathbf{w}$ separate homogeneity and monotonicity give a common modulus of continuity on compact spectral boxes. Thus the pointwise and locally uniform closures agree.
\end{proof}

What changes if we are given a matrix operation from the outset? Concavity and analytic continuation for positive monotone free functions are part of P\'alfia's multivariable L\"owner theorem~\cite{Palfia:2020}. With the tensor product law we obtain a representation by a single circle. The tensor test is now applied directly to the positive matrix in place of its logarithm. For one input tuple with two labels, testing ordinary tensor powers in~\eqref{class:metric-test} below characterizes the upper bound by the weighted geometric mean~\cite{Frenkel:2025}. The rank-one tests suffice there by spectral decomposition and H\"older. Applying the same bound to inverse transposes gives the reverse inequality. Including duals gives a simultaneous interpolation criterion for any finite list, even in different dimensions.

\begin{theorem}[Matrix means from one circle]\label{class:onemean}
A function $B$ taking $k$-tuples of positive definite matrices to positive definite matrices of the same size in every dimension respects order, simultaneous unitary conjugation, direct sums and tensor products exactly when it is a simultaneous locally uniform limit of single circle centers on $I,X_1,\ldots,X_k$. The masses can be held fixed at the values determined by the scalar restriction of $B$. Such $B$ is jointly concave and real analytic.

For a finite list of inputs write $T_i=(T_{li})_l$ for the list of matrices carrying label $i$, and $P=(P_l)_l$ for the proposed positive definite outputs. Then $P$ is a simultaneous limit of centers on labels $T_i$ with prescribed probability weights $w_i$ exactly when every tensor word $\pi$ and unit vector $v$ satisfy
\begin{equation}\label{class:metric-test}
 \log\ip{v}{\pi(P)v}\le\sum_i w_i\log\ip{v}{\pi(T_i)v}.
\end{equation}
One label may be the identity. The words can mix the components $l$ and their inverse transposes, even in different sizes. The same partition must be used on all components.
\end{theorem}
\begin{proof}
\MakeLinkTarget*{proof:onemean}\label{proof:onemean}On scalars, monotone additivity in logarithmic coordinates gives $B(\mathbf{x})=\prod_i x_i^{b_i}$ with $b_i\ge0$. Diagonalization gives $B(A,\ldots,A)=A^s$ for $s=\sum_i b_i$. We have $s\le1$. Indeed, if $s>1$, the derivative at $\diag(r,1)$ along the all-ones matrix has determinant
\[
 s^2r^{s-1}-\left(\frac{r^s-1}{r-1}\right)^2<0
\]
for large $r$, contradicting order. Assign the remaining mass $1-s$ to $I$.

On each component the reducing line of $\Omega$ used in Theorem~\ref{class:linear} gives
\[
 (B(\mathbf{T})\otimes B(\mathbf{T}^{-\T}))\Omega=\Omega,
 \qquad B(\mathbf{T}^{-\T})=B(\mathbf{T})^{-\T}.
\]
Thus $B$ respects tensor words. The same rank-one majorant as in that proof gives~\eqref{class:metric-test} for $P=B(\mathbf{T})$, with masses $b_i$ and an extra identity label of mass $1-s$ contributing zero. In particular, this proves necessity for centers and their limits by Section~\ref{prelim}.

Conversely, in~\eqref{class:metric-test} replace $v$ by the normalization of $\pi(P^{-1/2})v$. The normalization cancels since the weights sum to one. The new numerator inside the logarithm on the left is one. On the right we obtain the identity test in Lemma~\ref{conv:disc} for $R_i=P^{-1/2}T_iP^{-1/2}$. Undoing the congruence on every label, including $P^{-1}$ if the identity was a label, proves the finite-list criterion.

In the compact space of circle metrics with the prescribed masses, the condition of agreeing with $B$ at any one tuple is closed. By the criterion these conditions have the finite intersection property. Thus a single circle metric realizes $B$ on all tuples, and Corollary~\ref{cor:circle-compactness} gives the required approximation with exact masses. Conversely all four laws pass to limits. Concavity follows by minimizing affine functions in~\eqref{short}, reflecting if needed, and analyticity by Lemma~\ref{class:analytic}.
\end{proof}

In degree one the identity label disappears, giving the geometric means of Bunth and Vrana~\cite{Bunth:2021equivariant} for finite label spaces. With two inputs these are exactly $A\#_t B$. For three inputs consider the center with successive quarter labels $e^{uA},e^{uB},I,I$. Even limits of binary compositions miss this center. Indeed for noncommuting real symmetric $A,B$ the quadratic coefficient in its logarithm is a nonzero multiple of $\ii[A,B]$ by Lemma~\ref{orient:expansion}. Binary compositions and their limits commute with transposition, which excludes this term.

We next allow a continuous family of outputs. We will first interpolate among finitely many centers, using arcs whose lengths vary with the output. The following observation lets us replace those centers by their original labels.

\begin{lemma}[Replacing nested centers]\label{lem:repeat}
Let $W_i$, $1\le i\le m$, be measurable weights of the same size, bounded above and below by positive multiples of $I$, and let $P_i=R[W_i]$ be their row centers. On successive arcs $E_1,\ldots,E_m$ partitioning the circle from a fixed starting point put
\[
             W(z)=P_i,\qquad W_n(z)=W_i(z^n)\qquad(z\in E_i).
\]
Then $R[W_n]\to R[W]$ uniformly in the arc lengths.
\end{lemma}
\begin{proof}
First fix the arcs. Write $W_i=G_iG_i^*$ with bounded analytic row factors and bounded analytic inverses. Let $g$ minimize the row energy against $W$ with prescribed constant $v$. Against $W_n$ the row
\[
 g+\sum_i\mathbf1_{E_i}gD_{i,n},\qquad
            D_{i,n}(z)=G_i(0)G_i(z^n)^{-1}-I
\]
has the same energy since on $E_i$ its product with $G_i(z^n)$ is $gG_i(0)$. Replace each $\mathbf1_{E_i}g$ in the sum by its Fourier truncation to $|k|<n$. The change tends to zero in $L^2$ since the $D_{i,n}$ are uniformly bounded. Their Fourier modes start at $n$, so the new row is analytic with constant $v$. The weights are uniformly bounded, hence the change in energy tends to zero. Minimizing and varying $v$ shows that every limit point $R_\infty$ of the centers satisfies $R_\infty\le R[W]$.

To get equality, observe that for any row factor $G$ as above the mean-value property for $\log|\det G|^2$ gives
\[
             \log\det R[GG^*]=\int\log\det(GG^*)\,dm .
\]
On each $E_i$ all complete periods of $\log\det W_i(z^n)$ average exactly to $\log\det P_i$. The at most two partial periods contribute an error $O(1/n)$. Thus $\det R_\infty=\det R[W]$, forcing $R_\infty=R[W]$ by conjugation with $R[W]^{-1/2}$. Since all the centers belong to a fixed compact spectral box, this proves convergence.

Moving the endpoints changes the labels on a set of measure at most the sum of the endpoint displacements, uniformly in $n$. By~\eqref{eq:integrated-order} the centers are equicontinuous in the lengths. Compactness of the length simplex gives uniform convergence.
\end{proof}

Let $\mathcal Y,\mathcal Y'$ be nonempty compact Hausdorff spaces. Consider a rule which, in every size $d$, takes a continuous field $F:\mathcal Y\to M_d(\C)_{++}$ to a continuous field $\mathcal Y'\to M_d(\C)_{++}$. The geometric means $\mathcal G(\mathcal Y,\mathcal Y')$ of Bunth and Vrana~\cite{Bunth:2021equivariant} are precisely the rules which satisfy the four laws of Theorem~\ref{class:onemean}, are homogeneous of degree one and are concave.

\begin{corollary}[Continuous families]\label{class:onemeancont}
$\mathcal G(\mathcal Y,\mathcal Y')$ is the closure of the following operations. Choose a fixed ordered list $y_1,\ldots,y_m\in \mathcal Y$ and take the center with successive labels $F(y_j)$ and nonnegative lengths depending continuously on $y'\in \mathcal Y'$ and summing to one. Use uniform convergence on $\mathcal Y'$ for each field in each size. Sequences suffice for metrizable $\mathcal Y$.
\end{corollary}
\begin{proof}
These operations satisfy the four laws of Theorem~\ref{class:onemean}, homogeneity of degree one and concavity. They give continuous fields by~\eqref{eq:integrated-order}. All these properties persist in the closure, with positivity by scalar bounds.

Conversely, fix $B\in\mathcal G(\mathcal Y,\mathcal Y')$, finitely many fields $T(y)=(F_l(y))_l$ and one output $y'$. Put $P=(B(F_l)(y'))_l$. As in Theorem~\ref{class:onemean} the common reducing line gives the inverse transpose law, now on fields. For each $\pi$ including direct sums of words, apply the rank-one majorant to the whole field $\pi(T(y))$, taking the line entry $\max_y\ip{v}{\pi(T(y))v}+\epsilon$ and a uniform complementary bound by compactness. Constant scalar fields are fixed by homogeneity and the tensor law. We obtain
\[
 \ip{v}{\pi(P)v}\le\max_y\ip{v}{\pi(T(y))v}.
\]
Thus Lemma~\ref{conv:disc} applies at $g=P^{1/2}$ with $K=\bigcup_y T(y)^{1/2}U$. The boundary weights of the discs have row center $P$ and approach $T(\mathcal Y)$ in measure. Matching them to finite nets in the compact set $T(\mathcal Y)$ and approximating the label sets by arcs as in that lemma give centers using finitely many samples.

A symbol approximating $P$ with logarithmic order error strictly less than $\epsilon$ does so on a neighborhood of $y'$ by continuity. By compactness choose finitely many such symbols $W_i$ with centers $P_i$ and a subordinate partition of unity. Use its values as the lengths of successive arcs $E_i$ labeled by $P_i$. At each output every label on an arc of positive length satisfies the given error bound there. By order the center satisfies the same bound.

By Lemma~\ref{lem:repeat} we may now replace $P_i$ on $E_i$ by $W_i(z^n)$ with arbitrarily small additional error, uniformly over $\mathcal Y'$ for the finitely many fields. Intersect each moving arc with the fixed repeated subdivision for its symbol. In order of outer arc and then subdivision interval, these intersections give a fixed list of samples with continuous lengths, allowing zero lengths. This proves the closure assertion. For metrizable $\mathcal Y$, separability of the field spaces and equicontinuity by order and homogeneity give a diagonal sequence.
\end{proof}

\section{Relative entropy at order one}\label{sec:one}

At order one every classical moment in~\eqref{eq:classical} is equal to one. We would like to take a derivative, but the object given to us is a single divergence $D\in\mathcal D_1$. There is no family to differentiate.

Consider first what happens to one circle. Give $\rho,\sigma,I$ masses $s-v,v,1-s$, respectively, with $0<v\le s\le1$, and write $P$ for the row center. If we replace $\sigma$ by $\rho$, the center becomes $\rho^s$. Measure the change by
\begin{equation}\label{eq:onecenter}
    D^{(1)}_{s,v,P}(\rho,\sigma)=-\frac1v\Tr\rho\log W,\qquad
                   W=\rho^{-s/2}P\rho^{-s/2}.
\end{equation}
For commuting inputs $W=(\sigma\rho^{-1})^v$. Even the choice $s=v$ is instructive. Then $P=\sigma^v$ and~\eqref{eq:onecenter} becomes the upper bound on Umegaki relative entropy in the logarithmic trace inequality of Hiai and Petz~\cite{Hiai:1993}. At $v=1$ we obtain the Belavkin--Staszewski relative entropy. Letting $v$ decrease to zero gives the Umegaki relative entropy $\Tr\rho(\log\rho-\log\sigma)$, by differentiation at the identity.

Let $\mathcal L$ be the simultaneous pointwise closure of~\eqref{eq:onecenter} over finite arc partitions and the indicated parameters. We use the same partitions and parameters for every experiment. For $E=(\rho,\sigma)$ let $m=m(E)$ and $M=M(E)$ be the smallest and largest eigenvalues of $\log(\rho^{1/2}\sigma^{-1}\rho^{1/2})$. Put
\[
  \omega(E)=\tfrac12(M-m),\qquad \Gamma(E)=\max\{|m|,|M|\},\qquad
  c_\alpha=\min\{2,\max\{1,\alpha,2|\alpha-1|\}\}.
\]

\begin{theorem}[Characterization at order one]\label{thm:one}
We have $\mathcal D_1=\mathcal L$. Given any sequence of positive orders $\alpha_j\ne1$ tending to one, every $D\in\mathcal D_1$ is a pointwise limit of extreme points $D_j\in\mathcal D_{\alpha_j}$.

Conversely, for each $\alpha=1+h>0$ with $h\ne0$ and each $D_\alpha^*\in\mathcal D_\alpha$ there exists $D_{\mathrm{rel}}\in\mathcal D_1$ such that simultaneously on all experiments
\begin{equation}\label{eq:bridge}
  0\le \operatorname{sgn}(h)\big(D_\alpha^*(E)-D_{\mathrm{rel}}(E)\big)
    \le \frac{|h|}{c_\alpha}\omega(E)^2\le |h|\Gamma(E)^2 .
\end{equation}
\end{theorem}

In particular the set of limits of extreme points includes all the mixtures at order one. The erasure argument of Section~\ref{sec:bauer} will no longer recover a distribution of extreme points. We can still recover a unique probability law on matrix-valued functions, described in Theorem~\ref{thm:law} of Appendix~\ref{app:law}. The reference derivatives on tensor products of arbitrary experiments determine all its mixed moments. The uniqueness of this law does not by itself imply uniqueness of the decomposition into extreme relative entropies.

We first show that the circles give relative entropies and prove~\eqref{eq:bridge} with $D_{\mathrm{rel}}\in\mathcal L$. In Section~\ref{sec:nearone} we \hyperref[proof:one]{reduce the proof} of the hard inclusion $\mathcal D_1\subseteq\mathcal L$ to Proposition~\ref{prop:comparison}. If a relative entropy were missing from $\mathcal L$, we could find two experiments which it ranks in the opposite order to every member of $\mathcal L$. The uniform estimate would preserve the discrepancy for all orders just above one. A rare classical event will let us extend it to all higher orders, where a comparison theorem gives us a transformation. We \hyperref[proof:comparison]{complete the proof} in Section~\ref{sec:amplification} by amplifying its probability of success.

\subsection{Classical records and limits of extreme points}

The distinction between averaging a divergence and averaging its moment disappears to first order. This has a consequence even for a relative entropy which we do not yet know how to obtain as a limit.

\begin{proposition}\label{prop:oneflag}
Suppose $D$ satisfies~\eqref{intro:laws} and agrees with $D_1$ on the coins $u_{2,t}$ of~\eqref{coins:def} for three distinct values of $t\in(0,1)$. Then $D\in\mathcal D_1$ and
\begin{equation}\label{eq:oneflag}
 D\left(\bigoplus_i p_i\rho_i,\bigoplus_i q_i\sigma_i\right)
       =\sum_i p_i\left(\log(p_i/q_i)+D(\rho_i,\sigma_i)\right).
\end{equation}
\end{proposition}

The \hyperref[proof:coins]{proof} in Appendix~\ref{coins:finite} uses the same three coins as Proposition~\ref{prop:exist}. Here the linear combination of classical log moments has a triple zero at one. One zero is automatic and the other two isolate the order after division by the normalizing log moment. In particular $D(e_t(E))=tD(E)$ for every relative entropy, explaining the loss of information in erasure.

There is a direct way to see why the weights in~\eqref{eq:oneflag} must be $p_i$ once we know the classical formula. Denote the recorded experiment on the left by $W$ and put $E^{(i)}=(\rho_i,\sigma_i)$. In $n$ repetitions the observed string $z$ has laws $P=\mathbf{p}^{\otimes n}$ and $R=\mathbf{q}^{\otimes n}$. If it contains $N_i(z)$ occurrences of $i$, we have $N_i(z)$ copies of $E^{(i)}$. Compare this with a fixed supply
\[
  U=\bigotimes_i (E^{(i)})^{\otimes k_i},\qquad \sum_i k_i=n,\qquad |k_i-np_i|\le1.
\]
After matching as many copies as possible, each list lacks $m(z)=\tfrac12\sum_i|N_i(z)-k_i|$ systems of the other list.

For each $i$ choose a classical pair from which $E^{(i)}$ can be prepared, as in Lemma~\ref{lem:momentcompact}. Their tensor product $C$ can supply any one of the $E^{(i)}$ by discarding the other factors. Let $L_r$ be the \emph{classical} experiment with record laws $P,R$ and $r(z)$ copies of $C$ on string $z$. We have two exact conversions
\[
 U\otimes L_m\ \longrightarrow\ W^{\otimes n},\qquad
 W^{\otimes n}\otimes C^{\otimes n}\ \longrightarrow\ U\otimes L_{n-m}.
\]
In each direction keep the matched systems, discard the rest and prepare the missing systems from $m(z)$ copies of $C$. In the second direction return the unused copies with $z$. Given $z$, the output $U$ is independent of the unused copies of $C$. Its state under each hypothesis is the same for every $z$, so it factors out.

By the classical formula $D(L_r)=nD_1(\mathbf{p},\mathbf{q})+\E_P[r]D(C)$. Additivity and the two conversions therefore give
\[
 \left|nD(W)-nD_1(\mathbf{p},\mathbf{q})-\sum_i k_iD(E^{(i)})\right|\le \E_P[m]D(C).
\]
Since $\E_P|N_i-k_i|\le\sqrt{np_i(1-p_i)}+1$, division by $n$ gives~\eqref{eq:oneflag}. Only the signal law enters the expectation. The counts under the reference can be very different, but the conversions work on every string.

For $A,B$ positive definite, of traces $a,b$ respectively, put
\begin{equation}\label{eq:delta}
             \delta_D(A,B)=a\big(D(A/a,B/b)+\log(a/b)\big).
\end{equation}

\begin{lemma}\label{lem:oneflags}
For $D\in\mathcal D_1$, $\delta_D$ is additive on direct sums, jointly convex and decreasing in the second matrix in positive semidefinite order. The class $\mathcal D_1$ is compact and metrizable for pointwise convergence.
\end{lemma}
\begin{proof}
Direct-sum additivity follows from~\eqref{eq:oneflag}. Channels preserve the traces, so $\delta_D$ obeys data processing. Forgetting the flag gives subadditivity, which together with homogeneity gives convexity. In particular $\delta_D$ is continuous in the interior. For $C>0$,
\[
       \delta_D(A+\epsilon I,B+C)\le\delta_D(A,B)+\delta_D(\epsilon I,C).
\]
The last term tends to zero as $\epsilon\downarrow0$, since $\epsilon I$ and $C$ commute and each eigenvalue $c$ of $C$ contributes $\epsilon\log(\epsilon/c)$. This gives the asserted order, first for positive definite increments and then by continuity.

For later use we record a bound valid for $H\in\mathcal D_\alpha$ at every positive order,
\begin{equation}\label{eq:maxcost}
  0\le H(E)\le D_{\max}(E)=\log\|\sigma^{-1/2}\rho\sigma^{-1/2}\|_\infty .
\end{equation}
Indeed, write $\sigma^{-1/2}\rho\sigma^{-1/2}=\sum_i l_i P_i$ in spectral projections and $q_i=\Tr\sigma P_i$. Preparing $\sigma^{1/2}P_i\sigma^{1/2}/q_i$ from symbol $i$ realizes the experiment from the classical pair $(l_i q_i,q_i)_i$. Its divergence is at most $\log\max_i l_i$.

Thus~\eqref{eq:delta} is uniformly bounded in $D$ on each box $mI\leq A,B\leq MI$, $0<m<M<\infty$. Convexity bounds the secant slopes on smaller boxes, as in Lemma~\ref{lem:momentcompact}. Exhaustion over boxes and dimensions gives compact metrizability since the defining conditions on $D$ are pointwise closed.
\end{proof}

\begin{lemma}\label{lem:realizeone}
The set $\mathcal L$ is a compact subset of $\mathcal D_1$. Every member of $\mathcal L$ has the approximation by extreme points stated in Theorem~\ref{thm:one}.
\end{lemma}
\begin{proof}
For a single circle put $K=-v^{-1}\log W$ in~\eqref{eq:onecenter}. Since $e^{-M}\rho\leq\sigma\leq e^{-m}\rho$, order and the scalar multiplier law give $e^{-vM}\rho^s\leq P\leq e^{-vm}\rho^s$. Thus $mI\leq K\leq MI$. Write $\widehat P=\rho^{1/2}P^{-1}\rho^{1/2}$. Inversion, reflection and congruence give a row center on $I,\rho^{1/2}\sigma^{-1}\rho^{1/2},\rho$ with the original masses $s-v,v,1-s$. Thus $\rho^{-(1-s)/2}\widehat P\rho^{-(1-s)/2}=W^{-1}$, as illustrated in Fig.~\ref{fig:inverse}.

\begin{figure}[t]
\centering
\drawOrderOneLimits
\caption{\textsf{Approaching order one from opposite sides, here with $s=1/2$ and $v=1/4$. The reference arc becomes an arc of $B=\rho^{1/2}\sigma^{-1}\rho^{1/2}$. After normalization the centers have opposite logarithms.}}\label{fig:inverse}
\end{figure}

For $0<t<v$ and $a=t/v$ we have
\begin{align}
 \Tr\rho e^{-tK}&=\Tr\rho^{1-s}(\rho^s\#_a P),\\
 \Tr\rho e^{tK}&=\Tr\rho^s(\rho^{1-s}\#_a\widehat P).
\end{align}
In the second line regard $\rho$ and $B$ as independent labels in $\widehat P$ until the last step. Averaging the masses at the last mean gives $(s-t,t)$ on $\rho,\sigma$ in the first line and $(1-s,t)$ on $\rho,B$ in the second. The other factor adds mass $1-s$ or $s$ to $\rho$, respectively. Setting $B=\rho^{1/2}\sigma^{-1}\rho^{1/2}$ gives precisely the masses required in Definition~\ref{def:circles} with $r=1$. Theorem~\ref{thm:nested-contraction} and Theorem~\ref{bauer:thm} show that the logarithms divided by $-t$ and $t$, respectively, are extreme extensions at orders $1-t$ and $1+t$.

The second derivative of $\log\Tr\rho e^{uK}$ is the variance of the eigenvalues of $K$ under exponential tilting of their spectral probabilities in $\rho$. Subtracting the midpoint of $[m,M]$ before taking the second moment bounds the variance by $\omega(E)^2$. Both divergences therefore differ from $\Tr\rho K$ by at most $t\omega(E)^2/2$. Taking limits proves the defining laws of $\mathcal D_1$ for each circle and hence for its closure.

By Lemma~\ref{lem:oneflags}, $\mathcal L$ is compact and metrizable. Given $D_{\mathrm{rel}}\in\mathcal L$, choose a sequence of circles converging to it and write $v_\ell$ for their reference masses. Choose strictly increasing integers $N_\ell$ such that $|\alpha_j-1|<v_\ell$ whenever $j\ge N_\ell$. Use circle $\ell$ for $N_\ell\le j<N_{\ell+1}$, choosing the sign according to $\alpha_j-1$. The same choice works on all inputs, since the error bound at each $E$ is $|\alpha_j-1|\omega(E)^2/2$. A finite initial segment can use any extreme points.
\end{proof}

\subsection{Comparing the orders near one}\label{sec:nearone}

The preceding proof lets us follow a particular choice of circles as the order changes. For the converse we must allow the number of arcs, the partitions and the power outside the product to vary without any control. We will replace the product by the exponential of a sum. This gives an extreme point at the same order, even when we start with a mixture.

\begin{lemma}\label{lem:bridge}
Estimate~\eqref{eq:bridge} holds with $D_{\mathrm{rel}}\in\mathcal L$. Moreover, one can choose $D_{\mathrm{ext}}\in\mathcal E_\alpha$ whose value lies between $D_{\mathrm{rel}}(E)$ and $D_\alpha^*(E)$ on every experiment. The set $\mathcal L$ is convex.
\end{lemma}
\begin{proof}
We first obtain $D_{\mathrm{rel}}$ and $D_{\mathrm{ext}}$ from the same logarithmic generator. Put $q=\max(1,\alpha)$, $b=|h|/q$ and use the label $B$ of Definition~\ref{def:circles}. Let $\mathcal G_b$ be the set of logarithmic generators on two independent labels with weights $(1-b,b)$, in all dimensions. To $G\in\mathcal G_b$ associate
\begin{equation}\label{eq:generator-entropy}
 K=\frac{qG(\rho,B)-\log\rho}{h},\qquad
 D_{\mathrm{rel}}(E)=\Tr\rho K,\qquad D_{\mathrm{ext}}(E)=\frac1h\log\Tr e^{\log\rho+hK}.
\end{equation}
Abbreviate $G(\rho,B)$ to $G$ and write $L=\log\rho$. Then
\begin{equation}
 K=\begin{cases}
       (L-G)/b & (h<0),\\
       (G-(1-b)L)/b & (h>0).
    \end{cases}
\end{equation}
Below one compare $\sigma$ with $e^{-M}\rho$ and $e^{-m}\rho$, using $G(\rho,\rho)=L$. Above one compare $B$ with $e^mI$ and $e^MI$, using $G(\rho,I)=(1-b)L$. Order and the scalar law give $mI\le K\le MI$ in both cases. The convex function $t\mapsto\log\Tr e^{L+tK}$ has value zero and derivative $\Tr\rho K$ at zero, so its tangent gives $hD_{\mathrm{rel}}\le hD_{\mathrm{ext}}$.

By Corollary~\ref{cor:gen-approx}, $G$ is a simultaneous limit of $\epsilon^{-1}\log P_\epsilon$ with masses $\epsilon(1-b),\epsilon b$ on the two labels as $\epsilon\downarrow0$. Two identical circles at $r=q/(2\epsilon)$ give the moment $\Tr P_\epsilon^{q/\epsilon}\to\Tr e^{qG}$. Hence $D_{\mathrm{ext}}$ is extreme by Theorem~\ref{thm:character}.

To obtain $D_{\mathrm{rel}}$ in~\eqref{eq:onecenter} use $v=\epsilon b$. Below one take $P_\epsilon$ with $s=\epsilon$. Above one take $\rho^{1/2}P_\epsilon^{-1}\rho^{1/2}$ with $s=1-\epsilon(1-b)$, using the reflection in Fig.~\ref{fig:inverse}. Since $P_\epsilon=I+\epsilon G+o(\epsilon)$, the normalized centers are
\[
 W=\begin{cases}
 I+\epsilon(G-L)+o(\epsilon) & (h<0),\\
 I+\epsilon((1-b)L-G)+o(\epsilon) & (h>0).
 \end{cases}
\]
In either case $W=I-vK+o(v)$, so $D_{\mathrm{rel}}\in\mathcal L$.

How should we choose $G$ for a given $D_\alpha^*$? Suppose first that $D_\alpha^*$ comes from a finite prescription in Definition~\ref{def:circles}. Put $p=2r\ge q$ and let $v_j$ be the mass of $B$ on circle $j$. For $h<0$ replace $B=\sigma$ by $\rho$, and for $h>0$ replace $B=\rho^{1/2}\sigma^{-1}\rho^{1/2}$ by $I$. If the new centers are $\rho^{d_j}$, we have
\begin{align*}
  &\sum_j d_j=2/p,\qquad \sum_j v_j=2|h|/p,\\
  &H_j=\log(\rho^{-d_j/2}P_j\rho^{-d_j/2}),\qquad
         mv_jI\leq\operatorname{sgn}(h)H_j\leq Mv_jI .
\end{align*}
The bounds follow by comparing the second label with multiples of its replacement. On the original independent labels define
\[
 G=\frac{p}{2q}(\log P_1+\log P_2).
\]
The combined masses, the operator monotonicity of the logarithm and the tensor and sum laws give $G\in\mathcal G_b$. With $Z=I$ interpolate $(\infty,I,I)$ and $(p,P_2,P_1)$ in the scalar input case of Lemma~\ref{lem:strip}. For $0<z<1$ the interpolated weights are $P_2^z$ and $P_1^z$, giving
\[
 \big\|P_2^{z/2}P_1^{z/2}\big\|_{p/z}^{p/z}
 \le \big\|P_2^{1/2}P_1^{1/2}\big\|_p^p=e^{hD_\alpha^*(E)} .
\]
For this fixed prescription,
\[
 \frac p{2z}\log(P_1^{z/2}P_2^zP_1^{z/2})
    =\frac p2(\log P_1+\log P_2)+O(z)=qG+O(z).
\]
Taking the trace of the exponential shows that $\|P_2^{z/2}P_1^{z/2}\|_{p/z}^{p/z}\to\Tr e^{qG}$ as $z\downarrow0$. This gives $hD_{\mathrm{rel}}\le hD_{\mathrm{ext}}\le hD_\alpha^*$.

To bound $h(D_\alpha^*(E)-D_{\mathrm{rel}}(E))$ we consider the two circles separately. Put $K_j=\operatorname{sgn}(h)H_j/v_j$ if $v_j>0$. If $v_j=0$ then $H_j=0$. We first compare the means of the $K_j$ in the state $\rho$ with $D_{\mathrm{rel}}(E)$. For $d_j>0$ the logarithmic trace inequality of Hiai and Petz~\cite{Hiai:1993} with parameter $d_j$ and matrices $\rho,P_j^{-1/d_j}$ gives
\[
 \Tr\rho(L-d_j^{-1}\log P_j)
 \le d_j^{-1}\Tr\rho\log(\rho^{d_j/2}P_j^{-1}\rho^{d_j/2})
 =-d_j^{-1}\Tr\rho H_j .
\]
Thus $\Tr\rho H_j\le\Tr\rho(\log P_j-d_jL)$, which also holds for $d_j=0$ by equality. Put $a_j=pv_j/(2|h|)$, so $\sum_j a_j=1$. Summing gives
\[
 A=\sum_{a_j>0}a_j\Tr\rho K_j,\qquad
 hA=\frac p2\sum_j\Tr\rho H_j\le\Tr\rho(qG-L)=hD_{\mathrm{rel}}(E).
\]

Write $Z_j=e^{H_j/2}\rho^{d_j/2}$. Since $Z_j^*Z_j=P_j$, polar decomposition gives
\[
 hD_\alpha^*(E)=p\log\|Z_2 Z_1^*\|_p,\qquad
 Z_2 Z_1^*=e^{H_2/2}\rho^{1/p}e^{H_1/2}.
\]
We will split the middle power of $\rho$ into powers $t_2/2,\beta,t_1/2$ in that order, so we can interpolate the two outer factors separately. Put $c=c_\alpha$, $u=2h/c$ and $t_j=v_j/|u|$. We need $t_j\le1$ and $\beta\ge0$. Since $v_j\le\min(1,2|h|/p)$,
\[
 0\le t_j\le\frac{c}{\max(p,2|h|)},\qquad
 \beta=\frac1p-\frac{t_1+t_2}{2}=\frac{2-c}{2p}.
\]
This explains the choice $c=\min(2,\max(q,2|h|))$, which works for every $p\ge q$.

The middle factor $\rho^\beta$ has norm one in Schatten class $1/\beta$. A zero exponent gives $I$ in operator norm. On each side with $t_j>0$ we have $H_j=t_j uK_j$. For $Z=I$ interpolate $(\infty,I,I)$ with $(2,e^{uK_j},\rho)$ at $t_j$ in Lemma~\ref{lem:strip}, using the endpoint itself if $t_j=1$. This gives
\[
 \|e^{H_j/2}\rho^{t_j/2}\|_{2/t_j}
 \le\|e^{uK_j/2}\rho^{1/2}\|_2^{t_j}
 =(\Tr\rho e^{uK_j})^{t_j/2}.
\]
Use the adjoint of the displayed product for the rightmost factor. H\"older's inequality and $pt_j=c a_j$ yield
\[
 hD_\alpha^*(E)\le p\sum_{t_j>0}\log\|e^{H_j/2}\rho^{t_j/2}\|_{2/t_j}
 \le\frac c2\sum_{a_j>0} a_j\log\Tr\rho e^{uK_j}.
\]

Let $C_u$ be the affine chord of $e^{ux}$ on $[m,M]$, constant if $m=M$. Each $K_j$ with $v_j>0$ has spectrum in this interval. Concavity of the logarithm followed by the chord bound gives
\[
 e^{uD_{\mathrm{rel}}(E)}\le e^{uD_\alpha^*(E)}
 \le \sum_{a_j>0} a_j\Tr\rho e^{uK_j}\le C_u(A)\le C_u(D_{\mathrm{rel}}(E)).
\]
Indeed, for $h>0$ we have $A\le D_{\mathrm{rel}}(E)$ and $C_u$ is nondecreasing. For $h<0$ we have $A\ge D_{\mathrm{rel}}(E)$ and $C_u$ is nonincreasing. The right side is the exponential moment at $u$ of a variable on the two endpoints with mean $D_{\mathrm{rel}}(E)$. The variance bound in Lemma~\ref{lem:realizeone} gives
\[
 0\le u(D_\alpha^*(E)-D_{\mathrm{rel}}(E))\le\log C_u(D_{\mathrm{rel}}(E))-uD_{\mathrm{rel}}(E)
       \le u^2\omega(E)^2/2 .
\]
Dividing by $|u|$ proves~\eqref{eq:bridge} for finite prescriptions.

In passing to limits and mixtures we still need one generator that works for every $E$. In the product of $\mathcal G_b$ with the space of real functions on experiments, impose on $(G,D_\alpha^*)$ the two inequalities
\[
 \log\Tr e^{qG(\rho,B)}\le hD_\alpha^*(E),\qquad
 e^{uD_\alpha^*(E)}\le C_u(D_{\mathrm{rel}}(E))
\]
for every $E$. Their common solution set is closed in the pointwise topology and convex, by convexity of the log trace exponential and affinity of $G\mapsto C_u(D_{\mathrm{rel}}(E))$. The family $\mathcal G_b$ is convex by the defining laws and compact by Corollary~\ref{cor:gen-approx}. Hence the projection onto the second coordinate is closed. It is also convex and contains every finite prescription. By Theorem~\ref{thm:character} it contains all of $\mathcal D_\alpha$, since probability mixtures lie in the closed convex hull of the extreme points. Thus a single generator gives both comparisons on every experiment. The corresponding $D_{\mathrm{rel}}$ satisfies~\eqref{eq:bridge}, and $D_{\mathrm{ext}}$ has the asserted intermediate values.

Finally, replace $b$ by any $0<b'<b$ on the same side of one. Replacing $G$ by
\[
             (1-b'/b)L+(b'/b)G
\]
gives the new weights and leaves the value of $K$ in~\eqref{eq:generator-entropy} unchanged. For either fixed sign of $h$ the sets of relative entropies $D_{\mathrm{rel}}$ obtained this way are therefore convex and increase as $b\downarrow0$. Their union is dense in $\mathcal L$. Indeed, approximate any member by extreme points along orders tending to one from that side using Lemma~\ref{lem:realizeone}. The corresponding relative entropies $D_{\mathrm{rel}}$ have the same pointwise limit by~\eqref{eq:bridge}. This proves convexity of $\mathcal L$.
\end{proof}

One can read the theorem as a statement about the entire range of answers to a collection of tests. For example, on any fixed finite list of experiments $E^{(1)},\ldots,E^{(m)}$, the sets of vectors
\[
        \{(D_{\mathrm{ext}}(E^{(1)}),\ldots,D_{\mathrm{ext}}(E^{(m)})): D_{\mathrm{ext}}\in\mathcal E_\alpha\}
\]
converge in Hausdorff distance to the convex set obtained by allowing every $D\in\mathcal D_1$ on that list. Indeed, with $\mathcal L$ in place of $\mathcal D_1$, Lemma~\ref{lem:bridge} bounds the distance from each displayed vector to the limiting set. For the other direction, take a finite $\epsilon$-net of the compact projection of $\mathcal L$ and apply Lemma~\ref{lem:realizeone} to its finitely many representatives along any sequence approaching one. It remains to prove that $\mathcal L=\mathcal D_1$.

We will use only orders above one to prove exhaustiveness. Write $E\succeq_{>}E'$ if $H(E)\ge H(E')$ for every $H\in\mathcal D_\alpha$ at every finite $\alpha>1$.

\begin{proposition}\label{prop:comparison}
If $E\succeq_{>}E'$, then $D(E)\ge D(E')$ for every $D\in\mathcal D_1$.
\end{proposition}

Were $D$ already known to be a limit from above, the assertion would follow by taking limits. Its use lies in the reverse implication. We give the \hyperref[proof:comparison]{proof} in Section~\ref{sec:amplification} after the amplification step.

\begin{proof}[Proof of Theorem~\ref{thm:one} assuming Proposition~\ref{prop:comparison}]
\MakeLinkTarget*{proof:one}\label{proof:one}Suppose $D\in\mathcal D_1\setminus\mathcal L$. A basic pointwise neighborhood involves only finitely many experiments. On a suitable finite list we can therefore strictly separate $D$ from the compact convex projection of $\mathcal L$. To subtract a separating threshold $a$ from the linear functional, include a classical pair $C$ of positive relative entropy and use coefficient $-a/D_1(C)$. All the functions under consideration agree there. The strict margins and compactness allow us to approximate all coefficients by rationals. Clearing denominators and tensoring the experiments on either side, with $\mathbf1$ for an empty product, gives
\[
  \inf_{D_{\mathrm{rel}}\in\mathcal L}(D_{\mathrm{rel}}(E)-D_{\mathrm{rel}}(E'))>0,\qquad \Delta=D(E')-D(E)>0.
\]
The same function $D_{\mathrm{rel}}$ in Lemma~\ref{lem:bridge} works at $E$ and at $E'$. Thus for every $H\in\mathcal D_{1+h}$ with $h>0$,
\[
 H(E)-H(E')\ge \inf_{D_{\mathrm{rel}}\in\mathcal L}(D_{\mathrm{rel}}(E)-D_{\mathrm{rel}}(E'))-h\Gamma(E')^2.
\]
We can choose $\eta>0$ so that all orders $1<\alpha<1+\eta$ favor $E$.

A rare classical event can settle every remaining inequality at arbitrarily small cost in relative entropy. Fix $0<c<\Delta$ and take
\[
        Z=\big((u,1-u),(e^{-c/u},1-e^{-c/u})\big).
\]
For small $u>0$ we have $e^{-c/u}<u$. Hence the second term of $D(Z)$ is negative and the first is $c+u\log u$, so $D(Z)<c$. On the other hand, keeping only the first term of the moment gives
\[
     H(Z)\ge c/u+\frac{\alpha}{\alpha-1}\log u
            \ge c/u+(1+1/\eta)\log u\qquad(\alpha\ge1+\eta).
\]
The right hand side tends to infinity. By~\eqref{eq:maxcost} we can make it exceed every $H(E')$. Thus $E\otimes Z\succeq_{>}E'$ while $D(E\otimes Z)<D(E')$, contradicting Proposition~\ref{prop:comparison}. Lemmas~\ref{lem:realizeone} and~\ref{lem:bridge} give the other assertions.
\end{proof}

\subsection{From conditional success to near certainty}\label{sec:amplification}

We turn to Proposition~\ref{prop:comparison}. Let $E=(\rho,\sigma)$ and $E'=(\rho',\sigma')$. Write $\rho_n=\rho^{\otimes n}$, $\rho'_n=(\rho')^{\otimes n}$ and similarly for the references. By a branch we mean a completely positive trace-nonincreasing map. The trace of its output is the probability of success.

\begin{lemma}\label{lem:herald}
If $E\succeq_{>}E'$, there are branches $\Phi_n$ such that
\begin{equation}\label{eq:herald}
 \Phi_n(\rho_n)=p_n\rho'_n,\qquad
 \Phi_n(\sigma_n)\leq\sigma'_n,\qquad -\log p_n=o(n).
\end{equation}
\end{lemma}

The two conditions on the outputs are deliberately asymmetric. We want the signal to be right when the operation succeeds. For the reference an upper bound suffices, by the monotonicity of $\delta_D$ in Lemma~\ref{lem:oneflags}. In the \hyperref[proof:herald]{proof} below this asymmetry selects the orders above one. In the preorder of Perry, Vrana and Werner~\cite{Perry:2020} the signal has a lower bound and the reference is exact. Here we require equality for the signal, even before normalization on success. A lower bound in operator order on its own would not give the positive remainder we use below.

\begin{proof}
\MakeLinkTarget*{proof:herald}\label{proof:herald}Use pairs of positive definite matrices of arbitrary traces modulo simultaneous unitary conjugation, together with a formal zero. Direct sum and tensor product make these a commutative semiring with unit $\mathbf1$. Put $\mathbf{A}\le\mathbf{B}$ if a branch takes the first matrix of $\mathbf{B}$ to the first of $\mathbf{A}$ and the second to a matrix bounded above by the second of $\mathbf{A}$. Zero is least. Composition gives transitivity, and reading a block label or tensoring branches shows compatibility with addition and multiplication.

The scalar pair $\mathbf{u}=(2,1)$ dominates $\mathbf1$. For any nonzero $\mathbf{Z}=(A,B)$ we have
\[
                 \mathbf{Z}\le\mathbf{u}^{\otimes k},\qquad \mathbf1\le\mathbf{u}^{\otimes k}\otimes\mathbf{Z}
\]
for large $k$, using the maps $t\mapsto tA/2^k$ and $Z\mapsto\Tr Z/(2^k\Tr A)$, respectively. Indeed, take $2^k\ge\Tr A$, $2^k B\ge A$ and $2^k\Tr A\ge\max(1,\Tr B)$. These conditions ensure both trace bounds and both reference inequalities. Since $\mathbf1>0$, this makes $\mathbf{u}$ power universal~\cite[Lemma~3.29]{Fritz:2020}.

We use the comparison theorem of Fritz~\cite[Theorem~7.15(a)--(b)]{Fritz:2020} for a preordered semiring with $\mathbf1\ge0$ and such a $\mathbf{u}$. For nonzero $\mathbf{A},\mathbf{B}$ it suffices to check $\phi(\mathbf{A})\le\phi(\mathbf{B})$ for every monotone homomorphism to the nonnegative reals and to the nonnegative tropical reals, in the latter case with $\phi(\mathbf{u})>1$. Tropical addition is maximum. The conclusion is that for every $\epsilon>0$,
\[
              \mathbf{A}^{\otimes n}\le\mathbf{u}^{\otimes\lfloor\epsilon n\rfloor}\otimes\mathbf{B}^{\otimes n}
\]
for all sufficiently large $n$. The two power bounds above force every tested homomorphism to be positive on nonzero pairs.

For ordinary addition $\phi(a,a)=a$, since a scalar can be split reversibly into a direct sum of proportional parts and a positive additive function is linear. The function $r\mapsto\phi(r,1)$ is multiplicative and nondecreasing. Indeed for $0<r\le s$ attenuation by $r/s$ gives $(r,1)\le(s,1)$. Thus $\phi(r,s)=r^\alpha s^{1-\alpha}$, with $\alpha\ge1$ because increasing the reference decreases the value. At $\alpha=1$ the value on $(A,B)$ is $\Tr A$. Indeed, discarding gives one bound, and we can prepare the signal from the scalar pair $(\Tr A,b)$ with $b>0$ small enough that $bA/\Tr A\leq B$. For $\alpha>1$ the restriction of $\log\phi/(\alpha-1)$ to state pairs belongs to $\mathcal D_\alpha$.

With tropical addition, reversible splitting and order on the diagonal give $\phi(a,a)=1$ first for integers and then for all positive $a$ by multiplicativity and monotonicity. Thus $\phi(r,s)=(r/s)^c$ with $c>0$ since $\phi(\mathbf{u})>1$. For an experiment $E$ put $\lambda=\exp D_{\max}(E)$. Preparing $\rho$ gives $E\le(1,1/\lambda)$. In the other direction choose a unit vector $w$ maximizing $\langle w,\rho w\rangle/\langle w,\sigma w\rangle=\lambda$. The effect $|w\rangle\langle w|/2$ gives a scalar pair of ratio $\lambda$ below $E$. Consequently $\phi(E)=\lambda^c$.

Completing the same effect to a binary measurement gives strictly positive probabilities under both hypotheses, even in dimension one. The largest classical likelihood ratio is $\lambda$, since $\rho\le\lambda\sigma$ and the first effect attains equality. Thus by~\eqref{eq:measureprepare} and~\eqref{eq:maxcost}, $H(E)$ tends to $D_{\max}(E)$ uniformly over $H\in\mathcal D_\alpha$ as $\alpha\to\infty$. Since $\mathcal D_\alpha$ is nonempty for every finite $\alpha>1$, $E\succeq_{>}E'$ therefore gives the comparison also for the tropical homomorphisms.

Apply the theorem to the experiments $E',E$ in that order. By the two power bounds, for each $n$ there is a least nonnegative integer $k_n$ such that ${E'}^{\otimes n}\le\mathbf{u}^{\otimes k_n}\otimes E^{\otimes n}$. The theorem gives $k_n=o(n)$. Only the signal is multiplied by $2^{k_n}$, giving~\eqref{eq:herald} with $p_n=2^{-k_n}$.
\end{proof}

The branch in Lemma~\ref{lem:herald} might succeed with probability $e^{-\sqrt n}$. Completing it to a channel with a failure flag would then weight the desired relative entropy by $e^{-\sqrt n}$. Dividing the branch by $p_n$ gives the right signal but can violate the trace bound on other inputs. What we need is to spread the probability of success over the input space.

Imagine replacing the input by a freshly prepared copy of $\rho_n$ before trying the branch. This makes its success probability exactly $p_n$ on every input. It also destroys the distinction between signal and reference. We will realize a replacement which is accurate on the signal and costs only a subexponential factor on the reference.

After compression let $P$ select likely eigenvectors of the signal $\rho_c$. On this subspace the ideal replacement $Z\mapsto\Tr(PZ)P\rho_cP$ uses matrix units between these eigenvectors. We approximate the units in ordinary norm to control the probability of success. We need two further properties. The ratio of signal eigenvalues must be preserved exactly, and the cost of conjugating by the reference must remain small.

\begin{lemma}\label{lem:units}
Let $\rho,\sigma$ be faithful states in fixed dimension $d$. For $n\ge1$ take $0<p_n,\delta_n\le1$ and put
\[
                g_n=\log(1/(p_n\delta_n))+(2D+2)\log(n+1),\qquad D=d+2^d.
\]
Channels compress $(\rho_n,\sigma_n)$ reversibly to $(\rho_c,\sigma_c)$ of dimension $N\le(n+1)^D$. In an orthonormal eigenbasis $\rho_c|i\rangle=a_i|i\rangle$ there is a projection $P$ onto a subset of the basis with $\Tr((I-P)\rho_c)\le Ne^{-g_n}$. For any two retained indices $i,j$ there are operators $M_{ji}$ such that
\begin{equation}\label{eq:units}
\begin{aligned}
 \big\|M_{ji}-|j\rangle\langle i|\big\|_\infty&\le e^{-g_n},\qquad
              \rho_c M_{ji}=(a_j/a_i)M_{ji}\rho_c,\\
 \|\sigma_c^{-1/2}M_{ji}\sigma_c^{1/2}\|_\infty
        &\le \exp\big(O_{d,\sigma}(\min\{n,\sqrt{ng_n}\})\big).
\end{aligned}
\end{equation}
\end{lemma}

The \hyperref[proof:units]{proof} in Appendix~\ref{app:units} uses the permutation symmetry of tensor powers. The compression discards multiplicity spaces which carry the same state under both hypotheses. In the remaining spaces the typical eigenvectors can be reached from highest weight vectors by linear combinations of Fourier coefficients of rotations. For a height occurring in $M>0$ columns the angle is $O(\min\{1,\sqrt{ng_n}/M\})$. When $g_n=o(n)$ this keeps the cost of repeating the rotation subexponential even if the angle stays large. A scalar instance of the circle factorization of Section~\ref{statement} lets us select a highest weight vector while controlling the norm after conjugation by the reference.

\begin{proposition}[Amplification]\label{prop:amplify}
Suppose $\Phi_n$ is a branch satisfying the two output conditions in~\eqref{eq:herald} with $0<p_n\le1$. For any $0<\delta_n\le1$ there is a branch $\Lambda_n$ with $\Lambda_n^*(I)<I$ and
\begin{equation}\label{eq:amp}
 0<\Lambda_n(\rho_n)<\rho'_n,\qquad
 \Tr\Lambda_n(\rho_n)\ge1-\delta_n,\qquad
 0<\Lambda_n(\sigma_n)\leq e^{b_n}\sigma'_n
\end{equation}
where, with $d,g_n$ as in Lemma~\ref{lem:units},
\[
  0\le b_n\le\log(1/p_n)+C_{d,\sigma}\min\{n,\sqrt{ng_n}\}.
\]
In particular $b_n=O_{d,\sigma}(\sqrt{ng_n})=o(n)$ whenever $-\log(p_n\delta_n)=o(n)$.
\end{proposition}
\begin{proof}
Precede $\Phi_n$ by the channel restoring the multiplicities and denote this branch on the compressed space by $\Phi$. Its effect $T=\Phi^*(I)$ satisfies $0\leq T\leq I$ and $\Tr T\rho_c=p_n$. Write $p=p_n$, $g=g_n$ and $k=\min\{n,\sqrt{ng}\}$. Since $N\le(n+1)^D$ and $D\ge3$, we have
\[
 \epsilon=Ne^{-g}\le p\delta_n/(n+1)^{D+2}\le p\delta_n/32.
\]

Use the Kraus operators $\sqrt{a_j}M_{ji}$ over retained $i,j$ to define a completely positive map $\Psi$. With exact matrix units $F_{ji}=|j\rangle\langle i|$ we would have
\[
           \Psi_0(Z)=\Tr(PZ)\,P\rho_c P .
\]
We will use the three properties of~\eqref{eq:units} in turn. Each controls a different part of the argument.
\begin{center}
\small
\begin{tabular}{@{}lll@{}}
\toprule
Quantity & Property of $M_{ji}$ & Estimate needed\\
\midrule
Success probability & Norm approximation &
  $\|\Psi^*(T)-\Psi_0^*(T)\|_\infty\le 3\epsilon$\\
Signal & Exact eigenvalue ratio &
  $\Psi(\rho_c)\le (1+3\epsilon)\rho_c$\\
Reference & Norm after conjugation &
  $\Psi(\sigma_c)\le e^{C_{d,\sigma}k}\sigma_c$\\
\bottomrule
\end{tabular}
\end{center}

For the first estimate write $M=M_{ji}$ and $F=F_{ji}$. Since $\|M\|_\infty\le1+e^{-g}$,
\[
 \|M^*TM-F^*TF\|_\infty
 \le(\|M\|_\infty+\|F\|_\infty)\|M-F\|_\infty\le3e^{-g}.
\]
Summing with weights $a_j$ costs at most a factor $N$, since $\sum_j a_j\le1$ over the retained indices. Write $t=\Tr P\rho_c$ and $c=\Tr(TP\rho_cP)$. Since $P$ commutes with $\rho_c$, we have $0\le p-c\le1-t\le\epsilon$. Thus $\Psi_0^*(T)=cP$ gives
\[
     \Psi^*(T)\leq(p+3\epsilon)I,\qquad
     \Tr T\Psi(\rho_c)\ge ct-3\epsilon\ge p-5\epsilon.
\]

The signal estimate must be relative to $\rho_c$, whose smallest eigenvalue can be exponentially small. Both $M_{ji}$ and $F_{ji}$ obey the same eigenvalue ratio on the whole compressed space. Every nonzero entry has output and input eigenvalues in ratio $a_j/a_i$, so
\[
 \rho_c^{-1/2}\sqrt{a_j}M_{ji}\rho_c^{1/2}=\sqrt{a_i}M_{ji}
\]
and similarly for $F_{ji}$. In particular
\[
 \rho_c^{-1/2}\Psi(\rho_c)\rho_c^{-1/2}
       =\sum_{i,j}a_i M_{ji}M_{ji}^*,\qquad
 \sum_{i,j}a_i F_{ji}F_{ji}^*=tP .
\]
The same product estimate, now summing first in $i$, bounds the norm of the difference by $3\epsilon$. This proves the second estimate. For the third,~\eqref{eq:units} gives
\[
 \|\sigma_c^{-1/2}\Psi(\sigma_c)\sigma_c^{-1/2}\|_\infty
 \le\sum_{i,j}a_j\|\sigma_c^{-1/2}M_{ji}\sigma_c^{1/2}\|_\infty^2
 \le N\exp(O_{d,\sigma}(k)).
\]
Here $\log N=O_d(k)$ by the dimension bound and the definition of $g$, so we may absorb $N$ into the exponential.

Now put $\mathcal M=\Phi\circ\Psi/p$. Applying $\Phi$ to the signal and reference bounds gives, together with the success estimates,
\begin{equation}
\begin{aligned}
 \mathcal M^*(I)&\leq(1+3\epsilon/p)I,&
 \Tr\mathcal M(\rho_c)&\ge1-5\epsilon/p,\\
 \mathcal M(\rho_c)&\leq(1+3\epsilon)\rho'_n,&
 \mathcal M(\sigma_c)&\leq R\sigma'_n,\qquad R=e^{C_{d,\sigma}k}/p .
\end{aligned}
\end{equation}
To make the outputs faithful and the effect and signal bounds strict, take
\[
                   \frac{\mathcal M+(\delta_n/8)\Phi}{1+\delta_n/2}
\]
and precompose with the compression channel. Indeed $\Phi(\rho_c)=p\rho'_n>0$ and $\sigma_c$ dominates a positive multiple of $\rho_c$ for each $n$. Before division the effect and signal are bounded above by $1+7\delta_n/32$ times $I$ and $\rho'_n$, respectively. Division makes both bounds strict, and the adjoint of the compression channel is unital. The resulting map $\Lambda_n$ satisfies
\[
 \Tr\Lambda_n(\rho_n)\ge\frac{1-5\delta_n/32}{1+\delta_n/2}\ge1-\delta_n,\qquad
 \Lambda_n(\sigma_n)\le\frac{R+\delta_n/8}{1+\delta_n/2}\sigma'_n\le R\sigma'_n ,
\]
where the last inequality uses $R\ge1$. Thus~\eqref{eq:amp} holds with $b_n=\log R$. If $g=o(n)$ then $\log(1/p)\le g\le k$ eventually, proving the last assertion.
\end{proof}

Why do we insist that the output lie below $\rho'_n$? It lets us write the target as an exact convex combination with a positive remainder. We have no uniform continuity assumption on $D$ as the dimension grows.

\begin{proof}[Proof of Proposition~\ref{prop:comparison}]
\MakeLinkTarget*{proof:comparison}\label{proof:comparison}Apply Lemma~\ref{lem:herald} and Proposition~\ref{prop:amplify}, say with $\delta_n=1/n$. Put $U=\Lambda_n(\rho_n)$, $V=\Lambda_n(\sigma_n)$ and $a=\Tr U$. Complete the branch to a channel by adding a scalar failure flag. Both failure weights are positive by strictness of the effect bound. Since the reference weight is at most one, the failure contribution is
\[
 (1-a)\log\frac{1-a}{1-\Tr V}\ge (1-a)\log(1-a)\ge-1/e .
\]
By Lemma~\ref{lem:oneflags},
\begin{align}
 n D(E)&\ge\delta_D(U,V)-1/e\ge\delta_D(U,e^{b_n}\sigma'_n)-1/e\\
       &=aD(U/a,\sigma'_n)+a\log a-ab_n-1/e .
\end{align}
On the other hand $\tau_n=(\rho'_n-U)/(1-a)$ is a faithful state by the strict signal bound. Since $\tau_n\le I$, convexity and~\eqref{eq:maxcost} give
\begin{align*}
 nD(E')&\le aD(U/a,\sigma'_n)+(1-a)D(\tau_n,\sigma'_n)\\
      &\le aD(U/a,\sigma'_n)+(1-a)n\log\|(\sigma')^{-1}\|_\infty .
\end{align*}
Combining the two inequalities and dividing by $n$ gives
\[
 D(E')-D(E)\le (1-a)\log\|(\sigma')^{-1}\|_\infty
                    +\frac{a b_n-a\log a+1/e}{n}.
\]
The right hand side tends to zero since $a\to1$ and $b_n=o(n)$. This completes the characterization at order one.
\end{proof}

\section{Sufficiency of R\'enyi divergences}\label{sec:identify}
Consider the question of sufficiency posed by Galke, van Luijk and Wilming~\cite{Galke:2023sufficiency}. When does agreement on a family of R\'enyi divergences imply that two experiments can simulate one another by channels? For faithful experiments of dimensions at most $d$, where $d\ge2$, Theorem~\ref{thm:orders} shows that the extreme extensions at any $2d-2$ distinct positive finite orders suffice. The sharp obstruction to a shorter list is entirely classical.

Ordered products of modular cocycles are known to retain the information needed to establish equivalence of quantum experiments. See~\cite[Theorem~3.5]{Guta:2006} for minimal sufficient algebras and~\cite{Kuramochi:2018} for a finite set of parameters. The question here is whether this information can also be recovered from R\'enyi extensions.

\subsection{The information at one order}\label{s:irreducibles}\label{sep:sec}

Fix a positive finite order $\alpha\ne1$. Suppose that two experiments give the same value for every R\'enyi extension at that order. If the experiments are classical, we have learned just one number about the distribution of the likelihood ratio. At the other extreme, if the two states of each experiment act irreducibly, we shall see that this information determines the states up to a common change of basis. Both assertions are instances of the same result.

For faithful experiments we write $E\simeq E'$ when each can be simulated from the other by a channel. By data processing the two experiments then agree on every divergence. In proving the converse we shall distinguish the number of orders we use from the number of scalar readings we take at those orders.

Decompose $E=(\rho,\sigma)$ into simultaneous irreducible blocks,
\[
    E=\bigoplus_j (a_j\rho_j,b_j\sigma_j),\qquad
    \Tr \rho_j=\Tr \sigma_j=1 .
\]
Thus $a_j,b_j$ are the probabilities of observing the block label under the two hypotheses. We count repeated copies separately. By the structure of the finite-dimensional $*$-algebra generated by $\rho,\sigma$, these blocks are unique up to unitaries and permutations. Write $[\rho_0,\sigma_0]_{\rm u}$ for the simultaneous unitary class of a normalized pair.

For $U=[\rho_0,\sigma_0]_{\rm u}$ put $Q(U)=Q(\rho_0,\sigma_0)$. By the scalar and direct-sum laws, every $Q\in\mathcal Q_\alpha$ satisfies
\[
  Q(E)=\sum_U Q(U)\,\mu_\alpha(E)(\{U\}),\qquad
  \mu_\alpha(E)=\sum_j a_j^\alpha b_j^{1-\alpha}\,\delta_{[\rho_j,\sigma_j]_{\rm u}} .
\]
The measure $\mu_\alpha(E)$
assigns weight $a_j^\alpha b_j^{1-\alpha}$ to the class
$[\rho_j,\sigma_j]_{\rm u}$ of each normalized irreducible
block $(a_j\rho_j,b_j\sigma_j)$, summing the weights of
repeated classes.
In particular, all the one-dimensional blocks contribute to the same atom $[1,1]_{\rm u}$. The issue is whether the available functions $Q$ suffice to determine the measure.

\begin{theorem}[Fixed-order separation]\label{sep:thm}
Let $0<\alpha<\infty$, $\alpha\ne1$. Two faithful experiments in arbitrary finite dimensions agree on every $D\in\mathcal D_\alpha$ if and only if $\mu_\alpha(E)=\mu_\alpha(E')$. For dimensions at most $d$, either condition is equivalent to agreement on the moments in~\eqref{eq:analyticlaw} below. In particular, if two irreducible experiments agree on the extreme extensions at one such order, a single unitary takes the two states of one experiment to those of the other.
\end{theorem}

For \ref{sep:thm} we need to recover the masses of the normalized blocks from an explicit family of extreme extensions. The integral representation enters in the converse, where we pass from equality of the masses to agreement on every extension. Before giving the \hyperref[proof:separation]{proof} in Section~\ref{sec:blocks}, let us see how an arrangement of arcs can distinguish two irreducible experiments.

\subsection{A qutrit and its transpose}\label{sub:orientation}

Return to the experiment $E=(\rho,\sigma)$ and its transpose $E^\T$ from the introduction. Every tree divergence of Proposition~\ref{tree:extreme} takes the same value on the two experiments. Indeed, simultaneous transposition passes through each geometric mean and leaves the final trace unchanged. Even allowing every order and every tree would therefore leave the obstruction of Galke, van Luijk and Wilming~\cite{Galke:2023sufficiency} in place. We shall construct a single divergence which decides whether $E\simeq E^\T$ for qutrits with a given lower bound on their eigenvalues.

For a qubit, diagonalizing $\sigma$ leaves just one entry of $\rho$ above the diagonal. Changing the phase of a basis vector makes it real, so a common unitary takes the pair to its transpose. For a qutrit the off-diagonal entries can form a cycle. For $x>1$ consider the Fourier pair
\[
 \sigma=\frac{\diag(x^2,x,1)}{x^2+x+1},\qquad \rho=U\sigma U^*,\qquad
 U_{jk}=3^{-1/2}\exp(2\pi\ii jk/3)\quad (j,k=0,1,2).
\]
Here
\[
  \rho_{01}=\rho_{12}=\rho_{20}=\frac{(x-1)(2x+1-\ii\sqrt3)}{6(x^2+x+1)} .
\]
Each has argument strictly between $-\pi/6$ and zero. Since $\sigma$ has simple spectrum, every unitary fixing it is diagonal. The three phases cancel in $\rho_{01}\rho_{12}\rho_{20}$, whereas transposition conjugates this nonreal product.

There is a direct way to measure its imaginary part. Regard the eigenbasis of $\sigma$ as an energy basis with energies $E_0,E_1,E_2$. Put
\[
 O=|1\rangle\langle0|\otimes|2\rangle\langle1|\otimes|0\rangle\langle2|,
 \qquad L=\frac{O-O^*}{2\ii}.
\]
The two basis strings linked by $O$ have the same total energy, so $L$ commutes with the three-copy Hamiltonian. Its expectation is
\[
 \Tr \rho^{\otimes3}L=\im(\rho_{01}\rho_{12}\rho_{20})=:J_\rho .
\]
If the sums $E_i+E_j$ with $i\le j$ are all distinct, three copies are necessary for the same energy-invariant measurement to give different outcome distributions on $\rho$ and $\rho^\T$ when $J_\rho\ne0$. On one copy only populations contribute. On two copies the only off-diagonal entries within a common energy space are $\rho_{ij}\rho_{ji}=|\rho_{ij}|^2$. In the fixed basis of the Fourier example $\sigma$ is a Gibbs state for equally spaced energies, with $x$ the exponential of the gap times the inverse temperature. Even then the extra entries between $11$ and $02$ or $20$ are real since $\rho_{01}\rho_{21}=|\rho_{01}|^2$. Thus three copies are necessary in this example as well.

Here we use the same observable on both sources. In the comparison in the introduction we were free to transpose the observable as well.

The sign relevant to transposition can be written without choosing eigenvectors. For $\sigma=\diag(f_0,f_1,f_2)$, expansion gives
\[
 \chi(\rho,\sigma):=\im\Tr(\rho\sigma\rho^2\sigma^2)
 =\frac{\det[\rho,\sigma]}{2\ii}=J_\rho\prod_{j<k}(f_j-f_k).
\]
Indeed, only the two orientations of a cycle through all three indices contribute to the imaginary part. The same determinant occurs in Jarlskog's study of $CP$ violation~\cite[Eq.~(5)]{Jarlskog:2011}. Wang and Guo~\cite[Supplemental Material]{Wang:2026} show that two qutrit states admit a common real basis exactly when $\chi=0$. We will recover the sign of $\chi$ by comparing a trace law on the pair and its transpose.

How can a divergence detect the sign? A circle with two labels gives their weighted geometric mean, which respects transposition. A third label lets us specify which of two arcs comes first. The quadratic term in the variation of the center~\cite[Proposition~2.2]{Qiu:2013} shows where this order enters. We will also need one higher coefficient at order one.

\begin{lemma}\label{orient:expansion}
Let $A,B$ be Hermitian. On two consecutive quarters of the circle, read counterclockwise, put $e^{uA},e^{vB}$ and put $I$ elsewhere. For the row center $P$ we have, as $(u,v)\to(0,0)$,
\[
 \log P=\tfrac14(uA+vB)-cuv\,\ii[A,B]+O\big((|u|+|v|)^3\big),
 \qquad c=\sum_{k\ge0}\frac{(-1)^k}{2\pi^2(2k+1)^2}>0 .
\]
Reflection reverses the sign of the quadratic term. The coefficient of $uv^3$ in $\log P$ is $c_3\ii[B,[B,[B,A]]]$ with $c_3<0$.
\end{lemma}
\begin{proof}
Take $B=\diag(y_j)$ and let $E_1,E_2$ be the first two quarters, starting at angle zero. We factor out the second label before varying the first. For $|z|<1$ put
\[
 h(z)=\tfrac18+\frac{\log(1+z)-\log(1+\ii z)}{2\pi\ii},\qquad G_r(z)=e^{vh(z)B}.
\]
Using principal logarithms we have bounded real part with boundary value $\re h=\mathbf1_{E_2}/2$. On $E_1$, at angle $\theta$, we have $h=\ii\eta$ with
\[
 \eta=-\frac1{2\pi}\log\frac{\sqrt2}{1-\tan(\theta/2)}<0 .
\]
Thus $G_r,G_r^{-1}$ are bounded analytic for real $v$. The symbol is $W=G_r e^{uV}G_r^*$ with $V=e^{-\ii v\eta B}Ae^{\ii v\eta B}$ on $E_1$ and zero elsewhere. The center of $e^{uV}$ is $I+u\int V\,dm+O(u^2)$ by the row minimum in Lemma~\ref{lem:boundaryfactors}, since the coupling to the positive modes is $O(u)$. The two outer factors at zero are $e^{vB/8}$.

The divided difference of $\log$ at $e^{vy_j/4},e^{vy_k/4}$ therefore gives, with $d=y_j-y_k$,
\[
 (\partial_u\log P)_{jk}\big|_{u=0}
     = A_{jk}\,\frac{vd/4}{2\sinh(vd/8)}\int_{E_1} e^{-\ii vd\eta}\,dm ,
\]
using the continuous value at $vd=0$. Every power of the logarithmic singularity of $\eta$ is integrable. Expanding the last two factors gives the claimed coefficients with
\[
 c=-\int_{E_1}\eta\,dm
   =\frac{1}{2\pi^2}\int_0^{\pi/4}\log\cot x\,dx,\qquad
 c_3=\int_{E_1}(\eta^3/6+\eta/384)\,dm<0 .
\]
Putting $r=\tan x$ and integrating the geometric expansion of $1/(1+r^2)$ against $-\log r$ gives the series, absolutely summable after integration. The pure terms are exactly linear by the two-label formula. Reflection conjugates the scalar kernel, giving the opposite quadratic term.
\end{proof}

Fix $0<\alpha<1$. Write $P_s$ for the row center with successive labels $\rho^s,\sigma^s,I,I$ on the four quarters, as in Fig.~\ref{fig:quarter}. Its scalar degrees are $(s/4,s/4)$. We supply the missing degrees by a geometric mean. For $0<s<\min(1,4\alpha,4(1-\alpha))$ put
\begin{equation}\label{orient:Q}
 V_s= \rho^{\,1-s/(4\alpha)}\#_{1-\alpha}
                    \sigma^{\,1-s/(4(1-\alpha))},\qquad
 Q_s(\rho,\sigma)=\Tr P_s V_s .
\end{equation}
Both factors respect order, unitary conjugation, direct sums and tensor products. The trace of their product increases in each factor separately, and the degrees add to $(\alpha,1-\alpha)$. Thus $Q_s$ is a trace law in every dimension and hence an order-$\alpha$ moment by Theorem~\ref{class:both}. The trace of a degree-one mean of two inputs is invariant under transposition, since every such mean is a weighted geometric mean by Theorem~\ref{class:onemean}.

At order one take $0<s<1$, use the same $P_s$ and put
\[
              D^{(1)}_s(\rho,\sigma)=\frac{1}{s}\Tr\rho(2s\log\rho-4\log P_s).
\]
In fact, for any order-preserving operation $P$ respecting unitaries, sums and tensors, with scalar degrees $a,b>0$ and $a+b\le1$, the function $\Tr\rho^{1-t(a+b)}P^t$ is a trace law of weights $1-tb,tb$ for $0<t<1$. Both powers preserve order. Divide its logarithm by $-tb$ and let $t\downarrow0$. This gives
\[
        \frac1b\Tr\rho\big((a+b)\log\rho-\log P\big)\in\mathcal D_1
\]
by Theorem~\ref{class:both} and the defining laws. Take $a=b=s/4$ to get $D^{(1)}_s$.

\begin{figure}[t]
\centering
\drawCoherenceCycles
\caption{\textsf{Read the four labels for $P_s$ counterclockwise from $1$. In a fixed eigenbasis of $\sigma$ the arrow $j\to k$ carries $\rho_{jk}$. Rephasing a basis vector leaves the cycle product unchanged. Transposing $\rho$ reverses the arrows and conjugates the product.}}
\label{fig:quarter}
\end{figure}

\begin{proposition}[A uniform test in dimension three]\label{orient:thm}
Fix $0<\alpha<1$. Given $\mu>0$, there is $s_0>0$ such that for every $0<s<s_0$ and all qutrit states $\rho,\sigma\geq\mu I$, equality $Q_s(\rho,\sigma)=Q_s(\rho^\T,\sigma^\T)$ holds exactly when a common unitary takes the pair to its transpose. The difference $Q_s(\rho,\sigma)-Q_s(\rho^\T,\sigma^\T)$ has the sign of $\chi(\rho,\sigma)$ and
\[
 |Q_s(\rho,\sigma)-Q_s(\rho^\T,\sigma^\T)|\asymp_{\mu,\alpha}
     s^2\,|\chi(\rho,\sigma)| .
\]
The same assertion holds with $D^{(1)}_s$ in place of $Q_s$ and $s^3$ in place of $s^2$, with constants depending only on $\mu$.
\end{proposition}
Since $\alpha<1$, passing from $Q_s$ to $D_{Q_s}=(\alpha-1)^{-1}\log Q_s$ reverses the sign of the difference.

The quadratic term of Lemma~\ref{orient:expansion} explains the power $s^2$. At order one the trace of $\rho\,\ii[\log\rho,\log\sigma]$ vanishes by cyclicity. We have to go to the term in $uv^3$ and then divide by $s$. In both cases the issue is to control the error as the coefficient tends to zero, for instance when two eigenvalues of $\sigma$ approach one another. We give the \hyperref[proof:orientation]{proof} in Appendix~\ref{app:orientation}.

We record an observation about comparison with an allowance. Write $E=(X_1,X_2)$ and $E'=(Y_1,Y_2)$. If a channel into the full target space satisfies $\Phi(X_i)\le cY_i$ for $i=1,2$, then every trace law $J$ on pairs satisfies
\begin{equation}\label{eq:trace-allowance}
              J(E)\le cJ(E').
\end{equation}
Indeed, for faithful outputs this follows from Theorem~\ref{thm:reg}, order and homogeneity. In general, mix $\Phi$ with a fraction $\epsilon$ of the channel preparing the maximally mixed target state $\tau$. Since $Y_i>0$, we have $\tau\le C Y_i$ for both $i$ and some finite $C$. The new outputs are faithful and bounded by $((1-\epsilon)c+\epsilon C)Y_i$. Let $\epsilon\downarrow0$ with the experiments fixed.

For the Fourier pair $E$ the obstruction persists on tensor powers. Write $a=Q_s(E)/Q_s(E^\T)\ne1$ for small $s>0$. Any channel taking each state of $E^{\otimes n}$ below $c$ times its transposed target must have $c\ge a^n$ by~\eqref{eq:trace-allowance} and multiplicativity. Conjugating its Kraus operators gives the reverse comparison with the same $c$, so in fact $c\ge\max(a,1/a)^n$.

We can also quantify the loss in the number of copies
if we require the conversion to be exact. Put $D=D_{Q_s}$
with $s$ as above. Suppose a channel takes
$E^{\otimes n}$ to $(E^\T)^{\otimes m}$. Conjugating its
Kraus operators gives a channel taking $(E^\T)^{\otimes n}$
to $E^{\otimes m}$. Applying additivity and data processing
to the two channels gives
\begin{equation}\label{eq:transpose-rate}
 \frac{m}{n}\le
 \min\left\{
       \frac{D(E)}{D(E^\T)},
       \frac{D(E^\T)}{D(E)}
     \right\}<1.
\end{equation}
Thus even in the limit of arbitrarily many copies, exact
conversion in either direction entails a nonzero fractional
loss. Every $\alpha$--$z$ divergence gives only the bound
$m/n\le1$. The commutator that detects the phase of the cycle will also let us distinguish arbitrary irreducible experiments at a single order.

\subsection{Separating the irreducible components}\label{sec:blocks}

To distinguish the normalized blocks we shall use the order of the arcs. By Lemma~\ref{orient:expansion}, two consecutive arcs give a single commutator. To form longer words we put the result of the preceding operation between two arcs, one for each input. In this way we can take the next bracket with either letter.

Use the independent inputs and weights of~\eqref{eq:ordinary}, namely
\begin{equation}
 (T_1,T_2,\lambda,q)=
 \begin{cases}
 (\rho,\sigma,\alpha,1),&0<\alpha<1,\\
 (\rho,\rho^{1/2}\sigma^{-1}\rho^{1/2},1/\alpha,\alpha),&\alpha>1 .
 \end{cases}
\end{equation}
Put $A=\log T_1$, $B=\log T_2$. Start with $P=I$ of scalar degrees $(a,b)=(0,0)$. At each iteration replace $P$ by the row center with the following labels on successive quarters of the circle, updating the degrees as indicated,
\begin{equation}\label{eq:fourlabels}
 T_1^u,\quad P^v,\quad T_2^w,\quad I,\qquad
 (a',b')=\tfrac14(u+va,w+vb).
\end{equation}
Choose $u,v,w\in(0,1)$ independently at each iteration. In particular $a+b\le1$ throughout. Subtracting $aA+bB$ from $\log P$ removes its value on commuting inputs.

Take $K=2d^2+2$ independent choices $P_j$ of depth $K$, with degrees $(a(P_j),b(P_j))$. For $z_j\in(0,1)$ put
\begin{align}
 H&=\frac1{2K}\sum_{j=1}^K z_j(\log P_j-a(P_j)A-b(P_j)B),\label{eq:Hnested}\\
 Q_{\alpha,H}(\rho,\sigma)&=\Tr\exp\big(q[\lambda A+(1-\lambda)B+\lambda(1-\lambda)H]\big).\label{eq:analyticlaw}
\end{align}
The dimension bound only fixes how many centers to use and how often to iterate. Each prescription defines a moment in every dimension. We give a direct proof by interpolation.

Write the matrix in square brackets in~\eqref{eq:analyticlaw} as
\[
 L=\sum_i c_i\log R_i,\qquad
 (R_i)_i=(T_1,T_2,P_1,\ldots,P_K),\qquad C=\sum_i c_i .
\]
All $c_i$ are positive. Indeed, the subtractions in~\eqref{eq:Hnested} reduce each of the coefficients $\lambda,1-\lambda$ by at most $\lambda(1-\lambda)/2$. For an integer $m>C$ let $F_m$ be the row center with labels $R_i^{C/m}$ on arcs of lengths $c_i/C$. Since $R_i^{C/m}=I\#_{C/m}R_i$, this is a finite iteration of centers on $I,T_1,T_2$. The masses of $T_1,T_2$ are $\lambda/m,(1-\lambda)/m$, as we see by evaluating on scalars. Thus the factors $I,F_m$ have the masses prescribed in~\eqref{intro:circle} at $r=qm$. Theorem~\ref{thm:nested-contraction} gives the moment $\Tr F_m^{qm}$.

At fixed inputs the boundary weight on arc $i$ is $I+(C/m)\log R_i+O(m^{-2})$. To first order the center averages these weights. Indeed, in the row minimum of Lemma~\ref{lem:boundaryfactors} the coupling of the constant to the positive modes is $O(m^{-1})$ and the inverse on those modes stays bounded. Hence
\[
 \log F_m=m^{-1}L+O(m^{-2}),\qquad
 \Tr F_m^{qm}\longrightarrow\Tr e^{qL}=Q_{\alpha,H}(\rho,\sigma).
\]
The moment laws pass to this strictly positive limit.

For any moment $Q$, if $D_Q=(D'+D'')/2$ with $D',D''\in\mathcal D_\alpha$, the switch argument in the proof of Theorem~\ref{thm:extremeray} applies directly using the flag law for $Q$. It gives proportionality of $D',D''$ to $D_Q$, hence equality by the classical normalization. In particular $D_{Q_{\alpha,H}}$ is extreme.

For the comparison, evaluate the tuple on $E\oplus E'$ and put $J=I\oplus(-I)$. Let $\mathfrak g$ be the real Lie algebra generated by $A,B$ with bracket $\ii[R,S]$ on Hermitian matrices. Its derived algebra $\mathfrak l$ is the span of words of length at least two.

\begin{lemma}\label{sep:span}
The real span of the matrices $\log P-aA-bB$ of depth $K$ contains $\mathfrak l$.
\end{lemma}
\begin{proof}
Write $V_k$ for the span at depth $k$. Each span is finite dimensional and closed, so we may use endpoint values and one-sided differences. Taking $u=w=0$ in~\eqref{eq:fourlabels} replaces $P$ by $P^{v/4}$, giving $V_k\subseteq V_{k+1}$.

For fixed $P$ at depth $k$ write $F(u,v,w)$ for the corrected logarithm at the next step. By Lemma~\ref{orient:expansion} on the first two quarters,
\[
 \lim_{t\downarrow0}\frac{F(t,t,0)-F(t,0,0)-F(0,t,0)+F(0,0,0)}{t^2}
       =-c\,\ii[A,\log P]\in V_{k+1}.
\]
The scalar corrections cancel in this difference. The second and third quarters likewise give $\ii[\log P,B]\in V_{k+1}$. At depth one we can take $P=T_2^{w/4}$, so $\ii[A,B]\in V_2$. We can therefore subtract the brackets with $aA+bB$ for every $k\ge2$, obtaining
\[
 \ii[A,V_k]+\ii[B,V_k]\subseteq V_{k+1}.
\]
By Jacobi, words nested to the right span all Lie words. Thus $V_k$ contains the span of words of lengths two through $k$. As soon as this latter span remains unchanged for one more length, it is invariant under bracketing with either generator. It must stabilize by depth $K$ since the block diagonal Hermitian matrices on the two experiments have real dimension at most $2d^2$.
\end{proof}

Varying the exponent in~\eqref{eq:analyticlaw} gives traces of symmetrized products. To recover the blocks we need to know those traces for products in a specified order. For this purpose we use the directions in $\mathfrak l$, which are closed under brackets.

\begin{lemma}\label{sep:polarization}
Let $\mathfrak h$ be a real Lie algebra of Hermitian matrices with bracket $\ii[R,S]$. If a complex linear functional vanishes on $e^Z$ for all $Z\in\mathfrak h$, then it vanishes on the complex unital algebra generated by $\mathfrak h$.
\end{lemma}
\begin{proof}
Taking $Z=0$ gives the assertion for the identity. Differentiating along lines gives it for powers, and polarization over the reals gives it for the average over all permutations of a word. Interchanging adjacent letters $R,S$ changes the word by one with $[R,S]=-\ii(\ii[R,S])$ in their place. By complex linearity and induction on length the functional vanishes on this difference, so its value on the word is its value on the average.
\end{proof}

\begin{proof}[Proof of Theorem~\ref{sep:thm}]
\MakeLinkTarget*{proof:separation}\label{proof:separation}Suppose the moments~\eqref{eq:analyticlaw} agree and take $d$ large enough for both experiments. Since $\dim V_K\le 2d^2$, we can choose $K$ centers whose corrected logarithms span $V_K$. Fix these centers on $E\oplus E'$. The difference of the readings is now the trace against $J$ of the exponential of an affine function of the $z_j$. It is entire in each $z_j$, so the identity on the open cube extends to all real $z_j$. By Lemma~\ref{sep:span} we can therefore add any element of $\mathfrak l$ to the exponent.

The orthogonal complement of $\mathfrak l$ in $\mathfrak g$ for the trace inner product is the center of $\mathfrak g$. Indeed, by cyclicity orthogonality to all brackets is equivalent to commuting with all elements of $\mathfrak g$. Write $A=A_c+A_0$, $B=B_c+B_0$ for the central and derived parts. We can cancel the derived part of the original exponent, leaving
\begin{equation}\label{sep:trace}
 \Tr\big[J e^{q(\lambda A_c+(1-\lambda)B_c)}e^Z\big]=0
 \qquad(Z\in\mathfrak l).
\end{equation}
By Lemma~\ref{sep:polarization} we may replace $e^Z$ by any element of the complex unital algebra generated by $\mathfrak l$. This is precisely the unital $*$-algebra generated by $A_0,B_0$. Indeed, both belong to $\mathfrak l$, and the central parts drop out of every bracket.

Which projections does this algebra contain? On a block $j$ of size $n_j$ write $A_j,B_j$ for the restrictions of $A,B$. They generate the same unital $*$-algebra there as the two states, since above one $\sigma=T_1^{1/2}T_2^{-1}T_1^{1/2}$. The central parts are therefore scalar by irreducibility and the derived parts are traceless since they are sums of commutators. Thus $A_0,B_0$ restrict to
\[
 A_j-\frac{\Tr A_j}{n_j}I,\qquad B_j-\frac{\Tr B_j}{n_j}I .
\]
These restrictions remain irreducible. Exponentiating recovers $T_1,T_2$ and hence $\rho,\sigma$ on the block up to independent positive multiples. Trace normalization removes the multiples. Conversely, rescaling the two states adds only scalar terms to the logarithms. Hence two restrictions are unitarily equivalent precisely when they have the same normalized class $U$.

By the structure of finite-dimensional $*$-algebras, the algebra contains the central projection onto all copies of each such class. Insert this projection in~\eqref{sep:trace}. Scaling $(\rho_0,\sigma_0)$ by $(a_j,b_j)$ multiplies the central exponential by $a_j^\alpha b_j^{1-\alpha}$. Indeed, above one the two input scales are $a_j,a_j/b_j$, giving $a_j(a_j/b_j)^{\alpha-1}$. The trace for the normalized pair is positive and common to all copies. Cancelling it gives equality of the masses of $U$.

Conversely, equality of the measures gives equality of all moments by the block formula, hence of all divergences by Theorem~\ref{bauer:thm}. These include the divergences of~\eqref{eq:analyticlaw}. For an irreducible experiment the measure is a unit point mass, which proves the final assertion.
\end{proof}

The $\alpha$--$z$ divergences obey data processing under positive trace-preserving maps throughout their data processing range~\cite[Theorem~3.3]{Hiai:2024qve}. Transposition is such a map. We can now see exactly where this conclusion breaks down for general extensions.

\begin{corollary}\label{cor:twopositive}
At every positive finite order, all R\'enyi extensions obey data processing under trace-preserving $2$-positive maps. At each such order some extension fails data processing under transposition.
\end{corollary}
\begin{proof}
The first assertion follows from Theorems~\ref{class:both} and~\ref{bauer:thm} by integration and at one from Theorem~\ref{thm:one} by a pointwise limit. Transposition is an involution, so data processing would force equality. The Fourier qutrit of Section~\ref{sub:orientation} is irreducible, since the reference has simple spectrum and the signal connects every two levels. For this pair equality contradicts Theorem~\ref{sep:thm} away from one and Proposition~\ref{orient:thm} at one.
\end{proof}

The data-processing conclusion extends to trace-preserving sums
\[
       \Phi(Z)=\Psi(Z)+\sum_j V_j Z^\T V_j^* ,
       \qquad \Psi\ \text{$2$-positive},\quad \operatorname{rank} V_j\le2 .
\]
Indeed, put $C_j=\overline{V_j}$. On the range of $C_j$ the two matrices $C_j\rho C_j^*,C_j\sigma C_j^*$ have a common real basis by the qubit argument of Section~\ref{sub:orientation}. Complete this basis to an orthonormal basis of the output space and let $S_j$ have these basis vectors as columns. Then $U_j=\overline{S_j}S_j^*$ takes both matrices to their transposes. Replace the $j$th term by $U_jC_j Z C_j^*U_j^*$. Its trace is unchanged for every $Z$, since $V_jZ^\T V_j^*=(C_j Z C_j^*)^\T$. The new map is trace preserving and $2$-positive and agrees on both inputs. This allows qubit transposition, which fails $2$-positivity, while rank three would allow the qutrit transpose ruled out above.

\subsection{Longer cycles and the number of orders}\label{sec:suff}

Theorem~\ref{sep:thm} gives another way to see why orientation matters. Consider four energy levels with coherences only along the four edges of a square. Every restriction to three of these levels now misses the phase. In fact the length of the shortest cycle that carries a phase can be arbitrarily large.

\begin{example}\label{ex:longcycle}
Let $m\ge4$ and let $\sigma$ be a Gibbs state at positive inverse temperature for the Hamiltonian with energies $E_j=(m+1)^j$, $0\le j<m$, in fixed units. Define a unitary shift by
\[
  U|j\rangle=|j+1\rangle\quad(j<m-1),\qquad
  U|m-1\rangle=e^{-\ii\varphi}|0\rangle .
\]

For $0<t<1/2$ and $0<\varphi<\pi$ put
\[
                     \rho=\frac1m\big(I+t(U+U^*)\big).
\]
This is a faithful state since $\|U+U^*\|_\infty\le2$. The product around the cycle is
\[
                 \prod_{j=0}^{m-1}\rho_{j,j+1}=(t/m)^m e^{\ii\varphi}
\]
with indices taken modulo $m$. Removing even one vertex leaves only paths. We can make every surviving edge real by choosing phases successively along each path. On the full cycle the product precludes this choice. Fig.~\ref{fig:square} shows the difference when $m=4$.

Since $\sigma$ has simple spectrum, any common reducing projection is diagonal. The edges connect all vertices, so such a projection is zero or the identity. Also every unitary fixing $\sigma$ is diagonal and preserves the cycle product. Thus $(\rho,\sigma)$ and $(\rho^\T,\sigma)$ are irreducible and unitarily inequivalent. At \emph{each} positive finite order other than one some extreme extension distinguishes them by Theorem~\ref{sep:thm}. All tree divergences agree on them. In particular no channel fixing the Gibbs state can take $\rho$ to $\rho^\T$, since conjugating its Kraus operators would give the reverse conversion.

\begin{figure}[t]
\centering
\drawFourLevelRing
\caption{\textsf{A four-level signal with $r=t/4$. The arrow from $j$ to $k$ carries the matrix element $\rho_{jk}$. Omitting one level breaks the cycle. A change of basis then removes the phase from the surviving edges.}}\label{fig:square}
\end{figure}

How many copies are needed to see the phase with an observable commuting with the total Hamiltonian? The imaginary part of the product is the expectation of $(O-O^*)/(2\ii)$ for
\(
                O=\bigotimes_{j=0}^{m-1}|j+1\rangle\langle j| .
\)
This observable conserves energy. Conversely, on fewer than $m$ copies, two basis strings with the same energy have the same occupation numbers, by uniqueness of the base-$(m+1)$ expansion. A matrix element of the tensor power of $\rho$ between these strings is a product of entries for which each index occurs equally often as a row and as a column. For a nonzero product, the net number of forward passages is therefore the same on every edge of the cycle. Fewer than $m$ factors force this number to be zero. The product is real, so the two tensor powers have identical compressions to every energy eigenspace. Hence no energy-invariant measurement on fewer copies can distinguish the two orientations.
\end{example}

This example uses only one order, however long the cycle. The need for more orders has a different origin. 
If the same normalized block occurs several times, its mass in $\mu_\alpha$ combines all these occurrences. Some can be merged without losing any information. Indeed, given a group of copies with a common ratio $a_j/b_j$, the conditional probability of each copy within the group is the same under both hypotheses. A channel can restore the label by drawing from this common distribution. We are thus led to ask for the total reference weight at each ratio.

\begin{theorem}[Mutual simulation]\label{thm:orders}
Fix $d\ge2$ and let $S$ consist of any $2d-2$ distinct positive finite orders. At each order different from one use all extreme extensions. If $1\in S$, take any one additive quantum relative entropy there. Denote the resulting set of functions by $\mathcal F$. For faithful experiments of dimensions at most $d$,
\begin{equation}\label{eq:finite-orders}
 E\simeq E'
 \quad\Longleftrightarrow\quad
 D(E)=D(E')\qquad (D\in\mathcal F).
\end{equation}
For every shorter list there are faithful classical experiments on $d$ points whose divergences agree at precisely the listed orders.
\end{theorem}
\begin{proof}
\MakeLinkTarget*{proof:orders}\label{proof:orders}Necessity follows from data processing. At one we may in particular take the Belavkin--Staszewski relative entropy. It is extreme since it attains the upper bound in~\eqref{eq:measureprepare} with the classical preparation in the proof of~\eqref{eq:maxcost}.

For the converse fix a normalized block class $U$ and take the difference of its masses, now as a function of a real variable,
\begin{equation}
 m_U(s)=\sum_{j:\,[\rho_j,\sigma_j]_{\rm u}=U}\epsilon_j b_j(a_j/b_j)^s ,
 \qquad
 \epsilon_j=\begin{cases}1&\text{on }E,\\-1&\text{on }E'.\end{cases}
\end{equation}
Agreement on the extreme extensions at any one order different from one gives a zero of every $m_U$ by Theorem~\ref{sep:thm}. Here we only need the explicit moments~\eqref{eq:analyticlaw} and the recovery of the masses from their values.

After combining equal rates, a nonzero sum of $n$ exponentials of distinct real rates has at most $n-1$ real zeros counted with multiplicity. Indeed divide by the exponential of smallest rate and apply Rolle's theorem and induction to the derivative. Thus $k$ common zeros require at least $k+1$ occurrences of each class with $m_U\not\equiv0$. If there are two such classes, at least one has dimension at least two, since all normalized scalar blocks are the same. Together they use at least $3(k+1)$ dimensions. Consequently
\[
 3(k+1)>2d\quad\Longrightarrow\quad
 \#\{U:m_U\not\equiv0\}\le1.
\]

Here $k=|S\setminus\{1\}|\ge2d-3$. Suppose just one $m_U$ survives. Normalization gives $\sum_V m_V(0)=\sum_V m_V(1)=0$, so $m_U(0)=m_U(1)=0$. If $1\in S$, the classical record law~\eqref{eq:oneflag}, proved directly after Proposition~\ref{prop:oneflag}, gives
\[
  0=D(E)-D(E')=\sum_V\big(m_V(1)D(V)+m_V'(1)\big)=m_U'(1).
\]
Thus we have $k+2$ zeros if $1\notin S$ and $k+3$ counting multiplicity if $1\in S$. In either case these are $2d$ zeros, impossible with at most $2d$ terms.

Independence of exponentials now gives the same total $b$-weight in the two experiments for each class and ratio. Measure the block label, identify equivalent copies unitarily and merge those with a common class and ratio. This gives the same experiment on both sides. To recover either original experiment, split each merged block in proportion to its original $b_j$ and undo the unitaries.

For sharpness let $T$ be a set of at most $2d-3$ positive finite orders. Fix $t>1$ and form
\[
 P(z)=(z-1)(z-t)\prod_{\alpha\in T}(z-t^\alpha)=\sum_j c_j z^j .
\]
The coefficients alternate in sign since all roots are positive. Separate the two signs, with at most $d$ terms each. On either side put $b_j=|c_j|/M$ and $a_j=t^j|c_j|/N$, where the normalizations $M,N$ are the same on both sides by $P(1)=P(t)=0$. The difference of the classical moments at $s$ is
\[
                   M^{-1}(M/N)^s P(t^s).
\]
Its positive zeros other than one are precisely the orders in $T$ other than one. The difference of the relative entropies is its derivative at one, namely $t\log(t)P'(t)/N$. This vanishes exactly when $1\in T$. Split atoms proportionally if needed to reach $d$ points.
\end{proof}

The same counting argument lets us reduce the number of orders at which we need a whole family. Here we use the integral representation.

\begin{corollary}\label{cor:fewer-families}
In Theorem~\ref{thm:orders} choose $\lfloor 2d/3\rfloor$ orders different from one and use all extreme extensions there. At each remaining order any one R\'enyi extension suffices.
\end{corollary}
\begin{proof}
With $k=\lfloor 2d/3\rfloor$ we still have $3(k+1)>2d$. If just one $m_U$ survives, at every further order $\alpha\ne1$ the moment differences are $m_U(\alpha)Q(U)$. Unless $m_U(\alpha)=0$, all $D_Q(E)-D_Q(E')$ therefore have the same strict sign. By Theorem~\ref{bauer:thm} so does the difference for every extension. Agreement on the chosen extension gives the missing zero at each such order. The proof of Theorem~\ref{thm:orders} now applies.
\end{proof}

We conclude with two consequences of Theorem~\ref{thm:orders}. First, exact mutual simulation of faithful experiments is equivalent to mutual simulation with subexponential multiplicative allowances. For the latter, in the direction from $E=(X_1,X_2)$ to $E'=(Y_1,Y_2)$ we require channels $\Phi_n$ with $\Phi_n(X_i^{\otimes n})\le c_nY_i^{\otimes n}$ for both states, where $c_n^{1/n}\to1$, and similarly in the reverse direction. By~\eqref{eq:trace-allowance} we have $J(E)^n\le c_n J(E')^n$ for every trace law on pairs. Taking roots and using the reverse comparison gives equality. The moments~\eqref{eq:analyticlaw} below one are trace laws, since their logarithmic coefficients are positive and the trace exponential increases with the eigenvalues. Taking all orders below one in Theorem~\ref{thm:orders} gives exact mutual simulation. Conversely, tensoring the exact channels gives allowances equal to one.

\begin{corollary}[Cancellation]\label{cor:cancel}
If $E\otimes C$ can simulate $E'\otimes C$ and $E'\otimes C'$ can simulate $E\otimes C'$ for faithful experiments $C,C'$, then $E\simeq E'$. Also $E^{\otimes n}\simeq {E'}^{\otimes n}$ implies $E\simeq E'$ for any $n\ge1$.
\end{corollary}
\begin{proof}
In each data-processing inequality for~\eqref{eq:finite-orders}, additivity lets us cancel the contribution of the catalyst or divide by $n$.
\end{proof}

\subsection{Finite lists of readings}\label{sep:lists}

Theorem~\ref{thm:orders} allows us to use every extreme extension at a given order. We now choose a finite list of readings that works simultaneously for all experiments of dimensions at most $d$. For this we use the moments~\eqref{eq:analyticlaw}. At fixed depth they depend real analytically on the inputs and the parameters on either side of order one by Lemma~\ref{class:analytic}. We adapt Sontag's dimension count for analytic responses~\cite{Sontag:2002}. Dym and Gortler~\cite{Dym:2022} use a related count for semialgebraic invariants.

\begin{lemma}\label{sep:generic}
Let $x$ range over a subset of an open domain in $\R^n$. For $1\le j\le N$ let $f_j(x,\theta_j)$ be real analytic on the product of the domain and a connected open parameter set $\Theta_j$. Call index $j$ active at $x$ if $f_j(x,\cdot)$ is not identically zero. If more than $n$ indices are active at each $x$ in the subset, then for Lebesgue almost every $(\theta_1,\ldots,\theta_N)$ the equations $f_j(x,\theta_j)=0$ have no common solution there. If the subset has measure zero, $n$ active indices suffice.
\end{lemma}
\begin{proof}
At a common zero choose, for each active index, a derivative in its parameters of least order that does not vanish there. Such a derivative exists by analyticity and connectedness. Removing one differentiation gives a function $g_j$ vanishing there with nonzero $\theta_j$-gradient. The equations $g_j=0$ have independent differentials, since their parameter sets are disjoint.

Write $p=\sum_j\dim\Theta_j$. For $r$ active indices the implicit function theorem solves for one coordinate in each active parameter block as a smooth function of $x$ and the remaining $p-r$ coordinates. There are only countably many choices of indices and derivatives, and each regular level set has a countable atlas. For $r>n$ the charts have dimension $n+p-r<p$, so their projections to parameter space have measure zero. For $r=n$ restricting $x$ to a null set gives a null subset of the $p$ free coordinates by Fubini, and the locally Lipschitz parametrizations preserve null sets in equal dimensions.
\end{proof}

To count parameters in an experiment of size $k$, diagonalize $\rho$ without imposing any ordering. Join $i$ to $j$ when $\sigma_{ij}\ne0$ and choose a spanning forest. Rephase the basis vectors so that the entries on the forest are positive real. With $c$ connected components and $m$ missing edges this leaves
\[
 (k-1)+(k^2-1)-2m-(k-c)\le k^2-1
\]
real parameters, since $m\ge c-1$. There are finitely many graphs and forests. The resulting open coordinate domains supply representatives even when there are repeated eigenvalues. We do not need a continuous choice of representative for a given experiment.

This count also gives a lower bound on the number of readings.

\begin{proposition}\label{prop:readings-lower}
Let $d\ge2$. Any finite list of R\'enyi extensions whose values determine every faithful experiment in dimension $d$ up to mutual simulation has at least $d^2-1$ members.
\end{proposition}
\begin{proof}
Take $\rho$ diagonal with strictly increasing diagonal entries and require all off-diagonal entries in the first row of $\sigma$ to be positive real. These pairs form a nonempty open set in $(d-1)+(d^2-1)-(d-1)=d^2-1$ real coordinates. They are irreducible, since any common reducing projection is diagonal and the first row of $\sigma$ connects every level to the first. Two mutually simulable pairs in this set are unitarily equivalent by Theorem~\ref{sep:thm}. The ordering forces the unitary to be diagonal, and positivity of the first row off the diagonal forces all its phases to agree. Thus the pairs coincide.

The list therefore gives an injection on this open set. Each reading is continuous by Lemma~\ref{lem:momentcompact} and Theorem~\ref{bauer:thm} away from one and by the proof of Lemma~\ref{lem:oneflags} at one. With fewer than $d^2-1$ readings we could append zeros to obtain a continuous injection into $\R^{d^2-1}$ whose image has empty interior, contradicting invariance of domain.
\end{proof}

\begin{corollary}\label{sep:freelists}
For $d\ge2$, Lebesgue almost every independent choice of $N=2d^2-1$ moments~\eqref{eq:analyticlaw} with $K=2d^2+2$, varying the orders as well as the parameters, identifies all faithful experiments of dimensions at most $d$ up to mutual simulation. Each order may range on either side of one.
\end{corollary}
\begin{proof}
Take $x$ to describe two inequivalent experiments and $f_j$ the difference of the readings. If an index were inactive we would have equality for every parameter choice at any $2d-2$ distinct orders in the corresponding interval. Theorems~\ref{sep:thm} and~\ref{thm:orders} would give mutual simulation. Apply Lemma~\ref{sep:generic} on each choice of domains, since $n\le2(d^2-1)<N$.
\end{proof}

Can we prescribe the orders in advance? Agreement of the two block measures at an order makes all its readings useless for this pair of experiments. But it also restricts the number and size of the blocks that can differ.

\begin{theorem}[Prescribed orders]\label{thm:joint}
Fix $d\ge2$ and prescribe $2d-2$ distinct positive finite orders. Use $N=2d^2-1$ readings in all. At one of these orders we may fix an arbitrary R\'enyi extension as its only reading. If order one is present we do this there. Distribute all remaining readings as evenly as possible among the remaining orders, using~\eqref{eq:analyticlaw} with $K=2d^2+2$. For each such prescription, including the choice of the fixed reading if any, the following holds for Lebesgue almost every independent choice of the free parameters. Equality of all readings characterizes mutual simulation simultaneously in dimensions at most $d$.
\end{theorem}
\begin{proof}
Consider inequivalent experiments agreeing on the fixed reading $D$ if present. Call a freely sampled order active when the two block measures differ there. By Theorem~\ref{sep:thm} exactly the readings at these orders are active in Lemma~\ref{sep:generic}. At least one order is active by Corollary~\ref{cor:fewer-families}.

Suppose first that all freely sampled orders are active. Without a fixed reading the preceding count applies. Otherwise $D(E)=D(E')>0$, since zero would make both experiments trivial by~\eqref{eq:measureprepare}. This positive equality defines a Borel set by continuity as in the proof of Proposition~\ref{prop:readings-lower}. We claim that it has measure zero in the experiment coordinates.

Fix $E'$ and the diagonal signal $\rho$ of $E$. Write $\sigma=\rho+tV$ with $t>0$ and $\|V\|_2=1$. The vanishing entries and the chosen phases impose homogeneous conditions on $\sigma-\rho$, so the graph and phases stay fixed along the ray. To reduce $t$ to $s\in(0,t)$, keep the experiment with probability $s/t$ and otherwise prepare $(\rho,\rho)$. With the switch recorded,~\eqref{eq:oneflag} multiplies the reading at one by $s/t$. At any other order,~\eqref{eq:flag} moves the moment of every extreme extension strictly towards one, hence strictly lowers the corresponding divergence. Integrating gives the strict decrease for any mixture. Forgetting the switch can only lower the reading further. Thus at most one radius gives the prescribed positive value. Fubini in radial coordinates proves the claim, so $N-1$ active readings suffice by Lemma~\ref{sep:generic}.

Suppose $h\ge1$ sampled orders are inactive. For differences of moments we can discard all classes with $m_U\equiv0$. If only one class remains, its mass difference at any active order multiplies a strictly positive moment, so agreement is impossible.

Otherwise write $k_i$ for the dimensions of the remaining classes and $t_i$ for their multiplicities across both experiments. An inactive order forces each class to occur on both sides. By the zero count $t_i\ge h+1$. There is at most one scalar class, whence
\[
 3\le\sum_i k_i\le d,\qquad
 3(h+1)\le\sum_i t_i k_i\le2d,\qquad
 \sum_i t_i\le2d-2 .
\]
The last bound uses two occurrences of a nonscalar class. We need coordinates for each normalized pair only once and two weights for each occurrence. Both totals of the surviving weights agree between the two experiments, since the discarded classes have equal masses at $0,1$. We can therefore eliminate one signal weight and one reference weight by two independent linear equations. Since $\sum_i k_i^2\le(d-1)^2+1$, the parameter count is at most
\[
 \sum_i(k_i^2-1+2t_i)-2
 \le d^2+2d-6
 <\frac{4d^2}{3}-d+1
 \le N-1-h(d+3).
\]
Indeed $d\ge3$, $h\le 2d/3-1$ and the strict inequality follows from
\[
  \frac{4d^2}{3}-d+1-(d^2+2d-6)=\frac{(2d-9)^2+3}{12}.
\]
Each freely sampled order carries at most $\lceil(2d^2-2)/(2d-3)\rceil\le d+3$ readings. Thus the active indices still outnumber these parameters. For a fixed pattern the difference $\sum_i m_{U_i}(\alpha)Q_{\alpha,H}(U_i)$ is analytic in the representatives and positive weights. We may work on the open coordinate domain where all weights, including the two eliminated ones, are positive. Apply Lemma~\ref{sep:generic} to the subset realizing the pattern and the specified inactive orders. There are only finitely many such choices.
\end{proof}

How much error in the simulation do we have to allow if the readings agree only approximately? For two experiments $E=(X_1,X_2)$ and $E'=(Y_1,Y_2)$ put
\[
 e(E,E')=\min_\Phi\max_{i=1,2}\|\Phi(X_i)-Y_i\|_1,\qquad
 \Delta(E,E')=\max\{e(E,E'),e(E',E)\}.
\]
Here $\Phi$ ranges over channels into the full space of $E'$, and we use the trace norm without the factor $1/2$. Compactness gives a minimum, so $\Delta(E,E')=0$ precisely when $E\simeq E'$.

Fix $d\ge2$ and $\mu>0$. Restrict to experiments of dimension at most $d$ with both states bounded below by $\mu I$. If $\widetilde E=(\widetilde X_i)_i$ and $\widetilde E'=(\widetilde Y_i)_i$ in the respective dimensions of $E,E'$ can simulate one another, applying the two channels to $E,E'$ and using trace norm contraction gives
\begin{equation}\label{eq:stability-nearby}
 \Delta(E,E')\le\max_i\|X_i-\widetilde X_i\|_1+\max_i\|Y_i-\widetilde Y_i\|_1.
\end{equation}
The same argument with minimizing channels gives continuity of $\Delta$. Thus for any finite list $F$ of continuous divergences sufficient on this spectral box, $\Delta(E,E')$ tends uniformly to zero as $\|F(E)-F(E')\|_\infty$ tends to zero. Indeed, on the compact set where $\Delta\ge\epsilon$ the difference of the readings has strictly positive minimum whenever this set is nonempty.

\begin{proposition}\label{prop:holder}
Suppose the readings in $F$ are real analytic and the list is sufficient on all faithful experiments of dimensions at most $d$. Then on the spectral box there are constants $C,\theta>0$ such that
\begin{equation}\label{eq:holder}
                  \Delta(E,E')\le C\|F(E)-F(E')\|_\infty^\theta .
\end{equation}
\end{proposition}
\begin{proof}
Fix the two dimensions. In trace-one affine coordinates the function $f(E,E')=\|F(E)-F(E')\|_2^2$ is real analytic on the open set of faithful pairs of experiments. Its zero set $Z$ consists of pairs of equivalent experiments. The \href{https://encyclopediaofmath.org/wiki/Lojasiewicz_inequality}{\L ojasiewicz distance inequality} gives $\operatorname{dist}((E,E'),Z)^a\le C_0 f(E,E')$ on the compact spectral box for some $a,C_0>0$. By~\eqref{eq:stability-nearby} and equivalence of norms we obtain~\eqref{eq:holder} with $\theta=2/a$. Take the smallest exponent over the finitely many dimension pairs and adjust the constants.
\end{proof}

For instance we can use the analytic lists of Corollary~\ref{sep:freelists}. The proof gives little information about the exponent.

\section{Discussion}\label{sec:end}

At order $1/2$ the two expressions in~\eqref{eq:halves} are the
trace and the trace norm of $\sigma^{1/2}\rho^{1/2}$. They agree
precisely when $\rho$ and $\sigma$ commute. Thus two R\'enyi
extensions at a single order suffice to detect noncommutativity.
For an irreducible pair of faithful states, the values of
\emph{all} the extensions at that order determine both density
matrices up to a common unitary. This reconstruction is possible
at every positive finite order different from one
(Theorem~\ref{sep:thm}).

For faithful states in finite dimensions we have characterized
all the extensions compatible with additivity and data processing,
without assuming continuity. At $\alpha\ne1$ they form a Bauer
simplex. Each extension is a unique probability mixture of
extreme ones, and the extreme extensions are precisely the
simultaneous pointwise limits of the two-circle construction.
At order one, a single circle suffices in the limit to obtain
every additive quantum relative entropy.

For fixed $r$ in~\eqref{intro:circle}, the classical formula
constrains the total length assigned to each label. The
arrangement of the arcs is immaterial for commuting inputs.
For the qutrit in Section~\ref{sub:orientation}, interchanging
two arcs reveals the sign of $\im(\rho_{01}\rho_{12}\rho_{20})$.
Longer products allow us to identify the irreducible components
of a general experiment. Varying the R\'enyi order then separates
the contributions of repeated blocks with different likelihood
ratios. In dimensions at most $d$, with $d\ge2$, agreement on
all the extensions at any $2d-2$ distinct positive finite orders
is equivalent to mutual simulation. Every shorter list fails
already for classical experiments (Theorem~\ref{thm:orders}).

\subsection*{Further characterization}

Suppose we allow singular states and require agreement with the
classical divergence also on distributions with zero entries.
At and above order one, measuring the support projection of
$\sigma$ forces $D(\rho,\sigma)=+\infty$ unless
$\operatorname{supp}\rho\subseteq\operatorname{supp}\sigma$.
Under this inclusion we can restrict both states to the support
of $\sigma$. We are left with the problem of a possibly
nonfaithful signal and a faithful reference.
For such a pair, put $\rho_t=(1-t)\rho+t\sigma$. Replacing the
output by $\sigma$ with a suitable probability takes $\rho_s$
to $\rho_t$ for $0\le s<t<1$ and leaves $\sigma$ fixed. Hence
\[
       \lim_{t\downarrow0}D(\rho_t,\sigma)
       =\sup_{0<t<1}D(\rho_t,\sigma)\le D(\rho,\sigma).
\]
Lower semicontinuity in the signal would give equality and
hence fix the boundary value. However, one still needs to 
argue that this
regularity follows from the other axioms.

Below order one, the transformation
$D^\vee(\rho,\sigma)=\frac{1-\alpha}{\alpha}D(\sigma,\rho)$
interchanges orders $\alpha$ and $1-\alpha$. It relates the
two cases in which only one state is singular. A further
problem arises when neither support contains the other.
Two distinct nonorthogonal pure states, for instance, have
supports with zero intersection, yet their Petz moment is
the squared overlap of the two vectors.

On pure pairs, unitary invariance and removal of the common
kernel leave only the absolute overlap $r$. Writing $f(r)$
for the divergence, we have $f(rs)=f(r)+f(s)$. Nonnegativity
makes $f$ nonincreasing, so finiteness at one $r\in(0,1)$
implies finiteness at every positive overlap by taking powers
of $r$. The additive function $x\mapsto f(e^{-x})$ on the
positive half-line is then linear, so $f(r)=-c\log r$.
By polar decomposition we can choose purifications of
$\rho,\sigma$ with absolute overlap
$\|\sigma^{1/2}\rho^{1/2}\|_1$. Discarding the purifying system
therefore gives
\[
       D(\rho,\sigma)\le -c\log\|\sigma^{1/2}\rho^{1/2}\|_1
\]
whenever the overlap is positive. This gives a necessary
condition on the faithful pairs for the divergence to remain
finite on every nonorthogonal pair. The resulting problem is to
characterize the circle prescriptions satisfying this bound
and determine whether it suffices for such an extension.

Even on faithful pairs, the convex structure at order one
remains open. Away from one, the derivative at $t=0$ under a
common erasure~\eqref{eq:erasure} recovers mixed moments of
the representing measure. At order one the same experiment
gives only
\[
 D\bigl(e_t(E^{(1)}\otimes\cdots\otimes E^{(k)})\bigr)
      =t\sum_{j=1}^k D(E^{(j)}).
\]
The reference derivatives on tensor products do determine a
unique law on matrix-valued functions
(Theorem~\ref{thm:law}). The data processing constraint
in~\eqref{law:fixed} acts on the average, and every admissible
law is nonatomic, even when the relative entropy is extreme
(Corollary~\ref{cor:nonatomic}).

The simplex problem at order one therefore concerns the
decomposition of an admissible law into extreme admissible
laws. Uniqueness of this decomposition is equivalent to
$\mathcal D_1$ being a Choquet simplex. The closure of the
extreme points is a separate issue. Theorem~\ref{thm:one}
approximates every additive quantum relative entropy by extreme
extensions of nearby orders. It remains open whether one
can obtain the same approximation by extreme points of
$\mathcal D_1$ itself.

For normal states on von Neumann algebras there are two
distinct questions. The first is how to define the two factors
in~\eqref{intro:circle} when the densities can be unbounded and
the divergence can be infinite. The weighted spaces of Araki
and Masuda~\cite{ArakiMasuda1982} and the interpolation spaces
of Kosaki~\cite{KOSAKI198429} give two approaches to the
sandwiched divergence~\cite{Berta:2016vnw,jenvcova2018renyi}.
For the $\alpha$--$z$ family, the behavior of noncommutative
$L^p$ spaces under tensor products is important for
additivity~\cite{Kato:2023aro,Kato:2023hlj,Hiai:2024qve}.
For the circle construction, one needs an interpolation along
ordered arcs that gives a common domain for the two factors
and is compatible with spatial tensor products.

The second question is whether the values on matrices determine
the divergence on a von Neumann algebra $\mathcal M$. Suppose
$\mathcal M$ has an increasing net of finite-dimensional
unital subalgebras $\mathcal M_i$ with weakly dense union.
Write $\rho_i,\sigma_i$ for the restrictions of faithful
normal states $\rho,\sigma$. The generalized conditional
expectations $E_i\colon\mathcal M\to\mathcal M_i$ associated
with $\sigma$ satisfy $\sigma_i\circ E_i=\sigma$ and
$\rho_i\circ E_i\to\rho$ in norm~\cite[proof of Theorem~3.5,
(3.8)--(3.9)]{Hiai:2024qve}. If $D$ is lower semicontinuous
in its first variable in the predual norm and obeys data
processing under normal unital completely positive maps in
the Heisenberg picture, then
\[
 D(\rho,\sigma)\le\liminf_i D(\rho_i\circ E_i,\sigma)
 \le\sup_iD(\rho_i,\sigma_i)\le D(\rho,\sigma).
\]
Thus $D(\rho,\sigma)$ is the increasing limit of the values
on the finite-dimensional restrictions. The question of
uniqueness remains for algebras that admit no such approximation.

\subsection*{Conversion of experiments}

Consider again the Fourier pair $E=(\rho,\sigma)$ of
Section~\ref{sub:orientation}. We can regard $\sigma$ as
the Gibbs state of a three-level system and take the
transpose in the energy eigenbasis. The states $\rho$ and
$\rho^\T$ have identical energy populations and identical
spectra. In particular, they have the same free energy.
They also have the same values of every $\alpha$--$z$
divergence relative to $\sigma$.

Suppose we wish to prepare $m$ copies of $\rho^\T$ from
$n$ copies of $\rho$ by a channel that maps
$\sigma^{\otimes n}$ to $\sigma^{\otimes m}$. As we saw
in Section~\ref{sub:orientation}, a single circle divergence
bounds $m/n$ by a constant strictly smaller than one.
The same bound holds for the reverse transformation.
Thus reversing the phase of
$\rho_{01}\rho_{12}\rho_{20}$ entails a loss of a positive
fraction of the copies, however many copies we start with.
In this example a single circle divergence suffices to
detect the loss. More generally, Corollary~\ref{cor:conversion-bounds}
shows that obtaining the strongest conversion bounds implied
by additivity and data processing requires, up to normalization
and pointwise closure, every extreme R\'enyi extension.

This conclusion depends on the accuracy with which we
require the transformation to be implemented. Suppose we
keep the action on the Gibbs state exact but allow a
vanishing trace norm error on the signal. The optimal
asymptotic conversion rate is then the ratio of the
Umegaki relative entropies of the two
experiments~\cite{Wang:2019asymmetric,Buscemi:2019dichotomies}.
For the Fourier pair and its transpose this ratio is one.
In fact, at every fixed rate below one the error can be
made exponentially small in $n$~\cite[Remark~4.2]
{Buscemi:2019dichotomies}.

If we allow vanishing error on both outputs, there is
no finite upper bound on the conversion rate. To simulate
any target experiment $E'$, we can first measure the
$n$ copies of $E$ to decide which state was prepared and
then prepare $m_n$ copies of the corresponding state of
$E'$. The probability of an incorrect decision can be made
exponentially small in $n$. The trace norm error on either
output is at most twice this probability, independently
of $m_n$.

Already for the Fourier pair there is therefore an
interval of rates at which exact conversion is impossible
but conversion with exponentially small error on the
signal is possible while preserving the Gibbs state
exactly. It would be interesting to determine the optimal
error exponent in this interval and its relation to the
circle divergences.

\subsection*{Several preparations and a common measurement}

Consider a signal $\rho$ and several references
$\boldsymbol\sigma=(\sigma_1,\ldots,\sigma_k)$. A measurement
optimal for testing $\rho$ against one reference need not be
optimal for the others. Iterated circle norms give constraints
on the error probabilities attainable with a common test.

The matrix means of Theorem~\ref{class:onemean} and the
weighted norms used to prove data processing both allow
any finite number of inputs. For faithful states,
start with $I,\sigma_1^{-1},\ldots,\sigma_k^{-1}$ and form
an iterated row center $K$ giving each label mass $1/(k+1)$.
For two references we may take, for instance,
$K=(I\#_{1/2}\sigma_1^{-1})\#_{1/3}\sigma_2^{-1}$.
The corresponding norm satisfies
\[
 N_{\boldsymbol\sigma}(Z)=\|K^{1/2}ZK^{1/2}\|_{k+1},
 \qquad
 N_{\Phi\boldsymbol\sigma}(\Phi(Z))\le N_{\boldsymbol\sigma}(Z)
\]
for every channel $\Phi$, with the same prescription for the
input and output references. Indeed, in the proof of
Theorem~\ref{thm:nested-contraction}, Lemma~\ref{lem:corners}
allows any pair of inverse labels, and only the mass of the
identity enters the exponent in~\eqref{eq:identity-count}.
Since tensor products pass through each center,
$\frac{k+1}{k}\log N_{\boldsymbol\sigma}(\rho)$ is additive.
When all references coincide it reduces to the sandwiched
divergence of order $k+1$. For related constructions with
several states see~\cite{Furuya:2021}.

For a measurement giving outcome laws $\mathbf p$ and
$\mathbf q_1,\ldots,\mathbf q_k$, the contraction reads
\[
  \sum_j \frac{p_j^{k+1}}{q_{1j}\cdots q_{kj}}
          \le N_{\boldsymbol\sigma}(\rho)^{k+1}.
\]
Now let a test accept the signal with probability $a_n$ on
$\rho^{\otimes n}$ and with probability $b_{i,n}$ on
$\sigma_i^{\otimes n}$. Applying the contraction to this
binary measurement and retaining only the accepting outcome gives
\[
  a_n^{k+1}\le N_{\boldsymbol\sigma}(\rho)^{n(k+1)}
                   \prod_{i=1}^k b_{i,n}.
\]
If $a_n\to1$, the mean of the $k$ rates $-n^{-1}\log b_{i,n}$
is therefore at most
$\frac{k+1}{k}\log N_{\boldsymbol\sigma}(\rho)+o(1)$.
For noncommuting references one can optimize this upper bound
over the arrangements of the arcs while keeping the classical
expression fixed.

\subsection*{Recovery after measurement}

For two preparations, the number of divergences needed to
establish mutual simulation depends on whether a channel
in one direction is already given.
Theorem~\ref{thm:joint} gives $2d^2-1$ readings that decide
mutual simulation in dimensions at most $d$, for $d\ge2$.
For a given channel $\Phi$ and faithful input states, preservation
of the Petz divergence at order $1/2$ alone implies the existence
of a channel recovering both states~\cite[Theorem~4.5]{Hiai:2024qve}.

A measurement permitting exact recovery would preserve both
expressions in~\eqref{eq:halves}. They agree on the classical
output, so they must agree on the input. Thus the states
commute. Conversely, we can measure in a common eigenbasis
and prepare the corresponding basis states.

On $n$ copies, the decision procedure above with $E'=E$ and
$m_n=n$ gives a measurement followed by a preparation that
recovers both states with exponentially small trace norm error.
This estimate is compatible with an extensive loss of
distinguishability. Fix a positive finite order $\alpha$ and
take the Fourier pair $E$ of Section~\ref{sub:orientation}.
By the proof of Corollary~\ref{cor:twopositive} we can choose
$D\in\mathcal D_\alpha$ with $D(E)>D(E^\T)$, interchanging
$E$ and $E^\T$ if necessary. For any collective measurement
$\mathcal M_n$ on $n$ copies, transposing its effects gives the
same outcome laws on $(E^\T)^{\otimes n}$. Data processing
and additivity therefore give
\[
  \frac1nD_\alpha\bigl(\mathcal M_n(E^{\otimes n})\bigr)
     \le D(E^\T)<D(E).
\]
Thus even for measurements admitting exponentially accurate
recovery, the loss of this divergence per copy is bounded
below by the positive constant $D(E)-D(E^\T)$.

\subsection*{Convexity under null translations}

In quantum field theory the loss of distinguishability under
restriction enters the quantum null energy condition
(QNEC)~\cite{Bousso:2015wca,Balakrishnan:2017bjg,Ceyhan:2018zfg,Hollands:2025}.
Let $\mathcal M_a$, $a\ge0$, be the decreasing family of algebras
obtained by the canonical translations of a half-sided modular
inclusion. Write $\rho_a,\sigma_a$ for the restrictions of an
excited state and the vacuum, and put $F_D(a)=D(\rho_a,\sigma_a)$.
Suppose $F_D(0)<\infty$. Data processing implies that $F_D$
is nonincreasing. Convexity imposes a further constraint on the loss
of distinguishability over successive intervals of equal length,
\[
 F_D(a)-F_D(a+h)\ge F_D(a+h)-F_D(a+2h)\ge0
 \qquad(a\ge0,\ h>0).
\]

For relative entropy this is the null convexity form of the
QNEC. Lashkari~\cite{Lashkari:2018nsl} proposed the analogous
inequality for the sandwiched R\'enyi divergence. For $\alpha>1$,
Moosa, Rath and Su~\cite{Moosa:2020jwt} and
Roy~\cite{Roy:2022yzm} proved nonnegativity of the diagonal
null shape variation for free scalar and fermionic fields,
respectively, in spacetime dimension greater than two.
There are counterexamples for $1/2<\alpha<1$~\cite{Moosa:2020jwt}.
For half-sided modular inclusions, Kibe and Roy~\cite{Kibe:2026integer}
proved convexity for integer orders $\alpha\ge2$ and
Faulkner~\cite{Faulkner:2026} for all real $\alpha>1$.

Along each ray $z=c\alpha$, a finite $D_{\alpha,z}$ with
$\alpha>1$ can be written as a positive average of
ordinary relative entropies of auxiliary escort
states~\cite{Kibe:2026integral}. Applying the ordinary QNEC under
the integral would require control of the dependence of these
states on $a$. The escort state formed after restriction to
$\mathcal M_a$ need not be the restriction of the escort state
formed at $a=0$~\cite{Kibe:2026escort}.

In forthcoming work with Kibe~\cite{Kibe:2026NullConvexity},
we use Haagerup noncommutative $L^p$ spaces to show that in
the data processing range
\[
        \alpha>1,\qquad \max\{\alpha/2,\alpha-1\}\le z\le\alpha ,
\]
$D_{\alpha,z}$ is convex along the canonical translations of
every half-sided modular inclusion for every normal state of
finite initial divergence if and only if $z=\alpha$ or
$(\alpha,z)=(2,1)$. At the Petz point $(2,1)$ the divergence
is in fact constant.
It is natural to ask whether any of the new divergences discovered here satisfy similar null convexity properties, and what properties underlie the convexity of the sandwiched R\'enyi divergence. Note also that a broader ``off-diagonal'' QNEC has already been shown to not hold for our axiomatic class \cite{Kibe:2026offdiagonal}.

\appendix

\section{Spectral decomposition and binary calibration}\label{app:calibration}

Why should agreement with $D_\alpha$ on three coins imply agreement on every commuting pair? Even before imposing a classical formula we can write a normalized divergence satisfying~\eqref{intro:laws} as an average of functions whose classical restrictions each depend on a single order. After normalizing at the first experiment, we have two readings left. We shall take a linear combination of the three readings which vanishes at the prescribed order and is strictly positive at every other order.

\subsection{Comparison of experiments}

We follow the argument of Haapasalo~\cite{Haapasalo:2025}, keeping track of the classical order when taking limits. We seek a representation on states only, but the comparison theorem uses pairs of positive definite matrices of arbitrary traces. Up to simultaneous unitary conjugation and with a formal zero, these pairs form a commutative semiring under direct sum and tensor product. Write $\mathbf{X}\ge \mathbf{Y}$ if a channel takes $\mathbf{X}$ to $\mathbf{Y}$, and compare zero only with itself. This preorder respects both operations. For direct sums one first reads the block label and applies the appropriate channel in each block.

The two traces give a homomorphism onto $(0,\infty)^2\cup\{(0,0)\}$ with trivial kernel. Channels preserve both traces, and two pairs with the same traces both discard to the same scalar pair. Hence equality of traces is precisely the equivalence relation generated by comparisons. Fix a classical state pair $u$ with distinct distributions. Then $u\ge\mathbf1$, and whenever $\mathbf{X}\ge \mathbf{Y}\ne0$ we have $\mathbf{Y}\otimes u^{\otimes k}\ge \mathbf{X}$ for some $k$. Indeed, discard $\mathbf{Y}$ to its traces and prepare the normalized pair of $\mathbf{X}$ from the copies of $u$ by Lemma~\ref{lem:momentcompact}. Thus $u$ is power universal in the sense of Fritz~\cite{Fritz:2026}.

The comparison theorem uses two kinds of tests $\Delta$ on state pairs. The first come from semiring homomorphisms $h$ to the nonnegative reals with ordinary multiplication and either ordinary or maximum addition. We require trivial kernel, monotonicity in either direction and strict inequality on some comparison. For an experiment $E$ put
\begin{equation}\label{eq:Delta-def}
    \Delta(E)=\frac{\log h(E)}{\log h(u)} .
\end{equation}
Power universality shows that $h(u)=1$ would force equality on every comparison. The other tests are $\Delta(E)=\delta(E)$ for increasing derivations $\delta$ at either trace $\tau$. These are real functions on arbitrary pairs, additive on direct sums, with
\[
 \delta(\mathbf{X}\otimes \mathbf{Y})=\tau(\mathbf{X})\delta(\mathbf{Y})+\delta(\mathbf{X})\tau(\mathbf{Y}),\qquad \delta(u)=1 .
\]
In both cases $\Delta$ is increasing and tensor additive on states, with $\Delta(u)=1$.

For a classical state pair $C=(\mathbf{p},\mathbf{q})$ extend $M_\beta(C)$ in~\eqref{eq:classical} to all real $\beta$ and put $L_C(\beta)=\log M_\beta(C)$. Unless $\mathbf{p}=\mathbf{q}$, this log moment is strictly convex, since its second derivative is the variance of $\log(p_j/q_j)$ under weights proportional to $p_j^\beta q_j^{1-\beta}$. In particular its zeros at $0,1$ are simple. We extend
\[
                   f_C(\beta)=L_C(\beta)/L_u(\beta)
\]
continuously to $[-\infty,+\infty]$. At $0,1$ use the ratios of the derivatives. At $+\infty$ use the ratio of the largest log likelihood ratios for $C$ and $u$, and at $-\infty$ the ratio of the smallest ones, as follows by factoring out the dominant exponential.

Farooq et al.~\cite[Propositions~13 and~14]{Farooq:2023} classified the corresponding classical tests for tuples of distributions. We give a direct proof for pairs. As in R\'enyi's characterization, independent experiments give a functional equation. Here forgetting a binary record supplies the regularity needed to solve it.

\begin{lemma}[Classical restrictions of comparison tests]\label{lem:classicaltests}
Each test $\Delta$ has an order $\beta\in[-\infty,+\infty]$ such that
\[
    \Delta(C)=f_C(\beta) \qquad\text{for every classical state pair }C.
\]
At finite orders other than $0,1$, the test comes from an ordinary homomorphism with $h(x,y)=x^\beta y^{1-\beta}$ on scalar pairs.
\end{lemma}

\begin{proof}
A classical pair is a direct sum of scalar pairs $(p_j,q_j)$, so it suffices to determine the contribution of a single outcome.

Suppose first that the test comes from a homomorphism $h$. Write $\star$ for addition in the target, either the sum or the maximum, and put $g(s)=h(s,s)$. Splitting $(a+b,a+b)$ into $(a,a)\oplus(b,b)$ is reversible, since the same randomization with probabilities $a/(a+b)$ and $b/(a+b)$ works under both hypotheses. Hence
\[
    g(a+b)=g(a)\star g(b).
\]
In either case $g$ is nondecreasing. Since $g(1)=1$, splitting integers and using multiplicativity gives $g(s)=s$ for ordinary addition and $g(s)=1$ for maximum, first on the positive rationals and then by monotonicity on all of $(0,\infty)$. Put $\phi(r)=h(r,1)$. The factorization $(x,y)=(y,y)\otimes(x/y,1)$ gives
\[
    h(x,y)=g(y)\phi(x/y),\qquad \phi(rs)=\phi(r)\phi(s).
\]

Suppose $\star$ is ordinary addition. For $x,y>0$ and $0<t<1$, forgetting the binary record gives the comparison
\[
    (tx,t)\oplus((1-t)y,1-t)\ge (tx+(1-t)y,1).
\]
If $h$ is increasing, we obtain
\[
    t\phi(x)+(1-t)\phi(y)\ge\phi(tx+(1-t)y),
\]
with the reverse inequality for decreasing $h$. Thus $\phi$ is convex or concave and hence continuous. The function $s\mapsto\log\phi(e^s)$ is continuous and additive, so $\phi(r)=r^\beta$ for some real $\beta$. Summing over the outcomes gives
\[
    h(C)=\sum_j p_j^\beta q_j^{1-\beta}=M_\beta(C).
\]
Since $M_0(u)=M_1(u)=1$ and $h(u)\ne1$, the orders $0,1$ are excluded. Convexity gives $\beta<0$ or $\beta>1$ for increasing $h$, while concavity gives $0<\beta<1$ for decreasing $h$. In both cases normalization gives $\Delta(C)=L_C(\beta)/L_u(\beta)$.

Now let $\star$ be the maximum. For increasing $h$ the same comparison gives
\[
    \phi(tx+(1-t)y)\le\max\{\phi(x),\phi(y)\}.
\]
Thus $s\mapsto\log\phi(e^s)$ is additive and locally bounded above, hence linear. Writing $\phi(r)=r^c$, we have $c\ne0$ since $h(u)\ne1$. Now
\[
    \log h(C)=\max_j\{c\log(p_j/q_j)\},
\]
so normalization gives order $+\infty$ for $c>0$ and $-\infty$ for $c<0$.

For decreasing $h$, discarding $C$ would give $\max_j\phi(p_j/q_j)\le1$. Any $r>0$ occurs as a likelihood ratio by taking $q_1$ sufficiently small and $p_1=rq_1$ in a binary experiment. Thus both $\phi(r)$ and $\phi(1/r)$ are at most one. Their product is one, forcing $\phi\equiv1$ and contradicting $h(u)\ne1$.

It remains to consider the derivations. Let $\tau(A,B)=\Tr A$ and let $\delta$ be a derivation at $\tau$. Put
\[
    d(a)=\delta(a,a),\qquad \widetilde\delta(\mathbf{X})=\delta(\mathbf{X})-d(\tau(\mathbf{X})).
\]
Reversible splitting gives $d(a+b)=d(a)+d(b)$, and the product rule gives $d(ab)=a\,d(b)+b\,d(a)$, so $\widetilde\delta$ is again a derivation at $\tau$. Channels preserve $\tau$, so the subtraction leaves comparisons unchanged. It also leaves state values unchanged since $d(1)=0$. We now have $\widetilde\delta(a,a)=0$. Applying the product rule to the scalar factorization above gives
\[
    \widetilde\delta(x,y)=y\widetilde\delta(x/y,1)=x\psi(x/y),\qquad \psi(r)=\frac{\widetilde\delta(r,1)}{r}.
\]
The product rule on $(r,1)\otimes(s,1)$ gives $\psi(rs)=\psi(r)+\psi(s)$. Forgetting the same binary record gives convexity of $r\mapsto r\psi(r)$. Hence $\psi$ is continuous and $\psi(r)=c\log r$. Summing over the outcomes gives
\[
    \Delta(C)=c\sum_j p_j\log(p_j/q_j)=cL_C'(1).
\]
Since $\Delta(u)=1$, this is $f_C(1)$. Interchanging the two states gives $f_C(0)$ at the second trace, since $L_C'(0)=-\sum_j q_j\log(q_j/p_j)$ and the minus signs cancel in the ratio.
\end{proof}

Consider each test together with its order, $(\Delta,\beta)$. Let $E$ range over faithful state pairs on $\C^d$ for $d=1,2,\ldots$. For each $E$ choose $k_E$ with $u^{\otimes k_E}\ge E$. Since $E\ge\mathbf1$, we have $0\le\Delta(E)\le k_E$. Thus the closure
\[
 K_u=\overline{\{(\Delta,\beta)\mid\Delta\text{ is a test of order }\beta\}}\ \subseteq\
       \Bigl(\prod_E[0,k_E]\Bigr)\times[-\infty,+\infty]
\]
is compact Hausdorff in the product topology. By continuity the identity $\Delta(C)=f_C(\beta)$ holds throughout $K_u$.

\begin{lemma}\label{lem:markedmeasure}
If $D$ satisfies~\eqref{intro:laws} and $D(u)>0$, there is a regular Borel probability $\mu$ on $K_u$ such that
\[
                 \frac{D(E)}{D(u)}=\int_{K_u}\Delta(E)\,d\mu(\Delta,\beta).
\]
\end{lemma}
\begin{proof}
Suppose $\Delta(E)\le\Delta(E')$ for all tests. We use the
strict comparison theorem of Fritz~\cite[Theorem~7.1]{Fritz:2026},
in which the derivations are explicitly required to be additive.

Our semiring is a zerosumfree semidomain, since both traces
are strictly positive on every nonzero element. The power
universal pair is $(\mathbf1,u)$. The comparison quotient
$(0,\infty)^2\cup\{(0,0)\}$ has multiplicative inverses for
all nonzero elements and admits quasi-complements by subtraction
from sufficiently large pairs $(n,n)$. Its ring of differences
is $\R^2$. Every degenerate homomorphism to the nonnegative
reals factors through this quotient and extends to a unital
ring homomorphism $\R^2\to\R$. The two complementary coordinate
idempotents select one component. Moreover, every unital
endomorphism of $\R$ preserves squares and fixes the rationals,
hence is the identity. Thus the two traces exhaust the possible
bases of the derivations.

For every integer $m\ge1$ put
$x=E^{\otimes m}$ and $y=u\otimes {E'}^{\otimes m}$.
The traces agree and every test satisfies
\[
  \Delta(x)=m\Delta(E)
  \le m\Delta(E')
  <1+m\Delta(E')=\Delta(y).
\]
For a homomorphism the sign of $\log h(u)$ converts this
into the strict inequality in the appropriate target order.
For an additive derivation the required normalization is
$\delta(u)=\delta(\mathbf1)+1=1$.
The comparison theorem therefore supplies a nonzero pair
$\mathbf C_m$ such that
\[
  \mathbf C_m\otimes E^{\otimes m}
  \le
  \mathbf C_m\otimes u\otimes {E'}^{\otimes m}.
\]
Normalize each matrix of $\mathbf C_m$ by its own trace on
both sides. By linearity the same channel implements the
comparison. Applying~\eqref{intro:laws} and cancelling the
common catalyst term gives
\[
             mD(E)\le D(u)+mD(E').
\]
Letting $m\to\infty$ yields $D(E)\le D(E')$.
In particular the tests are nonempty, since
$D(u)>D(\mathbf1)=0$.

By the Riesz representation theorem and weak-star compactness, the regular Borel probabilities on $K_u$ form a compact convex set. Taking barycenters is continuous and affine for pointwise convergence, so their image $\mathcal B$ is also compact and convex.

Suppose $F=D/D(u)\notin\mathcal B$. The open sets $\{B\in\mathcal B\mid B(E)\ne F(E)\}$, indexed by experiments $E$, cover $\mathcal B$. A finite subcover gives experiments $E^{(1)},\ldots,E^{(m)}$ for which the projection of $F$ lies outside the corresponding compact convex projection of $\mathcal B$. Strict separation in $\R^m$ gives
\[
    \sup_{B\in\mathcal B}\sum_i a_i B(E^{(i)})<b<\sum_i a_i F(E^{(i)}).
\]
By boundedness and strict separation we may take the coefficients and threshold rational. Absorb the threshold using $B(u)=F(u)=1$ and clear denominators. Form $E$ by tensoring the experiments with positive coefficients, each repeated according to its coefficient. Use the absolute values of the negative coefficients to form $E'$, taking an empty product to be $\mathbf1$. Every test belongs to $\mathcal B$ by taking a point mass. Tensor additivity now gives $\Delta(E)\le\Delta(E')$ for every test but $D(E)>D(E')$, contradicting the preceding implication.
\end{proof}

\subsection{Isolating the order}\label{coins:finite}

Fix $0<\alpha<\infty$, now allowing $\alpha=1$. The coins in~\eqref{coins:def} have log moments
\[
 L_{b,t}(\beta)=L_{u_{b,t}}(\beta)
      =\log(1-t+tb^\beta)-\beta\log(1-t+tb).
\]
We take $u$ to be the first coin and denote the successive log moments by $L_i$. If $D$ satisfies~\eqref{intro:laws} and agrees with $D_\alpha$ on these coins, then $D(u)=D_\alpha(u)>0$. For any linear combination $H=\sum_i c_i L_i$, Lemma~\ref{lem:markedmeasure} gives
\begin{equation}\label{eq:coinexpectation}
            \int_{K_u}\frac{H(\beta)}{L_1(\beta)}\,d\mu
               =\frac{H(\alpha)}{L_1(\alpha)} ,
\end{equation}
with the quotient interpreted by continuity. In particular at $\alpha=1$ the right side is $H'(1)/L_1'(1)$.

We want the quotient to vanish at $\alpha$ without changing sign, forcing the measure to be concentrated at $\alpha$. Towards this, it is convenient to remove the two zeros shared by all the log moments. Write
\[
    g_i(\beta)=\frac{L_i(\beta)}{\beta(\beta-1)},\qquad
    G(\beta)=\sum_i c_i g_i(\beta).
\]
The singularities at $0,1$ are removable and $g_i$ is strictly positive on the real line. We will impose $G(\alpha)=G'(\alpha)=0$. This asks for a double zero of $H$ if $\alpha\ne1$, and a triple zero if $\alpha=1$.

\begin{lemma}\label{lem:coinzeros}
Suppose $G(\alpha)=G'(\alpha)=0$ and, in the variable $z=2^\beta-1$,
\[
             \frac{dH}{dz}=\frac{P(z)}{(1+z)B(z)}
\]
where $B(z)$ is cubic and positive on $[-1,\infty)$ and $P$ is a nonzero polynomial of degree at most three. Then the continuous quotient $H(\beta)/L_1(\beta)$ has strict constant sign on $[-\infty,+\infty]\setminus\{\alpha\}$.
\end{lemma}
\begin{proof}
Since $H(\beta)=\beta(\beta-1)G(\beta)$, we have at least four real zeros counting multiplicity, even if three coincide at one. The change of variable preserves their multiplicities. Thus Rolle's theorem gives at least three zeros of $P$ in $(-1,\infty)$, exhausting its degree. It follows that $G$ has exactly one real zero, of multiplicity two at $\alpha$. Hence $H/L_1=G/g_1$ has the required sign at finite orders.

We must also exclude zeros at the two orders arising from maximum addition. Since $P(-1)\ne0$ and $\deg P=3$, $H$ has a nonzero leading logarithmic term at each end, proportional to $\log(1+z)$ at $-1$ and to $\log z$ at infinity. The same holds for $L_1$ since the two likelihood ratios of $u$ straddle one. Hence neither endpoint value of the quotient vanishes.
\end{proof}

\begin{proof}[Proof of Propositions~\ref{prop:exist} and~\ref{prop:oneflag}]
\MakeLinkTarget*{proof:coins}\label{proof:coins}Take three distinct $t_i\in(0,1)$ and put $L_i=L_{2,t_i}$. The two homogeneous equations $G(\alpha)=G'(\alpha)=0$ admit a nonzero vector of coefficients. Since
\[
 L_{2,t_i}=\log(1+t_i z)-\frac{\log(1+t_i)}{\log 2}\log(1+z),
\]
the derivative of $H$ has the form in Lemma~\ref{lem:coinzeros} with $B(z)=\prod_i(1+t_i z)$. Its rational continuation has residue $c_i$ at $-1/t_i$, so it is nonzero. Choosing the overall sign, we have $H/L_1>0$ everywhere except at $\alpha$, where it vanishes. Equation~\eqref{eq:coinexpectation} forces $\mu$ to give full mass to $\beta=\alpha$. Thus the classical formula already holds for every commuting pair $C$, since $D(u)f_C(\alpha)=D_\alpha(C)$ after simultaneous diagonalization.

Every point of $K_u$ retains tensor additivity and monotonicity on states, since these conditions are closed. To handle the two cases together, fix $E^{(i)}=(\rho_i,\sigma_i)$ and positive probability vectors $\mathbf{p},\mathbf{q}$. Write $Z=(\bigoplus_i p_i\rho_i,\bigoplus_i q_i\sigma_i)$ and $r_i=\log(p_i/q_i)$. At finite positive orders $\beta\ne1$, using \eqref{eq:Delta-def} for the ordinary homomorphisms gives
\[
 \Delta(Z)=F\big(\beta,(\Delta(E^{(i)}))_i\big),\qquad
 F(\beta,\mathbf{z})=\frac{\log\sum_i p_i\exp\big((\beta-1)r_i+L_1(\beta)z_i\big)}{L_1(\beta)} .
\]
The numerator is jointly real analytic and vanishes identically in $\mathbf{z}$ at $\beta=1$. Since $L_1$ has a simple zero there, $F$ extends continuously by
\[
 F(1,\mathbf{z})=\sum_i p_i\left(z_i+\frac{r_i}{L_1'(1)}\right).
\]
The first-trace derivations obey this identity too. After the subtraction in Lemma~\ref{lem:classicaltests} their scalar values are $x\log(x/y)/L_1'(1)$, so this follows from the product rule on each block. Both sides of the flag identity are now continuous in the order and the finitely many evaluations involved. Hence the identity extends to every point of $K_u$ of finite positive order.

On the closed slice $\beta=\alpha$, put $D'=D(u)\Delta$. The classical values found above and the closed laws give $D'\in\mathcal D_\alpha$. For $\alpha\ne1$, exponentiating with $L_1(\alpha)=(\alpha-1)D(u)$ gives the flag law~\eqref{eq:flag}. Thus $Q=\exp((\alpha-1)D')$ extends by homogeneity to a moment by Section~\ref{sec:laws}. The map to $\mathcal Q_\alpha$ is continuous in every coordinate, so pushing forward $\mu$ from this full-measure slice gives~\eqref{bauer:main}. For $\alpha=1$ we have $D(u)=L_1'(1)$, so $F(1,\mathbf{z})$ gives~\eqref{eq:oneflag} for $D'$. Integrating gives the same identity for $D$.
\end{proof}

The three coins above work simultaneously for all orders. We close the appendix by asking how many coins are needed if we may choose them after fixing the order.

\begin{proposition}\label{calib:thm}
For any prescribed $0<\alpha<\infty$ the conclusion of Proposition~\ref{prop:exist} for $\alpha\ne1$, or of Proposition~\ref{prop:oneflag} for $\alpha=1$, holds with just the coins $u_{2,t_2},u_{4,t_4}$, where $t_b\in(0,1)$ are the unique solutions of
\begin{equation}\label{coins:crit}
 \left.\frac{d}{d\beta}\frac{L_{b,t_b}(\beta)}{\beta(\beta-1)}
                                      \right|_{\beta=\alpha}=0,\qquad b=2,4.
\end{equation}
They satisfy $1/(1+b^{\max\{1,\alpha\}})<t_b<1/2$.

Among classical state pairs, two evaluations are necessary for each prescribed order and three are necessary for a fixed list working for all orders.
\end{proposition}
\begin{proof}
Put $L=L_{b,t}$, $s=\log b$ and $g(\beta)=L(\beta)/[\beta(\beta-1)]$. Integrating first in $v$ and using $L(0)=L(1)=0$ gives
\[
  g(\beta)=\int_{\substack{v,w\ge0\\v+w\le1}} L''(v+\beta w)\,dv\,dw ,
\]
including $0,1$ by continuity. The derivative at $\alpha$ has integrand $wL'''(v+\alpha w)$, where $L'''(x)=s^3 r(1-r)(1-2r)$ and $r=tb^x/(1-t+tb^x)$. In the interior $0<v+\alpha w<\max\{1,\alpha\}$. Thus $g'(\alpha)$ is positive for $t\le(1+b^{\max\{1,\alpha\}})^{-1}$ and negative for $t\ge1/2$. Continuity in $t$ gives a solution $t_b$ in the stated interval.

Let us now argue for the uniqueness of $t_b$. If two distinct parameters worked for the same $b$, a nontrivial combination of their $g$'s vanishing at $\alpha$ would have a double zero there. The corresponding combination $H$ of the $L$'s would have at least four zeros with multiplicity. But in $z=b^\beta-1$, the derivative $dH/dz$ has denominator $(1+z)(1+t z)(1+t' z)$ and numerator of degree at most two, nonzero by the distinct simple poles. This contradicts Rolle's theorem.

For these coins choose a nontrivial combination $G$ vanishing at $\alpha$. By~\eqref{coins:crit} its derivative vanishes there too. Now $B(z)=(1+t_2z)(1+t_4(2z+z^2))$ in Lemma~\ref{lem:coinzeros}. Both coefficients are nonzero since each $g_i$ is positive. Consequently the quadratic factor gives two nonreal poles of $dH/dz$. The proof with three coins now applies unchanged.

For minimality observe that the classical divergences at any three distinct positive finite orders are linearly independent. Indeed the matrix $(D_{\alpha_j}(u_{2,t_i}))_{i,j=1}^3$ for three distinct $t_i$ is invertible. Otherwise a nontrivial row combination would give a $G$ vanishing at all three orders, since $D_\alpha(u_{2,t_i})=\alpha g_i(\alpha)$ even at one. Thus $H$ would have at least five zeros counting multiplicity, requiring four zeros of the derivative whose numerator has degree at most three.

Take three distinct orders in $(0,1)$, for which the Petz divergences give quantum extensions satisfying~\eqref{intro:laws}~\cite{Petz:1986entropies}. On two fixed classical inputs the three evaluation vectors are dependent. Omit inputs with identical distributions, which give no constraint. If any remain, all entries are positive, so the dependence expresses one vector as a positive combination of one or both others. The corresponding combination of quantum divergences agrees with that order on the list and differs elsewhere by independence. For a single input chosen for a prescribed $\alpha$, simply rescale a Petz divergence at another order in $(0,1)$ to match the one positive value. If all inputs are trivial even the zero function suffices as a counterexample.
\end{proof}

\section{Circle metrics and the change of Schatten exponent}\label{app:aux}

We first prove data processing for the two-circle divergences. For the converse we reduce the problem to a trace law and then prove the estimates and the scalar resonance theorem used in Section~\ref{sec:proof}. Unsubscripted matrix norms in this appendix are operator norms.

\subsection{Two-circle divergences and data processing}\label{app:disk}

Recall from Definition~\ref{def:circles} that we divide each of two circles into arcs with labels $I,\rho,B$. Below one, $B=\sigma$ and the total lengths of $\rho,B$ are $\alpha/r,(1-\alpha)/r$. Above one, $B=\rho^{1/2}\sigma^{-1}\rho^{1/2}$ and these lengths are $1/r,(\alpha-1)/r$. If $P_1,P_2$ are the row centers, we take the logarithm of $\Tr[(P_1^{1/2}P_2P_1^{1/2})^r]$ and divide by $\alpha-1$. We will see why the Schatten exponent that appears is $2r$ above one and its conjugate below one.

To remove the weights from the boundary norms we need the analytic factors of Lemma~\ref{lem:boundaryfactors}. Write $dm(e^{\ii t})=dt/(2\pi)$.

\begin{proof}[Proof of Lemma~\ref{lem:boundaryfactors}]
\MakeLinkTarget*{proof:factors}\label{proof:factors}For the general factorization theorem see~\cite{Ephremidze:2007analytic}. Give the Hardy space $H^2$ of square-integrable columns with no negative Fourier modes the equivalent squared norm $\int f^*Wf\,dm$. Multiplication by the disk coordinate $w$ is still isometric since $|w|=1$ on the boundary. The subspace $w H^2$ is closed with codimension equal to the column size, since it is the kernel of evaluation at zero. Let the columns of $U$ be an orthonormal basis of its weighted orthogonal complement. Their nonnegative shifts form a weighted orthonormal basis. Indeed the remaining subspace after $n$ steps is $w^n H^2$, and the intersection of these subspaces is zero.

Taking inner products of all the shifts shows that every Fourier coefficient of $U^*WU-I$ vanishes. Hence $U^*WU=I$ almost everywhere, and $\|U\|\le m_0^{-1/2}$ also inside by Poisson extension. Multiplication by $U$ maps the ordinary Hardy basis onto the weighted one. Taking preimages of the constant columns gives a matrix $G_c$ with $H^2$ entries and $UG_c=I$ throughout the disk. Thus $W=G_c^*G_c$ almost everywhere, and $\|G_c\|\le m_1^{1/2}$ inside by the same argument. If $\widetilde G_c$ is a column factor of $W(\bar\zeta)$, then $G_r(w)=\widetilde G_c(\bar w)^*$ is analytic and gives a row factor of $W$.

Multiplication by $G_c$ is invertible on $H^2$ and changes the prescribed value $v$ at zero to $G_c(0)v$. The constant column with this value minimizes the unweighted energy by Parseval. The same argument applies to rows by multiplication on the right by $G_r$. The minimizers in~\eqref{short} are therefore $G_c^{-1}G_c(0)v$ and $xG_r(0)G_r^{-1}$, with sup norms at most $\sqrt{m_1/m_0}$ times their initial norms. In particular both centers depend only on $W$.
\end{proof}

This gives the scalar multiplier law used in Section~\ref{statement}. For measurable $h>0$ with $h,h^{-1}$ bounded, factor $W=GG^*$ and $h=|g|^2$ as in Lemma~\ref{lem:boundaryfactors}. Then $gG$ is a row factor of $hW$. Applying the mean-value property to $\log|g|^2$ gives
\begin{equation}\label{eq:scalar-multiplier}
 R[hW]=|g(0)|^2R[W]=\exp\left(\int\log h\,dm\right)R[W].
\end{equation}
In particular, multiplying a label of mass $u$ by $a>0$ multiplies the center by $a^u$.

We now interpolate a norm. The two weights will depend on the states. For now the matrix $Z$ is arbitrary. Given measurable left and right weights $L,R$ bounded above and below by positive multiples of $I$, and a measurable $1\le q(\zeta)\le\infty$ on the unit circle, put
\begin{equation}\label{eq:diskcost}
 N(Z)=\inf_{A(0)=Z}\operatorname*{ess\,sup}_{|\zeta|=1}
       \|L(\zeta)^{1/2}A(\zeta)R(\zeta)^{1/2}\|_{q(\zeta)} .
\end{equation}
We take the infimum over bounded analytic matrix functions on the disk, using their almost everywhere radial limits on the circle. Suppose a fixed linear map $\Phi$ contracts the boundary norms for almost every $\zeta$, with some other weights on the output space. Each function $A$ in~\eqref{eq:diskcost} gives a function $\Phi\circ A$ with value $\Phi(Z)$ at zero and no larger boundary norm. Taking the infimum over $A$ proves
\[
                        N_{\rm out}(\Phi(Z))\le N_{\rm in}(Z).
\]
We have applied $\Phi$ to the original matrix function. We can now compute the two infima separately.

\begin{lemma}\label{lem:diskinterpolation}
Use a column factor $L(w)=G_c^*G_c$ and a row factor $R(w)=G_rG_r^*$, and denote their centers $L(0),R(0)$ by $L_\circ,R_\circ$. Then
\begin{equation}\label{eq:disknorm}
 N(Z)=\|G_c(0)ZG_r(0)\|_p=\|Z\|_{p;L_\circ,R_\circ},
 \qquad \frac1p=\int\frac1{q(\zeta)}\,dm(\zeta).
\end{equation}
In particular a linear map contracting the boundary norms almost everywhere contracts the center norms.
\end{lemma}
\begin{proof}
The substitution $F=G_c A G_r$ is invertible on bounded analytic matrix functions. By polar decomposition it removes both boundary weights and gives the second equality in~\eqref{eq:disknorm}. It remains to evaluate the unweighted infimum with $F(0)=Z_0=G_c(0)ZG_r(0)$. For $p=1$ or $\infty$ the exponent $q$ is constant almost everywhere. Constants and the mean-value property give the two bounds.

Suppose $1<p<\infty$. Omitting the trivial case $Z_0=0$, normalize $\|Z_0\|_p=1$ and write $Z_0=U|Z_0|$. To interpolate the reciprocal exponents take
\[
 h(w)=\int\frac{\zeta+w}{\zeta-w}\,\frac{dm(\zeta)}{q(\zeta)}.
\]
We have $h(0)=1/p$, and $\re h$ is the Poisson extension of $1/q$. In particular $0\le\re h\le1$ and its radial limit is $1/q$ almost everywhere. Put
\[
 F_0(w)=U|Z_0|^{p h(w)},\qquad H(w)=|Z_0|^{p(1-h(w))}U^*,
\]
keeping the powers zero on the kernel. Both functions are bounded analytic. Each positive singular value $s$ of $Z_0$ gives boundary singular values $s^{p/q}$ and $s^{p/q'}$ respectively, with $1/q+1/q'=1$. Thus the boundary norms in the respective Schatten classes are one even on arcs where one exponent is infinite.

Since $F_0(0)=Z_0$ this proves the upper bound. For the other direction pair an arbitrary competitor $F$ with $H$ under the trace. The product is analytic and $\Tr(H(0)F(0))=\Tr|Z_0|^p=1$. The mean-value property and H\"older's inequality give
\[
        1\le\int|\Tr(HF)|\,dm
            \le\operatorname*{ess\,sup}_{|\zeta|=1}
                            \|F(\zeta)\|_{q(\zeta)} .
\]
This proves the reverse inequality.
\end{proof}

\MakeLinkTarget*{proof:strip}\label{proof:strip}With two complementary arcs of lengths $1-\theta,\theta$ we recover Lemma~\ref{lem:strip}. Indeed both conventions for the center give the weighted geometric mean for two labels, and the reciprocal exponent in~\eqref{eq:disknorm} is $(1-\theta)/p_0+\theta/p_1$. Equivalently, on the strip the analytic function with these boundary real parts, bounded real part and real value at $\theta$ is $(1-z)/p_0+z/p_1$.

\MakeLinkTarget*{construction:nested}\label{construction:nested}We can now put the states back into the boundary norms. In Section~\ref{sec:blocks} we shall also need to place the row center of one circle on an arc of another. We therefore allow the following iteration.

Start with a list $\mathbf X_0=(X_1,X_2,X_3)$ of labels for positive definite matrices of the same size. With each list $\mathbf X_n$ we associate a \emph{mass matrix} $\mathsf M_n$ with one row for each entry of the list and one column for each of the three initial labels. Its $(i,j)$ entry records the mass of $X_j$ in the $i$th entry of $\mathbf X_n$. Initially $\mathsf M_0=I_3$.

At step $n\ge1$ partition the circle into finitely many arcs and assign to each arc any one of the $n+2$ entries of $\mathbf X_{n-1}$. A label may occur on several arcs or on none. Let $W_n$ be the resulting boundary weight and let $\mathbf t_n$ be the length $n+2$ row vector whose $j$th entry is the total normalized length of the arcs carrying the $j$th entry of $\mathbf X_{n-1}$. Of course, $t_{nj}\geq0$ and $\sum_jt_{nj}=1$. Put
\[
R_n=R[W_n],\qquad
\mathbf X_n=(\mathbf X_{n-1},R_n),\qquad
\mathsf M_n=
\begin{pmatrix}
\mathsf M_{n-1}\\
\mathbf t_n\mathsf M_{n-1}
\end{pmatrix}.
\]
Thus $\mathsf M_n$ is an $(n+3)\times3$ row-stochastic matrix. Distinct entries of the list retain their individual rows even when evaluated at the same matrix.

For example, the two successive means in Fig.~\ref{fig:strip-to-circle} are $R_1=X_1\#_{1/2}X_2$ and $R_2=R_1\#_{1/3}X_3$. Here
\[
\mathbf t_1=(1/2,1/2,0),\qquad
\mathbf t_2=(0,0,1/3,2/3),\qquad
\mathsf M_2=
\begin{pmatrix}
1&0&0\\
0&1&0\\
0&0&1\\
1/2&1/2&0\\
1/3&1/3&1/3
\end{pmatrix}.
\]
The masses are precisely the degrees of homogeneity in the initial labels, as follows by induction from~\eqref{eq:scalar-multiplier}.

After finitely many steps $N$, choose two entries $P_1,P_2$ of $\mathbf X_N$, allowing repetitions and initial labels. Write $\mathcal P$ for the whole prescription, including specifying the number of steps $N$, specifying at each step a partition of the circle and assignment of labels to the arcs, and finally a choice of $P_1,P_2$. Write $\mathsf M_{\mathcal P}$ for the $2\times3$ matrix consisting of the corresponding rows of $\mathsf M_N$. Its column sums, $(1,1)\mathsf M_{\mathcal P}$, give the combined masses of the three initial labels. We keep $\mathcal P$ fixed as the input matrices and their dimension vary.

\begin{theorem}[Data processing for iterated circle prescriptions]\label{thm:nested-contraction}
Take $B,a,b,r$ as in Definition~\ref{def:circles}. Let $\mathcal P$ be a prescription consisting of an arbitrary finite number of circle operations on the initial labels $(I,\rho,B)$. Suppose that
\[
(1,1)\mathsf M_{\mathcal P}
=\left(2-\frac{a+b}{r},\frac ar,\frac br\right).
\]
Then
\[
Q_{\mathcal P,r}(\rho,\sigma)
=\Tr\big[(P_1^{1/2}P_2P_1^{1/2})^r\big]
\]
is a moment of order $\alpha$, with data processing under trace-preserving $2$-positive maps.
\end{theorem}
\begin{proof}
Write $Q=Q_{\mathcal P,r}$. On scalar inputs $x,y$ the column sums of $\mathsf M_{\mathcal P}$ give $Q(x,y)=x^a y^b$ below order one and $Q(x,y)=x^a(x/y)^b$ above order one. Both expressions equal $x^\alpha y^{1-\alpha}$ by~\eqref{eq:circle-degrees}. Direct sums and tensor products pass through every row center, giving the other two laws in~\eqref{intro:mom}. It remains to prove data processing.

Let $\Phi$ be trace preserving and $2$-positive. The column of the mass matrix carrying the identity determines the Schatten exponent in the following contraction. Assign $I,\rho^{-1},\sigma^{-1}$ to the three initial labels in any order, and let $l$ be the position assigned to $I$. On the output space use $I,\Phi(\rho)^{-1},\Phi(\sigma)^{-1}$ in the same order. Write $Y_i,Y_i'$ for the values of entry $i$ on the two spaces. We claim that for every pair of entries of $\mathbf X_n$ and every $Z$,
\begin{equation}\label{eq:identity-count}
\|\Phi(Z)\|_{s;Y_i',Y_j'}\le\|Z\|_{s;Y_i,Y_j},
\qquad
\frac1s=\frac{(\mathsf M_n)_{il}+(\mathsf M_n)_{jl}}2 .
\end{equation}
For $n=0$ this is Lemma~\ref{lem:corners}. Each identity weight contributes $1/2$ to $1/s$ and each inverse weight contributes zero.

Suppose the claim holds for $\mathbf X_{n-1}$. Represent each entry $Y_i$ of $\mathbf X_n$ as the row center of a weight $U_i$. For an earlier entry take the constant weight $U_i=Y_i$ and for the new entry $R_n$ take $U_{n+3}=W_n$. Let $k_i(\zeta)$ be the index in $\mathbf X_{n-1}$ of the label carried by $U_i$ at $\zeta$. Then
\[
\int(\mathsf M_{n-1})_{k_i(\zeta),l}\,dm(\zeta)
=(\mathsf M_n)_{il}.
\]
Indeed, for an earlier entry $k_i$ is constant, while for the new entry the integral is the $l$th component of $\mathbf t_n\mathsf M_{n-1}$.

Use $U_i(\bar\zeta)$ on the left and $U_j(\zeta)$ on the right as matrix weights in the Schatten norm. By~\eqref{eq:reflection-inversion} their column and row centers are $Y_i,Y_j$, respectively. The same holds on the output space. On each arc of the common refinement the induction hypothesis gives a contraction with
\[
\frac1{q(\zeta)}
=\frac{(\mathsf M_{n-1})_{k_i(\bar\zeta),l}
+(\mathsf M_{n-1})_{k_j(\zeta),l}}2 .
\]
Since reflection preserves arc length, the two terms average to $(\mathsf M_n)_{il}$ and $(\mathsf M_n)_{jl}$, respectively. Thus, Lemma~\ref{lem:diskinterpolation} and $\int q(\zeta)^{-1}\,dm(\zeta)=1/s$ determine $s$ in~\eqref{eq:identity-count}.

We now apply~\eqref{eq:identity-count} with $l=2$ above order one and $l=1$ below. Put $p=2r\ge1$, so
\[
Q(\rho,\sigma)^{1/p}=\|P_2^{1/2}P_1^{1/2}\|_p .
\]
Primes on the factors below denote evaluation at $\Phi(\rho),\Phi(\sigma)$.

Suppose first that $\alpha>1$. Congruence by $\rho^{-1/2}$ passes through every row center and sends $(I,\rho,B)$ to $(\rho^{-1},I,\sigma^{-1})$. Thus for $K_j=\rho^{-1/2}P_j\rho^{-1/2}$ we use $l=2$. Since $a=1$,
\[
\frac1s=\frac12\big[(1,1)\mathsf M_{\mathcal P}\big]_2
=\frac{a}{2r}=\frac1p .
\]
Since $\rho^{1/2}K_j\rho^{1/2}=P_j$, polar decomposition gives $K_j^{1/2}\rho^{1/2}=V_jP_j^{1/2}$ with $V_j$ unitary. Then
\[
K_2^{1/2}\rho K_1^{1/2}
=V_2P_2^{1/2}P_1^{1/2}V_1^* .
\]
Applying~\eqref{eq:identity-count} to $Z=\rho$ with left and right weights $K_2,K_1$ gives
\[
Q(\Phi(\rho),\Phi(\sigma))^{1/p}
=\|\Phi(\rho)\|_{p;K_2',K_1'}
\le\|\rho\|_{p;K_2,K_1}
=Q(\rho,\sigma)^{1/p}.
\]

For $0<\alpha<1$ we need the reverse inequality. We use duality to move the weights into the constraint. By~\eqref{eq:reflection-inversion},
\[
R[W]^{-1}=C[W^{-1}]=R[\widetilde W],
\qquad \widetilde W(\zeta)=W(\bar\zeta)^{-1}.
\]
Thus we obtain $P_1^{-1},P_2^{-1}$ by starting with $(I,\rho^{-1},\sigma^{-1})$ and reflecting every partition. This preserves all the length vectors $\mathbf t_n$ and hence the mass matrix. Now $l=1$ and $a+b=1$, so the first column gives the conjugate exponent $p'$,
\[
\frac1s=\frac12\big[(1,1)\mathsf M_{\mathcal P}\big]_1
=\frac12\left(2-\frac1r\right)
=1-\frac1p=\frac1{p'} .
\]
By Schatten duality,
\begin{equation}\label{eq:circle-dual}
Q(\rho,\sigma)^{1/p}
=\max\{|\Tr Z|:\|Z\|_{p';P_1^{-1},P_2^{-1}}\le1\}.
\end{equation}
Indeed, writing $Z=P_1^{1/2}FP_2^{1/2}$ turns the constraint into $\|F\|_{p'}\le1$ and gives $\Tr Z=\Tr(P_2^{1/2}P_1^{1/2}F)$. This also covers $p=1$, when $p'=\infty$.

By~\eqref{eq:identity-count} each feasible $Z$ gives a feasible $\Phi(Z)$ for the output pair. Since $\Tr\Phi(Z)=\Tr Z$, the maximum can only increase. Thus $Q(\Phi(\rho),\Phi(\sigma))\ge Q(\rho,\sigma)$.
\end{proof}

The number of circles entering this construction is arbitrary, although only two of the resulting matrices enter the final trace. In particular, Definition~\ref{def:circles} is recovered by taking two circles whose arcs carry only the initial labels. Theorem~\ref{thm:character} shows that these simpler prescriptions already suffice, upon taking simultaneous pointwise limits, to recover all extreme extensions.

\subsection{Reduction to a trace law}\label{app:regularization}

Here we prove Theorem~\ref{thm:reg}. Let $S$ be admissible with exponent $q$ and scalar weights $\mathbf{w}$ as in~\eqref{eq:abstractS}. To change the direct-sum norm from $\ell_q$ to $\ell_1$, choose a basis decomposing $\mathbf{X}$ into inequivalent irreducible tuples $\mathbf{X}_\lambda$ with multiplicities $m_\lambda$ and put
\begin{equation*}
  \mathbf{X}=\bigoplus_\lambda \mathbf{X}_\lambda\otimes I_{m_\lambda},
       \qquad P(\mathbf{X})=\sum_\lambda m_\lambda S(\mathbf{X}_\lambda).
\end{equation*}
This decomposition is unique up to unitary conjugation by the structure of the $*$-algebra generated by the tuple. Write $r(\mathbf{X})$ for the largest block dimension and $\gamma=1-1/q$. Refining a block of size $d$ replaces an $\ell_q$ norm of at most $d$ entries by their sum, at cost at most $d^\gamma$ by H\"older. Thus $S\le P\le d^\gamma S$ in size $d$. Also $P$ is additive on sums. Each product of irreducible blocks of $\mathbf{T}_1,\ldots,\mathbf{T}_m$ has dimension at most $\prod_j r(\mathbf{T}_j)$. Refining these products gives
\begin{equation}\label{eq:Pbound}
  \prod_j P(\mathbf{T}_j)\le P\Big(\bigotimes_j\mathbf{T}_j\Big)
          \le\prod_j\big(r(\mathbf{T}_j)^\gamma P(\mathbf{T}_j)\big).
\end{equation}

\begin{lemma}\label{lem:tracelimit}
The limit $J(\mathbf{X})=\lim_{n\to\infty}P(\mathbf{X}^{\otimes n})^{1/n}$ exists and satisfies~\eqref{eq:abstractS} with exponent one and weights $\mathbf{w}$. It obeys $S(\mathbf{X})\le J(\mathbf{X})\le d^\gamma S(\mathbf{X})$.
\end{lemma}
\begin{proof}
Superadditivity of $\log P(\mathbf{X}^{\otimes n})$ and the estimates in size $d^n$ give existence and the bounds. On scalar tuples and tuples of identities the values of $J$ follow directly. Setting $\mathbf{T}_j=\mathbf{T}$ for all $j$ in \eqref{eq:Pbound} and taking roots gives
\[
  P(\mathbf{T})\le J(\mathbf{T})\le r(\mathbf{T})^\gamma P(\mathbf{T}) .
\]
We have thus replaced the full Hilbert-space dimension \(d\) by the dimension of the largest irreducible block. The irreducible block dimensions grow at most polynomially, though their multiplicities can grow exponentially.

Indeed the sum of the squared block dimensions, counted without multiplicity, is the dimension of the generated algebra. It is at most
\[
  b_d(n)=\binom{n+d^2-1}{d^2-1},
\]
since this algebra with tensor power $n$ commutes with all permutations of the $n$ factors, and their commutant consists of symmetric tensors of local matrices. Thus $r(\mathbf{X}^{\otimes h})\le\sqrt{b_d(h)}$. Also $J(\mathbf{X}^{\otimes h})=J(\mathbf{X})^h$ by definition, with the zeroth tensor power the scalar unit. For $\mathbf{Y}$ of size $e$ and $0\le h,l\le n$, applying the two comparisons above to $\mathbf{X}^{\otimes h},\mathbf{Y}^{\otimes l}$ gives
\[
 B_n^{-1}\le\frac{P(\mathbf{X}^{\otimes h}\otimes \mathbf{Y}^{\otimes l})}{J(\mathbf{X})^h J(\mathbf{Y})^l}\le B_n,
 \qquad B_n=(b_d(n)b_e(n))^{\gamma/2}.
\]
Taking $h=l=n$ and $n$th roots proves multiplicativity. To obtain additivity, expand $(\mathbf{X}\oplus \mathbf{Y})^{\otimes n}$, sum the bounds for $h+l=n$ with binomial multiplicities and again take $n$th roots.
\end{proof}

We still have to pass from matrix order for $S$ to channel monotonicity for $J$. A channel on tensor powers may have exponentially many Kraus operators. We can remove the multiplicity spaces first, since every input and output is constant on them.

\begin{lemma}\label{lem:carrierchannel}
If a channel takes $\mathbf{X}$ to a positive tuple $\mathbf{Y}$, then $J(\mathbf{X})\le J(\mathbf{Y})$.
\end{lemma}
\begin{proof}
Let $\mathbf{X},\mathbf{Y}$ have sizes $d,e$. At power $n$ write $\mathbf{X}_\lambda,\mathbf{Y}_\nu$ for the irreducible blocks and $m_\lambda,l_\nu$ for their multiplicities. Set
\[
 A_i=\bigoplus_\lambda m_\lambda X_{\lambda,i},\qquad
 B_i=\bigoplus_\nu l_\nu Y_{\nu,i}.
\]
Put $\mathbf{A}=(A_i)_i$ and $\mathbf{B}=(B_i)_i$. Their sizes $a,b$ are at most $b_d(n),b_e(n)$, respectively. Pinch onto the input blocks, insert the states $I_{m_\lambda}/m_\lambda$, apply the tensor power of the channel, pinch onto the output blocks and trace out their multiplicity spaces. This gives a channel $\Psi_n$ from size $a$ to size $b$ sending $A_i$ to $B_i$ for every $i$.

Choose a minimal Kraus representation of the compressed channel such that $\Psi_n(Z)=\sum_{j=1}^N V_jZV_j^*$, with $1\le j\le N\le ab$. Stack the Kraus operators vertically into a column $V$, so that $V^*V=I_a$ and $V$ is an isometry. Let $\mathbf x=(x_1,\dots,x_N),\,x_j\in\mathbb{C}^b$ be a vector in the enlarged space. Since $0\leq V_j A_i V_j^*\leq B_i=\sum_jV_jA_iV_j^*$, Cauchy--Schwarz applied to $\sum_j A_i^{1/2} V_j^* x_j$ gives
\begin{equation}\label{eq:stack}
                V A_i V^*\leq N I_N\otimes B_i .
\end{equation}
Add $\epsilon(I-VV^*)$ on the left and $\epsilon I$ on the right. The left contains $\mathbf{A}$ as a direct summand, and the right stays positive definite at $\epsilon=0$. On positive tuples $S$ is continuous by comparison with nearby scalar multiples. Thus order and~\eqref{eq:abstractS} give $S(\mathbf{A})\le N^{1+1/q}S(\mathbf{B})$ as $\epsilon\downarrow0$. By Lemma~\ref{lem:tracelimit},
\[
 J(\mathbf{X})^n=J(\mathbf{A})\le a^\gamma S(\mathbf{A})
       \le a^\gamma N^{1+1/q} J(\mathbf{B})=a^\gamma N^{1+1/q} J(\mathbf{Y})^n .
\]
Taking $n$th roots removes the polynomial factor.
\end{proof}

\begin{proof}[Proof of Theorem~\ref{thm:reg}]
\MakeLinkTarget*{proof:reg}\label{proof:reg}Merging the flags of $t\mathbf{X}\oplus(1-t)\mathbf{Y}$ gives joint concavity of $J$ by the two lemmas. Along any ray in a positive semidefinite direction a positive concave function is nondecreasing, since a negative secant slope would eventually force negative values. Thus $J$ is a trace law.

Any candidate trace law with the stated bounds lies on
$\mathbf X^{\otimes n}$ between $P(\mathbf X^{\otimes n})$
and its product with $r(\mathbf X^{\otimes n})^\gamma$,
by additivity on blocks. Taking $n$th roots gives uniqueness.

In fact this uniqueness argument uses only unitary invariance,
additivity on direct sums, multiplicativity on tensor products
and the stated bounds. Suppose $S=\|M\|_q$ and put
$K=\Tr M$. Then $K$ has these three algebraic properties
and, by positivity and H\"older's inequality,
\[
  S(\mathbf X)\le K(\mathbf X)
      \le d^{1-1/q}S(\mathbf X).
\]
Applying these bounds to the irreducible blocks of
$\mathbf X^{\otimes n}$ gives
\[
  P(\mathbf X^{\otimes n})
  \le K(\mathbf X)^n
  \le b_d(n)^{\gamma/2}P(\mathbf X^{\otimes n}).
\]
Taking $n$th roots and using Lemma~\ref{lem:tracelimit}
gives $K=J$, including for $q=\infty$.

Conversely, suppose $J=\Tr M$. On each block of dimension
$d_\lambda$, both $S$ and $\|M\|_q$ lie between
$J/d_\lambda$ and $J$. Taking $\ell_q$ norms over the blocks
with multiplicities therefore compares $S(\mathbf X)^n$
and $\|M(\mathbf X)\|_q^n$ within a factor
$\sqrt{b_d(n)}$ in either direction, also for $q=\infty$.
Taking $n$th roots proves~\eqref{eq:change}.
\end{proof}

\noindent\textbf{Remark} (Recovering $S$ from $J$)\textbf{.}
For fixed $q$, the trace law $J$ determines $S$ directly, without a matrix representation. For an irreducible decomposition $\mathbf{T}=\bigoplus_\lambda \mathbf{T}_\lambda\otimes I_{m_\lambda}$, put
\[
 \overline{S}_q(\mathbf{T})=
 \begin{cases}
  \displaystyle\left(\sum_\lambda m_\lambda
       J(\mathbf{T}_\lambda)^q\right)^{1/q}, & 1\le q<\infty,\\[6pt]
  \displaystyle\max_\lambda J(\mathbf{T}_\lambda), & q=\infty.
 \end{cases}
\]
Applying the bounds of Lemma~\ref{lem:tracelimit} on each block and taking the $\ell_q$ norm with multiplicities gives
\[
 S(\mathbf{T})\le \overline{S}_q(\mathbf{T})
 \le r(\mathbf{T})^\gamma S(\mathbf{T}).
\]
For $\mathbf{X}$ of size $d$, multiplicativity of $S$ and the bound $r(\mathbf{X}^{\otimes n})\le\sqrt{b_d(n)}$ therefore give 
\[
 S(\mathbf{X})\le \overline{S}_q(\mathbf{X}^{\otimes n})^{1/n}
 \le b_d(n)^{\gamma/(2n)} S(\mathbf{X}).
\]
Since $b_d(n)$ grows at most polynomially in $n$, it follows that
\[
 S(\mathbf{X})=\lim_{n\to\infty}\overline{S}_q(\mathbf{X}^{\otimes n})^{1/n}.
\]

\subsection{Small arcs and scalar resonance}\label{app:smallarcs}\label{rigidity}

Let $H(\mathbf{X})$ be a circle metric with labels $I,X_1,\ldots,X_k$, where $\mathbf{X}=(X_1,\ldots,X_k)$. Write $u_i$ for the mass of $X_i$ and put $r=\sum_{i=1}^k u_i$. For a single variable $A$ we have $H(A)=A^r$. As $r\downarrow0$, the center tends to $I$, but $r^{-1}\log H(A)=\log A$. We seek estimates that remain uniform as the input arcs shrink.

\begin{lemma}[Stability of circle metrics]\label{lem:circle-stability}
If $e^{-b_i}X_i\leq Y_i\leq e^{b_i}X_i$ for each $i$, then
\begin{equation}\label{eq:circle-order}
 e^{-\delta}H(\mathbf{X})\leq H(\mathbf{Y})\leq e^\delta H(\mathbf{X}),\qquad
 \|\log H(\mathbf{Y})-\log H(\mathbf{X})\|\leq\delta,\qquad
 \delta=\sum_i u_i b_i .
\end{equation}
\end{lemma}
\begin{proof}
If $e^{-b}W\leq W'\leq e^bW$, the scalar multiplier law~\eqref{eq:scalar-multiplier} and monotonicity of the row minimum in~\eqref{short} give
\[
 e^{-\delta}R[W]=R[e^{-b}W]\leq R[W']\leq R[e^bW]=e^\delta R[W],
 \qquad \delta=\int b\,dm .
\]
This proves~\eqref{eq:integrated-order}. For a finite partition take $b=b_i$ on the arcs carrying $X_i$ and zero on the identity arcs. The norm bound follows by operator monotonicity of $\log$ since $\log(e^{\pm\delta}H(\mathbf{X}))=\log H(\mathbf{X})\pm\delta I$.

Now suppose $H_n\to H$ simultaneously, where each $H_n$ comes from a finite partition with masses $u_i^{(n)}$. Let $\mathbf{x}^{(i)}$ be the scalar tuple with $i$th entry $e$ and all other entries one. Then $u_i^{(n)}=\log H_n(\mathbf{x}^{(i)})\to\log H(\mathbf{x}^{(i)})=u_i$. Hence $\delta_n=\sum_i u_i^{(n)}b_i\to\delta$, so~\eqref{eq:circle-order} passes to the limit.
\end{proof}

\begin{corollary}[Compactness]\label{cor:circle-compactness}
For fixed $k$ the family of circle metrics is compact for locally uniform convergence in each size. Every circle metric is a limit of centers of finite partitions with exactly its masses. The family of normalized logarithms $r^{-1}\log H$, $r>0$, is precompact in the same topology.
\end{corollary}
\begin{proof}
Fix a size and restrict $\mathbf{X},\mathbf{Y}$ to the box $e^{-L}I\leq X_i,Y_i\leq e^LI$. For $\epsilon=\max_i\|X_i-Y_i\|$ we have $Y_i\leq X_i+\epsilon I\leq(1+e^L\epsilon)X_i$ and likewise with $\mathbf{X},\mathbf{Y}$ interchanged. Comparing $\mathbf{X}$ with the identity tuple and with $\mathbf{Y}$ in~\eqref{eq:circle-order} gives
\[
 \|\log H(\mathbf{X})\|\leq rL,\qquad
 \|\log H(\mathbf{Y})-\log H(\mathbf{X})\|\leq r\log(1+e^L\epsilon).
\]
These estimates give uniform boundedness and equicontinuity even after division by $r>0$. Arzel\`a--Ascoli and a diagonal argument over sizes and integers $L\geq1$ give precompactness of both families. By equicontinuity, pointwise convergence is locally uniform in each size, so the circle metrics form the compact closure of the centers of finite partitions.

To match the limiting masses, transfer pieces of arcs from labels in excess to those in deficit, including the identity. Since the masses converge, the total length $\eta$ reassigned tends to zero. On this box we may take $b=2L$ on the reassigned arcs and zero elsewhere in~\eqref{eq:integrated-order}. The logarithm of the center changes by at most $2L\eta$, leaving the limit unchanged.
\end{proof}

\begin{lemma}\label{class:analytic}
Circle metrics and locally uniform limits of $r^{-1}\log H$ are real analytic in every size.
\end{lemma}
\begin{proof}
We use the column minimum~\eqref{short}. Reflection of the boundary labels then gives the row convention. Embed the constant columns in $H^2$ by $J$, let $P=I-JJ^*$ and let $T$ be multiplication by the boundary weight $W$ compressed to $H^2$. The minimizing column with value $x$ at zero is $g=Jx-D^{-1}PTJx$, where $D=PTP|_{\operatorname{ran}P}$. Indeed $PTg=0$ is precisely orthogonality to the variations. Thus
\[
                     H=J^*TJ-J^*TPD^{-1}PTJ .
\]

Allow the labels to be strictly accretive matrices, so their Hermitian parts are positive definite. Locally $\re W\geq mI$ and $\|W-I\|\le K$ for some $0<m\le1$ and $K<\infty$, independently of the arcs. Both $D$ and $D^*$ are bounded below by $m$, so $D$ is invertible with $\|D^{-1}\|\le1/m$. The formula for $H$ is holomorphic in the labels. We still have $PTg=0$, so $x^*Hx=\ip{g}{Tg}$ and $\re H\geq mI$ since $\|g\|\ge\|x\|$.

The support of $W-I$ has mass at most $r$. Integrating on constants and estimating the off-diagonal blocks by Cauchy--Schwarz give
\[
 \|J^*(T-I)J\|\le rK,\qquad
 \|PTJ\|,\ \|J^*TP\|\le\sqrt r K,\qquad
 \|H-I\|\le r(K+K^2/m).
\]
For the principal logarithm the resolvent formula now gives
\[
 \|\log H\|\le \|H-I\|\int_0^\infty\frac{dt}{(m+t)(1+t)} .
\]
Thus even after division by $r$ we have local boundedness on the complex domain. Montel's theorem supplies holomorphic subsequential limits there, agreeing on positive tuples with the given limits. The same argument applies to metrics already obtained as limits, since we can approximate each one with its masses fixed.
\end{proof}

In Section~\ref{finish} we obtain an analytic matrix function $D(\mathbf{E})$ commuting with $C(\mathbf{E})$. Commutation alone says little about the restriction of $C(\mathbf{E})$ to a multiple eigenspace of $D(\mathbf{E})$. We can probe that eigenspace by adjoining a scalar block at the same eigenvalue and varying the off-diagonal entries of the inputs. For $C$ we need only continuity.

\begin{theorem}[Scalar resonance]\label{class:rigid}
Let $C(\mathbf{E}),D(\mathbf{E})$ be commuting continuous matrix functions of positive tuples $\mathbf{E}=(A_i)_i$ in all sizes, preserving size and direct sums. Suppose $D$ is real analytic, unitarily covariant and diagonalizable with positive spectrum. If $C(x,\ldots,x)=x^\kappa$ and $D(x,\ldots,x)=x^s$ for all $x>0$, where $\kappa\in\R$ and $s>0$, then on the positive-spectrum branch
\begin{equation}\label{concl}
                         C(\mathbf{E})=D(\mathbf{E})^{\kappa/s}.
\end{equation}
\end{theorem}
\begin{proof}
For a tuple of size $d$, a scalar $a>0$ and $w\in\C^d$, put
\begin{equation}
 \mathbf{E}_t=\left(\begin{pmatrix} A_i&tw\\tw^*&a\end{pmatrix}\right)_i,
 \qquad D_t=D(\mathbf{E}_t),\quad C_t=C(\mathbf{E}_t),\quad
 \Phi(\mathbf{E},a)w=(D'_0)_{12}.
\end{equation}
The derivative is real linear in $w$. Covariance under $\diag(e^{\ii\theta}I_d,1)$ makes it complex linear, and $\Phi$ depends real analytically on $(\mathbf{E},a)$. On common inputs $D(A,\ldots,A)=A^s$ by diagonalization. Hence $\Phi((I,\ldots,I),1)=sI_d$.

We need $\Phi(\mathbf{E},\lambda^{1/s})$ to be invertible at every eigenvalue $\lambda$ of $D(\mathbf{E})$. This holds on a dense set. Indeed put $f(\mathbf{E},\lambda)=\det\Phi(\mathbf{E},\lambda^{1/s})$. The product of $f(\mathbf{E},\lambda)$ over the eigenvalues with multiplicity is real analytic even through collisions. By diagonalization it is the determinant of
\[
 \frac{1}{2\pi\ii}\oint f(\mathbf{E},z)(zI-D(\mathbf{E}))^{-1}\,dz ,
\]
using local holomorphic extensions and disjoint circles about the distinct eigenvalues, kept fixed for nearby tuples. The product is nonzero at the identity, so its zero set has empty interior by connectedness.

For such an $\mathbf{E}$ fix $\lambda$, take $a=\lambda^{1/s}$ and let $P$ be the possibly oblique spectral projection at $\lambda$. Since $D_0=D(\mathbf{E})\oplus\lambda$, we have $P[D_0,C_t]_{12}=0$. Subtracting this from $P[D_t,C_t]_{12}=0$ gives
\[
 0=\lim_{t\to0}P\left[\frac{D_t-D_0}{t},C_t\right]_{12}
   =P(a^\kappa I-C(\mathbf{E}))\Phi(\mathbf{E},a)w .
\]
Only continuity of $C$ enters this limit. Varying $w$ gives $PC(\mathbf{E})=\lambda^{\kappa/s}P$. Summing over the distinct eigenvalues proves~\eqref{concl} on the dense set, and continuity gives it everywhere.
\end{proof}

\section{Approximate matrix units on tensor powers}\label{app:units}

The last estimate in~\eqref{eq:units} is the difficulty in Lemma~\ref{lem:units}. An exact matrix unit between eigenvectors of the signal can have exponentially large norm after conjugation by the inverse square root of the reference. We single out one line in each irreducible summand of the tensor power. Fourier coefficients of rotations let us move from this line to the required eigenvectors, preserving the ratio of signal eigenvalues exactly. Only the projection onto the line will need to be approximated. All matrix norms in this appendix are operator norms.

\subsection{Compression and the choice of eigenvectors}\label{units:compression}

Choose an eigenbasis of $\rho$ with eigenvalues $r_1\ge\cdots\ge r_d>0$ and write $r^\eta=\prod_t r_t^{\eta_t}$. We recall the decomposition by highest weights~\cite{Fulton:1991representation} in a form that makes the symmetry of equal-height columns explicit.

\begin{lemma}\label{units:decomposition}
On $(\C^d)^{\otimes n}$ there is an orthogonal decomposition in which, simultaneously for all positive definite $Z$,
\[
 Z^{\otimes n}=\bigoplus_\lambda \pi_\lambda(Z)\otimes I_{m_\lambda},
 \qquad
 \lambda_1\ge\cdots\ge\lambda_d\ge0,\quad\sum_t\lambda_t=n .
\]
The labels $\lambda$ are integral and $m_\lambda\le n!/\prod_t\lambda_t!$. On the space $V_\lambda$ carrying $\pi_\lambda$ there is an isometry $J_\lambda$ intertwining $\pi_\lambda$ with the product action $\Pi_\lambda$ on
\begin{equation}\label{units:columns}
 W_\lambda=\bigotimes_{t=1}^d(\bigwedge^t\C^d)^{\otimes c_t(\lambda)},
 \qquad c_t(\lambda)=\lambda_t-\lambda_{t+1},\quad\lambda_{d+1}=0 .
\end{equation}
\end{lemma}
\begin{proof}
Write $e_{ij}$ for the sum over all sites of the matrix unit $E_{ij}$ acting at one site. These operators are closed under adjoints, so we may decompose their action orthogonally into irreducibles. This also decomposes $Z^{\otimes n}$ by exponentiating the sum of the copies of $\log Z$.

The $e_{tt}$ commute and their joint eigenvalues $\eta$ count occurrences of the letters in a tensor word. In each irreducible take a unit vector $v$ of weight $\lambda$ minimizing $\sum_t t\lambda_t$. The operators $e_{ij}$ with $i<j$ kill $v$, since they strictly decrease this sum. The relation $[e_{ij},e_{ji}]=e_{ii}-e_{jj}$ now gives $\|e_{ji}v\|^2=\lambda_i-\lambda_j$ for $i<j$, proving the ordering of $\lambda$.

All words in the generators applied to $v$ span its irreducible summand. Interchanging consecutive generators introduces a commutator, hence a linear combination of shorter words. Induction on length and then on the number of inversions lets us put the lower triangular generators first, then the diagonal and finally the upper triangular generators, fixing an order within each group. Only ordered monomials in the strictly lower triangular generators are needed to span.

Reordering inside an inner product shows that the Gram matrix of these spanning vectors is determined by $\lambda$. The strictly upper triangular generators kill the right vector, the strictly lower triangular ones kill the left covector and the diagonal operators give the specified weights. Equal Gram matrices give the same linear relations, so matching the spanning vectors for equal $\lambda$ defines an isometry. The same computation with one extra generator inserted shows that the isometry intertwines the actions. The highest vectors of these summands are orthogonal in the original weight space, of dimension $n!/\prod_t\lambda_t!$, giving the stated bound on multiplicity.

In~\eqref{units:columns} take the product of the unit vectors $e_1\wedge\cdots\wedge e_t$ in the respective factors. This vector has weight $\lambda$ and is killed by the same upper triangular generators. The Gram matrix argument identifies the subspace generated from it isometrically with $V_\lambda$ and gives $J_\lambda$. Taking adjoints and applying functional calculus gives, for $Z>0$ and $s\in\R$,
\[
 \pi_\lambda(Z)^sJ_\lambda^*=J_\lambda^*\Pi_\lambda(Z)^s .
\]
\end{proof}

Call a factor $\bigwedge^t\C^d$ in~\eqref{units:columns} a column of height $t$, and $e_1\wedge\cdots\wedge e_t$ its top vector. Denote the product of the top vectors by $o_\lambda$. Permutations of equal-height columns fix $o_\lambda$ and commute with the generators. Hence they fix every vector in $J_\lambda V_\lambda$.

For each height $t$, the column basis is indexed by the $\binom dt$ subsets of size $t$. We need only record how often each subset occurs. The normalized sum of all basis tensors with the same counts is called an \emph{occupation vector}. Products of these vectors over the heights form an orthonormal basis of the space fixed by the permutations. There are at most $(n+1)^{2^d}$ such products, since each count lies between zero and $n$.

Measure the shape $\lambda$ and discard its multiplicity space. Measuring the shape again and restoring the maximally mixed state on that space reverses the channel on our pair. With at most $(n+1)^d$ shapes, the compressed states
\[
 \rho_c=\bigoplus_\lambda m_\lambda\pi_\lambda(\rho),\qquad
 \sigma_c=\bigoplus_\lambda m_\lambda\pi_\lambda(\sigma)
\]
have dimension $N\le(n+1)^D$, where $D=d+2^d$. In each block choose an orthonormal basis of joint eigenvectors of all the $e_{tt}$, even when $\rho$ has repeated eigenvalues. A basis vector $|i\rangle$ of shape $\lambda$ and weight $\eta$ has eigenvalue $a_i=m_\lambda r^\eta$ for $\rho_c$. Put
\[
 g=g_n,\qquad k=\min\{n,\sqrt{ng}\},\qquad \kappa=\lambda_{\min}(\sigma)^{-d/2}.
\]
If $g\ge n$ we retain every vector and take the exact matrix units. Since $\lambda_{\min}(\sigma)^nI\leq\sigma_c\leq I$, their norms after conjugation by $\sigma_c^{-1/2}$ are at most $\kappa^n$.

Henceforth $g<n$, so $g\le k=\sqrt{ng}<n$. Retain precisely the vectors with $a_i\ge e^{-g}$. Their projection $P$ satisfies $\Tr((I-P)\rho_c)\le Ne^{-g}\le p_n\delta_n/(n+1)^{D+2}$. The following estimates are uniform even when consecutive eigenvalues of $\rho$ are arbitrarily close.

\begin{lemma}\label{units:typical}
Suppose $g<n$. If $a_i\ge e^{-g}$ and $|i\rangle$ has shape $\lambda$, then
\[
 \|\lambda-nr\|_1\le 2k,\qquad
 |\log m_\lambda-nH(r)|\le (1+2\sqrt d)k,
\]
where $H$ is Shannon entropy. In any occupation product occurring in $J_\lambda|i\rangle$, let $m$ of the $M=c_t(\lambda)$ columns of height $t$ differ from the top vector. Then $Mm\le 2k^2$.
\end{lemma}
\begin{proof}
The largest eigenvalue of $\Pi_\lambda(\rho)$ is $r^\lambda$, attained at $o_\lambda$. Put $\mathbf{q}=\lambda/n$. The multiplicity bound and the multinomial theorem give
\[
 e^{-g}\le a_i\le m_\lambda r^\lambda
       \le \frac{n!}{\prod_s\lambda_s!}r^\lambda
       \le e^{-nD_1(\mathbf{q},r)}.
\]
Indeed, the multinomial probability at parameter $\mathbf{q}$ is at most one. Here $D_1(\mathbf{q},r)$ denotes classical relative entropy with zero terms omitted. Jensen's inequality gives
\[
  \|\sqrt{\mathbf{q}}-\sqrt r\|_2^2
  \le -2\log\sum_s\sqrt{q_s r_s}\le D_1(\mathbf{q},r)\le g/n.
\]
Cauchy--Schwarz applied to $(\sqrt{q_s}-\sqrt{r_s})(\sqrt{q_s}+\sqrt{r_s})$ gives the bound on $\|\lambda-nr\|_1$. Also $nH(\mathbf{q})-g\le\log m_\lambda\le nH(\mathbf{q})$ by the same multinomial estimate. The derivative of $x\mapsto -x^2\log x^2$ has absolute value at most two on $[0,1]$ after extension at zero. Thus
\[
 n|H(\mathbf{q})-H(r)|\le 2n\|\sqrt{\mathbf{q}}-\sqrt r\|_1\le 2\sqrt d\,k .
\]

The column estimate is immediate if $M=0$ or $t=d$. Otherwise let $r'$ interchange $r_t,r_{t+1}$. Every occupation product in the expansion has weight $\eta$, since $J_\lambda$ intertwines the diagonal generators. Replacing the top subset of height $t$ by any other subset changes its eigenvalue by a factor at most $r_{t+1}/r_t$. At the other heights the factors are at most one. Since $(r')^\lambda/r^\lambda=(r_{t+1}/r_t)^M$, the same multinomial bound gives
\[
 e^{-g}\le a_i\le m_\lambda r^\lambda (r_{t+1}/r_t)^m
 \le \exp\{-n[(1-m/M)D_1(\mathbf{q},r)+(m/M)D_1(\mathbf{q},r')]\}.
\]
Now $r'_t\le r'_{t+1}$, so
\[
 \|\mathbf{q}-r'\|_1\ge (q_t-q_{t+1})-(r'_t-r'_{t+1})\ge M/n .
\]
By Pinsker's inequality $D_1(\mathbf{q},r')\ge M^2/(2n^2)$. Keeping just this term gives $g\ge mM/(2n)$, even if $r_t=r_{t+1}$.
\end{proof}

\subsection{Rotations and projection onto the top line}\label{units:move}

Consider one height with $M>0$ columns. Number the basis vectors of a column from $0$ to $b-1$, with $b=\binom dt$ and $e_0$ the top vector. Write $|\nu\rangle$ for the occupation vector with counts $\nu=(\nu_0,\ldots,\nu_{b-1})$. To produce it, we rotate all $M$ columns by the same amount, chosen so that the desired counts are the mean counts. We then extract just one Fourier coefficient. To control the effect on the reference, observe that
\[
 \kappa^{-1}I\le(\bigwedge^t\sigma)^{1/2}\le I ,
\]
since the eigenvalues of $\bigwedge^t\sigma$ are products of $t\le d$ eigenvalues of $\sigma$.

\begin{lemma}\label{units:rotation}
There is a map $U_\nu$ on the $M$ columns taking $e_0^{\otimes M}$ to $|\nu\rangle$ and changing the counts of every basis tensor by $\nu-(M,0,\ldots,0)$ whenever its image is nonzero. Its norm is at most $(M+1)^{b/2}$. For $B=(\bigwedge^t\sigma)^{\otimes M}$ and $m=M-\nu_0$ we have, for either sign,
\[
  \|B^{\pm1/2}U_\nu B^{\mp1/2}\|
       \le (M+1)^{b/2}\exp(\kappa\sqrt{2Mm}).
\]
\end{lemma}
\begin{proof}
Let $z=\sum_l\sqrt{\nu_l/M}\,e_l$. The coefficient $a$ of $|\nu\rangle$ in $z^{\otimes M}$ is positive. Its square is the multinomial probability of $\nu$ at parameter $\nu/M$, and this is a largest atom. Indeed, from any other counts $\xi$ of positive probability we can transfer a unit from a surplus coordinate $j$ to a deficient coordinate $l$. The probability increases by the factor $\xi_j\nu_l/((\xi_l+1)\nu_j)>1$. Thus $a^{-1}\le(M+1)^{b/2}$.

Take the plane rotation $V$ sending $e_0$ to $z$, with $V=I$ when $m=0$. Then $\|V-I\|^2=2-2\sqrt{1-m/M}\le2m/M$. With $D_\theta=\diag(e^{\ii\theta_l})$ and normalized Haar measure on the $b$-torus, put
\[
 U_\nu=a^{-1}\int e^{-\ii(\nu\cdot\theta-M\theta_0)}
            (D_\theta V D_\theta^*)^{\otimes M}\,d\theta .
\]
For input and output counts $\xi,\xi'$ the integrand has frequency $\xi'-\xi-\nu+(M,0,\ldots,0)$. Thus the integral retains only entries with the prescribed change of counts. In particular, on $e_0^{\otimes M}$ the integral before division by $a$ yields $a|\nu\rangle$. The ordinary norm bound follows from unitarity. After either similarity with $(\bigwedge^t\sigma)^{1/2}$ each rotated factor has norm at most $1+\kappa\|V-I\|\le1+\kappa\sqrt{2m/M}$, since the similarity fixes the identity. Taking the $M$th power gives the claim.
\end{proof}

For a retained $|i\rangle$ write $J_\lambda|i\rangle$ in the basis of occupation products. Replace each product by the tensor product of the corresponding maps $U_\nu$, keeping its coefficient, and denote the resulting sum by $R_i$. The rotations need not preserve $J_\lambda V_\lambda$. We project back by setting $S_i=J_\lambda^*R_i\colon W_\lambda\to V_\lambda$. Then
\begin{equation}\label{units:shift}
 S_i o_\lambda=|i\rangle,\qquad
 \pi_\lambda(\rho)S_i=\frac{r^\eta}{r^\lambda}S_i\Pi_\lambda(\rho).
\end{equation}
Indeed $R_i o_\lambda=J_\lambda|i\rangle$. Every term of $R_i$ changes the total letter counts by $\eta-\lambda$ on the entire space, so $\Pi_\lambda(\rho)R_i=(r^\eta/r^\lambda)R_i\Pi_\lambda(\rho)$. Applying $J_\lambda^*$ gives~\eqref{units:shift}.

The sum of absolute coefficients is at most $(n+1)^{2^d/2}$ by Cauchy--Schwarz. The product of the ordinary norm bounds in Lemma~\ref{units:rotation} is at most the same number. After conjugation each height contributes an additional factor at most $\exp(\kappa\sqrt{2Mm})\le\exp(2\kappa k)$ by Lemma~\ref{units:typical}. Using the intertwining property of $J_\lambda^*$ gives
\begin{equation}\label{units:bounds}
 \|S_i\|\le (n+1)^{2^d},\qquad
 \|\pi_\lambda(\sigma)^{\pm1/2}S_i\Pi_\lambda(\sigma)^{\mp1/2}\|
       \le (n+1)^{2^d}e^{2d\kappa k}.
\end{equation}
We will use both signs because $S_i^*$ occurs at the input and $S_j$ at the output.

On $W_\lambda$ let $H_\lambda$ count the columns differing from the top vector. It is the sum, over the columns, of the projections onto the orthogonal complements of their top vectors, each tensored with identities elsewhere. Thus $H_\lambda$ commutes with $\Pi_\lambda(\rho)$, has nonnegative integer eigenvalues and has kernel $\C o_\lambda$. The average of $e^{\ii tH_\lambda}$ over the circle projects onto this line. For the reference estimate we need to use only small $t$. A scalar spectral factor will allow us to discard the rest of the circle with very little error.

\begin{lemma}\label{units:arc}
There is a function $Q$ of $H_\lambda$ such that
\begin{equation}
 \big\|Q(H_\lambda)-|o_\lambda\rangle\langle o_\lambda|\big\|
 \le e^{-4g},\qquad
 \|\Pi_\lambda(\sigma)^{-1/2}Q(H_\lambda)\Pi_\lambda(\sigma)^{1/2}\|
 \le e^{(4+\pi\kappa)k}.
\end{equation}
\end{lemma}
\begin{proof}
Put $s=\sqrt{g/n}$ and let $I$ be the arc $|t|\le\pi s$. We have $0<s<1$. Apply Lemma~\ref{lem:boundaryfactors} to the weight $e^{2\ell}$, with $\ell$ given below, to obtain a bounded analytic scalar $G_c$ with bounded analytic inverse and almost everywhere
\begin{equation}
 \log |G_c(e^{\ii t})|=\ell(t)=
 \begin{cases}
 4g(1-s)/s &\text{on } I,\\
 -4g &\text{off } I .
 \end{cases}
\end{equation}
The right hand side has mean zero. Since $\log|G_c|$ is bounded and harmonic in the disk, we may choose the phase so that $G_c(0)=1$. Set
\[
 Q(H_\lambda)=\int_I G_c(e^{\ii t})e^{\ii t H_\lambda}\,\frac{dt}{2\pi}.
\]
Over the whole circle this integral is exactly the kernel projection, since the mean of $G_c(z)z^j$ vanishes for each integer $j>0$. The omitted integral has norm at most $e^{-4g}$. We need neither positivity of $Q(H_\lambda)$ nor an estimate on this error after conjugation.

Conjugate the integral over $I$ directly. The matrix $K=\Pi_\lambda(\sigma)^{-1/2}H_\lambda\Pi_\lambda(\sigma)^{1/2}$ is a sum of at most $n$ terms, each acting on a single column and of norm at most $\kappa$. The power series gives $\|\exp(\ii tK)\|\le\exp(|t|\|K\|)$ even when $K$ is nonnormal. The conjugated integral therefore has norm at most $\exp(4g/s+\pi s\kappa n)=\exp((4+\pi\kappa)k)$.
\end{proof}

\begin{proof}[Proof of Lemma~\ref{lem:units}]
\MakeLinkTarget*{proof:units}\label{proof:units}For retained vectors $|i\rangle,|j\rangle$ of shapes $\lambda,\mu$ and weights $\eta,\zeta$, match as many columns of equal height as possible. By Lemma~\ref{units:typical} the number of unmatched columns is $\sum_t|c_t(\lambda)-c_t(\mu)|\le2\|\lambda-\mu\|_1\le8k$. Reorder the factors to put the common columns first and let $u_\lambda,u_\mu$ be the products of the top vectors in the remaining columns, allowing empty products. The map
\[
 T=I_{\rm common}\otimes |u_\mu\rangle\langle u_\lambda|
       \colon W_\lambda\longrightarrow W_\mu
\]
takes $o_\lambda$ to $o_\mu$. The common factors cancel, giving
\[
 \Pi_\mu(\rho)T=\frac{r^\mu}{r^\lambda}T\Pi_\lambda(\rho),\qquad
 \|\Pi_\mu(\sigma)^{-1/2}T\Pi_\lambda(\sigma)^{1/2}\|
       \le\kappa^{8k}.
\]
Indeed each unmatched column contributes at most $\kappa$ from an exterior power of $\sigma^{1/2}$ or $\sigma^{-1/2}$.

On the block of $i$ define
\[
                    M_{ji}=S_j T Q(H_\lambda) S_i^*
\]
and extend by zero on the other blocks. Replacing $Q(H_\lambda)$ by the top projection gives $|j\rangle\langle i|$ exactly. The error by~\eqref{units:bounds} and Lemma~\ref{units:arc} is at most $(n+1)^{2\cdot 2^d}e^{-4g}\le e^{-3g}$.

Taking the adjoint in~\eqref{units:shift} gives $\Pi_\lambda(\rho)S_i^*=(r^\lambda/r^\eta)S_i^*\pi_\lambda(\rho)$. Since $Q(H_\lambda)$ commutes with $\Pi_\lambda(\rho)$, the ratios for the four factors multiply to
\[
 \frac{m_\mu}{m_\lambda}\,
 \frac{r^\zeta}{r^\mu}\,\frac{r^\mu}{r^\lambda}\,
 \frac{r^\lambda}{r^\eta}=\frac{a_j}{a_i}
\]
after including the multiplicities. This proves $\rho_c M_{ji}=(a_j/a_i)M_{ji}\rho_c$ on the whole compressed space, including the discarded eigenvectors.

For the reference the multiplicity factor is $\sqrt{m_\lambda/m_\mu}\le e^{(1+2\sqrt d)k}$ by Lemma~\ref{units:typical}. Use the minus sign in~\eqref{units:bounds} for $S_j$ and take the adjoint of the expression with the plus sign for $S_i$. Multiplying the four bounds gives
\[
 \|\sigma_c^{-1/2}M_{ji}\sigma_c^{1/2}\|
 \le e^{(1+2\sqrt d)k}(n+1)^{2\cdot 2^d}e^{4d\kappa k}\kappa^{8k}e^{(4+\pi\kappa)k}.
\]
Since $2\cdot 2^d\log(n+1)\le g\le k$, the bound in~\eqref{eq:units} holds with exponent $C_M k$, where
\[
 C_M=(4d+\pi)\kappa+8\log\kappa+6+2\sqrt d .
\]
This also covers the exact matrix units when $g\ge n$.
\end{proof}

\section{A unique law for relative entropy}\label{app:law}

Theorem~\ref{thm:one} describes every member of $\mathcal D_1$ by a limit of circle constructions. If two such limits agree, what do the constructions have in common? In Appendix~\ref{law:derivative} we recover a probability law from the divergence alone. A draw from this law is a matrix-valued function of the two inputs. The derivative in the reference determines its average, and the same derivative on tensor products determines all its mixed moments.

For positive definite $A,B$ of arbitrary traces let $w(A,B)$ be a finite product of factors $A^{\ii t}$ or $B^{\ii t}$ with real parameters. Use the same word in every dimension and on every pair. Let $\Omega$ be the simultaneous pointwise closure of the functions
\[
                        \omega_w(A,B)=w(A,B)A w(A,B)^* .
\]
This is a compact space in the product of the unitary orbits of $A$ indexed by the pairs $(A,B)$. Each $\omega\in\Omega$ respects direct sums and tensor products. Also $\omega(aA,bB)=a\omega(A,B)$ for positive scalars $a,b$, since the scalar phases in a word cancel.

For a regular Borel probability measure $\mu$ on $\Omega$ write
\[
 T_\mu(A,B)=B^{-1/2}\left(\int_\Omega \omega(A,B)\,d\mu(\omega)\right)B^{-1/2}.
\]
We call $\mu$ admissible if for every pair $A,B$ and every channel $\Phi$ with $\Phi(A)=A$,
\begin{equation}\label{law:fixed}
             \Tr T_\mu(A,B)\big(\Phi(B)-B\big)\ge0 .
\end{equation}
These inequalities are linear in the measure. Each uses only channels that leave the first input fixed. We take gradients in the real trace inner product, so that for Hermitian $H$,
\[
  \left.\frac{d}{dt}\delta_D(A,B+tH)\right|_{t=0}
     =\Tr\big((\nabla_B\delta_D(A,B))H\big).
\]

\begin{theorem}\label{thm:law}
The admissible laws on $\Omega$ with the weak-star topology and $\mathcal D_1$ with pointwise convergence are affinely homeomorphic. With the extension~\eqref{eq:delta}, the correspondence is given by
\begin{align}
  T_\mu(A,B)&=-\nabla_B\delta_D(A,B),\label{law:grad}\\
  \delta_D(A,B)&=-\int_0^1\Tr T_\mu(A,A+t(B-A))(B-A)\,dt .\label{law:rec}
\end{align}
\end{theorem}

We \hyperref[proof:law]{complete the proof} in Appendix~\ref{law:processing} by recovering $D$ from $\mu$. The constraint~\eqref{law:fixed} is on the average. The theorem leaves open whether every relative entropy admits a unique probability decomposition over the extreme points of $\mathcal D_1$.

\subsection{The reference derivative and its tensor moments}\label{law:derivative}

To control the factor $1/v$ in~\eqref{eq:onecenter} even for arbitrarily short reference arcs, we first factor the weight with the reference replaced by the signal.

\begin{lemma}\label{law:regularity}
For every $D\in\mathcal D_1$ and fixed $A>0$, the function $\delta_D(A,\cdot)$ extends holomorphically to $\re B>0$. In each size the extensions are locally bounded there, uniformly in $D$ and in $A$ on compact subsets of the positive definite cone.
\end{lemma}
\begin{proof}
Reflect the partition so that $P(A,B)$ is a column center, and let $E$ be the arcs carrying $B$. With $B$ replaced by $A$, write the weight as $W=G_c^*G_c$. Then $G_c(0)^*G_c(0)=A^s$, so $U=G_c(0)A^{-s/2}$ is unitary. For $B>0$, let $H(B)$ be the column center of
\[
            I+\mathbf1_E(G_c^{-1})^*(B-A)G_c^{-1}.
\]
Changing variables $f\mapsto G_c f$ in~\eqref{short} gives
\[
  A^{-s/2}P(A,B)A^{-s/2}=U^*H(B)U .
\]
On $E$ the matrix $V=A^{1/2}G_c^{-1}$ is unitary almost everywhere and the new weight is $V^*A^{-1/2}BA^{-1/2}V$. For $\re B>0$ this gives a local norm bound and a strictly positive lower bound on the Hermitian part, uniform over the partitions and for $A$ in a compact positive box.

Keep $G_c$ fixed and define $H(B)$ on this complex domain by the Schur complement in the proof of Lemma~\ref{class:analytic}. The weight depends affinely on $B$ and differs from $I$ only on a set of mass $v$. Both off-diagonal blocks have norm $O(\sqrt v)$ and the constant block differs from $I$ by $O(v)$. Thus $H(B)-I=O(v)$ and its principal logarithm is holomorphic of norm $O(v)$, with locally uniform bounds as above. For $B>0$, passing from $(A/\Tr A,B/\Tr B)$ to $(A,B)$ multiplies the matrix inside the logarithm in~\eqref{eq:onecenter} by $(\Tr B/\Tr A)^v$ by the scalar multiplier law. Thus the extension~\eqref{eq:delta} of this circle is
\[
              -v^{-1}\Tr A U^*\log H(B)U .
\]

Take a sequence of circles converging to $D$ by Theorem~\ref{thm:one} and compact metrizability. For fixed $A$, Montel's theorem gives holomorphic subsequential limits with the same bounds. They agree on the positive definite matrices, an open set in a real form of the complex matrix space. Holomorphic uniqueness gives local uniform convergence on the whole domain, and Cauchy's formula gives convergence of the derivatives.
\end{proof}

One also has an explicit quadratic remainder. Write $J(B)=\log(A^{-s/2}P(A,B)A^{-s/2})$ for a single circle and $K(C)=-J(C^{-1})$. In $K$ the matrix inside the logarithm is $A^{s/2}P(A,C^{-1})^{-1}A^{s/2}$. The inverse center has labels $I,A^{-1},C$ by Lemma~\ref{lem:boundaryfactors}. Thus both $J$ and $K$ are increasing and concave by the variational formula and operator monotonicity and concavity of $\log$. For $-B\leq H\leq B$ and $|t|<1$,
\[
 (B+tH)^{-1}\leq B^{-1}-tB^{-1}HB^{-1}+\frac{t^2}{1-|t|}B^{-1}.
\]
We have $K'(B^{-1})[B^{-1}HB^{-1}]=J'(B)[H]$ by the chain rule and $K'(B^{-1})[B^{-1}]=vI$ by scaling. Applying the upper tangent of $K$ at $B^{-1}$ to the preceding estimate, and that of $J$ at $B$, gives
\[
  0\leq J(B)+tJ'(B)[H]-J(B+tH)\leq \frac{vt^2}{1-|t|}I .
\]
Also $\|J'(B)[H]\|_\infty\le v$ by order and scaling. Taking the trace against $A/v$ and passing to the locally uniform holomorphic limit gives
\[
  0\le \delta_D(A,B+tH)-\delta_D(A,B)-t\Tr\big((\nabla_B\delta_D(A,B))H\big)
       \le \frac{t^2\Tr A}{1-|t|}.
\]

For $D\in\mathcal D_1$ and $\mathbf{X}=(A,B)$ put
\[
           \Sigma(\mathbf{X})=-B^{1/2}\nabla_B\delta_D(A,B)B^{1/2}.
\]
This is positive semidefinite by Lemma~\ref{lem:oneflags} and has trace $\Tr A$ by differentiation under scalar rescaling of $B$.

\begin{lemma}\label{law:orbit}
Suppose $\Tr A=1$ and let $G$ be the closed unitary group generated by $A^{\ii t},B^{\ii t}$, $t\in\R$. There is a random $\sigma$ on the orbit $\{gAg^*:g\in G\}$ satisfying
\[
                  \Sigma(\mathbf{X}^{\otimes n})=\E\sigma^{\otimes n}
                  \qquad(n\ge1).
\]
\end{lemma}
\begin{proof}
The states $\Sigma(\mathbf{X}^{\otimes n})$ are permutation invariant. For $\mathbf{X}=(A,B)$ and $\mathbf{Y}=(C,F)$, even with unnormalized references,~\eqref{eq:delta} gives
\[
  \delta_D(\mathbf{X}\otimes \mathbf{Y})=(\Tr C)\delta_D(\mathbf{X})+(\Tr A)\delta_D(\mathbf{Y}).
\]
Vary the reference on the first $k$ sites in direction $(B^{\otimes k})^{1/2} H (B^{\otimes k})^{1/2}$, leaving the other sites unchanged. Since $\Tr A=1$, the product formula gives
\[
 \Tr\big(\Sigma(\mathbf{X}^{\otimes n})(H\otimes I)\big)
      =\Tr\big(\Sigma(\mathbf{X}^{\otimes k})H\big).
\]
Thus we have a consistent exchangeable family. The quantum de Finetti theorem~\cite{Caves:2001unknown}, recalled in Section~\ref{supports}, gives the asserted tensor moments for some random state $\sigma$.

If $Q$ is a common reducing projection of $A^{\otimes n},B^{\otimes n}$, scale the reference by $e^t$ on its range alone. By the direct sum rule the derivative at zero is $-\Tr QA^{\otimes n}$. Hence
\[
                    \Tr Q\Sigma(\mathbf{X}^{\otimes n})=\Tr QA^{\otimes n}.
\]
The commutant of $(A^{\otimes n})^{\ii t}=(A^{\ii t})^{\otimes n}$ for all real $t$ is the commutant of $A^{\otimes n}$, and likewise for $B$. Hence the common reducing projections span the commutant of all $g^{\otimes n}$, $g\in G$. Averaging over $G$ with Haar probability projects onto this commutant in the trace inner product. It follows that
\[
  \int_G g^{\otimes n}\Sigma(\mathbf{X}^{\otimes n})(g^*)^{\otimes n}\,dg
       =\int_G (gAg^*)^{\otimes n}\,dg .
\]
Thus for a Haar unitary $g$ of $G$ independent of $\sigma$, the random matrices $g\sigma g^*$ and $gAg^*$ have identical tensor moments. Polynomials in matrix entries determine the law on the compact state space, since Hermiticity supplies the conjugate entries as well. Hence $g\sigma g^*$ lies on the indicated orbit almost surely, and so does $\sigma$ by invariance of the orbit.
\end{proof}

How can we use a common word for several pairs $\mathbf{X}_j=(A_j,B_j)$? Apply Lemma~\ref{law:orbit} to their direct sum after dividing the first inputs by their combined trace $a$. Every point of the resulting orbit has the form $a^{-1}\bigoplus_j\omega(\mathbf{X}_j)$ with a common $\omega\in\Omega$. Indeed it is a limit of common words, and the projection of $\Omega$ onto this finite list is compact. Reading the blocks and multiplying by $a$ gives a joint law on these coordinates without having to choose a word measurably. Restricting the $n$th tensor moment to a block indexed by $j_1,\ldots,j_n$ and cancelling $a^{-n}$ gives
\begin{equation}\label{law:tensor}
       \E\bigotimes_{\ell=1}^n\omega(\mathbf{X}_{j_\ell})
                 =\Sigma\left(\bigotimes_{\ell=1}^n \mathbf{X}_{j_\ell}\right).
\end{equation}
Here $\Sigma$ respects direct sums. Conjugation by independent scalar phases on the blocks makes the off-diagonal blocks of the gradient vanish, and differentiation of the direct-sum identity in Lemma~\ref{lem:oneflags} determines its diagonal blocks. Also $\Sigma$ scales linearly in the signal by~\eqref{eq:delta}.

Repetitions are allowed in~\eqref{law:tensor}. Since the entries are closed under conjugation by Hermiticity, these moments determine the law on each finite projection by Stone--Weierstrass. The distributions are therefore consistent. Their integrals define a positive normalized functional on the continuous functions depending on finitely many coordinates. These functions form a self-adjoint algebra separating the points of $\Omega$, hence are dense in $C(\Omega)$. Extension and the Riesz representation theorem give a unique regular Borel probability law $\mu$ on $\Omega$.

Taking $n=1$ gives~\eqref{law:grad}. Applying data processing to $(1-t)\id+t\Phi$ with $\Phi(A)=A$ and differentiating at $t=0+$ gives~\eqref{law:fixed}. Integrating from $B=A$ gives~\eqref{law:rec}, since $\delta_D(A,A)=0$.

\subsection{Data processing from channels fixing the signal}\label{law:processing}

Suppose now that only a law satisfying~\eqref{law:fixed} is given. We need to see why integrating its average produces a divergence, in particular why the result obeys data processing for channels that can change \emph{both} inputs. The freedom to use a direct sum of experiments in a single test will allow us to change the signal while keeping the total signal fixed.

\begin{proof}[Completion of the proof of Theorem~\ref{thm:law}]
\MakeLinkTarget*{proof:law}\label{proof:law}Write $T=T_\mu$. Take a cyclic list of pairs $(A_i,B_i)$ and channels $\Phi_i$ sending $A_i$ to $A_{i+1}$. On the direct sum, measure the block, apply $\Phi_i$ and put the output in the next block. This channel fixes $\bigoplus_i A_i$. Since $T$ respects direct sums,~\eqref{law:fixed} gives
\begin{equation}\label{law:cycle}
      \sum_i\Tr T(A_{i+1},B_{i+1})\big(\Phi_i(B_i)-B_{i+1}\big)\ge0 .
\end{equation}
No continuity of an individual limit word is needed. Keep the signal equal to $A$ and take identity channels between two points on a segment $B_t=B_0+tH$. For $r(t)=-\Tr T(A,B_t)H$ the two-point cycle reads
\[
                 (t-s)\big(r(t)-r(s)\big)\ge0 .
\]
Thus $r$ is nondecreasing. It is finite at both endpoints, hence Riemann integrable. Subdivide a closed polygon of references into short segments using identity channels. Each edge contributes a right Riemann sum to~\eqref{law:cycle}. Traversing the polygon backwards gives the negatives of the left sums. The integral around the polygon is therefore zero, giving independence of the polygonal path.

Denote the integral in~\eqref{law:rec} by $\delta(A,B)$. For any channel $\Phi$ with faithful outputs $A'=\Phi(A)$ and $B'=\Phi(B)$ use the cycle
\[
  (A,A)\xrightarrow{\id}(A,B)\xrightarrow{\Phi}(A',B')
       \xrightarrow{\id}(A',A')\xrightarrow{\Psi}(A,A),
       \qquad \Psi(Z)=(\Tr Z)A/\Tr A .
\]
The two identity arrows stand for subdivided reference segments. The $\Phi$ term is zero since $\Phi(B)=B'$, and the $\Psi$ term is zero since $\Tr A'=\Tr A$ gives $\Psi(A')=A$. Passing to the limit gives $\delta(A,B)\ge\delta(A',B')$.

The integral respects direct sums. For products we use
\[
 \Tr T(A\otimes A',B\otimes B')(H\otimes B')=(\Tr A')\Tr T(A,B)H .
\]
This holds before averaging because each $\omega$ respects tensor products and $\Tr\omega(A',B')=\Tr A'$. Vary the first reference from $A$ to $B$ with the other fixed at $A'$, then the second from $A'$ to $B'$. Path independence and the two versions of the last identity give
\[
 \delta(A\otimes A',B\otimes B')
       =(\Tr A')\delta(A,B)+(\Tr A)\delta(A',B').
\]
On commuting inputs every word fixes $A$ along the segment, giving the classical formula by integration. Hence the restriction $D$ to states belongs to $\mathcal D_1$, and the product formula with scalar pairs gives $\delta=\delta_D$.

Finally, monotonicity of the segment integrand and path independence give
\[
               \delta_D(A,B+H)-\delta_D(A,B)\ge-\Tr T(A,B)H .
\]
Apply this inequality to both signs of a small multiple of $H$. Lemma~\ref{law:regularity} then identifies $T$ with the negative reference gradient. Thus the given law satisfies~\eqref{law:tensor} by the tensor identity for each draw, and the uniqueness argument above applies. Affinity follows from~\eqref{law:rec}.

For fixed endpoints the monotone integrands in~\eqref{law:rec} have uniformly bounded endpoint values, since these are averages of continuous functions on $\Omega$. The upper and lower Riemann sums on $m$ equal intervals differ by $(r(1)-r(0))/m$ for the corresponding segment, hence converge uniformly in the law. Each sum is weak-star continuous, so the reconstruction is continuous. Admissibility is weak-star closed among regular probability measures on $\Omega$, hence compact. This proves the homeomorphism.
\end{proof}

\subsection{Atoms and extremality}

For example, to obtain the law for Umegaki relative entropy, draw $t$ on the real line with density $\pi/(2\cosh^2(\pi t))$ and take $\omega_t(A,B)=B^{\ii t}AB^{-\ii t}$. The resulting law is regular since $t\mapsto\omega_t$ is continuous. The substitution $y=e^{2\pi t}$ and the beta integral give
\[
  \int_{\R} e^{\ii st}\frac{\pi\,dt}{2\cosh^2(\pi t)}
   =\int_0^\infty \frac{y^{\ii s/(2\pi)}}{(1+y)^2}\,dy
   =\frac{s}{2\sinh(s/2)}
\]
with value one at zero. In an eigenbasis of $B$ with eigenvalues $b_j$, substituting $s=\log b_j-\log b_k$ shows that $T_\mu(A,B)$ has entries
\[
             A_{jk}\frac{\log b_j-\log b_k}{b_j-b_k},
\]
using $1/b_j$ for the quotient at equality. These are precisely the entries of the negative reference gradient of $\Tr A(\log A-\log B)$. By~\eqref{law:tensor} this determines the law, since each draw respects tensor products.

Could a law assign positive mass to a single function in $\Omega$? To test this, vary the signal by a rank-one projection about the identity. Each draw merely rotates the projection. We shall see that the average can nevertheless be made arbitrarily close to the maximally mixed state in any dimension.

\begin{corollary}\label{cor:nonatomic}
Every admissible law on $\Omega$ is nonatomic.
\end{corollary}
\begin{proof}
Let $\mu$ correspond to $D$ by Theorem~\ref{thm:law}. Fix a rank-one projection $P$ in dimension $d$ and put $A_\epsilon=I+\epsilon P$, $\epsilon>0$. By~\eqref{law:grad},
\begin{equation}\label{law:rankone}
 R_\epsilon(B)=\frac{\Sigma(A_\epsilon,B)-I}{\epsilon}
       =\int_\Omega \frac{\omega(A_\epsilon,B)-I}{\epsilon}\,d\mu(\omega).
\end{equation}
The integrand is a rank-one projection since $\omega(A_\epsilon,B)$ belongs to the unitary orbit of $A_\epsilon$. Thus a point mass $p$ would give $\|R_\epsilon(B)\|_\infty\ge p$ for every $d,P,B,\epsilon$.

To compute the limit in~\eqref{law:rankone} we first find the linear term in the signal by the two classical bounds. In an eigenbasis of $B$ with eigenvalues $b_j$ write $a_j=1+\epsilon P_{jj}$ and put $C_\epsilon=B^{-1/2}A_\epsilon B^{-1/2}$. Measuring in this basis and using the classical preparation in the proof of~\eqref{eq:maxcost} give
\[
 \sum_j a_j\log(a_j/b_j)
      \le \delta_D(A_\epsilon,B)
      \le \Tr B C_\epsilon\log C_\epsilon .
\]
Indeed, for $C_\epsilon=\sum_i l_i Q_i$ the classical inputs to the preparation are $(l_i q_i)_i$ and $(q_i)_i$ with $q_i=\Tr BQ_i$, of arbitrary traces as in~\eqref{eq:delta}. Both bounds have the same expansion, giving
\begin{equation}\label{law:signal}
 \delta_D(A_\epsilon,B)=-\Tr\log B+\epsilon\Tr P(I-\log B)+O(\epsilon^2).
\end{equation}
For the upper bound use $C_0=B^{-1}$, which commutes with $B$. In their common eigenbasis only the diagonal entries of the differential of $f(x)=x\log x$ enter the trace, giving the derivative
\[
 \Tr B f'(B^{-1})B^{-1/2}PB^{-1/2}=\Tr P(I-\log B).
\]
The remainders are locally uniform for positive definite $B$, by scalar Taylor expansion on the left and analyticity of the matrix function on the right.

To take the reference gradient in~\eqref{law:signal}, denote its remainder by $F_\epsilon(B)$. For fixed Hermitian $H$, the third derivatives of $t\mapsto F_\epsilon(B+tH)$ near zero are bounded uniformly for $0<\epsilon\le1$ by Lemma~\ref{law:regularity} and Cauchy's formula. A symmetric difference of step $h=\epsilon^{2/3}$ therefore gives
\[
 \Tr\big((\nabla_B F_\epsilon)H\big)
    =\frac{F_\epsilon(B+hH)-F_\epsilon(B-hH)}{2h}+O(h^2)
    =O(\epsilon^{4/3}).
\]
Testing on a basis shows that $\nabla_B F_\epsilon=o(\epsilon)$. The differential of the logarithm is self-adjoint in the trace inner product, as seen from its divided differences. Consequently
\[
 \lim_{\epsilon\downarrow0} R_\epsilon(B)
       =B^{1/2}(\mathrm d\log)_B[P]B^{1/2}.
\]

Now take $P_{jk}=1/d$ and $B=\diag(e^{Lj})_{j=1}^d$. The limit matrix has diagonal entries $1/d$ and off-diagonal entries
\[
             \frac{L(j-k)}{2d\sinh(L(j-k)/2)} .
\]
Sending $L$ to infinity gives $I/d$. Thus $p\le1/d$ in every dimension and no point has positive mass. Finally, any atom would contain a compact subset of positive and hence full relative mass by regularity. Some point of that subset has positive mass in every relative neighborhood, since otherwise finitely many null sets would cover it. Each such neighborhood then has the full mass of the atom, so outer regularity gives a point mass.
\end{proof}

Even an extreme relative entropy therefore has a nonatomic law. What prevents us from perturbing this law in two opposite directions? For each triple $(A,B,\Phi)$ as in~\eqref{law:fixed} let $f$ be the continuous real function on $\Omega$ obtained by evaluating its left hand side at a point mass. A perturbation must preserve every equality $\int f\,d\mu=0$, and one perturbation size must work for all strict inequalities, even those arbitrarily close to equality.

\begin{corollary}\label{law:extreme}
An admissible $\mu$ gives an extreme point of $\mathcal D_1$ if and only if there is no nonzero real $h\in L^\infty(\mu)$ of mean zero satisfying, for some finite $C\ge0$ and all the tests $f$,
\[
                     \left|\int hf\,d\mu\right|\le C\int f\,d\mu.
\]
\end{corollary}
\begin{proof}
Such an $h$ gives the two distinct admissible laws $(1\pm\epsilon h)\mu$ for sufficiently small $\epsilon>0$. Conversely, in any nontrivial midpoint decomposition of $\mu$ into admissible laws the two densities with respect to $\mu$ are $1\pm h$ with $|h|\le1$. Their admissibility gives the inequality with $C=1$.
\end{proof}

\section{The sign of the qutrit orientation test}\label{app:orientation}

\begin{proof}[Proof of Proposition~\ref{orient:thm}]
\MakeLinkTarget*{proof:orientation}\label{proof:orientation}
Work in a basis with $\sigma=\diag(f_0,f_1,f_2)$ and write $\mathbf{f}=(f_0,f_1,f_2)$. Put $A=\log \rho$, $B=\log \sigma$ and $\Delta_s=Q_s(\rho,\sigma)-Q_s(\rho^\T,\sigma^\T)$. Transposing the inputs and transposing back leaves $V_s$ unchanged and negates the commutator in Lemma~\ref{orient:expansion}. Exponentiating and taking the trace gives
\[
 \Delta_s=-2cs^2\Tr V_0\,\ii[A,B]+O(s^3).
\]
We need a bound even when the leading coefficient is arbitrarily small. We first find all its vanishing factors, then show that they divide the full difference.

Interpolate $x^{1-\alpha}$ by a quadratic on the eigenvalues of $\rho^{-1/2}\sigma\rho^{-1/2}$, using divided differences with multiplicity throughout. This gives
\[
 V_0=c_0\rho+c_1 \sigma+c_2 \sigma\rho^{-1}\sigma ,
\]
where $c_2$ is a strictly negative second divided difference. Since $\rho$ commutes with $A$ and $\sigma$ with $B$, only the last term contributes to the trace. Write $A=\sum_{j=0}^2 a_j\rho^j$ and $\rho^{-1}=\sum_{j=0}^2 b_j\rho^j$. On each cyclic edge $jk=01,12,20$ we have $\im(A_{jk}(\rho^{-1})_{kj})=(a_1b_2-a_2b_1)J_\rho$. Thus
\[
 \Tr \sigma\rho^{-1}\sigma\,\ii[A,B]
 =-2(a_1b_2-a_2b_1)J_\rho
    \sum_{jk=01,12,20}f_jf_k(\log f_k-\log f_j).
\]

Both spectral factors can be read from the same determinant. For $\mathbf{x}=(x_0,x_1,x_2)$ with distinct positive entries put
\[
 d(\mathbf{x})=\frac{\det(1,\log x_j,1/x_j)_{j=0}^2}{\det(1,x_j,x_j^2)_{j=0}^2},
\]
where $j$ indexes the rows. Factoring through the Vandermonde determinant at $y_j=\log x_j$ shows that $d(\mathbf{x})$ is the second divided difference of $e^{-y}$ times the three first divided differences of $\log x$. It extends continuously and stays strictly positive at repeated points. The interpolation coefficients give $a_1b_2-a_2b_1=d(\spec \rho)$. The cyclic sum is $\det \sigma$ times $\det(1,\log f_j,1/f_j)_{j=0}^2$, hence equals $\det \sigma\,d(\mathbf{f})\prod_{j<k}(f_k-f_j)$. The coefficient of $s^2$ divided by $J_\rho\prod_{j<k}(f_k-f_j)$ therefore extends continuously as $4c\,c_2\,d(\spec \rho)d(\mathbf{f})\det\sigma<0$ and is bounded away from zero on the spectral box.

To treat the remainder, rephase so that $\rho_{01}=x$ and $\rho_{12}=y$ are real and put $z=\im \rho_{20}$. Then $J_\rho=xyz$. If $xyz=0$ we can make both matrices real by rephasing. The same holds if two $f_j$ agree, by diagonalizing the compression of $\rho$ to the repeated eigenspace and rephasing the remaining couplings. In either case $\Delta_s$ vanishes by simultaneous unitary invariance. These arguments hold on the positive cone without trace normalization.

By Lemma~\ref{class:analytic}, $\Delta_s$ is real analytic in the entries and in $s$ near zero. Hence we can divide successively by the linear factors of $xyz\prod_{j<k}(f_k-f_j)$, since after each division the quotient still vanishes on a dense subset of each remaining hyperplane. The analytic quotient is still divisible by $s^2$. Its value after this last division at $s=0$ is the nonvanishing coefficient computed above. Compactness gives the uniform estimate. The negative coefficient multiplies $J_\rho\prod_{j<k}(f_k-f_j)=-\chi(\rho,\sigma)$, giving the asserted sign. For such $s$ the zero set of $\Delta_s$ consists of pairs admitting a real basis, and a common unitary taking the pair to its transpose always gives equality.

For the second assertion let $F(u,v)$ be the transpose difference of $\Tr\rho\log P$ in Lemma~\ref{orient:expansion} with $A=\log\rho$ and $B=\log\sigma=\diag(y_j)$, where $y_j=\log f_j$. First vary the three entries $z_j$ of the second log label independently. As above, the analytic difference is divisible by $J_\rho\prod_{j<k}(z_j-z_k)$ and also by $u$, since it vanishes when only the second label remains. Substitution of $z_j=vy_j$ gives the factor $uv^3 J_\rho\prod_{j<k}(y_j-y_k)$.

On the cyclic edges $\im(\rho_{kj}A_{jk})=-a_2J_\rho$, with $a_2<0$ the second divided difference of $\log$ on the spectrum of $\rho$. The three cyclic cubed gaps sum to $-3\prod_{j<k}(y_j-y_k)$. Thus Lemma~\ref{orient:expansion} gives
\[
 [uv^3]F=2c_3\Tr\rho\,\ii[B,[B,[B,A]]]
        =-12c_3a_2J_\rho\prod_{j<k}(y_j-y_k).
\]
Taking $u=v=s$ and multiplying by $-4/s$ gives the positive factor $48c_3a_2$ in front of $s^3 J_\rho\prod_{j<k}(y_j-y_k)$. The divided differences of $\log$ on the spectral box preserve the sign and give the uniform bounds.

\end{proof}

\section*{Statements and Declarations}

\noindent\textbf{Acknowledgments.} This work has been supported by the Polish National Science Centre through Sonata grant (2022/47/D/ST2/02058). This work was also supported in part by a grant of access to OpenAI models through the ChatGPT for Academic Researchers program.

\smallskip\noindent\textbf{Competing interests.} The author declares no competing interests relevant to this work.

\smallskip\noindent\textbf{Data availability.} No datasets were generated or used in this work.

\smallskip\noindent\textbf{AI use declaration.} The author conceived the idea of using complex interpolation to address the characterization of additive quantum Rényi divergences. The author developed this work over the course of nine months, with assistance of large language models (LLMs). LLMs were used to refine arguments, verify proofs and compare results with the literature, and
for drafting, editing and preparing the figures. The author verified all results and takes full responsibility for this work.

{\small
\providecommand{\href}[2]{#2}\begingroup\raggedright\endgroup
}
\end{document}